\documentclass[a4paper,11pt]{article}
\usepackage{jheppub} %
\usepackage{lineno}
\usepackage{makecell}
\usepackage{amsmath}
\usepackage{enumitem}
\usepackage{multirow}
\usepackage{tablefootnote}
\usepackage[table]{xcolor} 
\usepackage{tikz}
\usepackage{tikz-cd}
\usepackage{physics}
\usepackage[breakable]{tcolorbox}
\usepackage[normalem]{ulem}
\usepackage{float} 
\usetikzlibrary{decorations.markings}
\tcbuselibrary{breakable} 
\usepackage{cleveref}

\newcommand{\crl}[1]{\left\{ #1 \right\}}
\newcommand{\bv}[1]{\boldsymbol{#1}}
\newcommand{\BV}[1]{\bv{{\rm{#1}}}}

\newcommand{\bz}{\mathbb{Z}}

\def\beq{\begin{equation}}
\def\eeq{\end{equation}}
\def\bea{\begin{eqnarray}}
\def\eea{\end{eqnarray}}

\newcommand{\smod}{\text{ mod }}

\newcommand{\Ad}{\operatorname{Ad}}
\newcommand{\Hom}{\operatorname{Hom}}

\newcommand{\diag}{\operatorname{diag}}

\newcommand{\coker}{\operatorname{coker}}
\newcommand{\im}{\operatorname{Im}}
\newcommand{\Ker}{\operatorname{Ker}}

\newcommand{\Sym}{\operatorname{Sym}}
\newcommand{\Spin}{\text{Spin}}
\newcommand{\SO}{SO}

\providecommand{\reviewedit}[1]{{#1}}

\title{\Large Global Structures in Spontaneously Broken Gauge Theories}

\author[1]{\small Youngho Go,}
\author[1]{\small Sungwoo Hong,}
\author[2]{\small Sung Mook Lee,}
\author[3, 4]{\small Lian-Tao Wang}

\affiliation[1]{Department of Physics, Korea Advanced Institute of Science and Technology, Daejeon 34131, Korea}
\affiliation[2]{Theoretical Physics Department, CERN, CH-1211 Geneva 23, Switzerland}
\affiliation[3]{Department of Physics, Kadanoff Center for Theoretical Physics \& Enrico Fermi Institute, University of Chicago}
\affiliation[4]{Kavli Institute for Cosmological Physics, University of Chicago,  Chicago IL 60637, USA}

\emailAdd{edwardgo@kaist.ac.kr}
\emailAdd{sungwooh@kaist.ac.kr}
\emailAdd{sungmook.lee@cern.ch}
\emailAdd{liantaow@uchicago.edu}

\abstract{The global structure of a gauge group contains information beyond its Lie algebra and can have important consequences for the spectrum of particles and topological defects. In a spontaneously broken gauge theory, this structure is determined by the precise embedding of the unbroken gauge group into the ultraviolet (UV) gauge group. This is particularly relevant in the context of UV completion of the Standard Model into Grand Unification Theories (GUTs). We develop a systematic framework for determining the global structure of the infrared (IR) gauge group from this UV information. We also show how nontrivial quotients can arise from overlaps among the centers of different IR group factors. Several complementary methods are presented for extracting the global structure, using branching rules, projection matrices, and Smith normal form, and are applied to a variety of symmetry-breaking patterns relevant for GUTs. We further generalize the analysis to UV gauge groups with nontrivial global structure and determine which part of the UV quotient descends to the IR. This leads to constraints on the allowed IR particle spectrum, including an all-or-none rule for the branches of a UV irreducible representation. Finally, we relate the UV and IR global structures to the topology of the vacuum manifold and show how they control the topological charge sectors of magnetic monopoles and cosmic strings for connected stabilizers. These results provide a systematic way to connect discrete global information in UV completions to potentially observable low-energy particle spectra and topological defects.}

\preprint{CERN-TH-2026-358}

\begin{document}
\maketitle
\flushbottom

\section{Introduction}
\label{sec:intro}

Symmetries, both gauged and global, play indispensable roles in fundamental physics and, in particular, in particle physics.
They organize the spectrum of particles, constrain their interactions, and often provide an essential guiding principle for physics beyond the Standard Model (SM).
Over the past decade, the notion of global symmetry in quantum field theory has been substantially extended by the development of generalized global symmetries~\cite{GSreviewGaiotto2015,GSreviewSchafer2024,GSreviewBrennanHong2023}.
Among other things, this framework encompasses symmetries acting on extended operators, such as lines and surfaces, and non-invertible symmetries, for which the composition of symmetry operators need not admit an inverse.
These developments have brought renewed attention to global aspects of symmetry groups and gauge theories that are not apparent from their Lie algebras or from perturbation theory around the vacuum.

In this paper, we focus on one such aspect, the \emph{global structure} of a gauge group in a spontaneously broken gauge theory.
To illustrate the distinction between a Lie algebra and a Lie group, consider $SU(2)$ and $SO(3)$.
Both have the same Lie algebra, $\mathfrak{su}(2)\simeq\mathfrak{so}(3)$, but the groups are globally different: $SO(3)\cong SU(2)/\mathbb{Z}_{2}$.
The former admits both integer- and half-integer-spin representations, whereas the latter admits only integer-spin representations.
More generally, a compact connected Lie group $H$ with a semisimple Lie algebra $\mathfrak{h}$ can be written as
    \begin{equation}
        H \cong \frac{\widetilde{H}}{\Gamma} \,, \qquad \Gamma \subseteq Z(\widetilde{H}) \, , \label{eq:IntroGlobalStructure}
    \end{equation}
where $\widetilde{H}$ is the unique simply connected group associated with $\mathfrak{h}$ and $Z(\widetilde{H})$ denotes its center.
Throughout this paper, we refer to the discrete quotient subgroup $\Gamma$, together with the specification of its embedding into the center, as the global structure.
The simply connected groups associated with $\mathfrak{su}(n)$, $\mathfrak{so}(n)$ (for $n\geq 3$), and the compact symplectic algebra are $SU(n)$, $\operatorname{Spin}(n)$, and the compact symplectic group, respectively.
When the Lie algebra contains $\mathfrak{u}(1)$ factors, we use a compact covering group with properly normalized $U(1)$ factors in Eq.~\eqref{eq:IntroGlobalStructure}; 
we explain this convention in Appendix~\ref{Appendix:RepresentationTheory}.\footnote{We concentrate on connected gauge groups in this paper. Disconnected unbroken gauge groups can carry further discrete information through their group of connected components and its action on the identity component.
This information, which we refer to as topological-sector data, is distinct from a central quotient of a connected group; it is the subject of our companion work~\cite{GSreviewTopologicalSectors}. The notion of ``coupling a QFT to a TQFT'' was introduced in \cite{Kapustin:2014gua}, and possible TQFT couplings in axion theories and their effects on axion defects were subsequently explored in \cite{Brennan:2023kpw}. A more general study of the implications of TQFT couplings, together with the global structure of gauge groups, for both topological and non-topological defects will be presented in \cite{GSreviewBrennanHongLES}.}

A particularly familiar example is the SM gauge group. With the usual integer normalization of hypercharge, the observed matter and Higgs representations are compatible with four choices of global structure~\cite{GSreviewHucks1991,GSreviewTong2017}:
    \begin{equation}
        H_{\rm SM}=\frac{SU(3)_{C}\times SU(2)_{L}\times U(1)_{Y}}{\mathbb{Z}_{N}} \, , \qquad N=1,2,3,6 \, , \label{eq:IntroSMGlobalForms}
    \end{equation}
where $\mathbb{Z}_{N}$ is a subgroup of the diagonal $\mathbb{Z}_{6}$ that acts trivially on the known SM multiplets. The choice among these global forms is not fixed by the observed local particle content. While the Lie algebra and a specified set of local fields determine much of the familiar perturbative physics, the global structure constrains additional representations, the spectrum of genuine line operators, and the allowed gauge bundles. It can thereby affect charge quantization, nonperturbative effects, and the topology of the vacuum manifold. In the conventional $SU(5)$ grand unified theory (GUT)~\cite{Georgi1974}, for example, the unbroken SM gauge group has the $\mathbb{Z}_{6}$ quotient. The identification follows from the overlap of the embedded color, weak, and hypercharge subgroups, rather than from a choice made independently in the low-energy theory.

Global aspects of gauge groups have long played a role in unified theories and in the study of topological defects. In addition to the familiar GUT monopoles, multi-stage symmetry breaking can produce monopoles attached to strings or domain walls bounded by strings~\cite{Lazarides1980,Lazarides1980va,Kibble1982A}.
Identifications of vacua by gauge transformations also underlie the Lazarides--Shafi mechanism for the axion domain wall problem~\cite{GSreviewLazaridesShafi1982}. The role of global structure in this mechanism and its implications for the structure of axion string--domain wall networks were recently elucidated in \cite{GSreviewDFSZ2026}.
The importance of the global structure of symmetry groups is also manifest in condensed matter systems. For example, the spin and pseudospin symmetries of the Hubbard model at the particle-hole symmetric point form $SO(4) \cong [SU(2)_{\rm spin} \times SU(2)_{\eta}]/\mathbb{Z}_2$, where the diagonal $\mathbb{Z}_2$ quotient imposes correlations between the quantum numbers of physical states~\cite{GSreviewYangZhang1990,GSreviewEsslerKorepin1994}. The global topology of symmetry-breaking manifolds also has observable consequences for topological defects: the order-parameter manifold $SO(3) \cong SU(2)/\mathbb{Z}_2$ of a ferromagnetic spin-one Bose--Einstein condensate supports vortices with $\mathbb{Z}_2$ topological charges, as demonstrated experimentally~\cite{GSreviewKawaguchiUeda2012,GSreviewWeiss2019}.
In formal quantum field theory, different global forms of a gauge algebra and different choices of genuine magnetic and dyonic lines lead to distinct theories even when their local correlation functions on flat spacetime agree~\cite{GSreviewAharony2013}. These examples emphasize that global information has physical content well beyond the classification of Lie algebras.

The language of generalized symmetries makes the global-structure distinction particularly transparent. Suppose a subgroup $\Gamma$ of the center of a covering gauge group acts trivially on all dynamical matter. Then it defines an electric one-form global symmetry: its topological surface operators act on Wilson lines, which describe electrically charged probes, by the corresponding center phases. Gauging a gaugeable subgroup of this symmetry amounts to summing over the associated two-form gauge backgrounds. At the level of the gauge group this replaces $\widetilde{G}$ by $\widetilde{G}/\Gamma$, so that a Wilson line in a representation charged under $\Gamma$ is no longer a genuine Wilson line of the quotient theory. Conversely, additional magnetic flux sectors are admitted. In a four-dimensional gauge theory with simply connected semisimple cover, the corresponding magnetic one-form symmetry in the absence of dynamical magnetic charges has group $\Hom(\Gamma,U(1))$, the character group of $\pi_{1}(G)\cong\Gamma$. Matter fields, dynamical monopoles, and discrete theta parameters must be taken into account in specifying the actual higher-form symmetries and the full spectrum of genuine electric, magnetic, and dyonic lines~\cite{GSreviewGaiotto2015,GSreviewAharony2013,GSreviewTong2017}. In particular, a gauge group does not by itself specify every possible choice of line operators or topological terms. The group-theoretic restriction on electric representations, which is central to the analysis below, is independent of these additional choices.

Another way to see the physical effect of the quotient is through the global definition of the gauge field. Transition functions of a $\widetilde{G}/\Gamma$ bundle can be lifted locally to $\widetilde{G}$, but the lifted functions can fail to satisfy the cocycle condition on triple overlaps by an element of $\Gamma$. The resulting discrete flux, or obstruction to lifting the bundle, allows topological charges of individual gauge factors to take fractional values on suitable spacetime manifolds. Such fractional instanton sectors can change the selection rules of anomalous chiral symmetries and the quantization of topological couplings. More generally, if several gauge or global symmetry factors have a shared center identification, fractional fluxes in different factors can be correlated so that every matter field is nevertheless globally well-defined. Examples are color-flavor-$U(1)$ (CFU) or baryon-color-flavor flux backgrounds~\cite{GSreviewAnberPoppitzBCF,Anber:2021iip,GSreviewAnberPoppitzSM}.
Fractional instanton numbers can arise in the presence of nontrivial background fluxes for an electric one-form symmetry. Upon gauging this symmetry, the corresponding gauge-bundle sectors are included in the dynamical path integral. This illustrates how theories with the same Lie algebra and local Yang--Mills Lagrangian, but different global structures, can admit different topological sectors and consequently exhibit different nonperturbative physics.

There are now several concrete particle-physics applications of these ideas. The quantization of axion couplings to the SM gauge fields depends on the global form in Eq.~\eqref{eq:IntroSMGlobalForms}~\cite{GSreviewAxionQuantization2024,GSreviewAxionWalls2024,GSreviewReece2023}. Fractional instantons and the associated generalized chiral symmetries have also motivated mechanisms for generating small symmetry-breaking effects through UV nonperturbative physics, including small neutrino masses in gauged lepton-flavor models~\cite{GSreviewNeutrino2022} and a massless-quark approach to the strong CP problem based on non-invertible Peccei--Quinn symmetry~\cite{GSreviewStrongCP2024}. See also \cite{Delgado:2024pcv,Hong:2025qbw,Delgado:2026lwj} for other related applications.
In axion theories, the global structure can affect both the identification of the axion vacua and the species of cosmic strings to which domain walls attach. Recent work on non-invertible symmetry breaking by small instantons and on the DFSZ axion illustrates how such information is relevant for the domain wall problem and its possible cosmological signatures~\cite{GSreviewAxionWalls2024,GSreviewDFSZ2026}. The important lesson is that the same apparent low-energy Lagrangian can arise in theories whose nonperturbative and topological physics are substantially different.

The electric-representation constraints furnish another potentially more direct phenomenological probe. Searches for fractionally charged particles, including fractionally charged hadrons and leptons, have been proposed as a way to discriminate between possible SM global forms and to rule out certain UV completions~\cite{Koren2024,Alonso2025A,Koren:2025utp}. Recent studies have also identified distinctions among SM gauge groups in their topological responses, in analogy with fractional transport coefficients in condensed matter physics~\cite{Hsin:2024lya,Wan:2024kaf}. Fractional topological sectors of the SM and their relation to generalized symmetries have continued to be explored, including in gravitational-instanton backgrounds~\cite{GSreviewAnber2026}. Although the experimental accessibility of these effects varies, together they illustrate why determining the global form of a gauge group is an important question in particle phenomenology.

These considerations suggest a potential sensitivity to the far UV. For instance, the SM algebra can originate from $SU(5)$, Pati--Salam, or trinification models, with different possible global forms of the SM gauge group depending on the UV groups and the actual embeddings~\cite{Georgi:1974sy,PatiSalam1974,Glashow:1984gc}. It is therefore not enough to specify a Lie-algebra breaking pattern: inequivalent embeddings of the same unbroken algebra, as well as different UV global structures for the same embedding, can lead to different IR representation and defect spectra. At the same time, distinct UV constructions can lead to the same IR group, so reconstructing the UV is in general an inverse problem rather than a unique identification. Understanding which information is retained after symmetry breaking, and which low-energy observables might probe it, is one of the motivations for the present work.

Questions about the global structure of a gauge group arise from two complementary starting points. In a given UV construction, the gauge group, Higgs and matter representations, and symmetry-breaking vacuum could all be specified. The task is then to determine the global structure of the IR gauge group and its consequences, including constraints on quantum numbers of the particles in the low-energy spectrum and the possible presence of magnetic monopoles and cosmic strings. More often, however, we start from low-energy observations and search for possible UV completions. Moreover, the IR information may be incomplete because additional light particles may remain undiscovered, and the known particles need not uniquely determine the global form of the gauge group. The Standard Model provides a familiar example, since its observed particle content is compatible with several global forms of the same gauge algebra. In this situation, it is useful to explore a broad range of UV theories, such as grand unified theories, determine which IR global structures they produce, and identify consequences that could distinguish them. Therefore, both approaches, especially the latter, require an efficient way to connect UV embeddings to IR global structure.

In this paper, we develop a systematic framework for establishing this connection, illustrate it with numerous examples, and collect results useful for model building. We first consider a simply connected UV gauge group. Starting from the embedding of the unbroken Lie algebra, we identify the discrete kernel of the corresponding group homomorphism, which determines the quotient needed to obtain the connected IR gauge group. We then translate this statement into practical methods based on center identifications, branching rules, and projection matrices, culminating in an approach based on Smith decomposition that determines both the quotient group and the associated charge constraints. We next extend the analysis to UV gauge groups that are themselves quotients of their simply connected covers. We show that only the part of the UV quotient lying in the connected unbroken subgroup produces an additional IR identification, and implement this restriction by applying the same lattice methods to the allowed UV weights. We also discuss how the UV quotient constrains the choice of Higgs representation. Turning to the particle spectrum, we derive the resulting conditions on IR representations and establish an all-or-none rule: the additional center identifications inherited from the UV either permit every branch of a given UV irreducible representation or exclude every branch. When the breaking preserves rank, the entire UV quotient descends. On the other hand, when the rank decreases, some UV restrictions can become invisible to the IR gauge group. These are statements about the quantum numbers permitted by the global form, rather than predictions that particular particles must be present.

Finally, we relate the UV and IR global structures to the topology of the vacuum manifold. For connected UV and IR groups, this determines the topological charge sectors of monopoles and cosmic strings associated with the given breaking. In particular, we show how UV center identifications that do not descend to the connected IR group can give rise to nontrivial string sectors. A more comprehensive analysis, allowing for disconnected unbroken gauge groups and using the maps in the long exact sequence of homotopy groups to relate the charges and possible junctions of defects to the underlying symmetry groups, is being developed in separate work~\cite{GSreviewBrennanHongLES}. In particular, the latter work formulates the inverse problem of extracting UV and IR global information from defect data. Together with the analysis of topological sectors in Ref.~\cite{GSreviewTopologicalSectors}, this provides a natural extension of the connected-group analysis presented here.

The rest of this paper is organized as follows. In Section~\ref{sec:SimplyConnectedUVGaugeGroup}, we develop several complementary group-theoretic methods for determining the IR global structure with a simply connected UV gauge group: the kernel of the group homomorphism, overlaps of subgroup centers, branching rules of faithful representations, and Smith decomposition of the projection matrix. In Section~\ref{NontrivialUVGlobalStructure}, we incorporate a nontrivial UV quotient and explain how to construct appropriate Higgs representations and a modified projection matrix that implements the UV constraints. In Section~\ref{Section:ConstraintsonIRRepGS}, we establish the all-or-none rule for the branching of a UV irreducible representation and give a criterion, based on the kernel weights of the projection matrix, for determining which UV center elements survive in the IR. In Section~\ref{sec:DefectsGlobalStructure}, we derive the relation between global structure and the topological charge sectors of defects for connected groups. Section~\ref{sec:GlobalStructureTables} collects results for a number of breaking patterns, including exceptional gauge groups. We conclude in Section~\ref{sec:ConclusionGlobalStructure}. Readers interested primarily in applications can locate the principal statements in the gray boxes throughout the main text. Appendix~\ref{Appendix:RepresentationTheory} provides a self-contained review of the group-theoretic ingredients; the subsequent appendices give further proofs, details of Smith decomposition, and a short review of exact sequences of homotopy groups.

Although many of our examples are drawn from GUTs and particle physics, the methods themselves concern the global forms of embedded compact Lie groups and are not restricted to these applications. The renewed interest in generalized symmetries provides a particularly promising setting in which to investigate the largely unexplored phenomenological consequences of global information. We hope that the tools developed here will facilitate such investigations, both within and beyond particle physics.
\section{IR Global Structure with Simply-Connected UV Gauge Group} \label{sec:SimplyConnectedUVGaugeGroup}

We consider a spontaneously broken gauge theory such as a grand unified theory (GUT) or the Standard Model (SM), and our primary goal is to develop group theory methods to determine the global structure of the unbroken gauge group.

Suppose a gauge theory based on a compact Lie group $G$ at short distance (UV) is spontaneously broken at large distance (IR) to a subgroup $H \subset G$.
The connected IR group $H$ may take the form $H=\widetilde{H}/\Gamma$, where $\Gamma$ is a discrete central subgroup. For a semisimple algebra $\widetilde H$ is the simply connected cover; when abelian factors are present we instead use a compact covering group as defined in Appendix~\ref{Appendix:RepresentationTheory}. A disconnected stabilizer additionally requires its component group and the associated extension data. We reserve the term global structure for the central quotient of the connected group, and discuss the other discrete data in the companion work~\cite{GSreviewTopologicalSectors}.

As we discuss in detail below, the global structure can be determined by knowing exactly how the IR symmetry group $H$ is embedded in the UV symmetry group $G$, and we will denote the ``embedding of $H$ inside $G$" as $ H \hookrightarrow G $, while we write $ G \rightarrow H $ to mean breaking of $G$ to $H$.
More precisely, a spontaneous symmetry breaking pattern $ G \rightarrow H $ includes a Higgs field responsible for such a pattern in the definition, while the embedding $H \hookrightarrow G$ does not.
However, even when we talk about the embedding $ H \hookrightarrow G $, one is always guaranteed to find a Higgs representation and its vev (or the vev of any other operators responsible for SSB) which realizes the corresponding $  G \rightarrow H$ \cite{Brocker1985}.
Because of this, we will use these two terminologies interchangeably throughout this paper. Also, throughout this paper, unless otherwise specified, $ G $ is connected and symmetry breaking arrows specify the connected unbroken subgroup $ H $.

\subsection{Invitation. $ SU(3) \rightarrow SU(2) / \Gamma_{0} $}

We begin with a simple example where the symmetry breaking is described by a \emph{Lie algebra} breaking pattern $\mathfrak{su}(3) \rightarrow \mathfrak{su}(2)$.
We further assume that the UV symmetry group is $SU(3)$. Then, the IR symmetry group could be either $SU(2)$ or $SO(3) = SU(2) / \mathbb{Z}_2$.

The Lie algebra of $\mathfrak{su}(2)$ contains generators $T_i =\sigma_{i}/2, \ i=1,2,3$, where $ \sigma_{i}$s are Pauli matrices, while $\mathfrak{su}(3)$ is generated by $A_i =\lambda_{i}/2, \ i=1,...,8$, where $\lambda_{i}$s are Gell-Mann matrices.\footnote{See Appendix \ref{Appendix:RepresentationTheory} for our conventions for Lie algebra generators.}
Here, we first use known facts to make a few useful observations, and later we present more general conceptual points and concrete methods to extract global structure information.

If $H_{0}=SU(2)$, then its generators can be embedded in $\mathfrak{su}(3)$ as $T_i \mapsto A_i, \ i=1,2,3$.
On the other hand, if $H=SO(3)$, its generators $T_i, \ i=1,2,3$, can be instead embedded as $T_1 \mapsto 2 A_2, \ T_2 \mapsto 2A_5, \ T_3 \mapsto 2 A_7$.
Here, one must include the factor $2$ to embed $T_{i}$ into $\mathfrak{su}(3)$ as a $\mathfrak{su}(2)$ subalgebra with proper normalization. 

The difference between two embeddings can be detected by considering a special group element, i.e. a center element, obtained by direct exponentiation of $T_3 \in \mathfrak{su}(2)$. We recall that the center of a group $G$, denoted as $Z(G)$, is the subgroup consisting of elements that commute with every element of $G$. Concretely, let us consider $\exp (i 2 \pi T_3)$. If $H_{0}=SU(2)$, we have 
    \begin{equation}
        e^{i 2 \pi T_3} \mapsto e^{i 2 \pi A_3} =\diag(-1, -1, 1) \, . \label{eq:SU3toSU2}
    \end{equation}
On the other hand, if $H_{0}=SO(3)$, we instead have
    \begin{equation}
        e^{i 2 \pi T_3} \mapsto e^{i 4 \pi A_7} =1 \, . \label{eq:SU3toSO3}
    \end{equation}
These two different cases can be explained in a single framework, if we understand $SO(3)$ as $SU(2)$ with the elements of its $\mathbb{Z}_{2} = \crl{1, -1}$ subgroup identified with each other.
The former case \eqref{eq:SU3toSU2} maps $-I_2$ of $SU(2)$ to $\diag(-1,-1,1)$ in $SU(3)$, which is nontrivial but not central, implying no identification in $SU(2)$.
On the other hand, the latter case \eqref{eq:SU3toSO3} maps $-1$ of $SU(2)$ to $1$ of $SU(3)$ instead, implying the $\mathbb{Z}_2$ identification, and hence $\mathbb{Z}_2$ global structure.\footnote{The SSB pattern $SU(3) \rightarrow SU(2)$ can be achieved by a Higgs in the $SU(3)$ fundamental representation, with a branching rule $ \BV{3} \rightarrow \BV{1} + \BV{2} $.  The other case $SU(3) \rightarrow SO(3)$ can be realized by a Higgs field in the symmetric rank 2 tensor, which branches as $ \BV{6} \rightarrow \BV{1} + \BV{5} $.}

We can phrase the lesson learned here more generally as follows.
Suppose we have an SSB process $\mathfrak{g} \rightarrow \mathfrak{h}$, and $\widetilde{H}$ and $\widetilde{G}$ are universal covering groups associated to $\mathfrak{h}$ and $\mathfrak{g}$, respectively. 
In this case,  we have an injective (one-to-one) Lie algebra homomorphism $\varphi: \mathfrak{h} \hookrightarrow \mathfrak{g}$, which describes the embedding of $\mathfrak{h}$ inside $\mathfrak{g}$.
Now, we lift this to a Lie group homomorphism $\widetilde{\Phi}:\widetilde{H} \longrightarrow \widetilde{G}$.
In general, this map is not necessarily injective, and could have a nontrivial kernel $\Gamma_{0}$ which is mapped to the identity element of $ \widetilde{G} $. 
The kernel $\Gamma_{0}$ is always a subgroup of the center of $\widetilde{H}$,\footnote{Given a group homomorphism $\widetilde{\Phi}: \widetilde{H} \longrightarrow \widetilde{G}$, its kernel $\Gamma_{0}$ is always a normal subgroup within $\widetilde{H}$.
Also, since the associated Lie algebra homomorphism $\varphi: \mathfrak{h} \hookrightarrow \mathfrak{g}$ is injective, it must be discrete.
Then any discrete normal subgroup of a connected Lie group must be a subgroup of the center of $\widetilde{H}$.
To show the last statement, take any $\gamma \in \Gamma_{0}$ and any $h \in \widetilde{H}$. Then $h \gamma h^{-1} \in \Gamma_{0}$.
Define a curve $h(t)$ such that $h(0) = e$ and $h(1) = h$. Using this, we define a curve $h(t) \gamma h(t)^{-1}$. 
Since $\Gamma_{0}$ is a normal subgroup, this curve must lie within $\Gamma_{0}$. 
But since $\Gamma_{0}$ is discrete, this curve can only be constant, implying $h(t) \gamma h(t)^{-1} = \gamma$.}
so we can extract $\Gamma_{0}$ by examining how center elements of $\widetilde{H}$ are mapped to $\widetilde{G}$.
We then mod out $\widetilde{H}$ with this $\Gamma_{0}$, and construct the injective Lie group homomorphism $\Phi: H_{0} \hookrightarrow \widetilde{G}$, where $H_{0} \cong \widetilde{H} / \Gamma_{0}$. This gives our Lie group SSB process $\widetilde{G} \rightarrow H_{0}$.

In this section, we develop a general framework on calculating $\Gamma_{0}$. We will first begin with the case where $ G $ is simply connected so that $ \widetilde{G} = G $. 
Later in Section~\ref{NontrivialUVGlobalStructure}, we will weaken this constraint, allowing nontrivial global structure of the UV group $ G $.

\subsection{Simple $H_{0} \subset \widetilde{G}$}\label{GlobalStructureSimpleIRGaugeGroup}

We first consider the case where the IR symmetry group $H_{0}$ is simple. While this is not directly related to the Standard Model, it serves as a simpler example and exhibits properties that are readily generalized to more general cases.

\subsubsection{Global structure from kernel of the group homomorphism}

We consider a gauge theory with both the Lie algebra symmetry breaking pattern $\mathfrak{g} \to \mathfrak{h}$ and the branching of the representations of $\mathfrak{g}$ into representations of $\mathfrak{h}$ (also known as the branching rules) specified. In particular, we assume that the embedding of $\mathfrak{h}$ into $\mathfrak{g}$, and hence the corresponding projection matrix $P$, is known.
For now, we assume that both $\mathfrak{g}$ and $\mathfrak{h}$ are compact simple Lie algebras, and denote their associated simply connected groups by $\widetilde{G}$ and $\widetilde{H}$, respectively.
With this information, we can determine the global structure of the connected unbroken group $H_{0}$ by identifying the kernel $\Gamma_{0}$ of the homomorphism $\widetilde{\Phi}: \widetilde{H} \to \widetilde{G}$ that integrates the Lie algebra embedding. Recall that $H_{0} \cong \widetilde{H}/\Gamma_{0}$, where $\Gamma_{0}$ is a subgroup of the center of $\widetilde{H}$.
Below, we explain the basic idea behind the general formula for determining $\Gamma_{0}$, while further technical details are relegated to Appendix~\ref{GlobalStructureSimpleGroupProof}.
More general results for non-simple groups will be presented later in the paper.

We first consider the IR part. We denote the fundamental weights of $\mathfrak{h}$ by $\omega_{\mathfrak{h},i}$, which are defined by their pairing with the simple coroots $\alpha_{\mathfrak{h},j}^{\vee}$ as
    \begin{equation}
        \langle \omega_{\mathfrak{h},i}, \alpha_{\mathfrak{h},j}^{\vee} \rangle = \delta_{ij} \, .
    \end{equation}
We can then write any weight $\mu$ of $\mathfrak{h}$ as $\mu = \sum_{i} \mu_{i} \omega_{\mathfrak{h},i}$, where the integer coefficients $\mu_{i}$ are called Dynkin labels (or Dynkin coordinates for a general weight).
By the definition of the fundamental weights, we have $\mu_{i} = \langle \mu, \alpha_{\mathfrak{h},i}^{\vee} \rangle$. In physical terms, $\mu_{i}$ is the charge of a state of weight $\mu$ under the Cartan generator associated with the $i$-th simple coroot. That is,
    \begin{equation}
        \alpha_{\mathfrak{h},i}^{\vee} \ket{\mu} = \mu_{i} \ket{\mu} \, ,
    \end{equation}
where we use the convention in which the Cartan generators are Hermitian and suppress the representation map when writing their action on states.
Note that here $\ket{\mu}$ denotes a state of weight $\mu$, i.e.~a component of a representation carrying the corresponding Cartan charges, and $\mu$ need not be the highest weight of the representation. For example, the $\mathbf{2}$ representation of $SU(2)$ consists of two states, $\ket{\uparrow}$ and $\ket{\downarrow}$, carrying weights $+1$ and $-1$, respectively, in the simple-coroot normalization ($\alpha^{\vee}=2T_{3}$). While both are weights of the doublet representation, only $+1$ is its highest weight.

Consider first the case where the center of the simply connected IR group is cyclic, $Z(\widetilde{H}) = \mathbb{Z}_{N}$, and let $z$ be its generator. The action of $z$ on a state $\ket{\mu}$ is given by
    \begin{align}
         z \ket{\mu} = \exp \left( \frac{2\pi i}{N} Q(\mu) \right) \ket{\mu} \, , \label{eq:IRCenterAction}
    \end{align}
where the center charge $Q(\mu)$ is defined modulo $N$.
The center charge can be obtained from the Dynkin labels $\mu_{i}$ and another piece of group-theoretic information called the congruence vector $c = (c_{1}, c_{2}, \cdots)$:
    \begin{align}
        Q(\mu) = c \cdot \mu = \sum_{i} c_{i} \mu_{i} \pmod{N} \, .
    \end{align}
In other words, the congruence vector specifies which combination of the Cartan charges is measured by the center generator $z$. Although different components of a given irreducible representation generally carry different Cartan charges, they all carry the same center charge, since a central element acts by a \emph{single phase} on an irreducible representation by Schur's lemma.
In particular, the adjoint representation has $Q = 0 \pmod{N}$, since every central element acts trivially in the adjoint representation.
We provide explicit expressions for the congruence vectors of classical and exceptional groups in Table~\ref{tab:CongruencyVectorTable}. When the center has multiple generators, we denote the corresponding center charges collectively by $\mathbf{Q} = (Q_{1}, Q_{2}, \cdots)$.

It is useful at this point to introduce a Cartan generator whose eigenvalue on a state $\ket{\mu}$ gives its center charge before reduction modulo $N$. Since $\mu_{i}$ is the eigenvalue of the simple coroot $\alpha_{\mathfrak{h},i}^{\vee}$, such a generator is simply given by
    \begin{equation}
        \widehat{Q}_{\mathfrak{h}} \equiv \sum_{i} c_{i} \alpha_{\mathfrak{h},i}^{\vee} \, .
    \end{equation}
Indeed, its action on a state of weight $\mu$ is
    \begin{equation}
        \widehat{Q}_{\mathfrak{h}} \ket{\mu} = \sum_{i} c_{i} \alpha_{\mathfrak{h},i}^{\vee} \ket{\mu} = \left( \sum_{i} c_{i} \mu_{i} \right) \ket{\mu} \, .
    \end{equation}
Comparing this with Eq.~\eqref{eq:IRCenterAction}, we see that the center generator $z$ can be expressed as
    \begin{equation}
        z = \exp \left( \frac{2\pi i}{N} \widehat{Q}_{\mathfrak{h}} \right) = \exp \left( \frac{2\pi i}{N} \sum_{i} c_{i} \alpha_{\mathfrak{h},i}^{\vee} \right) \, .
    \end{equation}
Thus, while $z$ itself is a discrete group element, it can be obtained by exponentiating an appropriate linear combination of Cartan generators, with the coefficients of this combination specified by the congruence vector $c$.

We now consider the embedding into the UV group $\widetilde{G}$. Let $\nu = \sum_{j} \nu_{j} \omega_{\mathfrak{g},j}$ be a UV weight, where $\omega_{\mathfrak{g},j}$ are the fundamental weights of $\mathfrak{g}$ and $\nu_{j}$ are the corresponding Dynkin labels.
Under the restriction to the unbroken algebra $\mathfrak{h}$, a state $\ket{\nu}$ of UV weight $\nu$ carries an IR weight $\mu$ given by
    \begin{equation}
        \mu_{i} = P_{ij} \nu_{j} \, ,
    \end{equation}
where $P_{ij}$ is the projection matrix and summation over repeated indices is understood.
Here, the projection does not remove the state $\ket{\nu}$, but rather determines its charges under the unbroken Cartan generators. That is, the same state, when viewed as a component of an IR representation, carries the weight $\mu$.
Consequently, the action of the embedded center element $\widetilde{\Phi}(z)$ on the UV state $\ket{\nu}$ must agree with the action of $z$ on a state of IR weight $\mu$, as described in Eq.~\eqref{eq:IRCenterAction}:
    \begin{equation}
        \widetilde{\Phi}(z) \ket{\nu} = \exp \left( \frac{2\pi i}{N} Q(\nu) \right) \ket{\nu} \, .
    \end{equation}
Here, $Q(\nu)$ denotes the IR center charge associated with a given UV weight $\nu$. Since the projection matrix determines the IR weight as $\mu = P\nu$, we have
    \begin{equation}
        Q(\nu) = c_{i} \mu_{i} = c_{i} P_{ij} \nu_{j} \pmod{N} \, .
    \end{equation}
In other words, the projection matrix first extracts the unbroken Cartan charges from the UV weight, and the congruence vector then determines the IR center charge from these charges.

Analogously to the IR discussion above, we now introduce the corresponding charge operator $\widehat{Q}$ in the UV Cartan subalgebra, whose eigenvalue on a state of weight $\nu$, taken modulo $N$, gives $Q(\nu)$.
Recall that the Dynkin label $\nu_{j}$ of a UV weight is its charge under the $j$-th simple coroot of $\mathfrak{g}$, i.e.
    \begin{equation}
        \alpha_{\mathfrak{g},j}^{\vee} \ket{\nu} = \nu_{j} \ket{\nu} \, .
    \end{equation}
Since $\mu_{i} = P_{ij} \nu_{j}$, the image of the $i$-th IR simple coroot under the Lie algebra embedding $\varphi$ is given by
    \begin{equation}
        \varphi(\alpha_{\mathfrak{h},i}^{\vee}) = P_{ij} \alpha_{\mathfrak{g},j}^{\vee} \, .
    \end{equation}
Indeed, acting with the right-hand side on a UV weight state gives $P_{ij} \nu_{j} \ket{\nu} = \mu_{i} \ket{\nu}$, as required for the action of the corresponding unbroken Cartan generator. Thus, each row of the projection matrix specifies how an IR simple coroot is expressed as a linear combination of UV simple coroots.
It then follows that the charge operator $\widehat{Q}$ in the UV algebra is given by
    \begin{equation}
        \widehat{Q} \equiv \varphi(\widehat{Q}_{\mathfrak{h}}) = c_{i} \varphi(\alpha_{\mathfrak{h},i}^{\vee}) = c_{i} P_{ij} \alpha_{\mathfrak{g},j}^{\vee} \, .
    \end{equation}
To express this operator in terms of a chosen basis of UV Cartan generators $H_{\mathfrak{g},k}$, with $k = 1, \cdots, {\rm rank}(\mathfrak{g})$, we expand the simple coroots as
    \begin{equation}
        \alpha_{\mathfrak{g},j}^{\vee} = (\alpha_{\mathfrak{g},j}^{\vee})_{k} H_{\mathfrak{g},k} \, .
    \end{equation}
Here, the index $j$ labels the different simple coroots of $\mathfrak{g}$, while the index $k$ labels the expansion coefficients of a given coroot in the chosen Cartan basis.
Substituting this expression into the above equation, we obtain
    \begin{align}
        \widehat{Q} = c_{i} P_{ij} (\alpha_{\mathfrak{g},j}^{\vee})_{k} H_{\mathfrak{g},k} \, .
    \end{align}
We can explicitly check that the action of this operator on a UV weight state indeed gives the desired IR center charge:
    \begin{equation}
        \widehat{Q} \ket{\nu} = c_{i} P_{ij} \alpha_{\mathfrak{g},j}^{\vee} \ket{\nu} = c_{i} P_{ij} \nu_{j} \ket{\nu} = c_{i} \mu_{i} \ket{\nu} \, .
    \end{equation}
Therefore, $\widehat{Q}$ is a linear combination of UV Cartan generators whose eigenvalue on a UV weight state, taken modulo $N$, gives the IR center charge of that state.
Since the group homomorphism commutes with exponentiation of the corresponding Lie algebra elements, the image of the IR center generator $z$ in the UV group is given by
    \begin{equation}
        \widetilde{\Phi}(z) = \exp \left( \frac{2\pi i}{N} \widehat{Q} \right) = \exp \left[ \frac{2\pi i}{N} c_{i} P_{ij} (\alpha_{\mathfrak{g},j}^{\vee})_{k} H_{\mathfrak{g},k} \right] \, .
    \end{equation}
More technical details on the basics of representation theory and the projection matrix can be found in Appendices~\ref{Appendix:RepresentationTheory} and~\ref{Appendix:ProjectionMatrix}, respectively.

Now, suppose that an element $z^{m}$ of the center of $\widetilde{H}$ is mapped to the identity element of $\widetilde{G}$ under $\widetilde{\Phi}$. Then, for any UV weight state $\ket{\nu}$, the following must hold:
    \begin{equation}
        \widetilde{\Phi}(z^{m}) \ket{\nu} = \exp \left( \frac{2\pi i m}{N} \widehat{Q} \right) \ket{\nu} = \exp \left( \frac{2\pi i m}{N} Q(\nu) \right) \ket{\nu} = \ket{\nu} \, .
    \end{equation}
Since this must hold for every weight in every representation of $\widetilde{G}$, we obtain the condition
    \begin{equation}
        \exp \left( \frac{2\pi i m}{N} Q(\nu) \right) = 1 \qquad \text{for every integral UV weight } \nu \, .
    \end{equation}
Equivalently, this condition can be expressed as an equation at the group level:
    \begin{equation}
        \exp \left( \frac{2\pi i m}{N} \widehat{Q} \right) = 1_{\widetilde{G}} \, .
    \end{equation}
For practical calculations, it suffices to check this equation in a faithful representation of $\widetilde{G}$, i.e.~a representation in which distinct group elements are represented by distinct operators.
The smallest positive integer $m$ satisfying this equation determines the subgroup of the center of $\widetilde{H}$ generated by $z^{m}$, all of whose elements are mapped to the identity element of $\widetilde{G}$. Since the center is cyclic, this subgroup is precisely the kernel $\Gamma_{0}$ of $\widetilde{\Phi}$.\footnote{The kernel of $\widetilde{\Phi}$ is contained in the center of $\widetilde{H}$. This follows from the injectivity of the Lie algebra embedding $\varphi$, which implies that the kernel of $\widetilde{\Phi}$ is discrete. A discrete normal subgroup of a connected Lie group is necessarily central: for any element in the discrete subgroup, its conjugation by elements of the connected group must leave it unchanged.}
We therefore state our conclusion as follows:
    \begin{tcolorbox}[breakable]
        \underline{\textbf{Kernel and global structure}}
        \mbox{}
        \\
        Consider a Lie algebra symmetry breaking pattern $\mathfrak{g} \to \mathfrak{h}$ with projection matrix $P$, and let $\widetilde{G}$ and $\widetilde{H}$ be the associated simply connected compact groups. Suppose that the center of $\widetilde{H}$ is cyclic, $Z(\widetilde{H}) = \mathbb{Z}_{N}$, generated by an element $z$ of order $N$.\footnote{As listed in Table~\ref{tab:CongruencyVectorTable}, for $\widetilde{H} = \text{Spin}(4n)$ ($n \geq 2$), the center is $\mathbb{Z}_{2} \times \mathbb{Z}_{2}$ and is generated by two generators $z_{1}$ and $z_{2}$. In this case, one applies the same procedure to each of the three nontrivial elements of the center: $z_{1}$, $z_{2}$, and $z_{1} z_{2}$. Testing $z_{1}$ and $z_{2}$ determines whether the first or second $\mathbb{Z}_{2}$ factor is contained in the kernel, respectively, while testing $z_{1} z_{2}$ determines whether the diagonal $\mathbb{Z}_{2}$ subgroup is contained in the kernel. More generally, for a noncyclic center, one must also consider products of different center generators.}
        Then the homomorphism $\widetilde{\Phi}: \widetilde{H} \to \widetilde{G}$ integrating the Lie algebra embedding has kernel
            \begin{equation}
                \Gamma_{0} = \langle z^{m} \rangle \cong \mathbb{Z}_{N/m} \, ,
            \end{equation}
        where $\langle z^{m} \rangle$ denotes the cyclic subgroup generated by $z^{m}$, and $m$ is the smallest positive integer satisfying
            \begin{equation}
                \widetilde{\Phi}(z^{m}) = \exp \left[ \frac{2\pi i m}{N} c_{i} P_{ij} (\alpha_{\mathfrak{g},j}^{\vee})_{k} H_{\mathfrak{g},k} \right] = 1_{\widetilde{G}} \, . \label{eq:CenterEquations}
            \end{equation}
        Here, $c_{i}$ is the congruence vector associated with $z$, and summation over repeated indices is understood.
        The global structure of the connected unbroken group is therefore given by
            \begin{equation}
                H_{0} \cong \frac{\widetilde{H}}{\Gamma_{0}} = \frac{\widetilde{H}}{\langle z^{m} \rangle} \, .
            \end{equation}
        In particular, $m = N$ corresponds to a trivial kernel, while $m = 1$ corresponds to quotienting out the entire center of $\widetilde{H}$.
    \end{tcolorbox}
For a cyclic center, Eq.~\eqref{eq:CenterEquations} also admits a simple formulation directly in terms of the projection matrix and the congruence vector, without explicitly constructing the Cartan generators as matrices.
Defining $C_{j} \equiv c_{i} P_{ij}$, the IR center charge of a UV weight $\nu$ is given by $Q(\nu) = C_{j} \nu_{j} \pmod{N}$. Since every integral UV weight is an integer linear combination of the UV fundamental weights, it suffices to impose the neutrality condition on each fundamental weight. This gives
    \begin{equation}
        m C_{j} = 0 \pmod{N} \qquad \text{for all } j = 1, \cdots, {\rm rank}(\mathfrak{g}) \, .
    \end{equation}
Equivalently, the smallest positive integer satisfying these conditions is
    \begin{equation}
        m = \frac{N}{d} \, , \qquad d \equiv \gcd(N,C_{1},C_{2},\cdots,C_{{\rm rank}(\mathfrak{g})}) \, .
    \end{equation}
We thus obtain $\Gamma_{0} \cong \mathbb{Z}_{d}$. This provides a particularly simple way to determine the embedding-induced global structure when the center of $\widetilde{H}$ is cyclic.

    \begin{figure}[t]
        \centering
        \includegraphics[width=0.9\linewidth]{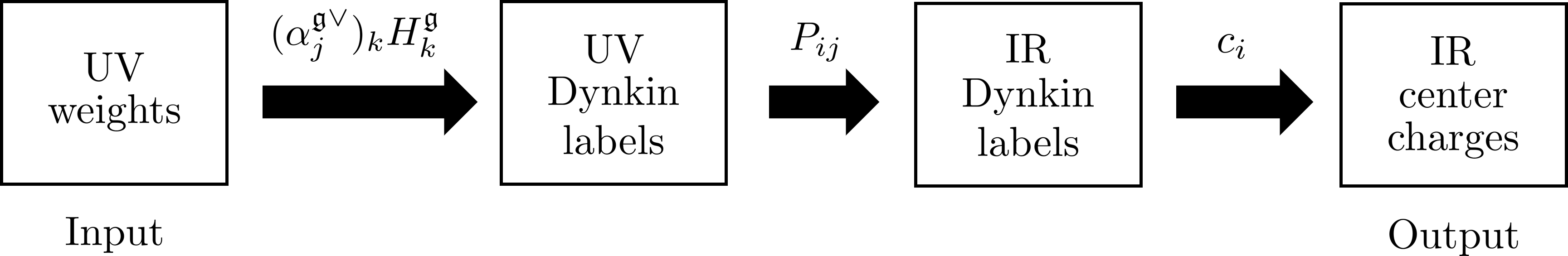}
        \caption{The mechanism behind the charge operator $\widehat{Q} = c_{i} P_{ij} (\alpha_{\mathfrak{g},j}^{\vee})_{k} H_{\mathfrak{g},k}$ appearing in Eq.~\eqref{eq:CenterEquations}. Acting on a UV weight state, the simple coroots measure its UV Dynkin labels, the projection matrix $P$ determines the corresponding IR Dynkin labels, and the congruence vector $c$ extracts the IR center charge with respect to the center generator $z$.}
        \label{fig:MechanismofCenterEquations}
    \end{figure}

Let us finally interpret Eq.~\eqref{eq:CenterEquations} in terms of the representations allowed in the IR. The left-hand side of Eq.~\eqref{eq:CenterEquations} is the image of the IR center element $z^{m}$ in the UV group $\widetilde{G}$. When acting on a state of UV weight $\nu$, it generates a phase $e^{2\pi i m Q(\nu)/N}$.
Equation~\eqref{eq:CenterEquations} requires this phase to be trivial for every UV weight state.
This implies that the $\mathbb{Z}_{N/m}$ subgroup generated by $z^{m}$ must act trivially on every IR representation obtained by branching a representation of $\widetilde{G}$ under the symmetry breaking $\widetilde{G} \to H_{0}$.
More generally, among all possible representations of $\widetilde{H}$, only those on which $z^{m}$ acts trivially are admitted as genuine representations of the unbroken group $H_{0}$. The remaining representations, although perfectly well-defined as representations of the IR Lie algebra $\mathfrak{h}$ or of its simply connected group $\widetilde{H}$, are forbidden by the IR global structure.
In other words, the embedding into the UV group already imposes restrictions on the electric representations allowed in the IR, even when the UV gauge group itself is simply connected.
At the level of the gauge group and its allowed electric representations, this restriction is equivalent to quotienting out the subgroup $\Gamma_{0}$ of the center of $\widetilde{H}$. In the language of generalized global symmetries, such a quotient can be understood as gauging the corresponding subgroup of the electric one-form center symmetry, when this symmetry is present and can be consistently gauged.
It is in this sense that the global structure of the IR gauge group encodes restrictions on its allowed electric representations. See Figure~\ref{fig:MechanismofCenterEquations} for a summary of this mechanism.

\begin{table}[t]
        \centering
        \begin{tabular}{|c|c|c|}
             \hline 
             Lie algebras & Congruence vector & Center  \\ 
             \hline 
             $A_{n} = \mathfrak{su}(n+1)$ & $(1, 2, \cdots, n) \smod (n+1)$ & $\mathbb{Z}_{n+1}$ \\ 
             $B_{n} = \mathfrak{so}(2n+1)$ & $ (0, 0, 0, \cdots, 0,1) \smod 2$ & $\mathbb{Z}_{2}$  \\ 
             $C_{n} = \mathfrak{sp}(2n)$ & $(1, 2, \cdots, n) \smod 2$ 
             & $\mathbb{Z}_{2}$  \\ 
             \multirow{2}{*}{$D_{n} = \mathfrak{so}(2n)$  ($n$ is even)}  & $ (1, 2, \cdots, n-2, n/2, n/2-1) \smod 2$ & \multirow{2}{*}{$\mathbb{Z}_{2} \times \mathbb{Z}_{2}$}\\ 
             &$ (1, 2, \cdots, n-2, n/2-1, n/2) \smod 2$ & \\  
            $D_{n} = \mathfrak{so}(2n)$ ($n$ is odd) & $ (2, 4, \cdots, 2(n-2), n-2, n) \smod 4$ & $\mathbb{Z}_{4}$ \\ 
             \hline 
             $E_{6}$ & $ (1, 2, 0, 1, 2, 0) \smod 3$ &  $\mathbb{Z}_{3}$ \\ 
             $E_{7}$ & $ (0, 0, 0, 1, 0, 1, 1) \smod 2$ & $\mathbb{Z}_{2}$ \\ 
             $E_{8}$ & $-$&  $1$ \\ 
             $F_{4}$ & $-$ & $1$ \\ 
             $G_{2}$ & $-$ & $1$ \\ 
             \hline 
        \end{tabular}
        \caption{Congruence vectors of compact, simple Lie algebras. Here, the components are labeled in the order of the rows and columns of Cartan matrices. 
        }
        \label{tab:CongruencyVectorTable}
    \end{table}

\subsubsection{Examples}

Here, we illustrate the utility of Eq.~\eqref{eq:CenterEquations} by applying it to several examples. 

\paragraph{Example 1. $\mathfrak{su}(3) \rightarrow \mathfrak{su}(2)$} 

\mbox{}

Our first example is $\mathfrak{su}(2) \hookrightarrow \mathfrak{su}(3)$, with $\widetilde{G}=SU(3)$, $\widetilde{H}=SU(2)$ (center order $N=2$).
There are two fundamental weights of $\mathfrak{su}(3)$, corresponding to the fundamental representation $\BV{3}$ and antifundamental representation $\overline{\BV{3}}$.
Their Dynkin labels are $[1, 0]$ and $[0, 1]$, respectively. 
On the other hand, there is only one fundamental representation of $\mathfrak{su}(2)$, $\BV{2}$ -- the spin-1/2 representation. 
We consider the Lie algebra breaking $\mathfrak{su}(3) \rightarrow \mathfrak{su}(2)$, supplied by the following branching rule: 
\begin{equation}
        \BV{3} \rightarrow \BV{2} \oplus \BV{1} \, . \label{Equation:BranchingRuleofSU3} 
    \end{equation}
The projection matrix can be understood as the map that sends the weights of $\mathfrak{su}(3)$ to weights of $\mathfrak{su}(2)$.
We can explicitly evaluate the projection matrix from the branching rule.
This starts by determining how the weights of $\BV{3}$ are mapped to the IR.
Once the images of the defining weights are assigned consistently, they span the real weight space and determine $P$; the defining representation is faithful.

The weights of $\BV{3}$ are $[1, 0]$, $[-1, 1]$ and $[0, -1]$; we map them to $1$, $0$, $-1$ of $\mathfrak{su}(2)$ according to \eqref{Equation:BranchingRuleofSU3}. One choice is as follows:  
    \begin{equation}
        [1, 0] \mapsto 1 \, , \qquad [-1, 1] \mapsto 0 \, , \qquad [0, -1] \mapsto -1 \, .  
    \end{equation}
Therefore, the projection matrix must be of the form 
    \begin{equation}
        P = \left[
           \begin{matrix}
                1 & 1 
            \end{matrix}
        \right] \,.
        \label{Equation:SU3toSU2ProjectionMatrixA}
    \end{equation}

The congruence vector $c_{i}$ for $\mathfrak{su}(2)$ is $1$, since $ -I_{2}$ acts as $-1$ on the defining doublet.
The coroot of $\mathfrak{su}(2)$ is $2$, and the coroots of $\mathfrak{su}(3)$ are\footnote{To obtain these coroots, consider a general Cartan element $H=\diag(h_1,h_2,h_3)$ with $\sum_i h_i=0$, and define linear functionals $e_i(H)=h_i$. The roots of $\mathfrak{su}(3)$ are given by $e_i-e_j$ ($i\neq j$). Here, we choose the simple roots $\alpha_1=e_1-e_3$ and $\alpha_2=e_3-e_2$. Evaluating these on the orthonormal Cartan generators $H_1=\lambda_3/2$ and $H_2=\lambda_8/2$, we obtain $\alpha_1=(1/2,\sqrt{3}/2)$ and $\alpha_2=(1/2,-\sqrt{3}/2)$, both of unit length. Using the definition $\alpha_i^\vee=2H_{\alpha_i}/(\alpha_i,\alpha_i)$ discussed in Appendix~\ref{Appendix:RepresentationTheory}, we obtain $\alpha_1^\vee=H_1+\sqrt{3}H_2=(1,\sqrt{3})$ and $\alpha_2^\vee=H_1-\sqrt{3}H_2=(1,-\sqrt{3})$, where the last expressions denote their expansion coefficients in the Cartan basis. See Appendix~\ref{Appendix:RepresentationTheory},  especially Appendix~\ref{app:review:roots}, for more details.} 
    \begin{align}
        \alpha_{\mathfrak{g},1}^{\vee} = \left( 1, \sqrt{3}\right), \qquad \alpha_{\mathfrak{g},2}^{\vee} = \left( 1, -\sqrt{3} \right) \,.
    \end{align}

Then $
        P_{11}(\alpha_{\mathfrak{g}, 1}^{\vee}) + P_{12} (\alpha_{\mathfrak{g}, 2}^{\vee}) = (2, 0)
    $, and hence $ c_{i} P_{ij} (\alpha_{\mathfrak{g},j}^{\vee})_{k} H_{\mathfrak{g},k} 
            = 2H_{\mathfrak{g},1} $.
Equation \eqref{eq:CenterEquations} then reads 
    \begin{equation}
        \exp \left( \frac{2\pi i m}{2} \cdot 2H_{\mathfrak{g},1}\right) = \exp \left( 2\pi im \cdot \frac{1}{2} \left[ \begin{matrix}
            1 & 0 & 0 \\ 
            0 & -1 & 0 \\ 
            0 & 0 & 0 
        \end{matrix}\right]\right) = I_{3} \,, 
    \end{equation}
where we use the fact $ N = 2 $ from $ z^{2} = 1 $ with $ z $ being the generator of the $\mathbb{Z}_{2}$ center of $SU(2)$ in this example.
Here, we used the fundamental representation, which is faithful.

The smallest integer $m$ satisfying this equation is $m=2$. 
That is, we conclude that 
    \begin{equation}
        \widetilde{\Phi}(z^{2}) = \exp ( 4\pi i H_{\mathfrak{g},1}) = I_{3} \,. 
    \end{equation}
At the same time,  $\widetilde{\Phi}(z) = \exp(2\pi i H_{\mathfrak{g},1}) = \diag(-1, -1, 1)$.
Hence, there is no global structure in the IR for this case -- we conclude that the correct Lie group SSB pattern is $SU(3) \rightarrow SU(2)$.

Let us next consider another case with the same $\mathfrak{su}(3) \rightarrow \mathfrak{su}(2)$, but with a different branching rule: 
    \begin{equation}
        \BV{3} \rightarrow \BV{3} \, .  
    \end{equation}
Here, we map the weights of $\BV{3}$ of $\mathfrak{su}(3)$ to $2$, $0$, $-2$ of $\mathfrak{su}(2)$. One valid projection matrix for these branching rules is 
    \begin{equation}
        P = \left[
            \begin{matrix}
                2 & 2 
            \end{matrix}
        \right]. \label{Equation:SU3SU2ProjectionMatrixB} 
    \end{equation}
Compared to the previous case, now we have $ c_{i} P_{ij} (\alpha_{\mathfrak{g},j}^{\vee})_{k} H_{\mathfrak{g},k} = 4H_{\mathfrak{g},1} $.
Then \eqref{eq:CenterEquations} is rewritten as 
    \begin{equation}
        \exp \left( \frac{2\pi i m}{2} \cdot 4H_{\mathfrak{g},1} \right) 
        =1 \,. 
    \end{equation}
The smallest integer $m$ satisfying this equation is $1$.
That is, $\widetilde{\Phi}(z) = \exp(4\pi i H_{1}) = 1$;
all of the $\mathbb{Z}_{2}$ center of $SU(2)$ is mapped to a trivial element of $SU(3)$.
Hence, the appropriate Lie group SSB pattern should be $SU(3) \rightarrow SU(2) / \mathbb{Z}_{2} \cong SO(3)$.

\paragraph{Example 2. $\mathfrak{so}(10) \rightarrow \mathfrak{su}(5)$}
 \mbox{}

As another example, we determine the IR global structure of $\mathfrak{so}(10) \rightarrow \mathfrak{su}(5)$ described by the following projection matrix \cite{Slansky1981}, where we assume the UV group is $\text{Spin}(10)$:
    \begin{equation}
      P = 
            \begin{bmatrix}
                1 & 1 & 0 & 0 & 0 \\ 
                0 & 0 & 1 & 0 & 1 \\
                0 & 0 & 0 & 1 & 0 \\ 
                0 & 1 & 1 & 0 & 0 
            \end{bmatrix} \,.
    \end{equation}
Note that $SO(10) \cong \text{Spin}(10) / \mathbb{Z}_{2}$.
The Cartan generators of $\mathfrak{g} = \mathfrak{so}(10)$ are 
    \begin{equation}
        [H_{\mathfrak{g},i}]_{jk} = - i(\delta_{j, 2i-1} \delta_{k, 2i} - \delta_{k, 2i-1} \delta_{j, 2i}) \,,   \qquad (i=1 \,, \cdots \,, 5) \, .
    \end{equation}
In matrix form, $H_{\mathfrak{g}, i}$ has $\sigma_2$ as its $i$th $2 \times 2$ block diagonal, with the rest of the entries being $0$. 
For example, 
    \begin{equation}
        H_{\mathfrak{g}, 1} = 
            \begin{bmatrix}
                \sigma_{2} & & & \\ 
                & 0 & & \\ 
                & & \ddots & \\ 
                & & & 0 
            \end{bmatrix}
        \, , \qquad \sigma_{2} =  
            \begin{bmatrix}
                0 & -i \\ 
                i & 0 
            \end{bmatrix}\, .
    \end{equation}
The associated coroots are given by \cite{Georgi1974}
    \begin{equation}
        \begin{aligned}
            \alpha_{\mathfrak{g}, 1}^{\vee}  = (1, -1, 0, 0, 0) \, , &&
            \alpha_{\mathfrak{g}, 2}^{\vee}  &= (0, 1, -1, 0, 0) \, , &&
            \alpha_{\mathfrak{g}, 3}^{\vee}  = (0, 0, 1, -1, 0)  \,, \\ 
            \alpha_{\mathfrak{g}, 4}^{\vee} = (0, 0, 0, 1, -1)  \, , &&
            \alpha_{\mathfrak{g}, 5}^{\vee} & = (0, 0, 0, 1, 1)  \, . &&
        \end{aligned}
    \end{equation}
Also, the congruence vector $c$ is $(1, 2, 3, 4)$ for $\mathfrak{su}(5)$. Then 
    \begin{equation}
        c_{i} P_{ij} (\alpha_{\mathfrak{g}, j}^{\vee})_{k} H_{\mathfrak{g}, k} = H_{\mathfrak{g}, 1} + 4 H_{\mathfrak{g}, 2} +  H_{\mathfrak{g}, 3} - H_{\mathfrak{g}, 4} - H_{\mathfrak{g}, 5} \, .  
    \end{equation}
Let $z$ be the generator of the $\mathbb{Z}_{5}$ center of $SU(5)$. Then \eqref{eq:CenterEquations} is rewritten as 
    \begin{equation}
        \widetilde{\Phi}(z^{m}) = \exp \left[ \frac{2\pi i m}{N} (H_{\mathfrak{g}, 1} + 4 H_{\mathfrak{g}, 2} +  H_{\mathfrak{g}, 3} - H_{\mathfrak{g}, 4} - H_{\mathfrak{g}, 5}) \right] = 1 \, ,  
    \end{equation}
where $1$ on the right hand side is the identity element of $\text{Spin}(10)$. The smallest integer $m$ satisfying this equation is $m = 5$. Hence the kernel of $\widetilde{\Phi} : SU(5) \hookrightarrow \text{Spin}(10)$ is trivial. Therefore, the Lie group SSB pattern associated to $\mathfrak{so}(10) \rightarrow \mathfrak{su}(5)$ is $\text{Spin}(10) \rightarrow SU(5)$.

\subsection{Global structure of reductive $H_{0} \subset \widetilde{G}$ from overlap} \label{sec:GlobalStructureIRGaugeGroupSemisimple}

In this section, we allow the IR gauge algebra to be reductive (while the UV algebra is still simple), so that
    \begin{equation}
        \mathfrak{h}=\mathfrak{h}_{1}\oplus\cdots\oplus\mathfrak{h}_{N}\, ,
    \end{equation}
where each $\mathfrak h_i$ is a compact simple algebra or an abelian $\mathfrak u(1)$ factor. The Standard Model algebra is one familiar example.
Strictly speaking, a semisimple algebra has no $\mathfrak u(1)$ factors. We include these factors in the discussion below by choosing a compact covering group $\widetilde H=\widetilde H_{\rm ss}\times U(1)^r$ with a fixed integral normalization of the abelian generators. In particular, for a circle generator $X_i$ we require $\exp(2\pi i\varphi(X_i))=1_{\widetilde G}$. This replaces the literal universal cover $\widetilde H_{\rm ss}\times\mathbb R^r$ by a compact cover, so that the remaining kernel is finite. We count the abelian factors in the rank. See Appendix~\ref{Appendix:RepresentationTheory} for details.

Similar to the previous approach, we consider the homomorphism of each individual covering group $\widetilde\Phi_i:\widetilde H_i\to\widetilde G$, and define $\widetilde\Phi(h_1,\ldots,h_N)=\widetilde\Phi_1(h_1)\cdots\widetilde\Phi_N(h_N)$, where $h_i\in\widetilde H_i$. Their images commute because their Lie algebras commute.
It is tempting to apply the result of the previous section to each factor of this map, and calculate the IR global structure.
However, this misses out the important phenomena of {\it overlap}, which we discuss in detail here.
(See, for example, \cite{Baez2009,Dierigl2024} for earlier discussions on this point.)
We first discuss examples where `overlap' occurs, and then show how overlap gives rise to nontrivial IR factors in general.

\paragraph{Motivation. $SU(3) \rightarrow SU(2) \times U(1) / \mathbb{Z}_{2}$}

 \mbox{}

Let us start with a simple example: $\mathfrak{su}(3) \rightarrow \mathfrak{su}(2) \oplus \mathfrak{u}(1)$.
We embed $\mathfrak{su}(2) \oplus \mathfrak{u}(1)$ into $\mathfrak{su}(3)$ as follows:
    \begin{equation}
        \left[ 
            \begin{matrix}
                \mathfrak{su}(2) & 0 \\ 
                0 & 0 
            \end{matrix}
        \right] \in \mathfrak{su}(3) \, , \qquad Y = \left[ 
            \begin{matrix}
                1 & & \\ 
                & 1 & \\ 
                & & -2 
            \end{matrix}
        \right]  \in \mathfrak{su}(3) \,.
    \end{equation}
From this, one easily sees that individual $SU(2)$ and $U(1)$ factors are embedded within $SU(3)$ as
 \begin{equation}    
    \widetilde{\Phi}_{2} (g_{2}) = \left[ 
            \begin{matrix}
                g_{2} & 0 \\ 
                0 & 1 
            \end{matrix}
        \right] \quad (g_{2} \in SU(2) ) \, , \qquad \widetilde{\Phi}_{1} (e^{i\alpha}) = e^{i\alpha  Y} = \left[ 
            \begin{matrix}
                e^{i \alpha} & & \\ 
                & e^{i \alpha} & \\ 
                & & e^{-2i \alpha} 
            \end{matrix}
        \right] \,.
    \end{equation} 
Then it is natural to define the map $\widetilde{\Phi}: SU(2) \times U(1) \longrightarrow SU(3)$ for any $g_{2} \in SU(2)$ and $e^{i \alpha} \in U(1)$ as follows:
    \begin{equation}
        \widetilde{\Phi}(g_{2}, e^{i \alpha}) = \widetilde{\Phi}_{2}(g_{2}) \widetilde{\Phi}_{1}(e^{i \alpha}) \, . 
    \end{equation}
Note that both $\widetilde{\Phi}_{1}$ and $\widetilde{\Phi}_{2}$ have no nontrivial kernel; the smallest positive value of $\alpha$ with $e^{i \alpha Y} = 1$ is $\alpha = 2\pi$. Therefore, each of $SU(2)$ and $U(1)$ by itself has no global structure.

Nevertheless, the kernel of $\widetilde{\Phi}$ is nontrivial;
$(e^{2\pi i /2} I_{2}, e^{\pi i})$ is mapped to $1$ in $SU(3)$, since
    \begin{equation}
        \widetilde{\Phi}_{2} (e^{2\pi i /2} I_{2}) = \widetilde{\Phi}_{1} (e^{\pi i}) =  \diag(-1,-1,1)   \,, \label{eq:SU2U1OverlapinSU3}
    \end{equation}
hence $ (e^{2\pi i /2} I_{2}, e^{\pi i}) $ as a whole is mapped to the identity element of $SU(3)$ by $\widetilde{\Phi}$. 
In fact, it is the only nontrivial element of the kernel of $\widetilde{\Phi}$ --- the kernel of $\widetilde{\Phi}$ is $\mathbb{Z}_{2}$. Therefore, we can construct a one-to-one map $\Phi$ by identifying the kernel elements in $SU(2) \times U(1)$ with each other:
 \begin{equation}
        \Phi: \frac{SU(2) \times U(1)}{\mathbb{Z}_{2}} \hookrightarrow SU(3) \, . 
        \label{eq:su2xu1modz2}
    \end{equation}

One may wonder whether a similar embedding can be constructed starting with the spin-one $SO(3)$ subgroup of $SU(3)$ discussed above. In fact, this is not possible: $SO(3)$ acts irreducibly on the defining $\BV{3}$ of $SU(3)$, so by Schur's lemma every matrix commuting with this action is a scalar. The traceless condition then leaves no nonzero commuting $\mathfrak u(1)$ generator in $\mathfrak{su}(3)$. Thus the spin-one embedding cannot be extended to an embedding of $\mathfrak{so}(3)\oplus\mathfrak u(1)$ into $\mathfrak{su}(3)$. This illustrates that the choice of nonabelian embedding also constrains the possible abelian factors.

Global structure in the first example, Eq.~\eqref{eq:su2xu1modz2}, can be reinterpreted in terms of restrictions on allowed IR representations along the lines of the discussion below Eq.~\eqref{eq:CenterEquations}. The diagonal $\mathbb{Z}_2$ subgroup generated by $(-I_2,-1)$ is quotiented out, and a spin-$j$ representation of integer $U(1)$ charge $q$ is allowed precisely when $2j+q\equiv0\pmod2$. In particular, an adjoint of $SU(2)$ must carry an even $U(1)$ charge. This quotient is equivalent at the level of the gauge group to gauging the corresponding electric one-form symmetry of the covering-group theory when that symmetry is present and can be gauged. 

With this warm-up, we can now make a general statement regarding what \emph{overlap} is and how it gives rise to global structure.

\begin{tcolorbox}[breakable]
    \underline{\textbf{Overlap and global structure}} \\
    Let $\mathfrak{g}$ and $\mathfrak{h}$ be the UV and IR Lie algebras, with an embedding map $\varphi: \mathfrak{h} \hookrightarrow \mathfrak{g}$ that is exponentiated to $\widetilde{\Phi}: \widetilde{H} \rightarrow \widetilde{G}$, i.e. $ \widetilde{\Phi}(e^{iX}) = e^{i \varphi(X)} $ for any $X \in \mathfrak{h}$. 
    Assume that $\mathfrak{h} = \mathfrak{h}_{1} \oplus \cdots \oplus \mathfrak{h}_{N}$, where each $\mathfrak{h}_{i}$ is either simple or a $\mathfrak{u}(1)$ factor. 
    Let $\varphi_{i}: \mathfrak{h}_{i} \hookrightarrow \mathfrak{g}$ be the map obtained by restricting $\varphi$ to $\mathfrak{h}_{i}$. Let $\widetilde{\Phi}_{i}$ be the map obtained by exponentiating $\varphi$, i.e. for each $X_{i} \in \mathfrak{h}_{i}$, 
        \begin{equation}
            \widetilde{\Phi}_{i}( e^{iX_{i}}) = e^{i \varphi_{i}(X_{i})} \, , 
        \end{equation}
    so that $\widetilde{\Phi} = \widetilde{\Phi}_{1} \cdots \widetilde{\Phi}_{N}$. 

    \quad If the images of two distinct commuting factors $\widetilde{\Phi}_{i}$ and $\widetilde{\Phi}_{j}$ have a nontrivial intersection, we say $\mathfrak{h}_{i}$ and $\mathfrak{h}_{j}$ overlap with each other within $\mathfrak{g}$. Then any $h_{i} \in \widetilde{H}_{i}$ and $h_{j} \in \widetilde{H}_{j}$ such that $\widetilde{\Phi}_{i}(h_{i}) = \widetilde{\Phi}_{j}(h_{j})$ satisfy the following:
        \begin{enumerate}[label=(\arabic*)]
            \item $(h_{i}, h_{j}^{-1})$ or $(h_{i}^{-1}, h_{j})$ is an element of the kernel of the map $\widetilde{\Phi}: \widetilde{H} \rightarrow \widetilde{G}$, defined by
                \begin{equation}
                    \widetilde{\Phi}(h_{1}, \cdots, h_{N}) = \widetilde{\Phi}_{1}(h_{1}) \cdots \widetilde{\Phi}_{N}(h_{N}) \,, 
                \end{equation}
            where $\widetilde{H} = \widetilde{H}_{1} \times \cdots \times \widetilde{H}_{N}$. 
            \item $h_{i}$ and $h_{j}$ are the elements of the center of $\widetilde{H}_{i}$ and $\widetilde{H}_{j}$, respectively.
            That is, overlap can occur only through center elements. This follows because an element common to two commuting connected images commutes with both; its lift commutes with the covering factor up to a discrete kernel.
        \end{enumerate}

    Our discussion above illustrates that two types of global structure can occur: 
        \begin{enumerate}[label=(\arabic*)]
            \item The first type arises from the nontrivial kernel of $\widetilde{\Phi}_i$ itself. This gives each factor group its  own global structure of the form $H_i = \widetilde{H}_i/\Gamma_i$,  where $\Gamma_i$ is the kernel of $\widetilde{\Phi}_i$. This is essentially what we described in Section~\ref{GlobalStructureSimpleIRGaugeGroup}. 
            \item The second type arises from the non-trivial \emph{overlaps}. If we denote the non-trivial kernel appearing in the product of subsets of reduced homomorphisms of the form $\widetilde{\Phi}_{i_1} \widetilde{\Phi}_{i_2} \cdots \widetilde{\Phi}_{i_n}$ as $\Gamma_{i_1 \cdots i_n}$, then there exists global structure acting on multiple factor groups of the form
            \beq    
            \frac{ \widetilde{H}_{i_1} \times \cdots \times \widetilde{H}_{i_n} }{\Gamma_{i_1 \cdots i_n}} .
            \eeq
        \end{enumerate}
\end{tcolorbox}

We emphasize that the images of two distinct commuting factors $H_{i}$ and $H_{j}$ can overlap only by their center.
That is, the intersection between the images of $\widetilde{\Phi}_{i}$ and $\widetilde{\Phi}_{j}$ is isomorphic to a common subgroup of the center of $H_{i}$ and $H_{j}$.
This fact can be used to realize an apparent restriction. For instance, $SU(N)$ and $SU(M)$ with $\gcd(M, N) = 1$ can not have any non-trivial global structure through overlap.

\paragraph{Example. $SU(5) \rightarrow SU(3) \times SU(2) \times U(1) / \mathbb{Z}_{6} $}

 \mbox{}

This is the Georgi-Glashow model \cite{Georgi1974}.
The spontaneous symmetry breaking pattern is $\mathfrak{su}(5) \rightarrow \mathfrak{su}(3) \oplus \mathfrak{su}(2) \oplus \mathfrak{u}(1)$. The embedding of the SM gauge group algebra takes the form %
\begin{equation}
            \begin{bmatrix}
                \mathfrak{su}(3) & 0 \\ 
                0 & \mathfrak{su}(2) 
            \end{bmatrix}
        \subset \mathfrak{su}(5) \, ,  
\quad
        Y = 
            \begin{bmatrix}
                2 & & & & \\ 
                & 2 & & & \\ 
                & & 2 & & \\ 
                & & & -3 & \\ 
                & & & & -3 
            \end{bmatrix} 
        \in \mathfrak{su}(5)  \,,
        \label{eq:GeorgiGlashowU1}        
\end{equation}
where in the first expression, $\mathfrak{su}(3)$ is embedded in the upper-left $3\times 3$ block, while $\mathfrak{su}(2)$ is embedded in the lower-right $2 \times 2$ block. The $U(1)$ generator embedding is defined by the second expression.

Based on this generator embedding, we define $\widetilde{\Phi}_{3}: SU(3) \rightarrow SU(5)$ and $\widetilde{\Phi}_{2}: SU(2) \rightarrow SU(5)$ such that
    \begin{equation}
        \widetilde{\Phi}_{3}(g_{3}) = \left[ 
            \begin{matrix}
                g_{3} & 0 \\ 
                0 & I_{2}
            \end{matrix}
        \right] \, , \qquad \widetilde{\Phi}_{2}(g_{2}) = \left[ 
            \begin{matrix}
                I_{3} & 0 \\ 
                0 & g_{2}
            \end{matrix}
        \right] \, , \qquad \widetilde{\Phi}_{1}(e^{i \alpha}) = e^{i\alpha Y} \,,
    \end{equation}
where $g_{3} \in SU(3)$ and $g_{2} \in SU(2)$.
We combine these to construct $\widetilde{\Phi}: SU(3) \times SU(2) \times U(1) \rightarrow SU(5)$ such that 
    \begin{align}
        \widetilde{\Phi}(g_{3}, g_{2}, e^{i \alpha}) \equiv \widetilde{\Phi}_{3}(g_{3}) \widetilde{\Phi}_{2}(g_{2}) \widetilde{\Phi}_{1}(e^{i \alpha}) \,. \label{EmbeddingMapSU5} 
    \end{align}

Regarding the global structure, we first note that the kernel of each reduced map $\widetilde{\Phi}_i$ is trivial.
For the $SU(2)$ and $SU(3)$ parts, this is easily seen from the fact that they are embedded in the form of the fundamental representation.
For the $U(1)$ part, one can check this by realizing that the largest positive integer satisfying $\widetilde{\Phi}_1 \left( e^{2\pi i / N} \right)= e^{2\pi i Y / N} = 1$ is $N=1$.\footnote{To see this, we look for a positive integer $N$ that satisfies $\exp(4\pi i /N) = 1$ and $\exp(-6\pi i / N) = 1$ simultaneously. However, the former is true only when $N = 1, 2$, and the latter is true only when $N = 1, 3$, so $N = 1$ is the unique solution. 
}

The nontrivial global structure in the IR arises from the overlaps. 
A quick computation shows that
    \begin{align}
    \label{eq:Z_3 in SU(5)}
        \widetilde{\Phi}(e^{2\pi i /3}I_{3}, I_{2}, e^{2\pi i /3}) = \widetilde{\Phi}(I_{3}, e^{2\pi i / 2} I_2, e^{2\pi i /2}) = I_{5} \, ,
    \end{align}
implying that $(e^{2\pi i /3} I_{3}, I_{2}, e^{2\pi i /3})$ and  $(I_{3}, e^{2\pi i / 2} I_2, e^{2\pi i /2})$ are kernel elements of $\widetilde{\Phi}$. 
In fact, these two generate the $\mathbb{Z}_{6}$ kernel of $\widetilde{\Phi}$. This reproduces the well-known fact:
    \begin{align} \label{eq:Z_6 in SU(5)}
        \frac{SU(3) \times SU(2) \times U(1)}{\mathbb{Z}_{6}} \hookrightarrow SU(5) \, .
    \end{align}

We can understand the $\mathbb{Z}_6$ global structure encoded by the kernel condition Eq.~\eqref{eq:Z_3 in SU(5)} in a different way, by rewriting it as  
    \begin{align}
        \widetilde{\Phi}_{1}(e^{4\pi i /3})   = \widetilde{\Phi}_{3}(e^{2\pi i /3} I_{3}) \,, \qquad \widetilde{\Phi}_{1}(e^{\pi i} )   = \widetilde{\Phi}_{2}(e^{2\pi i/2 } I_{2}) \,.
        \label{eq:OverlapSU3U1}
    \end{align}
The former shows that the $\mathbb{Z}_3$ subgroups of $U(1)$ and $SU(3)$ are identified inside the $SU(5)$, where the latter shows that the $\mathbb{Z}_2$ subgroups of $U(1)$ and $SU(2)$ are identified. These identifications are the precise definition of the $\mathbb{Z}_6$ quotient appearing at Eq.~\eqref{eq:Z_6 in SU(5)}.

\subsection{Global structure from branching rule}
\label{sec:GS from Branching}

When we discussed determination of global structure using Eq.~\eqref{eq:CenterEquations}, we stated that the projection matrix can be constructed once branching rules are given, up to basis choice.
In this section, we describe how branching rule information itself can be used to determine global structure.
This approach is not necessarily mathematically or logically independent from the ``kernel-method'' presented above. 
Nevertheless, it can be practically useful to understand how global structure data is encoded in different (but related) group theory data.
For instance, it is possible that one may not know the explicit embedding of the IR gauge group into the UV gauge group.
Moreover, in the context of model building such as GUT, we often work with the explicit embedding of IR particles into UV multiplets, directly working with branching rules rather than the embedding map.
Therefore, it will be useful to understand how the global structure data is encoded in the branching rules alone.

Before we present our main results, we comment on two cases, which are related but not equivalent to each other.
First, one typically has only partial information about the particle spectrum in the IR.
For example, while we know the SM matter content, we remain ignorant about potential new particles beyond our experimental reach.
We can check the action of any subgroup of the center of the universal covering group of IR $\widetilde{H}$ on the known particles.
If part of $\widetilde{H}$ acts trivially, the IR group $H_{0}$ could have possible global structure.
At the same time, there could be new (unknown) particles that can change the answer.
Hence, in this case, IR data alone does not fully fix the global structure. 

The second case is when we are given full branching rules.
Branching rules specify how UV representations reduce to IR representations, and any restriction imposed on IR representations is therefore manifestly from the specified UV embedding. 
This extra UV data, together with the complete set of allowed IR representations, fixes the IR global structure uniquely, and it is this case we consider below. Given the resulting constraints on the possible IR spectrum for a specific UV theory, any violation observed in the IR would rule out the assumed UV theory, thereby providing meaningful information.

Let us consider the $SU(5)$ GUT example again, now from the perspective of branching rules.
The Georgi-Glashow model branching rules are
    \begin{equation}
        \begin{aligned}
            \BV{5} &\rightarrow (\BV{3}, \BV{1})_{2} \oplus (\BV{1}, \BV{2})_{-3} \, , 
            \\ 
            \overline{\BV{10}} & \rightarrow  (\BV{3}, \BV{1})_{-4} \oplus (\bar{\BV{3}}, \BV{2})_{1} \oplus (\BV{1}, \BV{1})_{6} \,.  
        \end{aligned}
        \label{eq:SU5toSMBranchingRule}
    \end{equation}
The displayed $\BV{5}$ and $\overline{\BV{10}}$ contain the conjugates of the usual left-handed SM multiplets.\footnote{The hypercharge assignment has opposite sign with respect to the conventional choice in the literature. To return to this conventional hypercharge assignment, choose $-Y$ instead of $Y$ as the generator of $U(1)_{Y}$ at \eqref{eq:GeorgiGlashowU1}.}
The ordinary left-handed matter embedding is $\overline{\BV{5}}\oplus\BV{10}$; in particular $(\BV{3},\BV{1})_{-2}$ in $\BV{5}$ has the quantum numbers of the right-handed down quark, not an up quark. 
The branching of $\BV{10}$ follows from $\bigwedge^2\BV{5}$: its three terms are $(\overline{\BV{3}},\BV{1})_{-4}\oplus(\BV{3},\BV{2})_1\oplus(\BV{1},\BV{1})_6$.

The strategy to determine the global structure is to identify the maximal subgroup of the IR center under which all branches of a faithful UV representation are neutral. Since the defining $\BV{5}$ of $SU(5)$ is faithful, it suffices to check its two branches.
Let $(\omega_3^a I_3,(-1)^b I_2,z)\in Z(SU(3))\times Z(SU(2))\times U(1)$, where $\omega_3=e^{2\pi i/3}$, $a=0,1,2$, and $b=0,1$.
The phases on the two branches of $\BV{5}$ are $\omega_3^a z^{2}$ and $(-1)^b z^{-3}$.
Thus their respective kernels within the center are specified by
    \begin{equation}
        \omega_3^a z^{2}=1 \, , \qquad
        (-1)^b z^{-3}=1 \, .
    \end{equation}
Their common solutions have $z=e^{2 \pi i k/6}$, $a\equiv k\pmod3$ and $b\equiv k\pmod2$ for $k=0,\ldots,5$. The common kernel is therefore the $\mathbb Z_6$ generated by $(\omega_3 I_3,-I_2,e^{-2\pi i/6})$.
In particular, this is an intersection of kernels, not a quotient within either individual kernel.
The Standard Model group inherited from this embedding is $[SU(3)\times SU(2)\times U(1)]/\mathbb{Z}_6$.

Conversely, a particle with nontrivial charge under the corresponding $\mathbb Z_6$ would rule out the conventional $SU(5)$ embedding and matter normalization. 
Analogous constraints arise in the usual $\operatorname{Spin}(10)$, Pati--Salam and trinification embeddings, but the precise conclusion depends on the UV global form and the embedding of hypercharge; the abstract Lie algebra alone does not suffice.
See Refs.~\cite{Alonso2025A,Koren2024,Alonso2025B,Koren:2025utp} for recent discussions.
More systematically, the connection between branching rules and global structure is summarized as follows (see also Appendix~\ref{app:review:branching}).
    \begin{tcolorbox}[breakable]

        \underline{\textbf{Branching rule and global structure}} \\
        Consider the embedding of the Lie algebra $ \mathfrak{h} \hookrightarrow \mathfrak{g}$, where $\mathfrak{h} \cong \mathfrak{h}_{1} \oplus \mathfrak{h}_{2} \oplus \cdots \oplus \mathfrak{h}_{N}$ for simple Lie algebras $\mathfrak{h}_{1}, \cdots , \mathfrak{h}_{N}$, where we allow some of the $\mathfrak{h}_{i}$ to be $\mathfrak{u}(1)$.
        Assume that the group associated with $\mathfrak{g}$ is the universal covering group $\widetilde{G}$.\footnote{Certain simple groups can have more than one center generator, so the number of center generators and the simple IR factors need not exactly match.} 
        Then, if the branching rule of one (and not necessarily all) faithful representation $V$ of $\widetilde{G}$ is 
        \begin{equation}
            V \rightarrow V_{1} \oplus V_{2} \cdots 
        \label{eq:branching_vs global_structure}
        \end{equation}
        and the \emph{entire} irreducible representations of $\mathfrak{h}$ appearing on the right-hand-side of the branching rule \eqref{eq:branching_vs global_structure} are acted on trivially by the maximal subgroup $\Gamma_0 \subset Z (\widetilde{H}_1 \times \cdots \times \widetilde{H}_N)$, then the global form of the gauge group associated with $\mathfrak{h}$ is
        \begin{equation}
             H_{0} = \frac{\widetilde{H}_1 \times \cdots \times \widetilde{H}_N}{\Gamma_0} \, .
        \end{equation}
    \end{tcolorbox}

\subsection{Global Structure from Smith Decomposition} \label{SmithDecompositionGlobalStructure} 

\subsubsection{Smith normal form and global structure}

In this section, we describe how the IR global structure can be extracted from the projection matrix $P$, which maps the weights of $\mathfrak{g}$ to the weights of $\mathfrak{h}$. 
Our method is based on Smith decomposition of the projection matrix.
Weights of $\mathfrak{h}$ outside the image of $P$ are precisely those that cannot be obtained by the SSB pattern $\mathfrak{g} \rightarrow \mathfrak{h}$. These are forbidden because there is a nontrivial IR global structure forbidding them. Therefore, identifying which weight of $\mathfrak{h}$ is not in the image of $P$ is the same as calculating the IR global structure, and this can be analyzed by calculating the Smith decomposition of $P$.
Provided one has access to the projection matrix (e.g. see \cite{Slansky1981}, \cite{Yamatsu2015}), this method appears to be the most general and practical in determining the global structure of $H_{0}$. 

To begin, let us briefly explain what Smith decomposition or Smith normal form is and why it is useful for global structure (see Appendix~\ref{app:SmithNormalFormAppendix} for more details).
Consider a map
\beq
P : \bz^n \to \bz^m
\eeq
between abelian groups.
Then, $P$ is an $m \times n$ integer matrix, which can be thought of as a homomorphism between two integer lattices.
The image $P \bz^n$ is the sublattice inside $\bz^m$, and the quotient
\beq
\coker(P) = \bz^m / P \bz^n
\eeq
is called the cokernel of $P$. 
It basically measures what remains in $\bz^m$ after we identify vectors that differ by elements of the image lattice $P \bz^n$.
In our case, we have the following conceptual correspondence:
\begin{equation}
    \begin{aligned}
 \bz^n \quad & \leftrightarrow \quad {\rm all \;\;  \mathfrak{g}\text{-}weights} \;\; \Lambda_{\mathfrak{g}} \, , \\
 \qquad \bz^m \quad & \leftrightarrow \quad {\rm all \;\; \mathfrak{h} \text{-} weights} \;\; \Lambda_{\mathfrak{h}} \, , \\
 \bz^m / P \bz^n \quad & \leftrightarrow \quad \text{cosets of IR weights modulo the allowed weight lattice}\, ,
\end{aligned}
\end{equation}
where $\Lambda_{\mathfrak g}$ and $\Lambda_{\mathfrak h}$ denote the weight lattices of the chosen covering groups. If either algebra includes $\mathfrak u(1)$ factors, their charges are included in the lattice.
The normalization must correspond to a specified integral period lattice of the compact circles; arbitrary rescalings at fixed periods can change the map and its Smith invariants.

The Smith normal form procedure provides a powerful computational tool to determine $\coker (P)$ and uses integer basis changes to ``diagonalize'' $P$.
The Smith normal form theorem says that for any integer matrix $ P \in M_{m\times n}(\bz) $, there exist integer invertible matrices (i.e. with determinant $\pm1$) $ V\in GL(m,\bz) $ and $ U\in GL(n,\bz) $ such that
\begin{equation}
    V^{-1} P U=D \, ,
\end{equation}
where $D$ is ``diagonal'', but not necessarily a square matrix. Here, by ``diagonal'' we mean a possibly non-square matrix whose only non-zero entries are $D_{ii}$:
\begin{equation}
    D=
    \begin{pmatrix}
    d_1 & 0 & 0 & \cdots \\
    0 & d_2 & 0 & \cdots \\
    0 & 0 & d_3 & \cdots \\
    \vdots & \vdots & \vdots & \ddots
    \end{pmatrix},
\label{eq:diagonal D}
\end{equation}
with $ d_i\ge 0 $ and $  d_i\mid d_{i+1} $, i.e., $d_i$ is a divisor of $d_{i+1}$.
The nonzero $d_i$'s are called the invariant factors.\footnote{There is a useful practical formula for computing the Smith invariant factors. Let $\Delta_k$ be the greatest common divisor of all $k\times k$ minors (i.e., determinants of all $k \times k$ submatrices) of $P$, and set $\Delta_0=1$. Then, the invariant factor $d_k$ can be computed by $d_k= \Delta_k / \Delta_{k-1}.$}
As an abuse of the notation, we will denote $ D = \diag(d_{1}, \cdots, d_{m}) $ neglecting irrelevant zero rows or columns.
The divisibility condition $ d_1\mid d_2\mid d_3\mid\cdots $ is what makes the Smith form canonical.
Multiplying by $U$ or $V$ implements an allowed change of integer basis: $V^{-1}$ expresses the codomain vector in the new basis and the columns of $U$ specify the new domain basis.
For a projection matrix arising from a Lie algebra embedding, the rows are linearly independent and $n\geq m$, so all $m$ diagonal entries are strictly positive. For a general integer matrix of rank $r$, there are $r$ nonzero invariant factors.

Operationally, this means that if $ V^{-1} P U = D = \operatorname{diag}(d_1,\dots,d_m) $,
\begin{equation}
    \bz^m/P\bz^n\cong \bz^m/D\bz^n \,,
\end{equation}
and therefore
\begin{equation}
    \coker(P)\cong \bz_{d_1}\oplus\cdots\oplus\bz_{d_r}\oplus\bz^{m-r}\qquad (r=\rank P\leq m) \, ,
\end{equation}
where any trivial factor $\bz_1$ is omitted. Also, we used that in a symmetry breaking situation $n \geq m$, i.e. the rank of $\mathfrak{g}$ is equal to or larger than the rank of $\mathfrak{h}$.
We see that Smith normal form converts a possibly complicated lattice quotient into a direct sum of simple cyclic groups. 

In the symmetry-breaking problem, the image $P\Lambda_{\mathfrak g}$ consists of the IR weights compatible with the embedding into the UV gauge group. The cokernel $\coker(P)=\Lambda_{\mathfrak h}/P\Lambda_{\mathfrak g}$ then classifies IR weights according to their charges under the quotient subgroup $\Gamma_0$. For example, if the cokernel is $\mathbb{Z}_2$, the two classes correspond to weights with even and odd $\mathbb{Z}_2$ center charges, respectively. The former consists of allowed IR weights, whereas the latter consists of forbidden weights.
More precisely, we have
    \begin{equation}
        \coker(P)\cong\Hom(\Gamma_0,U(1)) \, ,
    \end{equation}
where $\Hom(\Gamma_0,U(1))$ is the character group of $\Gamma_0$, i.e.~the group of all possible center-charge assignments under $\Gamma_0$. Thus, while $\Gamma_0$ describes the central transformations identified with the identity in the IR gauge group, $\coker(P)$ describes the possible charges under these transformations. Since a finite abelian group and its character group are abstractly isomorphic, the Smith normal form of $P$ determines the abstract group structure of $\Gamma_0$.
However, knowing the abstract group structure alone does not necessarily determine which subgroup of $Z(\widetilde H)$ is quotiented. For instance, a $\mathbb{Z}_2$ quotient may act on a single IR factor group or diagonally on multiple factor groups, imposing different constraints on the IR representations. As we explain below, this additional information can be extracted from the congruence vectors obtained in the Smith decomposition.

With this preparation, we now state our main results. More details will be presented below and in Appendix~\ref{app:SmithNormalFormAppendix}. 

    \begin{tcolorbox}[breakable]
        \underline{\textbf{Smith decomposition and global structure}} \\
Consider a Lie-algebra SSB pattern $\mathfrak g\to\mathfrak h$ with a specified closed connected embedding. Let $P$ map the full integral UV weight lattice to the weight lattice of the chosen IR compact covering group, with abelian periods fixed as in Appendix~\ref{Appendix:RepresentationTheory}. Let its Smith decomposition be as follows:
            \begin{equation}
                P =V D U^{-1}\qquad (V  \in GL(m; \mathbb{Z}), \quad U \in GL(n; \mathbb{Z})) \, ,
            \end{equation}
        where $n, m$ are respectively the ranks of $\mathfrak{g}$ and $\mathfrak{h}$, and $D$ is a ``diagonal'' $m \times n$ matrix such that $D_{ij} = 0$ whenever $i \neq j$. If we denote the diagonal entries as $d_i = D_{ii} > 0$, they satisfy the divisibility condition $d_i\mid d_{i+1}$ for all $i$. If $\mathfrak{h} \cong \mathfrak{h}_{1} \oplus \mathfrak{h}_{2} \oplus \cdots \oplus \mathfrak{h}_{N}$ for simple Lie algebras $\mathfrak{h}_{1}, \cdots , \mathfrak{h}_{N}$, allowing some of the $\mathfrak{h}_{i}$ to be $\mathfrak{u}(1)$, then the following is true: 
            \begin{enumerate}[label=(\arabic*)]
                \item \emph{Smith decomposition and global structure.} If $D = \operatorname{diag} (d_{1}, \cdots, d_{m})$, then the global structure $ \Gamma_{0} $ of the IR gauge group $  H_{0} = \widetilde{H} / \Gamma_0 $ is 
                    \begin{equation}\label{eq:GammaH_Smith}
                        \Gamma_0  \cong \mathbb{Z}_{d_{1}} \times \cdots \times \mathbb{Z}_{d_{m}} \, ,
                    \end{equation}
                provided that the UV gauge group has a trivial global structure. Here $\mathbb{Z}_{d_{i}} = 1$ if $d_{i} = 1$.
                
                \item \emph{Finding Congruence Vectors.} If $d_{i} \neq 1$, then the $i$th row of $V^{-1}$ is the congruence vector for $\mathbb{Z}_{d_{i}}$.

                \item \emph{Identifying the quotient subgroup $\Gamma_0$.} Let $K_j$ denote the Cartan generators of $\widetilde H$ dual to the chosen integer weight coordinates. 
                The order-$d_i$ generator specified by the $i$th row $c_i$ of $V^{-1}$ is
                    \begin{equation}
                        \gamma_i=\exp\left(\frac{2\pi i}{d_i}\sum_j(c_i)_jK_j\right)\in Z(\widetilde H)\, .
                    \end{equation}
                Its action on a weight $\mu$ is $\exp(2\pi i c_i\cdot\mu/d_i)$, which is trivial for every weight in the image of $P$. These $\gamma_i$ generate the full quotient subgroup $\Gamma_0$. To express $\gamma_i$ in terms of the center elements of individual IR factor groups, let $z_j$ denote the generators of the centers of the nonabelian factors of $\widetilde{H}$, with their respective orders $N_j$ and congruence vectors $c^{(j)}$. Here, each congruence vector is extended to the full IR weight space by inserting zeros for the entries corresponding to the other factor groups.
If $\widetilde{H}$ also contains $U(1)$ factors, we denote their group elements by $e^{2\pi i\theta_a}$, with $\theta_a$ defined modulo $1$. Let $e_a$ denote the unit vector selecting the corresponding $U(1)$ charge from the full IR weight vector.
To determine which combination of these center elements corresponds to $\gamma_i$, we compare their phases acting on an arbitrary integral IR weight $\mu$. This amounts to finding integers $k_j$ and, when $U(1)$ factors are present, parameters $\theta_a$ satisfying
    \begin{equation}
        \frac{c_i}{d_i} \equiv \sum_j \frac{k_j c^{(j)}}{N_j} + \sum_a \theta_a e_a \pmod{1} \, ,
    \end{equation}
where the equality modulo $1$ is understood component by component. That is, the two vectors may differ by an integer in each entry, since such differences do not affect the resulting phase when contracted with an integral weight $\mu$.
The corresponding center element is then given by
    \begin{equation}
        \gamma_i = \left(\prod_j z_j^{k_j}\right) \cdot (1_{\rm ss},e^{2\pi i\theta_1},\ldots,e^{2\pi i\theta_r}) \, ,
    \end{equation}
where $1_{\rm ss}$ denotes the identity element of the semisimple part of $\widetilde{H}$ and $r$ is the number of $U(1)$ factors. In the absence of $U(1)$ factors, the second factor is simply omitted.
               
                \item \emph{Overlap and reduced projection matrices.} Alternatively, center identifications involving a subset of the IR factor groups can be probed using a \emph{reduced projection matrix}. For example, to examine possible center identifications between $\widetilde{H}_1$ and $\widetilde{H}_2$, we construct $P_r$ from the original projection matrix $P$ by retaining only the rows corresponding to the Dynkin labels (or $U(1)$ charges) of these two factors. The Smith normal form $D_r=V_r^{-1}P_rU_r$ determines the joint kernel $\Gamma_{12}$ and hence the global form of the subgroup $(\widetilde{H}_1\times\widetilde{H}_2)/\Gamma_{12}$. By comparing $\Gamma_{12}$ with the individual kernels $\Gamma_1$ and $\Gamma_2$, one can determine whether additional center identifications arise from overlap between the two factors.

                \item \emph{Trivially projected UV weights.} If $m < n$, then the last $(n-m)$ column vectors of $U$ generate the UV weights projected down to the trivial weight in the IR. We call them the \emph{kernel weights} of $P$. 
            \end{enumerate}
            
    \end{tcolorbox}
Let us explain some details. For the item (2), consider a UV weight $\nu = (\nu_1, \cdots, \nu_n) \in \bz^n$ and the corresponding IR weight $\mu = P \cdot \nu = (\mu_1, \cdots, \mu_m) \in \bz^m$. We can rewrite this as
\beq\label{eq:Smith decomp and congruence}
V^{-1} \mu = \left( V^{-1} P U \right) \left( U^{-1} \nu \right) = D \cdot \nu' \, ,
\eeq 
where $D$ is the diagonalized projection matrix and $\nu' = U^{-1} \nu$ is the UV weight in the diagonal basis. Similarly, the IR weight descent from the UV in this new basis is $V^{-1} \mu$ and its $i$th entry is given by $c_i \cdot \mu$, where $c_i$ is the $i$th row vector of $V^{-1}$. It follows that $c_i \cdot \mu \in d_i \bz$; the allowed IR representations coming from the gauge symmetry breaking $\mathfrak{g} \to \mathfrak{h}$ have to satisfy this condition. Since $\bz_{d_i}$ appears as a factor of the quotient in the IR gauge group $H$, $c_i$ is indeed the congruence vector for $\bz_{d_i}$ in that $c_i \cdot \mu$ computes the center charge, and $H$ keeps only representations neutral under centers $\bz_{d_i}$s.

The item (5) can be understood along a similar line of logic. It suffices to realize that for $m < n$ the last $(n-m)$ columns of $D$ are trivial and hence a vector $\nu'$ whose only nonzero entry is the $j$th entry $\nu'_{j} $ is always mapped to $0$ for each $j = m+1$, $\cdots$, $n$. To understand the meaning of this better, we note that $\nu_{i} = U_{ij} \nu_{j}'$, so the corresponding vector $\nu$ is $ \nu_{j}^{\prime} $ times the $j$th column of $U$. Therefore, UV weights corresponding to the last $n-m$ columns of $U$ restrict to the zero IR weight in the breaking process $\mathfrak{g} \rightarrow \mathfrak{h}$.

In the rest of this section, we present several examples with different qualitative features and illustrate our method and show how IR global structure information can be extracted. 

\subsubsection{Examples}

\paragraph{Example 1: ${\rm Spin}(10) \rightarrow SU(2)_L \times SU(2)_R \times SU(4) / \bz_{2} $} %

\mbox{}

This example does not include a $U(1)$ factor and the projection matrix is a square matrix. Since the IR gauge group was adapted in the Pati-Salam GUT model \cite{PatiSalam1974}, this is sometimes called the Pati-Salam gauge group. We use this example to illustrate how our method works and also explain how to determine the global structure direction when the quotiented discrete factor is a non-trivial combination of centers of the universal covering group of the IR.
The projection matrix of $\mathfrak{so}(10) \rightarrow  \mathfrak{su}(2)_L \oplus \mathfrak{su}(2)_R \oplus \mathfrak{su}(4)$ is given by \cite{Slansky1981}
    \begin{equation}
      P = 
           \begin{bmatrix}
                0 &  0 & 1 & 1 & 1 \\ 
                0 & 0 & 1 & 0 & 0 \\ 
                1 & 1 & 1 & 0 & 1 \\ 
                0 & 1 & 1 & 1 & 0 \\ 
                -1 & -1 & -1 & -1 & 0 
            \end{bmatrix} \,. 
        \label{SO10PmodelMatrix} 
    \end{equation}
The first and second rows each correspond to $SU(2)_L$ and $SU(2)_R$, and the last three rows are the $SU(4)$.
Thus, a $\mathfrak{so}(10)$ weight $w = [w_1, w_2, \cdots , w_5]$ is projected to the $SU(2)_{L} \times SU(2)_{R} \times SU(4)$ weight $P \cdot w = [b_L ; b_R ; \mu_1, \mu_2, \mu_3 ]$, where $b_{L,R}$, respectively, are the $SU(2)_{L,R}$ Dynkin labels, and $[\mu_1, \mu_2, \mu_3]$ are $SU(4)$ Dynkin labels. The symbol $;$ is used to distinguish Dynkin labels of different simple Lie algebras.

The Smith decomposition of $P$ is 
    \begin{equation}
        U = \left[
            \begin{matrix}
                1 & 0 & 0 & 0 & 0 \\ 
                0 & 1 & 0 & 0 & -1 \\ 
                0 & 0 & 1 & 0 & 0 \\ 
                0 & 0 & 0 & 1 & -1 \\ 
                0 & 0 & 0 & 0 & 1 
            \end{matrix}
        \right], \qquad V = \left[ 
            \begin{matrix}
                0 & 0 & 1 & 1 & 0 \\ 
                0 & 0 & 1 & 0 & 0 \\ 
                1 & 1 & 1 & 0 & 0 \\ 
                0 & 1 & 1 & 1 & -1 \\ 
                -1 & -1 & -1 & -1 & 1 
            \end{matrix}
        \right], \qquad D = \left[ 
            \begin{matrix}
                1 & 0 & 0 & 0 & 0 \\ 
                0 & 1 & 0 & 0 & 0 \\ 
                0 & 0 & 1 & 0 & 0 \\ 
                0 & 0 & 0 & 1 & 0 \\ 
                0 & 0 & 0 & 0 & 2 
            \end{matrix}
        \right].
    \end{equation}
Then, from the form of $D$, we can infer that the cokernel $\Lambda_{\mathfrak{h}} / P \Lambda_{\mathfrak{g}}$ is $ \mathbb{Z}_{2}$ --- the global structure of the IR is $\mathbb{Z}_{2}$. 

As mentioned above, our method is capable of determining which $\bz_2$ of $Z(\widetilde{H}) = \bz_2^L \times \bz_2^R \times \bz_4$ is quotiented. To this end, we need to study the congruence vector for $\bz_2$, which can be obtained from the row vectors of $V^{-1}$.
The inverse of $V$ is 
    \begin{equation}
        V^{-1} = \left[
            \begin{matrix}
                0 & 0 & 0 &-1 & -1 \\ 
                0 & -1 & 1 & 1 & 1 \\ 
                0 & 1 & 0 & 0 & 0 \\ 
                1 & -1 & 0 & 0 & 0 \\ 
                1 & -1 & 1 & 0 & 1
            \end{matrix}
        \right]. 
    \end{equation}
Since only the last diagonal entry of $D$ is nontrivial, the last row of $V^{-1}$, $c = (1, -1, 1, 0, 1)$, will serve as the congruence vector of $\bz_2$. That is, if $\mu = [b_L; b_R; \mu_{1}, \mu_{2}, \mu_{3}]$ is a weight of $\mathfrak{su}(2)_L \oplus \mathfrak{su}(2)_R \oplus \mathfrak{su}(4)$, it will be admitted in the branching rule if the following condition is satisfied: 
    \begin{equation}
        c \cdot \mu = b_L - b_R + \mu_{1} + \mu_{3} \equiv 0 \smod 2 \, . \label{eq:CongruencyVectorSO10PS}
    \end{equation}
To understand the meaning of this constraint, let us evaluate the above quantity for $(\BV{2}, \BV{1}, \BV{4})$ and $(\BV{1}, \BV{2}, \overline{\BV{4}})$ since they are included in the branching rule $\BV{16} \rightarrow (\BV{2}, \BV{1}, \BV{4}) \oplus (\BV{1}, \BV{2}, \overline{\BV{4}})$. The highest weights of $(\BV{2}, \BV{1}, \BV{4})$ and $(\BV{1}, \BV{2}, \overline{\BV{4}})$ are $[1; 0; 1, 0, 0]$ and $[0;1;0,0,1]$, respectively, and one can explicitly check that \eqref{eq:CongruencyVectorSO10PS} is $0$ for both of the cases.

The condition \eqref{eq:CongruencyVectorSO10PS} also clearly shows that the quotiented $\bz_2$ is a specific linear combination of $ Z(SU(2)_{L}) = \bz_2^L$, $ Z(SU(2)_{R}) =  \bz_2^R$ and $\bz_2 \subset Z(SU(4)) = \bz_4 $.
Let $z_{L}$ and $z_{R}$ denote the generators of $ Z(SU(2)_{L}) $ and $ Z(SU(2)_{R}) $, respectively, and let $z_{4}$ generate $Z(SU(4))$. The last $\mathbb{Z}_{2}$ subgroup is generated by $z_{4}^{2}$.

Embedded in the full weight space, the congruence vectors corresponding to $z_{L}$, $z_{R}$, and $z_{4}^{2}$ are
\begin{equation}
    \begin{aligned}
        & c_{L} = (1,0,0,0,0) \smod 2 \,, \quad c_{R} = (0,1,0,0,0)  \smod 2 \,, \\
        & c_{4} = (0,0,1,2,3) \sim (0,0,1,0,1)  \smod 2\,.
    \end{aligned}
\end{equation}
Hence,  
    \begin{equation}
       c \equiv  c_{L} + c_{R} + c_{4} \smod 2 \, . \label{eq:CongruencyVectorRelations} 
    \end{equation}

Now, recall that if $z_{i}$ is a generating element of a $\mathbb{Z}_{N}$ factor within the center, and $c_{i}$ is its associated congruence vector, then the center charge for a representation $\mu$ with respect to $z_{i}$ is computed by $ z_{i} \cdot \mu = e^{\frac{2\pi i }{N} (c_{i} \cdot \mu)} \mu$.
Then, when we apply $c$ to $\mu$, \eqref{eq:CongruencyVectorRelations} states that 
    \begin{equation}
        \begin{aligned}
            (z_{L}, z_{R}, z_{4}^{2}) \cdot \mu & = \exp \left( \frac{2\pi i}{2} (c_{L} \cdot \mu) + \frac{2\pi i}{2} (c_{R} \cdot \mu) + \frac{2\pi i}{4} 2(c_{4} \cdot \mu) \right) \mu  \\ 
            & = \exp \left( \frac{2\pi i}{2} (c_{L} + c_{R} + c_{4}) \cdot \mu \right) \mu = \mu \, .  
        \end{aligned}
    \end{equation}
Since this holds for every IR weight $\mu \in P \Lambda_{\mathfrak{g}}$, this states that $(z_{L}, z_{R}, z_{4}^{2}) \sim (1, 1, 1)$, or equivalently, $(z_{L}, z_{R}, 1) \sim (1, 1, z_{4}^{2})$. 
Therefore, the global structure $\bz_2$ appearing in $ SU(2)_L \times SU(2)_R \times SU(4) / \bz_{2}$ is the diagonal combination of $ \bz_2^L$, $\bz_2^R$ and $\bz_2 \subset \bz_4$.

\paragraph{Example 2: $\text{Spin}(10) \rightarrow SU(5)$} 
\mbox{}

This method works even with non-square projection matrices. Take $\mathfrak{so}(10) \rightarrow \mathfrak{su}(5)$ for example. Its projection matrix is defined as \cite{Slansky1981}
    \begin{equation}
       P  =  \left[ 
            \begin{matrix}
                1 & 1 & 0 & 0 & 0 \\ 
                0 & 0 & 1 & 0 & 1 \\ 
                0 & 0 & 0 & 1 & 0 \\ 
                0 & 1 & 1& 0 & 0 
            \end{matrix} 
        \right] \,. \label{eq:SO10SU5ProjectionMatrix} 
    \end{equation}
The Smith decomposition of this matrix is as follows: 
    \begin{equation}
        U = \left[
            \begin{matrix}
                1 & 0 & 0 & 0 & -1 \\ 
                0 & 1 & 0 & 0 & 1 \\ 
                0 & 0 & 1 & 0 & -1 \\ 
                0 & 0 & 0 & 1 & 0 \\ 
                0 & 0 & 0 & 0 & 1 
            \end{matrix}
        \right] \, , \qquad V = \left[ 
            \begin{matrix}
                1 & 1 & 0 & 0 \\ 
                0 & 0 & 1 & 0 \\ 
                0 & 0 & 0 & 1 \\ 
                0 & 1 & 1 & 0 
            \end{matrix}
        \right] \, , \qquad D = \left[ 
            \begin{matrix}
                1 & 0 & 0 & 0 & 0 \\ 
                0 & 1 & 0 & 0 & 0 \\ 
                0 & 0 & 1 & 0 & 0 \\ 
                0 & 0 & 0 & 1 & 0 
            \end{matrix}
        \right] \, . \label{SmithDecompositionSO10SU5}
    \end{equation}
Note that $D$ has a zero column. This stems from the fact that the last column of $U$, a nontrivial weight of $\mathfrak{so}(10)$, is projected to a trivial weight of $\mathfrak{su}(5)$. One can check this directly, by applying the projection matrix directly to  $[-1, 1, -1, 0, 1]$. If we ignore this zero column, then there are no nontrivial entries within $D$, so the global structure of the IR is trivial.

\paragraph{Example 3: $ SU(5) \rightarrow SU(3) \times SU(2) \times U(1) / \mathbb{Z}_{6} $}
\mbox{}

This example will illustrate several important aspects of our method. First, we show how a $U(1)$ factor can be incorporated in the analysis. Second, by using two different forms of the projection matrix related by a basis change, we show that the global structure information is basis-independent. Third, the global structure of this example has more than one factor, $\bz_6 = \bz_3 \times \bz_2$, and we describe how each factor can be probed separately by reducing the projection matrix to an appropriate form.

The projection matrix associated with the breaking $\mathfrak{su}(5) \rightarrow \mathfrak{su}(3) \oplus \mathfrak{su}(2) \oplus \mathfrak{u}(1)$ is
    \begin{equation}
      P = \left[
            \begin{matrix}
                1 & 0 & 0 & 0 \\ 
                0 & 1 & 0 & 0 \\ 
                0 & 0 & 0 & 1 \\ 
                2 & 4 & 6 & 3 
            \end{matrix}
        \right] \, , \label{eq:SU5SMProjectionMatrix} 
    \end{equation}
where the first two rows correspond to $SU(3)$, the third row to $SU(2)$, and the last row to $U(1)$ \cite{LieART2}.
For $U(1)$ Dynkin labels, as stated above, we use $U(1)$ charges.
These $U(1)$ charges are chosen so that they align with the embedding of $Y$ within $\mathfrak{su}(5)$.
(See Appendix \ref{Appendix:ProjectionMatrix} for a detailed explanation on how the projection matrix by itself contains such information.)

The Smith decomposition of this projection matrix is as follows: 
    \begin{equation}
        U = 
            \begin{bmatrix}
                1 & 0 & 0 & 0 \\ 
                0 & 1 & 0 & 0 \\ 
                0 & 0 & 1 & -1 \\ 
                0 & 0 & 1 & 0 
            \end{bmatrix}
        \, , \qquad V = 
            \begin{bmatrix}
                1 & 0 & 0 & 0 \\ 
                0 & 1 & 0 & 0 \\ 
                0 & 0 & 1 & 0 \\ 
                2 & 4 & 9 & -1 
            \end{bmatrix}
        \, , \qquad D =  
            \begin{bmatrix}
                1 & 0 & 0 & 0 \\ 
                0 & 1 & 0 & 0 \\ 
                0 & 0 & 1 & 0 \\ 
                0 & 0 & 0 & 6 
            \end{bmatrix} \,.
        \, \label{eq:FirstSU5SmithDecomposition} 
    \end{equation}
If we respectively let the weight lattices of $\mathfrak{su}(5)$ and $\mathfrak{su}(3) \oplus \mathfrak{su}(2) \oplus \mathfrak{u}(1)$ be $\Lambda_{\mathfrak{g}}$ and $\Lambda_{\mathfrak{h}}$, we conclude that the cokernel (whose finite character dual gives the global structure) is $\Lambda_{\mathfrak{h}} / P \Lambda_{\mathfrak{g}} \cong \mathbb{Z}_{6}$.
That is, there are $\mathbb{Z}_{6}$ charge classes of weights, of which the zero class is allowed by the branching rules from the representations of $\mathfrak{su}(5)$. 

Since $V^{-1} = V$, the congruence vector associated to this $\mathbb{Z}_{6}$ is given as $c = (2, 4, 9, -1)$. Hence, if we have a $\mathfrak{su}(3) \oplus \mathfrak{su}(2) \oplus \mathfrak{u}(1)$ weight $\mu = [\mu_{1}, \mu_{2}; b ; q]$ ($[\mu_1, \mu_2]$ are $SU(3)$ Dynkin labels, $b$ is the $SU(2)$ Dynkin label, and $q$ is the $U(1)$ charge), then $\mu$ is an allowed weight in the IR when 
    \begin{equation}
        c \cdot \mu = 2\mu_{1} + 4 \mu_{2} + 3 b - q \equiv 0 \smod 6 \, . \label{CongruencyClassSU5SM1}
    \end{equation}
Here, we used that $c \cdot \mu$ is defined mod $6$ to simplify the expression.
For example, $(\BV{3}, \BV{1})_{2}$ is admitted, since the highest weight associated to this is $[1, 0; 0;2]$. On the other hand, $(\BV{3}, \BV{1})_{1}$ is not allowed. This explicitly shows how global structure imposes a relation among quantum numbers of different IR factor groups, and agrees with our discussion given in Section~\ref{sec:GlobalStructureIRGaugeGroupSemisimple} using the notion `overlap'.

We note that the projection matrix is basis-dependent, hence can take different explicit forms, and yet we expect that the final global structure information must be invariant. Let us demonstrate this point.
For instance, there is another form of the projection matrix given as \cite{Slansky1981}
    \begin{equation}
        P' = \left[
            \begin{matrix}
                1 & 1 & 0 & 0 \\ 
                0 & 0 & 1 & 1 \\ 
                0 & 1 & 1 & 0 \\ 
                2 & -1 & 1 & - 2 
            \end{matrix}
        \right] \, , \label{eq:SU5SMProjectionMatrixAlternative}
    \end{equation}
where again the first two rows are $SU(3)$, the third row is $SU(2)$, and the last row is $U(1)$ charges. 
The Smith decomposition of this projection matrix is as follows: 
    \begin{equation}
        U' = \left[ 
            \begin{matrix}
                1 & 0 & 0 & -1 \\ 
                0 & 1 & 0 & -5 \\ 
                0 & 0 & 1 & -1 \\ 
                0 & 0 & 0 & 1 
            \end{matrix}
        \right] \,, \qquad V' = \left[ 
            \begin{matrix}
                1 & 1 & 0 & -1 \\ 
                0 & 0 & 1 & 0 \\ 
                0 & 1 & 1 & -1 \\ 
                2 & -1 & 1 & 0 
            \end{matrix}
        \right] \,, \qquad D = \left[ 
            \begin{matrix}
                1 & 0 & 0 & 0 \\ 
                0 & 1 & 0 & 0 \\ 
                0 & 0 & 1 & 0 \\ 
                0 & 0 & 0 & 6 
            \end{matrix}
        \right] \,. \label{eq:SecondSU5SmithDecomposition}
    \end{equation}
Note that if one compares Eq.~\eqref{eq:FirstSU5SmithDecomposition} with Eq.~\eqref{eq:SecondSU5SmithDecomposition}, these two have the same $D$ even though $U$ and $V$ are different. This shows that these two projection matrices are equivalent \cite{MNewman1997}.

Convincingly, the equivalence can also be seen at the level of the congruence vector and the projection condition \eqref{CongruencyClassSU5SM1}. Note that the inverse of $V'$ is 
    \begin{equation}
        (V')^{-1} = \left[ 
            \begin{matrix}
                1 & 1 & -1 & 0 \\ 
                 2 & 3 & -2 & -1 \\ 
                 0 & 1 & 0 & 0 \\ 
                 2 & 4 & -3 & -1
            \end{matrix}
        \right] \,.
    \end{equation}
The congruence vector for the projection matrix $P'$ is $c' = (2,4, -3, -1)$. Hence, if we consider a $\mathfrak{su}(3) \oplus \mathfrak{su}(2) \oplus \mathfrak{u}(1)$ weight $\mu = [\mu_{1}, \mu_{2}; b ; q]$, then it is included in the branching rule of $\mathfrak{su}(5) \to \mathfrak{su}(3) \oplus \mathfrak{su}(2) \oplus \mathfrak{u}(1)$ if and only if the following is satisfied: 
    \begin{equation}
        c' \cdot \mu = 2\mu_{1} + 4 \mu_{2} + 3 b - q \equiv 0 \smod 6 \, ,
    \end{equation}
where we used that coefficients are defined mod $6$, to rewrite $- 3 b$ to $+ 3b$. This is equivalent to \eqref{CongruencyClassSU5SM1} and hence assures that our method renders global structure information regardless of basis choice, as desired.

One might wonder whether this method can probe refined and explicit identification of centers between IR factor groups. For the current example, the relevant question is whether Smith decomposition can determine the $\bz_3$ and $\bz_2$ identifications separately or not. As explained above, this is indeed possible. Namely, by writing the quotiented direction $c'$ as an appropriate linear combination of congruence vectors of each IR factor group, one can explicitly determine which combination of centers of IR factor groups is projected out. Here, we introduce an alternative method that can achieve the same goal. This can be achieved by deleting all the rows of the projection matrix except the ones for the IR factor groups we want to test (recall that rows correspond to the unbroken subgroup). For example, if we want to detect whether there exists an identification between $SU(3)$ and $U(1)$, we delete the third row of the projection matrix \eqref{eq:SU5SMProjectionMatrix} to get a reduced projection matrix: 
    \begin{equation}
        P_{SU(3)\times U(1)} = 
            \begin{bmatrix}
                1 & 0 & 0 & 0 \\ 
                0 & 1 & 0 & 0 \\ 
                2 & 4 & 6 & 3 
            \end{bmatrix}
        \,.
    \end{equation}
Then if we conduct Smith decomposition on this projection matrix, we have 
    \begin{equation}
        U = \left[ 
            \begin{matrix}
                1 & 0 & 0 & 0 \\ 
                0 & 1 & 0 & 0 \\ 
                0 & 0 & 0 & -1 \\ 
                0 & 0 & 1 & 2 
            \end{matrix}
        \right] \,, \quad V = \left[ 
            \begin{matrix}
                1 & 0 & 0 \\ 
                0 & 1 & 0 \\ 
                2 & 4 & 1 
            \end{matrix}
        \right] \,, \quad D_{SU(3)\times U(1)} = \left[ 
            \begin{matrix}
                1 & 0 & 0 & 0 \\ 
                0 & 1 & 0 & 0 \\ 
                0 & 0 & 3 & 0 
            \end{matrix}
        \right] \,.
    \end{equation}
Since there is a nontrivial `diagonal' entry $3$ on the Smith normal form, one learns that there indeed is a $\mathbb{Z}_{3}$ identification between $SU(3)$ and $U(1)$. 

We can also test the $\bz_2$ identification. This time, we delete the first two rows of the projection matrix \eqref{eq:SU5SMProjectionMatrix} to detect the identification between $SU(2)$ and $U(1)$. The reduced projection matrix is 
    \begin{equation}
        P_{SU(2) \times U(1)} = \left[ 
            \begin{matrix}
                0 & 0 & 0 & 1 \\ 
                2 & 4 & 6 & 3 
            \end{matrix}
        \right] \,.
    \end{equation}
Then the Smith decomposition of this truncated projection matrix is 
    \begin{equation}
        U = \left[ 
            \begin{matrix}
                1 & -1 & -3 & -2 \\ 
                0 & 0 & 0 & 1 \\ 
                0 & 0 & 1 & 0 \\ 
                1 & 0 & 0 & 0 
            \end{matrix}
        \right] \,, \quad V = \left[ 
            \begin{matrix}
                1 & 0 \\ 
                5 & -1 
            \end{matrix}
        \right] \,, \quad D_{SU(2) \times U(1)} = \left[ 
            \begin{matrix}
                1 & 0 & 0 & 0 \\ 
                0 & 2 & 0 & 0  
            \end{matrix}
        \right] \,. 
    \end{equation}
From the nontrivial `diagonal' entry $2$ on the Smith normal form, we conclude that there is a $\mathbb{Z}_{2}$ identification between $SU(2)$ and $U(1)$.

\paragraph{Example 4: $ E_{6} \rightarrow SU(3)_L \times SU(3)_R \times SU(3)_C / \bz_{3}$} 
\mbox{}

Our last example is the breaking of $E_6$ to trinification: $E_{6} \rightarrow \mathfrak{su}(3)_L \oplus \mathfrak{su}(3)_R \oplus \mathfrak{su}(3)_C$.
This example illustrates that even when matrix expressions for the subgroup generator embedding (as in the $SU(5)$ GUT example) are not available or even the explicit inclusion map is not so straightforward, we can still determine the global structure, so long as the projection matrix is provided.

The projection matrix is given as \cite{Slansky1981} 
    \begin{equation}
      P =  \left[ 
            \begin{matrix}
                1 & 1 & 1 & 1 & 1 & 0 \\ 
                0 & -1 & -1 & -1 & -1 &  0 \\ 
                0 & 0 & 1 & 0 & 0 & 0 \\ 
                0 & 0 & -1 & -1 & 0 & 0 \\ 
                1 & 2 & 2 & 1 & 0 & 1 \\ 
                0 & 0 & 1 & 1 & 1 & 1 
            \end{matrix}
        \right] . \label{E6TrinificationProjection}
    \end{equation}
Here, the first and second two rows correspond to $SU(3)_L \times SU(3)_R$ Dynkin labels, and the last two rows to $SU(3)_C$ labels.
The Smith decomposition of this matrix is as follows: 
    \begin{equation}
        U = \left[ 
            \begin{matrix}
                1 & 0 & 0 & 0 & 0 & 0 \\ 
                0 & 1 & 0 & 0 & 0 & -2 \\ 
                0 & 0 & 1 & 0 & 0 & 0 \\ 
                0 & 0 & 0 & 1 & 0 & 0 \\ 
                0 & 0 & 0 & 0 & 1 & -1 \\ 
                0 & 0 & 0 & 0 & 0 & 1 
            \end{matrix}
        \right] \, , \qquad V = \left[ 
            \begin{matrix}
                1 & 1 & 1 & 1 & 1 & -1 \\ 
                0 & -1 & - 1& -1 & -1 & 1 \\ 
                0 & 0 & 1 & 0 & 0 & 0 \\ 
                0 & 0 & -1 & -1 & 0 & 0 \\ 
                1 & 2 & 2 & 1 & 0 & -1 \\ 
                0 & 0 & 1 & 1 & 1 & 0 
            \end{matrix}
        \right] \, , \qquad D = \left[ 
            \begin{matrix}
                1 & 0 & 0 & 0 & 0 & 0 \\ 
                0 & 1 & 0 & 0 & 0 & 0 \\ 
                0 & 0 & 1 & 0 & 0 & 0 \\ 
                0 & 0 & 0 & 1 & 0 & 0 \\ 
                0 & 0 & 0 & 0 & 1 & 0 \\ 
                0 & 0 & 0 & 0 & 0 & 3 
            \end{matrix}
        \right] \,.
    \end{equation}
Therefore, we conclude that the IR global structure is $\mathbb{Z}_{3}$.

Let us determine exactly which $\bz_3 \subset \bz_3^L \times \bz_3^R \times \bz_3^C$ is projected out.
The congruence vector for this SSB pattern can be found by examining the last row of $V^{-1}$: 
    \begin{equation}
        V^{-1} = \left[ 
            \begin{matrix}
                1 & 1 & 0 & 0 & 0 & 0 \\ 
                -1 & 0 & -1 & 1 & 1 & 1 \\ 
                0 & 0 & 1 & 0 & 0 & 0 \\ 
                0 & 0 & -1 & -1 & 0 & 0 \\ 
                0 & 0 & 0 & 1 & 0 & 1 \\ 
                -1 & 1  & -1 & 1 & 1 & 2 
            \end{matrix}
        \right] \,.
    \end{equation}
Therefore, we see that an IR weight $\mu = [\mu_{1}, \mu_{2}; \mu_{3}, \mu_{4}; \mu_{5}, \mu_{6}]$ has a UV origin, if 
    \begin{equation}
        c \cdot \mu = -\mu_{1} + \mu_{2} - \mu_{3} + \mu_{4} + \mu_{5} -\mu_{6} \equiv 0 \smod 3 \,. \label{eq:E6TrinificationCriterion}
    \end{equation}
Note that \eqref{eq:E6TrinificationCriterion} projects out $[1, 0; 0, 0; 0, 0]$, but allows $[1, 1; 0, 0; 0, 0]$, $[1, 0; 0, 1; 0, 0]$ or $[1, 0; 1, 0; 0, 1]$. The accepted weights are highest weights of $(\BV{8}, \BV{1}, \BV{1})$, $(\BV{3}, \overline{\BV{3}}, \BV{1})$, $(\BV{3}, \BV{3}, \overline{\BV{3}})$, respectively. 

To figure out the exact global structure, we need to find how this congruence vector $c$ is expressed in terms of the IR congruence vectors $c_{L}$, $c_{R}$ and $c_{C}$ associated to each $SU(3)$ IR factor group. Since the $SU(3)$ congruence vector is $[1,2] = [1,-1] \smod 3$, the IR congruence vectors $c_{L}$, $c_{R}$ and $c_{C}$ are 
    \begin{equation}
        \begin{aligned}
            c_{L} & = [1, -1; 0, 0; 0, 0] \smod 3 \\ 
            c_{R} & = [0, 0; 1, -1; 0, 0] \smod 3 \\
            c_{C} & = [0, 0; 0, 0; 1, -1] \smod 3 \, . 
        \end{aligned} \label{eq:TrinificationIRCongruency} 
    \end{equation}
Note that $c = -c_{L} - c_{R} + c_{C}$ and the criterion \eqref{eq:E6TrinificationCriterion} can be rephrased as 
    \begin{equation}
        c_{L} \cdot \mu + c_{R} \cdot \mu - c_{C} \cdot \mu \equiv 0 \smod 3 \, . 
    \end{equation}
But $c_{L} \cdot \mu$, $c_{R} \cdot \mu$ and $c_{C} \cdot \mu$ each 
represent the $\bz_3$ central charge of $\mu$ for each $SU(3)$ factor group in the IR. 
This therefore shows that the correct identification is
    \begin{equation}
        (e^{2\pi i /3} I_{3}, e^{2\pi i /3} I_{3}, I_{3}) \sim (I_{3}, I_{3}, e^{2\pi i /3} I_{3}) \, .
        \label{eq:identification}
    \end{equation}
It may be worth mentioning that this identification may have a form different from the conventional identification, e.g. appearing in \cite{ExceptionalLieGroups}. However, this is actually equivalent to such an identification. 
The equivalence can be understood by realizing that there is an ambiguity in choosing the center generator. For example, for the $\mathbb{Z}_{3}$ center of $SU(3)$, either $e^{2\pi i /3} I_{3}$ or $e^{4\pi i /3} I_{3}= e^{-2 \pi i / 3} I_{3}$ is an equally valid choice for the generator. Therefore, by choosing the generator of the $SU(3)_C$ center as $e^{4\pi i /3} I_{3}$, the above identification indeed becomes
    \begin{equation}
        (e^{2\pi i /3} I_{3}, e^{2\pi i /3} I_{3}, e^{2\pi i /3} I_{3}) \sim (I_{3}, I_{3}, I_{3}) \,.
    \end{equation}
We conclude that the correct Lie group SSB pattern is 
    \begin{equation}
        E_{6} \rightarrow \frac{SU(3) \times SU(3) \times SU(3)}{\mathbb{Z}_{3}} \,. \label{eq:E6TrinificationSSB} 
    \end{equation}

As a further check, we can show that none of the two $SU(3)$ factors are correlated with each other: all three $SU(3)$s have to be included. This can be done by using the reduced projection matrix method explained above. 
For example, suppose we want to see the correlation between the second and the third $SU(3)$ factor group. Then we erase the first two rows in the projection matrix \eqref{E6TrinificationProjection} to obtain: 
    \begin{equation}
       P_{SU(3)_{R} \times SU(3)_{C}} = \left[ 
            \begin{matrix}
                0 & 0 & 1 & 0 & 0 & 0 \\ 
                0 & 0 & -1 & -1 & 0 & 0 \\ 
                1 & 2 & 2 & 1 & 0 & 1 \\ 
                0 & 0 & 1 & 1 & 1 & 1 
            \end{matrix}
        \right] \, . \label{eq:TruncatedProjectionMatrixE6} 
    \end{equation}
The Smith decomposition of this matrix is then 
    \begin{equation}
        U = \left[ 
            \begin{matrix}
                1 & 0 & 0 & 0 & -2 & -1 \\ 
                0 & 0 & 0 & 0 & 1 & 0 \\ 
                0 & 1 & 0 & 0 & 0 & 0 \\ 
                0 & 0 & 1 & 0 & 0 & 0 \\ 
                0 & 0 & 0 & 1 & 0 & -1 \\ 
                0 & 0 & 0 & 0 & 0 & 1 
            \end{matrix}
        \right] \, , \qquad V = \left[ 
            \begin{matrix}
                0 & 1 & 0 & 0 \\ 
                0 & -1 & -1 & 0 \\ 
                1 & 2 & 1 & 0 \\ 
                0 & 1 & 1 & 1 
            \end{matrix}
        \right] \, , \qquad D_{SU(3)_{R} \times SU(3)_{C}} = \left[ 
            \begin{matrix}
                1 & 0 & 0 & 0 & 0 & 0 \\ 
                0 & 1 & 0 & 0 & 0 & 0 \\ 
                0 & 0 & 1 & 0 & 0 & 0 \\ 
                0 & 0 & 0 & 1 & 0 & 0 
            \end{matrix}
        \right] \, . 
    \end{equation}
The Smith normal form of Eq.~\eqref{eq:TruncatedProjectionMatrixE6} has no nontrivial `diagonal' entries, so we see that there is no identification between only $SU(3)_R$ and the third $SU(3)_C$ factor groups. One can apply this to other combinations to show that the identification acts diagonally on all three $\bz_3$ centers.

\section{IR Global Structure with Non-trivial UV Global Structure} \label{NontrivialUVGlobalStructure}

So far, we have assumed that the UV gauge group is simply-connected, i.e., without any global structure and discrete factors.
We now relax this assumption and discuss the implications of UV global structure on the IR global structure.

\subsection{Effects of UV global structure on IR global structure}\label{sec:UVIRGSCorrelation}

The question we will address in this section can be posed as follows.
Consider a Lie algebra SSB pattern $\mathfrak{g} \rightarrow \mathfrak{h}$.
We first consider the corresponding breaking pattern of the Lie group (as we did in previous sections)
    \begin{equation}
        \widetilde{G} \rightarrow H_{0} \, , 
    \end{equation}
where $H_{0}$ is a connected, i.e.~$\pi_0 (H_0)=1$, compact 
subgroup of $\widetilde{G}$, the universal covering group associated with $\mathfrak{g}$.
As discussed in the previous sections, $H_0$ itself can have nontrivial global structure $H_0=\widetilde{H}/\Gamma_0$, where $\widetilde H$ is the simply connected or compact covering group associated with $\mathfrak h$.

If there is a nontrivial global structure $\Gamma_{G}$ in the UV gauge group $G = \widetilde{G} / \Gamma_{G}$, let $H$ be the unbroken subgroup arising from the breaking of $G$, compatible with the Lie algebra SSB pattern $\mathfrak{g} \rightarrow \mathfrak{h}$. Then what is the global structure $\Gamma_{\text{tot}}$ of $H$? 
Our answer is as follows.
    \begin{tcolorbox}[breakable]
    \underline{\textbf{IR global structure from UV global structure}} \\
        Consider a Lie algebra symmetry breaking $\mathfrak{g} \to \mathfrak{h}$.
        Let $\widetilde G$ be the simply connected cover of the compact semisimple UV algebra, and let $H_0=\im\widetilde\Phi\subseteq\widetilde G$ be the connected subgroup specified by the embedding, with $H_0\cong\widetilde H/\Gamma_0$ and $\Gamma_0=\ker\widetilde\Phi$. Here $\widetilde H$ is the IR compact covering group in the chosen abelian normalization.
        Given a Lie group breaking pattern $\widetilde{G} \to H_0$,
        the UV gauge group $G \equiv \widetilde{G} / \Gamma_{G}$ is broken to the IR gauge group $H$ whose global structure is given by
            \begin{equation}
                G = \frac{\widetilde{G}}{\Gamma_{G}} \longrightarrow H =\frac{ H_{0}}{\Gamma_{H}} = \frac{\widetilde{H}}{\Gamma_{\text{tot}}} \, , \label{eq:LieGroupSSBPattern} 
            \end{equation}
        with \reviewedit{$\Gamma_{\rm tot}=\widetilde\Phi^{-1}(\Gamma_G)$, $\Gamma_{\rm tot}/\Gamma_0\cong\Gamma_H$, and $\Gamma_H=\Gamma_G\cap H_0$ (identifying $H_0$ with its image in $\widetilde G$).}
    \end{tcolorbox}

Let us explain the idea behind this.
Taking the quotient as in $\widetilde{G} \to G = \widetilde{G} / \Gamma_G$ corresponds to \reviewedit{identifying central group elements} of $\Gamma_G$ with the identity in $\widetilde{G}$.
Elements of $\Gamma_G \cap H_{0}$ correspond to $H_0$ center elements identified with $1$ of $H_0$.
Therefore, these must appear as a quotient in the IR, hence the global structure.
In the remainder of this subsection, we discuss a few examples to illustrate the point.

\paragraph{Example 1. Cases with $\Gamma_{G} \cap H_{0} = 1$}
\mbox{}

In our first example, we consider $\mathfrak{su} (3) \to \mathfrak{su} (2)$ with two choices of UV group, $SU(3)$ vs. $SU(3) / \bz_3$, and discuss the resulting IR global structure.

Let us first consider the SSB breaking pattern $SU(3) \rightarrow SU(2)$.
Here, the $\mathbb{Z}_{3}$ center of $SU(3)$ does not intersect with $SU(2)$; it is spontaneously broken.
One can confirm this in two different ways. 
First, a nontrivial center element of $SU(3)$ commutes with every element of $SU(3)$, so if it is included within $SU(2)$, it should have been a nontrivial center element of $SU(2)$. The center of $SU(2)$ is generated by $\exp(2\pi i T_{3})  = - I_{2}$, and when we embed the generator in $SU(3)$ as described in Section \ref{GlobalStructureSimpleIRGaugeGroup}, it will be mapped to $\exp(2\pi i A_{3}) = \text{diag}(-1, -1, 1)$. Since this is not proportional to the identity, we see that this is not a central element of $SU(3)$.

Second, one can also observe this by using the Higgs field.
The SSB breaking pattern $SU(3) \rightarrow SU(2)$ can be reproduced by a fundamental Higgs field, which has center charge $1$. 
No nontrivial element of the $\mathbb{Z}_{3}$ center of $SU(3)$ leaves this Higgs field invariant, so it is spontaneously broken.
Hence it is not included in $SU(2)$, implying that, in the notation of Eq.~\eqref{eq:LieGroupSSBPattern}, \reviewedit{$Z(\widetilde G)\cap H_0=\{1\}$} in this example.

Now suppose that the UV gauge group is $SU(3) / \mathbb{Z}_{3}$. This identifies the $\mathbb{Z}_{3}$ center generating element $z$ with $1$ in the UV. But $z$ is not included in $SU(2)$, so no center elements of $SU(2)$ are identified with one another by this ``UV-identification''. Hence, the correct SSB pattern is 
    \begin{equation}
        SU(3) / \mathbb{Z}_{3} \rightarrow SU(2) \, . 
    \end{equation}
This is consistent with our formula Eq.~\eqref{eq:LieGroupSSBPattern}: here, $\Gamma_{G} \cap H_{0}$ is trivial.

\paragraph{Example 2. Case with $\Gamma_G \cap H_{0} \neq 1$ but contained in $U(1)$} 
\mbox{}

The Georgi-Glashow model, $SU(5) \rightarrow SU(3) \times SU(2) \times U(1) / \mathbb{Z}_{6}$, embeds the UV $\mathbb{Z}_{5}$ center into the $U(1)$ factor group in the IR.
This is because $U(1)$ is embedded into $SU(5)$ as 
    \begin{equation}
     e^{i \alpha } \in U(1) \mapsto     \left[ 
            \begin{matrix}
                e^{2i\alpha} & 0 & 0 & 0 & 0\\
                0 & e^{2i\alpha}  & 0 & 0 & 0 \\ 
                0 & 0 & e^{2i\alpha} & 0 & 0 \\ 
                0 & 0 & 0 & e^{-3i \alpha} & 0 \\ 
                0 & 0 & 0 & 0 & e^{-3i \alpha} 
            \end{matrix} 
        \right] \in SU(5) \qquad (0 \leq \alpha < 2\pi) 
        \label{eq:u(1)_embedding_to_su(5)}
    \end{equation}
and when we choose $\alpha = 2\pi / 5$, this becomes $\exp(4\pi i /5) I_{5}$, which is just a $\mathbb{Z}_{5}$ UV center generator.

One can reach the same conclusion by realizing that this SSB pattern can be reproduced by an adjoint Higgs field. It has center charge $0$, so the $\mathbb{Z}_{5}$ center is left unbroken. On the other hand, since the centers of $SU(3)$ and $SU(2)$ are $\mathbb{Z}_{3}$ and $\mathbb{Z}_{2}$, respectively, it is clear that $\bz_5$ can not be embedded here. Therefore, $\bz_5$ must be within the $U(1)$ factor in the IR. 

Now, suppose the UV gauge group is instead $SU(5) / \mathbb{Z}_{5}$.
This is the same as identifying the $\mathbb{Z}_{5}$ center generator $z$ with the identity element in $SU(5)$.
But $z$ is included in the $U(1)$ factor group in the IR, i.e.~$\Gamma_G \cap H_{0} = \bz_5$, so this identification will lead to a quotient of $U(1)$ by $\mathbb{Z}_{5}$ . 
However, $U(1) / \mathbb{Z}_{5} \cong U(1)$, implying that the correct SSB pattern is 
    \begin{equation}
        SU(5) / \mathbb{Z}_{5} \rightarrow [SU(3) \times SU(2) \times U(1)] / \mathbb{Z}_{6} \, . 
        \label{eq:su(5)/z_5_to_sm}
    \end{equation}

While the abstract group structure of the IR is the same whether the UV group is $SU(5)$ or $SU(5) /\bz_5$, it does not mean that the $\bz_5$ quotient in the UV gauge group has no physics effect.
First, although $U(1)$ and $U(1)/\mathbb{Z}_5$ are isomorphic as abstract groups, their charge normalizations relative to the UV embedding differ.
If $q \in\mathbb{Z}$ denotes the charge under the quotient circle, its charge under the original $U(1)$ in Eq.~\eqref{eq:u(1)_embedding_to_su(5)} is $q^{\prime}=5q$.
Equation~\eqref{eq:su(5)/z_5_to_sm} uses this charge normalization and the corresponding $\mathbb{Z}_6$ identification.

A simultaneous rescaling of the abelian charge unit and coupling is only a change of convention if the global periods and the complete electric and magnetic charge lattices are transformed consistently. The embedding fixes the generator relative to the unified gauge coupling, however, so changing the physical hypercharge assignment can change the unification-scale matching condition. The global information is not removed merely by writing an abstractly isomorphic circle.

Second, compared to $SU(5)$ theory, $SU(5) / \bz_5$ theory projects out a set of representations carrying non-zero $\bz_5$ center charge. This in turn means that there are fewer electric representations appearing in the IR. This feature may appear as more constraints on IR quantum numbers, i.e.~correlation among center charges under factor groups of the IR.
Conversely, the quotient admits additional magnetic flux sectors; the actual spectrum of genuine magnetic and dyonic lines also depends on discrete theta parameters and screening by dynamical charges.

Although we showed this explicitly above, one may still wonder if the fact that the $\bz_6$ quotient exists even with $\bz_5$ global structure in the UV can be seen more intuitively. As we explained in Section~\ref{sec:GS from Branching}, IR global structure can be determined from the branching rule of representations of the UV. For the current case, considering $SU(5)$ first, it is straightforward to show that center-neutral representations of the UV, e.g.~the adjoint representation, branch to IR representations in such a way that the resulting IR representations are invariant under the $\bz_6$ center transformation but with $U(1)$ scaled up by a factor of 5. If we now take the UV group to be $SU(5) / \bz_5$, these nontrivial center-neutral representations become faithful representations of $SU (5) / \bz_5$ and the aforementioned $\bz_6$ quotient becomes the IR global structure with proper $U(1)$ charge normalization.

\paragraph{Example 3.  $SO(2N) \rightarrow SU(N)$
}
\mbox{}

Next, take $SO(2N) \rightarrow SU(N)$ as an example.
This is an example which shows that a nontrivial UV global structure does not always imply nontrivial IR global structure.
We embed $U \in SU(N)$ into $SO(2N)$ as follows: 
    \begin{equation}
         U \equiv V + iW   \in SU(N) \mapsto \left[ 
            \begin{matrix}
                V & -W \\ 
                W & V 
            \end{matrix}
        \right]\in SO(2N) \, , 
    \end{equation}
where $V$ and $W$ are real $N \times N$ matrices satisfying $V^{\top} V + W^{\top} W = 1$ and $V^{\top} W - W^{\top} V = 0$.
Then, we will show that
    \begin{equation}
        \begin{cases}
            SO(2N) / \mathbb{Z}_{2} \rightarrow SU(N)/\mathbb{Z}_{2} & (N\text{ is even}) \\ 
            SO(2N) / \mathbb{Z}_{2} \rightarrow SU(N) & (N \text{ is odd}) \, .
        \end{cases} \label{SO2NSUNSSBPattern}
    \end{equation}

To check when the $\bz_2$ center of $SO(2N)$ is included in the IR group $SU(N)$, we first note that the $\mathbb{Z}_{2}$ center elements $\crl{\pm I_{2N}}$ of $SO(2N)$ correspond to taking $V = \pm I_{N}$ and $W = 0$. Since $\det (- I_{N}) = (-1)^{N}$, the nonidentity choice belongs to $SU(N)$ only when $N$ is even. Therefore, the UV center remains in the IR only when $N$ is even.

Suppose now the UV gauge group is $SO(2N) / \mathbb{Z}_{2}$. 
If $N$ is even, this leads to quotienting $SU(N)$ by $\mathbb{Z}_{2}$. On the other hand, if $N$ is odd, the IR gauge group is unaffected.

\paragraph{Example 4. $\text{Spin}(10) \rightarrow [SU(4) \times SU(2) \times SU(2)] / \mathbb{Z}_{2}$}
\mbox{}

Consider the SSB breaking $\text{Spin}(10) \rightarrow [SU(4) \times SU(2) \times SU(2)] / \mathbb{Z}_{2}$, or equivalently \cite{Kibble1982A}\footnote{This may be seen as follows. First, recall the Lie algebra equivalence: $\mathfrak{spin}(6) \simeq \mathfrak{so} (6) \simeq \mathfrak{su} (4)$. So, the simply connected group with this algebra is $\text{Spin} (6) \simeq SU(4)$. The double-cover map is $\text{Spin} (6)\to SO(6)$, implying $SO(6) \simeq SU(4) / \bz_2$, where $\bz_2$ is the subgroup $\{\pm 1\}$ of the center $Z (SU(4) ) \simeq \bz_4$. Similarly, $\text{Spin} (4) \simeq SU(2) \times SU(2)$. The double-cover map is $\text{Spin} (4) \to SO(4)$, hence $SO(4) \simeq SU(2) \times SU(2) / \bz_2^{\rm diag}$, where $\bz_2^{\rm diag}$ is the diagonal $\bz_2$ of $Z (SU(2) \times SU(2)) \simeq \bz_2 \times \bz_2$.
}
    \begin{equation}
        \text{Spin}(10) \rightarrow \frac{\text{Spin}(6) \times \text{Spin}(4)}{\mathbb{Z}_{2}} \, . \label{eq:UVSpin10}
    \end{equation} 
The center of $\text{Spin}(10)$ is $\mathbb{Z}_{4}$, so the global structure of the UV can be trivial, $\mathbb{Z}_{2}$ or $\mathbb{Z}_{4}$. 
With a non-trivial quotient, the SSB pattern becomes 
    \begin{equation}
        \frac{\operatorname{Spin}(10)}{\mathbb{Z}_{2}} \rightarrow SO(6) \times SO(4) \, , \qquad \frac{\operatorname{Spin}(10)}{\mathbb{Z}_{4}}\rightarrow \frac{SO(6) \times SO(4)}{\mathbb{Z}_{2}} \, , \label{eq:UVSpin10Nontrivial} 
    \end{equation}
where we recall that $ \text{Spin}(10) / \mathbb{Z}_{2} \cong SO(10) $.

Note that even when the UV global structure is trivial as in \eqref{eq:UVSpin10}, there is an overall $\mathbb{Z}_{2}$ global structure in the IR acting diagonally on two factor groups.
However, if the UV global structure is $\mathbb{Z}_{2}$, the combined total $\bz_2 \times \bz_2$ quotient in the IR can be reorganized such that two factors, $\text{Spin}(6)$ and $\text{Spin}(4)$, each get quotiented by $\bz_2$ and the resulting group becomes factorized into a direct product of $SO(6)$ and $ SO(4)$. Let us explain how this can happen more precisely.

\subparagraph{UV center in terms of IR center.} 
Let us first describe how $\text{Spin}(10)$ is defined. The spin group $\text{Spin}(n)$ is a subgroup of a set called the Clifford algebra $\text{Cl}_{n}$. Here, a Clifford algebra $\text{Cl}_{n}$ is an algebra generated by $n$ generators, $\crl{e_{1}, \cdots, e_{n}}$, each of which satisfies the following properties \cite{Baker2001}: (i) $e_{i}^{2} = -1$ and (ii) $e_{i} e_{j} = - e_{j}e_{i}$ if $i \neq j$.

Within this algebra, there exists a subset called the unit sphere $S^{n-1}$:\footnote{This terminology is from identifying each $e_{r}$ as a unit vector $\hat{\BV{e}}_{r}$ in $\mathbb{R}^{n}$.} 
    \begin{equation}
        S^{n-1} = \crl{\sum_{r=1}^{n} x_{r} e_{r} ~ \middle | ~ \sum_{r=1}^{n} x_{r}^{2} = 1} \,.  
    \end{equation}
We call the elements of the unit sphere unit vectors. Then $\text{Spin}(n)$ is defined as the set of products of an even number of unit vectors. That is, 
    \begin{equation}
        \text{Spin}(n) = \crl{v_{1} \cdots v_{2k} ~ | ~ v_{i} \in S^{n-1}} \,. 
    \end{equation}
 From this definition, one can check that for $ n \geq 3 $ the center of $\text{Spin}(n)$ is given by

    \begin{equation}
        Z(\text{Spin}(n)) = \begin{cases}
            \left\{\pm 1 \right\} & (\text{if }n\text{ is odd}) \\ 
            \left\{ \pm 1, \pm e_{1} \cdots e_{n} \right\} & (\text{if }n\text{ is even})
        \end{cases} \,.
    \end{equation}
Now, among the 10 Clifford generators $e_{1}$, $\cdots$, $e_{10}$ defining $\text{Spin}(10)$, we attribute $e_{1}, \cdots, e_{6}$ to $\text{Spin}(6)$ and $e_{7}, \cdots, e_{10}$ to $\text{Spin}(4)$. This then immediately defines the embedding map $\text{Spin}(6) \times \text{Spin}(4) \rightarrow \text{Spin}(10)$ as $(g, h) \mapsto gh$ where $g \in \text{Spin} (6)$ and $h \in \text{Spin} (4)$. Under this map, $(-1, -1)$ is mapped to $1$ of $\text{Spin}(10)$, so the kernel of this map is $\mathbb{Z}_{2}$. Hence, the correct embedding is
    \begin{equation}
        \frac{\text{Spin}(6) \times \text{Spin}(4)}{\mathbb{Z}_{2}} \hookrightarrow \text{Spin}(10) \, , 
    \end{equation}
which agrees with \eqref{eq:UVSpin10}. Here, the $\mathbb{Z}_{2}$ identification is defined as $(-1, -1) \sim (1, 1)$. 

Note that the centers of $\text{Spin}(6)$ and $\text{Spin}(4)$ are $\crl{\pm 1, \pm e_{1} \cdots e_{6}}$ and $\crl{\pm 1, \pm e_{7} \cdots e_{10}}$, respectively. Then the center of $\text{Spin}(10)$ is expressed in terms of centers of $\text{Spin}(6) \times \text{Spin}(4) / \mathbb{Z}_{2}$ as
    \begin{equation}
        (-1, 1) \mapsto -1 \, ,  \qquad (e_{1} \cdots e_{6}, e_{7} \cdots e_{10}) \mapsto e_{1} \cdots e_{10} \, . \label{UVCenterEmbeddingSpin10}
    \end{equation}

\subparagraph{$\mathbb{Z}_{2}$ UV global structure.} Now suppose that the UV gauge group is actually $SO(10) \cong \text{Spin}(10) / \mathbb{Z}_{2}$. This can be obtained by quotienting out $\crl{1, -1}$ from $\text{Spin}(10)$. Then from \eqref{UVCenterEmbeddingSpin10}, this induces an additional identification $(-1, 1) \sim (1, 1)$ in the IR. Thus, the IR identification now becomes 
    \begin{equation}
        (-1, 1) \sim (1, -1) \sim (-1, -1) \sim (1, 1) \, . 
    \end{equation}
We can rearrange these into two distinct identifications, one of which acts only on $\text{Spin} (6)$ while the other acts only on $\text{Spin} (4)$: %
    \begin{equation} 
        (-1, 1) \sim (1, 1), \qquad (1, -1) \sim (1, 1) \, . 
    \end{equation}
Each identification quotients out $\mathbb{Z}_{2}$ from $\text{Spin}(6)$ and $\text{Spin}(4)$, respectively. Hence, the correct embedding is 
    \begin{equation}
        SO(6) \times SO(4) \hookrightarrow SO(10) \, . 
    \end{equation}
Therefore, we see that the IR gauge group does not have diagonal global structure (but there exists global structure acting on each factor).

\subparagraph{$\mathbb{Z}_{4}$ UV global structure.} If the UV gauge group is $SO(10) / \mathbb{Z}_{2}$, we further identify $e_{1} \cdots e_{10}$ with $1$ within $SO(10)$. According to \eqref{UVCenterEmbeddingSpin10}, this is the same as identifying $(e_{1} \cdots e_{6}, e_{7} \cdots e_{10})$ with $(1, 1)$. This will then introduce a diagonal $\mathbb{Z}_{2}$ global structure in the IR: 
    \begin{equation}
    \frac{SO(6) \times SO(4)}{\mathbb{Z}_{2}} \hookrightarrow \frac{SO(10)}{\mathbb{Z}_{2}} \, . 
    \end{equation}

\subsection{UV global structure and the Higgs field} \label{NontrivialUVGSHiggsField}

Suppose the SSB pattern $\widetilde{G} \rightarrow H_{0}$ is realized through the vev of a Higgs field $\Psi$.
In the previous subsection, we have shown that this SSB pattern should be modified to Eq.~\eqref{eq:LieGroupSSBPattern} if the UV gauge group $G = \widetilde{G} / \Gamma_{G}$ has a nontrivial global structure.
Then, it is natural to ask whether there always exists a Higgs field $\Psi^\times$ realizing the symmetry breaking pattern $G \to H$, and, if so, how $\Psi^\times$ is related to $\Psi$. In this section, we address this question.

Recall that $G = \widetilde{G} / \Gamma_{G}$ only admits representations of $\widetilde{G}$ that are invariant under $\Gamma_{G}$.
For an irreducible Higgs representation $R$, let $\Lambda=\{z\in Z(\widetilde G)\mid R(z)=I\}$ be the subgroup of the center that acts trivially on $R$. If $\Gamma_G\not\subseteq\Lambda$, the original Higgs representation is not an allowed representation of $G$. Nevertheless, since center charges are additive under tensor products, we can construct a representation neutral under $\Gamma_G$ by taking the tensor product of an appropriate number of copies of $R$. As we explain below, one can choose a vev in this new representation that preserves the same connected stabilizer as the original Higgs vev, at the level of the Lie algebra.

More generally, it turns out that there always exists at least one Higgs representation that achieves the desired symmetry breaking: if $G$ is a compact Lie group and $H$ is its compact subgroup, there always exists a Higgs field that can spontaneously break $G$ to $H$ \cite{Brocker1985}.

In general, however, such a Higgs field does not necessarily transform under an irreducible representation. In other words, multiple Higgs fields in irreducible representations may need to be used to get the desired symmetry breaking when the UV gauge group has nontrivial global structure.
We now give an explicit construction of $ \Psi^{\times}$ using tensor products of $\Psi$:

\begin{tcolorbox}[breakable]
    \underline{\textbf{UV global structure and Higgs representation}} \\
    Suppose $\Psi$ is a Higgs field in an irreducible representation $\BV{R}$ and its vev $\langle \Psi \rangle = v$ breaks $\widetilde{G} \rightarrow H_{0}$.
    Let the center charge of $\Psi$ be $\BV{Q}$, with respect to the center of $\widetilde{G}$, such that $m\BV{Q}$ is trivial for some integer $m$. 
    For $G = \widetilde{G} / \Gamma_{G}$, the scalar $\Psi^\times$ responsible for the breaking $G \to H$ can be constructed from the tensor products of the copies of $\Psi$.

    \begin{enumerate}[label=(\roman*)]
        \item If $\BV{R}$ is neutral under $\Gamma_{G}$, then we are done. If not, take the tensor product of the copies of $\BV{R}$ until it becomes neutral under $\Gamma_{G}$. 
        Choose $m>0$ such that the central character of $\BV R^{\otimes m}$ is trivial on $\Gamma_G$. Then $v^{\otimes m}$ in the tensor product $\BV R^{\otimes m}$ has the same infinitesimal stabilizer $\mathfrak h$ as the nonzero vector $v$. This follows from the proof in Appendix~\ref{app:Proof_of_Section_3.2}. The choice of Higgs representation need not be unique.
       \item The connected component of the little group of $v^{\otimes m}$ is $H = H_{0} / (\Gamma_{G} \cap H_{0})$, %
       which is guaranteed by the following math theorem: 

       \underline{\textbf{Theorem:} } Let $G$ be a compact, connected Lie group whose Lie algebra is $\mathfrak{g}$. Let $\mathfrak{h}$ be a Lie subalgebra of $\mathfrak{g}$. Then there exists a unique connected immersed Lie subgroup $H$ of $G$ that has $\mathfrak{h}$ as its Lie algebra. (See Theorem 5.20 of \cite{Hall2015}.)

       We emphasize that the little group of $v^{\otimes m}$ may be disconnected.

       \item Suppose $\BV{R}^{\otimes m}$ decomposes into irreducible representations $\BV{R}_{1} \oplus \cdots \oplus \BV{R}_{k}$ for some positive integer $k$. Each 
       vev $\langle \BV{R}_{i} \rangle$, the $\BV{R}_{i}$ component of $\langle R^{\otimes m}\rangle$, leaves a Lie subalgebra (including a $\mathfrak{u}(1)$ factor) $\mathfrak{h}_i \subset \mathfrak{g}$, which is in general larger than $\mathfrak{h}$.
       To ensure the desired breaking, a subset of $\{ \BV{R}_i \}$ should be chosen whose net invariant subalgebra is $\mathfrak{h}$. That this is always possible, and more specifically, 
       that the identity components of the little groups of $\langle \BV{R}^{\otimes m} \rangle$ and $\langle \BV{R} \rangle$ are the same, is proven in Appendix \ref{app:Proof_of_Section_3.2}.  
        In general, there are multiple choices of $\{ \BV{R}_i \}$, and we can choose one, possibly minimal, choice. We denote this $\BV{R}^\times$.

        \item The possible vev directions of $\BV{R}^{\times}$ can be identified by examining its branching rule under $\mathfrak{g} \to \mathfrak{h}$. While the vev must lie along a singlet direction of $\mathfrak{h}$, this condition alone does not guarantee that the unbroken Lie algebra is precisely $\mathfrak{h}$, since a given singlet direction may also be invariant under additional generators of $\mathfrak{g}$.
To ensure the desired breaking, we choose the vev of $\BV{R}^{\times}$ to be the corresponding components of $v^{\otimes m}$ selected in (iii), whose common invariant Lie algebra is exactly $\mathfrak{h}$. Using the theorem in (ii), we then conclude that the connected component of the resulting unbroken group is necessarily $H=H_0/(\Gamma_G\cap H_0)$.
       
    \end{enumerate}

\end{tcolorbox}
It may be worth mentioning that our prescription determines the identity component of the unbroken subgroup.
The full unbroken subgroup may have additional connected components which do not include the identity.

\paragraph{Example. $SU(3) / \mathbb{Z}_{3} \rightarrow SU(2)$}
\mbox{}

The symmetry breaking $SU(3) \rightarrow SU(2)$ can be obtained by the vev of a fundamental Higgs field $\Psi$.
Under the breaking $SU(3) \rightarrow SU(2)$, the fundamental representation $\BV{3}$ branches according to
    \begin{equation}
        \BV{3} \rightarrow \BV{2} \oplus \BV{1} \, , 
    \end{equation}
and $\langle \Psi \rangle$ is along the singlet direction.
Now, when the UV gauge group is $SU(3) / \mathbb{Z}_{3}$, the SSB pattern becomes 
    \begin{equation}
        SU(3) / \mathbb{Z}_{3} \rightarrow SU(2) \, . \label{eq:SU3toSU2NontrivialUVGS}
    \end{equation}

The fundamental Higgs field $\Psi$ itself cannot make this breaking happen because the $\mathbb{Z}_{3}$ global structure in the UV does not admit the fundamental representation $\BV{3}$.
Therefore, one must use a Higgs field whose central charge is $0$.

Following our prescription described above, such a representation is obtained from the tensor product of three copies of the fundamental representation $\BV{3}$:
    \begin{equation}
        \BV{3} \otimes \BV{3} \otimes \BV{3} = \BV{10} \oplus \BV{8} \oplus \BV{8} \oplus \BV{1} \, . \label{eq:TensorProduct}
    \end{equation}
Here, $\BV{10}$ corresponds to a totally symmetric combination of the three $\BV{3}$s, and $\BV{8}$ is the adjoint representation. The little group of the specified $SU(2)$-singlet vev in $\BV{8}$ is $U(2) = SU(2) \times U(1) / \bz_2$, which is larger than $SU(2)$. This means that although the branching of $\BV{8} \to \BV{3} \oplus \BV{2} \oplus \BV{2} \oplus \BV{1}$ contains an $SU(2)$ singlet, this does not realize the breaking we want.
On the other hand, the singlet direction in $\BV{10}$ leaves $SU(2)$ invariant as its connected stabilizer, hence a good candidate for $\Psi^\times$. Its branching rule is
    \begin{equation}
        \BV{10} \rightarrow \BV{4} \oplus \BV{3} \oplus \BV{2} \oplus \BV{1} \,
    \end{equation}
and we can choose $\langle \BV{10} \rangle$ along the singlet direction. 
More explicitly, take $ \Psi^{\times} $ in $\mathbf{10}$ with 
\begin{align}
    \langle \Psi^\times \rangle^{ijk} \propto v^{(i} v^j v^{k)} \,,    
    \label{eq:NewSSBBreakingPattern}
\end{align}
where $ v $ specifies the fundamental direction of the covering group and $i, j, k \in \crl{1, 2, 3}$. The symbol $(ijk)$ means the symmetrization of indices. 

Before we end this section, let us discuss the discrete factor existing in the current breaking scenario.
The $\BV{10}$ Higgs field does not exactly reproduce the original SSB breaking pattern, $SU(3) \rightarrow SU(2)$. 
The center charge of this Higgs field is $0$, so the UV center is left unbroken.
However, one cannot embed the $\mathbb{Z}_{3}$ UV center within $SU(2)$, so the IR gauge group contains disconnected components. For the vev $v^{\otimes 3}$, the breaking is $ SU(3) \rightarrow SU(2) \times \mathbb{Z}_{3} $.
Once the UV group is chosen to be $SU(3) / \mathbb{Z}_{3}$, the discrete factor $\bz_3$ appearing in the IR gets projected out, resulting in 
    \begin{equation}
        SU(3) / \mathbb{Z}_{3} \rightarrow SU(2) \, ,
    \end{equation}
which agrees with our expectation \eqref{eq:SU3toSU2NontrivialUVGS}.

\subsection{UV global structure and the Smith decomposition} \label{sec:UVGlobalStructureandSmithDecomposition}

In Section \ref{SmithDecompositionGlobalStructure}, we showed how the IR global structure can be extracted by applying Smith decomposition to the projection matrix and our focus was when the UV global structure is trivial. Here, we extend this to the case when the UV theory has nontrivial global structure.
We note that even though in this section we only consider the examples with $\mathfrak{g}$ being semisimple without $\mathfrak{u}(1)$ factors, one can include $\mathfrak{u}(1)$ factors straightforwardly by treating $U(1)$ charges as labels of weights.

To begin, we note that when the UV global structure is nontrivial, UV weights incompatible with such global structure, i.e.~charged under the quotiented center, must be filtered out before applying the projection matrix to obtain the surviving IR representations.
If we represent this filtering process by an $r \times r$ matrix $X$ ($r=$ rank of $\mathfrak{g}$), the correct net projection matrix then takes the form $PX$. Applying Smith decomposition to $PX$ results in the correct IR global structure with UV global structure properly incorporated. 

Thus, our job is to find a systematic way to choose an appropriate filter $X$ for a given global structure $\Gamma_{G}$. Since $\Gamma_{G}$ is a subgroup of the UV center, requiring $\nu$ to be neutral under $\Gamma_{G}$ is the same as requiring the UV center charges of $\nu$ to satisfy a certain constraint. Hence, we start by choosing a basis of the weights so that the UV center charge of $\nu$ can be read off from the coefficients under this basis. This then allows us to write down constraints imposed by $\Gamma_{G}$ as linear equations; the problem is now reduced to solving a system of linear equations.

Let $A_{\mathfrak{g}}$ be the Cartan matrix of the UV semisimple Lie algebra $\mathfrak{g}$ of rank $r$. Recall that the root lattice $\Lambda_r$ and the weight lattice $\Lambda_w$ are generated by integer linear combinations of the simple roots $\alpha_i$ and the fundamental weights $\omega_i$, respectively. While they span the same real vector space, the root lattice is in general a proper sublattice of the weight lattice.
With our convention for the Cartan matrix, $(A_{\mathfrak{g}})_{ij}=\langle\alpha_i,\alpha_j^\vee\rangle$, each simple root can be expressed in terms of the fundamental weights as $\alpha_i=(A_{\mathfrak{g}})_{ij}\omega_j$. Thus, for a root-lattice element $\nu=\sum_i b_i\alpha_i=\sum_j a_j\omega_j$, the corresponding coordinate vectors are related by
    \begin{equation}
        a=A_{\mathfrak{g}}^{\top}b \, .
    \end{equation}
In other words, $A_{\mathfrak{g}}^{\top}$ maps integer coordinates in the simple-root basis to integer coordinates in the fundamental-weight basis, thereby describing the inclusion of the root lattice into the weight lattice. Since the quotient of these two lattices encodes the center-charge information (see Appendix~\ref{Appendix:RepresentationTheory}), it is useful to consider the Smith decomposition of $A_{\mathfrak{g}}^{\top}$:
    \begin{equation}
        A_{\mathfrak{g}}^{\top}=S\Delta_{\mathfrak{g}}T^{-1} \,, \qquad \Delta_{\mathfrak{g}}=\text{diag}(d_1^{\mathfrak{g}},d_2^{\mathfrak{g}},\cdots,d_r^{\mathfrak{g}}) \, ,
    \end{equation}
where $S$ and $T$ are $r\times r$ integer matrices with determinant $\pm1$.
In particular, $S$ represents a change of basis within the weight lattice. Since both $S$ and its inverse $S^{-1}$ have integer entries, multiplying an integer vector by either matrix gives another integer vector. Consequently, every integral weight $\nu$, expressed in fundamental-weight coordinates, can be uniquely written as $\nu=S\mathbf{n}$ with $\mathbf{n}=S^{-1}\nu\in\mathbb{Z}^r$.
That is, denoting the $i$th column of $S$ by $s_i$, an arbitrary integral weight $\nu$ of $\mathfrak{g}$ can be expressed as
    \begin{equation}
        \nu=n_1s_1+\cdots+n_rs_r \, , \label{Equation:ParametrizationofWeights}
    \end{equation}
for some integers $n_1,\cdots,n_r$. The column vectors $s_i$ therefore provide another integer basis of the weight lattice, replacing the original fundamental-weight basis.
Now, if we write the $j$th row of $S^{-1}$ as $c_{j}$, then $c_{j} \cdot s_{i} = \delta_{ij}$ by definition. That is, $ c_{j} \cdot \nu = n_{j} $. 

Now we use the fact that $c_{i}$ is a congruence vector for the center whose inner product with a weight $\nu$ mod $d_{i}^{\mathfrak{g}}$ gives the center charge of $\nu$ with respect to the $\mathbb{Z}_{d_{i}^{\mathfrak{g}}}$ factor in $Z(\widetilde{G})$ (see discussion around \eqref{eq:Smith decomp and congruence}). That is, 
    \begin{equation}
        \BV{Q} = (n_{1} \smod d_{1}^{\mathfrak{g}}, n_{2} \smod d_{2}^{\mathfrak{g}}, \cdots, n_{r} \smod d_{r}^{\mathfrak{g}}) 
    \end{equation}
is the center charge of $\nu$.

In the basis $\crl{s_{1}, \cdots, s_{r}}$, the constraint from the global structure can be written as a linear equation of center charges. 
To illustrate the idea, let us describe an example.
Let us consider $\mathfrak{g} = \mathfrak{su}(4)$. 
Its Cartan matrix is 
    \begin{equation}
        A_{\mathfrak{g}} = \left[ 
            \begin{matrix}
                2 & -1 & 0 \\ 
                -1 & 2 & -1  \\ 
                0 & -1 & 2  \\ 
            \end{matrix}
        \right]
    \end{equation}
with Smith decomposition given by
    \begin{equation}
        T = \left[ 
            \begin{matrix}
                1 & 0 & -1 \\ 
                0 & 1 & -2 \\ 
                0 & 0 & 1 
            \end{matrix}
        \right], \qquad S = \left[ 
            \begin{matrix}
                2 & -1 & 0 \\ 
                -1 & 2 & -1 \\ 
                0 & -1 & 1 
            \end{matrix}
        \right], \qquad \Delta_{\mathfrak{g}} = \left[ 
            \begin{matrix}
                1 & 0 & 0 \\ 
                0 & 1 & 0 \\ 
                0 & 0 & 4 
            \end{matrix} 
        \right] .
    \end{equation}
Then any weight $\nu$ of $\mathfrak{su}(4)$ can be written as 
    \begin{equation}
        \nu = n_{1}s_{1} + n_{2}s_{2} + n_{3} s_{3} \, , 
    \end{equation}
where $n_{i}$ are arbitrary integers, and $s_{i}$ refers to the $i$th column of $S$. If the center charge of $\nu$ is $Q$, then $Q \equiv n_{3} \smod 4$. 

Now suppose one imposes $\mathbb{Z}_{2}$ global structure. Then only weights with $Q \equiv 0$ or $2 \smod 4$ survive, which is equivalent to requiring $n_{3} \equiv 0 \smod 2$. That is, $n_{3}$ must be an even integer. Therefore, the surviving weights all take the form 
    \begin{equation}
        \hat{\nu} = n_{1}s_{1} + n_{2} s_{2} + 2n_{3}' s_{3} 
    \end{equation}
for an arbitrary integer $n_{3}'$. One quickly realizes that this class of surviving weights can be written in matrix form as 
    \begin{equation}
        \hat{\nu} = S M_{\mathfrak{g}} \BV{n} \, , \qquad M_{\mathfrak{g}} = \left[ 
            \begin{matrix}
                1 & 0 & 0 \\ 
                0 & 1 & 0 \\ 
                0 & 0 & 2 
            \end{matrix}
        \right]  \,, \label{ExampleA: Parametrization} 
    \end{equation}
with $\BV{n} = [n_{1} ~ n_{2} ~ n_{3}']^{\top}$. Hence, we see that $X = SM_{\mathfrak{g}}$. 
If we instead impose $\mathbb{Z}_{4}$ global structure, then we choose $M_{\mathfrak{g}} = \text{diag}(1, 1, 4)$. This is exactly $A_{\mathfrak{g}}^{\top}$ up to basis transformation. %

We can generalize the above construction. Let the Smith decomposition of $A_{\mathfrak{g}}^{\top}$ be $A_{\mathfrak{g}}^{\top} = S\Delta_{\mathfrak{g}} T^{-1}$, with $\Delta_{\mathfrak{g}}= \text{diag}(d_{1}, \cdots, d_{r})$. Then the center of $\widetilde{G}$ is $\mathbb{Z}_{d_{1}} \times \cdots \mathbb{Z}_{d_{r}}$, and let $z_{i}$ be the generator of $\mathbb{Z}_{d_{i}}$ acting on $ \nu $ by $\exp(2\pi i n_{i}/d_{i}) $. Suppose we impose $\mathbb{Z}_{a_{1}} \times \cdots \times \mathbb{Z}_{a_{k}}$ global structure on $\widetilde{G}$, where $\mathbb{Z}_{a_{j}}$ ($j = 1, \cdots, k$) is defined by the following identification relation 
    \begin{equation}
        (z_{1}^{q_{j1}}, \cdots, z_{r}^{q_{jr}}) \sim (1, \cdots, 1) \qquad (q_{jp} \in \mathbb{Z}\text{ for } p = 1, \cdots, r) \label{Equation:IdentificationRelation} 
    \end{equation}
such that $(z_{p}^{q_{jp}})^{a_{j}} = 1$ for each $p = 1, \cdots, r$. It then follows that $d_{p}$ must divide $\reviewedit{q_{jp} a_j}$. Let us denote this relation as $d_{p} ~ | ~ q_{jp} a_{j}$.

The identification \eqref{Equation:IdentificationRelation} imposes the following constraint: 
    \begin{equation}
        \exp\left(2\pi i\sum_{p,m}\frac{q_{jp}}{d_p}(S^{-1})_{pm}\nu_m\right)=1 \, ,
    \end{equation}
where $\nu_m$ denotes the numerical Dynkin coordinate of a UV weight $\nu$, not the fundamental-weight basis vector. Using the parametrization in Eq.~\eqref{Equation:ParametrizationofWeights}, this is equivalent to
    \begin{equation}
        \frac{q_{j1} n_{1}}{d_{1}} + \cdots + \frac{q_{jr} n_{r}}{d_{r}} \equiv 0 \smod 1 \, . 
    \end{equation}
Since $d_{p} ~ | ~ q_{jp} a_{j}$, there exists an integer $B_{jp}$ such that $B_{jp} d_{p} = q_{jp} a_{j}$ (no summation on the repeated indices). Thus, this equation can be rewritten as
    \begin{equation}
        B_{j1} n_{1} + \cdots + B_{jr} n_{r} \equiv 0 \smod a_{j} \, , \label{Equation:GlobalStructuretoLinearEquation} 
    \end{equation}
and the global structure $\mathbb{Z}_{a_{1}} \times \cdots \times \mathbb{Z}_{a_{k}}$ is rewritten as a system of linear equations, consisting of equations \eqref{Equation:GlobalStructuretoLinearEquation} for $j = 1, \cdots, k$. 
The simultaneous solution to this system of linear equations can be written in a matrix form as  
    \begin{equation}
        \BV{n} = M_{\mathfrak{g}} \BV{n}', \qquad (\BV{n} = [n_{1} ~ \cdots ~ n_{r}]^{\top} \,, \quad \BV{n}' = [n_{1}' ~ \cdots ~ n_{r}']^{\top}) \, , 
    \end{equation}
where $n_{i}'$ are arbitrary integers. Hence, the appropriate filter is $X = SM_{\mathfrak{g}}$. One is guaranteed to find an appropriate $M_{\mathfrak{g}}$, since the solution of this system of linear equations always forms a finite-index sublattice of the weight lattice.

We have thus verified our construction can handle the general UV global structure case.
We summarize our discussion below.

    \begin{tcolorbox}[breakable]
        \underline{\textbf{Smith Decomposition with UV global structure}}
      
        Let $A_{\mathfrak{g}}$ be the Cartan matrix of the UV Lie algebra $\mathfrak{g}$, whose rank is $r$. Let the Smith decomposition of its transpose be $\reviewedit{A_{\mathfrak{g}}^{\top}} = S \Delta_{\mathfrak{g}} T^{-1}$, with $\Delta_{\mathfrak{g}} = \text{diag}(d_{1}, \cdots, d_{r})$. 
        Then, any UV weight $\nu$ can be represented in the Smith basis as 
        \beq
            \nu = n_1 s_1 + n_2 s_2 + \cdots + n_r s_r \, ,
        \eeq
        where $s_i$ ($i=1, \cdots , r$) is the $i$th column vector of $S$, and the center charge $\BV{Q}$ of $\nu$ is computed by $\BV{Q} = (n_{1} \smod d_{1}, \cdots, n_{r} \smod d_{r})$, where $n_{i} \smod d_{i}$ is the center charge with respect to the $\mathbb{Z}_{d_{i}}$ factor in $Z(\widetilde{G})$. 
        
        $~~~~$A given UV global structure $\Gamma_{G}$ imposes algebraic constraints on the UV center charge $\BV{Q}$, which is represented as the following system of linear equations: 
            \begin{equation}
                \begin{aligned}
                    B_{11} n_{1} + \cdots + B_{1r} n_{r} & = 0 \smod a_{1} \,, \\ 
                    \vdots  & \\ 
                    B_{k1} n_{1} + \cdots + B_{kr} n_{r} & = 0 \smod a_{k} \,,
                \end{aligned}
            \end{equation}
        for some integers $B_{ij}$. One can always find the filtering matrix $M_{\mathfrak{g}}$, such that the complete set of solutions to this system is given by $\BV{n} = M_{\mathfrak{g}} \BV{n}'$, where $\BV{n} = (n_{1}, \cdots, n_{r})^{\top}$ and $\BV{n}' = (n_{1}', \cdots, n_{r}')$ with $n_{i}'$ ($i = 1, \cdots, r)$ being arbitrary integers. 

        $~~~~$The corresponding IR global structure $\Gamma_{\text{tot}}$ can be evaluated by applying Smith decomposition to $PS M_{\mathfrak{g}}$. If its Smith decomposition is 
            \begin{equation}
                PSM_{\mathfrak{g}} = VDU^{-1} \, ,
            \end{equation}
        then $D$ describes the IR global structure for a given UV global structure and row vectors of $V^{-1}$ are associated congruence vectors for IR center charges, in precisely the same way as in Section~\ref{SmithDecompositionGlobalStructure}.
    \end{tcolorbox}

In the following, we present examples to illustrate how this method works. 

\paragraph{Example 1. $\mathfrak{so}(10) \rightarrow \mathfrak{su}(2)_{L} \oplus \mathfrak{su}(2)_{R} \oplus \mathfrak{su}(4)$}

\mbox{}

Here, we consider cases in which the IR global structure is affected by the UV global structure. One such example is $\mathfrak{so}(10) \rightarrow \mathfrak{su}(2)_{L} \oplus \mathfrak{su}(2)_{R} \oplus \mathfrak{su}(4)$.
This corresponds to an $\mathfrak{so}(10)$ GUT that is first broken to the Pati--Salam theory and subsequently to the Standard Model (at least at the level of the Lie algebra, without necessarily assuming the conventional SM matter embedding).
As we will show, different choices of the UV global structure can lead to different global forms of the Pati--Salam gauge group, which can in turn give rise to different global forms of the Standard Model gauge group.

Let the Smith decomposition of its Cartan matrix $A_{\mathfrak{g}}$ be $A_{\mathfrak{g}}^{\top} = S \Delta_{\mathfrak{g}} T^{-1}$.
The result for $\mathfrak{so}(10)$ is
    \begin{equation}
        T = \left[ 
            \begin{matrix}
                1 & 0 & 0 & 0 & -2 \\ 
                0 & 1 & 0 & 0 & 0 \\ 
                0 & 0 & 1 & 0 & -2 \\ 
                0 & 0 & 0 & 1 & -1 \\ 
                0 & 0 & 0 & 0 & 1 
            \end{matrix}
        \right] \,, \quad S = \left[ 
            \begin{matrix}
                2 & -1 & 0 & 0 & -1 \\ 
                -1 & 2 & -1 & 0 & 1 \\ 
                0 & -1 & 2 & -1 & -1 \\ 
                0 & 0 & -1 & 2 & 0 \\ 
                0 & 0 & -1 & 0 & 1 
            \end{matrix}
        \right] \,, \quad \Delta_{\mathfrak{g}} = \left[ 
            \begin{matrix}
                1 & 0 & 0 & 0 & 0 \\ 
                0 & 1 & 0 & 0 & 0 \\ 
                0 & 0 & 1 & 0 & 0 \\ 
                0 & 0 & 0 & 1 & 0 \\ 
                0 & 0 & 0 & 0 & 4 
            \end{matrix}
        \right] \,. 
    \end{equation}
When the UV global structure is $\mathbb{Z}_{2}$, the appropriate choice of filter matrix is $M_{\mathfrak{g}}= \text{diag}(1, 1, 1, 1, 2)$. Then, using the appropriate projection matrix $P$ defined in \eqref{SO10PmodelMatrix}, we get
    \begin{equation}
        PS M_{\mathfrak{g}} = \left[ 
            \begin{matrix}
                0 & -1 & 0 & 1 & 0 \\ 
                0 & -1 & 2 & -1 & -2 \\ 
                1 & 0 & 0 & -1 & 0 \\ 
                -1 & 1 & 0 & 1 & 0 \\ 
                -1 & 0 & 0 & -1 & 2 
            \end{matrix}
        \right] \,.
    \end{equation}
Its Smith decomposition is as follows: 
    \begin{equation}
        U = \left[ 
            \begin{matrix}
                1 & 0 & 0 & 0 & 0 \\ 
                0 & 1 & 0 & 0 & 0 \\ 
                0 & 0 & 1 & -1 & 0 \\ 
                0 & 0 & 1 & 0 & 0 \\ 
                0 & 0 & 1 & -1 & 1 
            \end{matrix}
        \right], \quad V = \left[
            \begin{matrix}
                0 & -1 & 1 & 0 & 0 \\ 
                0 & - 1 & -1 & 0 & -1 \\ 
                1 & 0 & -1 & 0 & 0 \\ 
                -1 & 1 & 1 & 0 & 0 \\ 
                -1 & 0 & 1 & -1 & 1 
            \end{matrix}
        \right], \quad D = \left[ 
            \begin{matrix}
                1 & 0 & 0 & 0 & 0 \\ 
                0 & 1 & 0 & 0 & 0 \\ 
                0 & 0 & 1 & 0 & 0 \\ 
                0 & 0 & 0 & 2 & 0 \\ 
                0 & 0 & 0 & 0 & 2 
            \end{matrix}
        \right] \,.
    \end{equation}
Therefore, the IR global structure is $\mathbb{Z}_{2}^{A} \times \mathbb{Z}_{2}^{B}$. 
Since   
    \begin{equation}
        V^{-1} = \left[ 
            \begin{matrix}
                1 & 0 & 2 & 1 & 0 \\ 
                0 & 0 & 1 & 1 & 0 \\ 
                1 & 0 & 1 & 1 & 0 \\ 
                -1 & -1 & -3 & -2 & -1 \\ 
                -1 & -1 & -2 & -2 & 0 
            \end{matrix}
        \right] \,, 
    \end{equation}
the congruence vectors $c_{A}$ and $c_{B}$ for $\mathbb{Z}_{2}^{A}\times \mathbb{Z}_{2}^{B}$ are given as the last two row vectors (which in turn correspond to the last two diagonal entries in $D$):
    \begin{equation}
        c_{A} = [1; 1; 1, 0, 1]\smod 2 \,, \qquad c_{B} = [1; 1; 0, 0, 0]\smod 2 \,,
    \end{equation}
where we used that $2 = 0 \smod 2$ and $3 = 1 \smod 2$.  
Note that $c_{A}$ is the congruence vector for $\bz_2$ appearing in $\text{Spin}(10) \rightarrow SU(4) \times SU(2)_{L} \times SU(2)_{R} / \mathbb{Z}_{2}$.
Recall that the congruence vector for $\bz_4$ of $SU(4)$ is $[1,2,3]$. Restricting this to the $\bz_2$ subgroup becomes $[1,0,1]$. 
$c_{B}$ is then the congruence vector for the newly generated $\bz_2$ from the nontrivial $\mathbb{Z}_{2}$ UV global structure. As is clear from $c_{B}$, this $\bz_2$ acts diagonally on $SU(2)_L \times SU(2)_R$. 

From Table~\ref{tab:CongruencyVectorTable}, one can write $c_{A}$ and $c_{B}$ as linear combinations of the congruence vectors for $\mathfrak{su}(2)_{L}$, $\mathfrak{su}(2)_{R}$ and $\mathfrak{su}(4)$. If we denote them as $c_{L}$, $c_{R}$ and $c_{4}$ respectively, then  
    \begin{equation}
        c_{A} = c_{L} + c_{R} + c_{4} \smod 2 \,, \quad c_{B} = c_{L} + c_{R} \smod 2 \, . 
    \end{equation}
Observe that $c_{A} - c_{B} = c_{4} \smod 2$ and $c_{B} = c_{L} + c_{R} \smod 2$; the former corresponds to a $\mathbb{Z}_{2}$ center for $SU(4)$, whereas the latter is a diagonal $\mathbb{Z}_{2}$ center for $SU(2)_{L} \times SU(2)_{R}$. Hence, the correct SSB pattern is 
    \begin{equation}
        SO(10) \rightarrow \frac{SU(4)}{\mathbb{Z}_{2}} \times \frac{SU(2)_{L} \times SU(2)_{R}}{\mathbb{Z}_{2}} \cong SO(6) \times SO(4) \, .
    \end{equation}

For $\mathbb{Z}_{4}$ UV global structure, we choose $M_{\mathfrak{g}} = \Delta_{\mathfrak{g}}$: 
    \begin{equation}
        P S \Delta_{\mathfrak{g}} = \left[ 
            \begin{matrix}
                0 & -1 & 0 & 1 & 0 \\ 
                0 & -1 & 2 & -1 & -4 \\ 
                1 & 0 & 0 & -1 & 0 \\ 
                -1 & 1 & 0 & 1 & 0 \\ 
                -1 & 0 & 0 & -1 & 4 
            \end{matrix}
        \right]\, , 
    \end{equation}
whose Smith decomposition is 
    \begin{equation}
        U = \left[ 
            \begin{matrix}
                1 & 0 & 0 & 0 & 0 \\ 
                0 & 1 & 0 & 0 & 0 \\ 
                0 & 0 & 1 & -1 & 0 \\ 
                0 & 0 & 1 & 0 & 0 \\ 
                0 & 0 & 1 & -1 & 1 
            \end{matrix}
        \right] \, , \quad V = \left[ 
            \begin{matrix}
                0 & - 1 & 1 & 0 & 0 \\ 
                0 & -1 & -3 & 1 & -1 \\ 
                1 & 0 & -1 & 0 & 0 \\ 
                -1 & 1 & 1 & 0 & 0 \\ 
                -1 & 0 & 3 & -2 & 1 
            \end{matrix}
        \right] \, , \quad D = \left[ 
            \begin{matrix}
                1 & 0 & 0 & 0 & 0 \\ 
                0 & 1 & 0 & 0 & 0 \\ 
                0 & 0 & 1 & 0 & 0 \\ 
                0 & 0 & 0 & 2 & 0 \\ 
                0 & 0 & 0 & 0 & 4 
            \end{matrix}
        \right] \, . 
    \end{equation}
From the form of $D$, we deduce that the IR global structure is $\mathbb{Z}_{2}^{A} \times \mathbb{Z}_{4}^{B}$. 

For an explicit definition of the IR global structure, we use $V^{-1}$: 
    \begin{equation}
        V^{-1} = \left[ 
            \begin{matrix}
                1 & 0 & 2 & 1 & 0 \\ 
                0 & 0 & 1 & 1 & 0 \\ 
                1 & 0 & 1 & 1 & 0 \\ 
                -1 & -1 & -3 & -2 & -1 \\ 
                -4 & -2 & -7 & -6 & -1 
            \end{matrix}
        \right] \,.
    \end{equation}
The congruence vectors $c_{A}$ and $c_{B}'$ for the $\mathbb{Z}_{2}^{A}$ and $\mathbb{Z}_{4}^{B}$ factors, respectively, are
    \begin{equation}
        c_{A} = [1; 1; 1, 0, 1]\smod 2, \qquad c_{B}' = [0; 2; 1, 2, -1] \smod 4. 
    \end{equation}
These can be written as linear combinations of $c_{L}$, $c_{R}$ and $c_{4}$ as follows:  
    \begin{equation}
        c_{A} = c_{L} + c_{R} + c_{4} \smod 2, \quad c_{B}' = 2c_{R} + c_{4} \smod 4. \label{eq:Example:CongruenceVectorUVZ4}  
    \end{equation}
Reducing $c_B'$ modulo two gives $c_4$ modulo two. Together with $c_A$, this reproduces the two order-two constraints found for the $\mathbb{Z}_2$ UV quotient. The additional order-four condition on $c_B'$ now implements the full $\mathbb{Z}_4$ UV quotient.
This agrees with the result obtained in Section~\ref{sec:UVIRGSCorrelation}.

To get the explicit definition of $\mathbb{Z}_{2A} \times \mathbb{Z}_{4B}$, we use that any allowed IR weight $\nu$ must satisfy 
    \begin{equation}
        c_{A} \cdot \nu = 0 \smod 2, \quad \reviewedit{c_{B}\prime \cdot \nu} = 0 \smod 4.
    \end{equation}
If we let the generators of the centers of $SU(2)_{L}$, $SU(2)_{R}$ and $SU(4)$ be $z_{L}$, $z_{R}$ and $z_{4}$, then the former states that the action of $(z_{L}, z_{R}, z_{4}^{2})$ on $\nu$ is always trivial: 
    \begin{equation}
        \begin{aligned}
            (z_{L}, z_{R}, z_{4}^{2}) \cdot \nu & = \exp \left( \frac{2\pi i}{2} (c_{L} \cdot \nu) + \frac{2\pi i}{2} (c_{R} \cdot \nu) + \frac{2\pi i}{4} (2c_{4} \cdot \nu) \right) \nu \\ 
            & = \exp \left( \frac{2\pi i}{2} (c_{L} + c_{R} + c_{4}) \cdot \nu \right) \nu = \nu. 
        \end{aligned}
    \end{equation}
Similarly, the latter states that the action of $(1, z_{R}, z_{4})$ on $\nu$ is always trivial: 
    \begin{equation}
        \begin{aligned}
            (1, z_{R}, z_{4}) \cdot \nu & = \exp \left( \frac{2\pi i}{4} (2c_{R} \cdot \nu) + \frac{2\pi i}{4} (c_{4} \cdot \nu) \right) \nu \\ 
            & =\exp \left( \frac{2\pi i}{4} (2c_{R} + c_{4}) \cdot \nu \right) \nu = \nu. 
        \end{aligned}
    \end{equation}
Hence, $\mathbb{Z}_{2A}$ and $\mathbb{Z}_{4B}$ each impose the following identification in the IR:  
    \begin{equation}
        \mathbb{Z}_{2A}: (z_{L}, z_{R}, 1) \sim (1, 1, z_{4}^{2}), \qquad \mathbb{Z}_{4B}: (1, z_{R}, 1) \sim (1, 1, z_{4}^{-1}). \label{Example:IRIdentificationUVZ4} 
    \end{equation}

Note that these identifications contain $(z_{L}, z_{R}, 1) \sim (1, 1, 1)$ and $(1, 1, z_{4}^{2}) \sim (1, 1, 1)$, which corresponds to $SO(6) \times SO(4)$. Hence,   
    \begin{equation}
        \frac{SO(10)}{\mathbb{Z}_{2}} \rightarrow \frac{SO(6) \times SO(4)}{\mathbb{Z}_{2}}, 
    \end{equation}
which was the conclusion we had in Example 4 of Section \ref{NontrivialUVGlobalStructure}. 

\paragraph{Example 2. $\mathfrak{su}(5) \rightarrow \mathfrak{su}(3) \oplus \mathfrak{su}(2) \oplus \mathfrak{u}(1)$}
\mbox{}

Here, we consider cases when a nontrivial UV global structure induces a nontrivial quotient in the IR, but can be trivialized in the sense that such a nontrivial quotient appears in the IR in the $U(1)$ factor (see the discussion in Section \ref{sec:UVIRGSCorrelation}).
One example is $\mathfrak{su}(5) \rightarrow \mathfrak{su}(3) \oplus \mathfrak{su}(2) \oplus \mathfrak{u}(1)$, whose projection matrix is given in \eqref{eq:SU5SMProjectionMatrix}.
Specifically, we consider the UV gauge group to be $PSU(5) \equiv SU(5)/\mathbb{Z}_{5}$ instead of $SU(5)$. Although the resulting factor of five in the quantization of the $U(1)$ charges can be absorbed into a suitable redefinition of the $U(1)$ charge normalization, this does not remove the restriction on the matter representations imposed by the UV global structure. In particular, the conventional SM matter embedding in $SU(5)$ GUTs, which makes use of the $\overline{\mathbf{5}}$ and $\mathbf{10}$ representations carrying nontrivial $\mathbb{Z}_{5}$ center charges, is not available in $PSU(5)$ GUTs. One must therefore seek an alternative embedding of the SM matter content into representations with trivial $\mathbb{Z}_{5}$ center charge. We leave this interesting task to future investigations. We develop technical details of restrictions on the matter representation and matter embedding imposed by the UV global structure in Section~\ref{Section:ConstraintsonIRRepGS}.

With that introductory remark, let us now present the analysis.
The Cartan matrix $A_{\mathfrak{g}}$ for $\mathfrak{su}(5)$ is 
    \begin{equation}
        A _{\mathfrak{g}} = \left[ 
            \begin{matrix}
                2 & -1 & 0 & 0  \\ 
                -1 & 2 & -1 & 0  \\ 
                0 & -1 & 2 & -1 \\ 
                0 & 0 & -1 & 2 
            \end{matrix}
        \right]\, ,
    \end{equation}
whose Smith decomposition is 
    \begin{equation}
        T = \left[ 
            \begin{matrix}
                1 & 0 & 0 & -1 \\ 
                0 & 1 & 0 & -2 \\ 
                0 & 0 & 1 & -3 \\ 
                0 & 0 & 0 & 1 
            \end{matrix}
        \right], \quad  S = \left[ 
            \begin{matrix}
                2 & -1 & 0 & 0 \\ 
                -1 & 2 & -1 & 0 \\ 
                0 & -1 & 2 & -1 \\ 
                0 & 0 & -1 & 1 
            \end{matrix}
        \right], \quad \Delta_{\mathfrak{g}} = \left[ 
            \begin{matrix}
                1 & 0 & 0 & 0 \\ 
                0 & 1 & 0 & 0 \\ 
                0 & 0 & 1 & 0 \\ 
                0 & 0 & 0 & 5 
            \end{matrix}
        \right]. 
    \end{equation}

For $\mathbb{Z}_{5}$ UV global structure, we choose $M_{\mathfrak{g}} = \Delta_{\mathfrak{g}}$. Then 
    \begin{equation}
        P S \Delta_{\mathfrak{g}} = \left[ 
            \begin{matrix}
                2 & -1 & 0 & 0 \\ 
                -1 & 2 & -1 & 0 \\ 
                0 & 0 & -1 & 5 \\ 
                0 & 0 & 5 & -15 
            \end{matrix}
        \right] \,. \label{eq:ProjectedMatrix} 
    \end{equation}
The Smith decomposition of this matrix is as follows: 
    \begin{equation}
        U = \left[ 
            \begin{matrix}
                1 & -6 & 0 & 55 \\ 
                0 & 1 & 0 & -10 \\ 
                0 & -4 & 1 & 15 \\ 
                0 & 1 & 0 & -9 
            \end{matrix}
        \right] \,, \quad V = \left[ 
            \begin{matrix}
                2 & -13 & 0 & 4 \\ 
                -1 & 12 & -1 & -3 \\ 
                0 & 9 & -1 & -2 \\ 
                0 & -35 & 5 & 7 
            \end{matrix}
        \right] \,, \quad D = \left[ 
            \begin{matrix}
                1 & 0 & 0 & 0 \\ 
                0 & 1 & 0 & 0 \\ 
                0 & 0 & 1 & 0 \\ 
                0 & 0 & 0 & 30 
            \end{matrix}
        \right] \,.
    \end{equation}
From $D$, we deduce that the IR global structure is  $\mathbb{Z}_{30}$ --- the $\mathbb{Z}_{5}$ quotient in the UV increases the IR global structure from $\mathbb{Z}_{6}$ to $\mathbb{Z}_{30}$. 
However, the $\mathbb{Z}_{5}$ factor comes from the $\mathbb{Z}_{5}$ quotient in the $U(1)$ factor. To see this more directly, consider only the last line of \eqref{eq:ProjectedMatrix} corresponding to the $U(1)$ factor: $[0, 0, 5, -15 ]$.
Its Smith normal form is $[5 ~ 0 ~ 0 ~ 0]$, showing the existence of a $\mathbb{Z}_{5}$ quotient in the $U(1)$ factor. Since $U(1) / \mathbb{Z}_{5} \cong U(1)$, the IR global structure is still $\mathbb{Z}_{6}$.  

We arrive at the same conclusion by looking at $V^{-1}$. Recall that row vectors of $V^{-1}$ are congruence vectors for the center, and hence any IR weight $\mu$ must satisfy $\hat{c} \cdot \mu \equiv 0$ mod $30$, where $\hat{c}$ is defined by $  \hat{c} = [20, 10; 15; -7] \smod 30  $.

In order to determine an additional global structure coming from the UV $\bz_5$ quotient, recall that when the UV global structure is trivial, the congruence vector was $c = [2, 4; 3; -1]$ mod $6$. This is equivalent to $5c = [10, 20; 15; -5]$ mod $30$.
The additional IR global structure can be found by looking at
    \begin{equation}
        \hat{c} + 5c = [0, 0, 0; -12] \smod 30 \, ,
    \end{equation}
which is equivalent to $[0, 0; 0; -2] \smod 5$. This signals the $\mathbb{Z}_{5}$ quotient in the $U(1)$ factor in the IR. Since $U(1) / \mathbb{Z}_{5} \cong U(1)$, the IR group admits a presentation with a $\mathbb{Z}_6$ quotient after the change of charge normalization.

\paragraph{Example 3: $\mathfrak{so}(10) \rightarrow \mathfrak{su}(5)$}
\mbox{}

Here, we examine the case when the UV global structure does not affect the IR. We consider $\mathfrak{so}(10) \rightarrow \mathfrak{su}(5)$. Since the center of $\text{Spin}(10)$ does not intersect with $SU(5)$, according to our criterion presented in Section~\ref{sec:UVIRGSCorrelation} we should obtain the same results regardless of the UV global structure.

The projection matrix associated to this symmetry breaking pattern is \eqref{eq:SO10SU5ProjectionMatrix}. To examine the case when the UV global structure is $\mathbb{Z}_{2}$, we conduct Smith decomposition on the UV Cartan matrix $A_{\mathfrak{g}}^{\top} = S \Delta_{\mathfrak{g}} T^{-1}$, and take $M_{\mathfrak{g}} = \text{diag}(1, 1, 1,1, 2)$ as the filtering matrix. Then we can analyze the IR global structure for the case of $\mathbb{Z}_{2}$ UV global structure using the following matrix: 
    \begin{equation}
        PS M_{\mathfrak{g}} = \left[ 
            \begin{matrix}
                1 & 1 & -1 & 0 & 0 \\ 
                0 & -1 & 1 & -1 & 0 \\ 
                0 & 0 & -1 & 2 & 0 \\ 
                -1 & 1 & 1 & -1 & 0 
            \end{matrix}
        \right] \, .
        \label{eq:so10toso5_z2}
    \end{equation}
Its Smith decomposition is as follows: 
    \begin{equation}
        U = \left[ 
            \begin{matrix}
                1 & 0 & 0 & 0 & 0 \\ 
                0 & 1 & 0 & 0 & 0 \\ 
                0 & 0 & 1 & 0 & 0 \\ 
                0 & 0 & 0 & 1 & 0 \\ 
                0 & 0 & 0 & 0 & 1 
            \end{matrix}
        \right], \quad V = \left[ 
            \begin{matrix}
                1 & 1 & -1 & 0 \\ 
                0 & -1 & 1 & -1 \\ 
                0 & 0 & -1 & 2 \\ 
                -1 & 1 & 1 & -1 
            \end{matrix}
        \right], \quad D = \left[ 
            \begin{matrix}
                1 & 0 & 0 & 0 & 0 \\ 
                0 & 1 & 0 & 0 & 0 \\ 
                0 & 0 & 1 & 0 & 0 \\ 
                0 & 0 & 0 & 1 & 0 
            \end{matrix}
        \right] \,.
    \end{equation}
Since the Smith normal form $D$ has no nontrivial `diagonal' entries, we conclude that the IR gauge group does not pick up any global structure: 
    \begin{equation}
        SO(10) \rightarrow SU(5) \, . 
    \end{equation}

To examine when the UV global structure is $\mathbb{Z}_{4}$, we choose $M_{\mathfrak{g}} = \Delta_{\mathfrak{g}}$. In this case we get
    \begin{equation}
        PS M_{\mathfrak{g}} = \left[ 
            \begin{matrix}
                1 & 1 & -1 & 0 & 0 \\ 
                0 & -1 & 1 & -1 & 0 \\ 
                0 & 0 & -1 & 2 & 0 \\ 
                -1 & 1 & 1 & -1 & 0 
            \end{matrix}
        \right] \,.
    \end{equation}
Note that this is exactly the same as $PS M_{\mathfrak{g}}$ given in \eqref{eq:so10toso5_z2} for $\mathbb{Z}_{2}$ UV global structure. Hence, even in this case, the IR has a trivial global structure. Therefore, the correct SSB pattern is 
    \begin{equation}
        SO(10)/ \mathbb{Z}_{2} \rightarrow SU(5) \, , 
    \end{equation}
which agrees with our conclusion in Section \ref{sec:UVIRGSCorrelation}. 

\paragraph{Example 4. $E_{6} \rightarrow \mathfrak{su}(3) \oplus \mathfrak{su}(3) \oplus \mathfrak{su}(3)$} 

\mbox{}

Here, the Cartan matrix of $E_{6}$ is given as 
    \begin{equation}
        A_{\mathfrak{g}} = \left[ 
            \begin{matrix}
                2 & -1 & 0 & 0 & 0 & 0 \\ 
                -1 & 2 & -1 & 0 & 0 & 0 \\ 
                0 & -1 & 2 & -1 & 0 & -1 \\ 
                0 & 0 & -1 & 2 & -1 & 0 \\ 
                0 & 0 & 0 & -1 & 2 & 0 \\ 
                0 & 0 & -1 & 0 & 0 & 2 
            \end{matrix}
        \right] \, .
    \end{equation}
The Smith decomposition of this Cartan matrix is 
    \begin{equation}
        S = \left[ 
            \begin{matrix}
                2 & -1 & 0 & 0 & 0 & 0 \\ 
                -1 & 2 & -1 & 0 & -3 & 1 \\ 
                0 & -1 & 2 & -1 & 2 & -1 \\ 
                0 & 0 & -1 & 2 & -3 & 1 \\ 
                0 & 0 & 0 & -1 & 3 & -1 \\ 
                0 & 0 & -1 & 0 & 2 & 0 
            \end{matrix}
        \right], \quad T = \left[ 
            \begin{matrix}
                1 & 0 & 0 & 0 & -1 & 1 \\ 
                0 & 1 & 0 & 0 & -2 & 2 \\ 
                0 & 0 & 1 & 0 & 0 & 0  \\ 
                0 & 0 & 0 & 1 & -1 & 1 \\ 
                0 & 0 & 0 & 0 & 1 & -1 \\ 
                0 & 0 & 0 & 0 & 1 & 0 
            \end{matrix}
        \right], \quad \Delta_{\mathfrak{g}} = \left[ 
            \begin{matrix}
                1 & 0 & 0 & 0 & 0 & 0 \\ 
                0 & 1 & 0 & 0 & 0 & 0 \\ 
                0 & 0 & 1 & 0 & 0 & 0 \\ 
                0 & 0 & 0 & 1 & 0 & 0 \\ 
                0 & 0 & 0 & 0 & 1 & 0 \\ 
                0 & 0 & 0 & 0 & 0 & 3 
            \end{matrix}
        \right] \, .
    \end{equation}
To evaluate the IR global structure when the UV global structure is $\mathbb{Z}_{3}$, we choose $M_{\mathfrak{g}} = \Delta_{\mathfrak{g}}$. 
Then $PS M_{\mathfrak{g}}$ equals
    \begin{equation}
        PS M_{\mathfrak{g}} = \left[ 
            \begin{matrix}
                1 & 0 & 0 & 0 & -1 & 0 \\ 
                1 & -1 & 0 & 0 & 1 & 0 \\ 
                0 & -1 & 2 & -1 & 2 & -3 \\ 
                0 & 1 & -1 & -1 & 1 & 0 \\ 
                0 & 1 & 0 & 0 & -3 & 3 \\ 
                0 & -1 & 0 & 0 & 4 & -3 
            \end{matrix}
        \right] \, .
    \end{equation}
The Smith decomposition of this matrix is 
    \begin{equation}
        U = \left[ 
            \begin{matrix}
                1 & 0 & 0 & 0 & 0 & 0 \\ 
                0 & 1 & 0 & 0 & 0 & 0 \\ 
                0 & 0 & 1 & -1 & 1 & 0 \\ 
                0 & 0 & 0 & 1 & -1 & 0 \\ 
                0 & 0 & 0 & 1 & 0 & 0 \\ 
                0 & 0 & 0 & 1 & -1 & 1 
            \end{matrix}
        \right], \quad V = \left[ 
            \begin{matrix}
                1 & 0 & 0 & -1 & 0 & 0 \\ 
                1 & -1 & 0 & 1 & 0 & 0 \\ 
                0 & -1 & 2 & -4 & 2 & -1 \\ 
                0 & 1 & -1 & 1 & 0 & 0 \\ 
                0 & 1 & 0 & 0 & -1 & 1 \\ 
                0 & -1 & 0 & 1 & 1 & -1 
            \end{matrix}
        \right], \quad D = \left[ 
            \begin{matrix}
                1 & 0 & 0 & 0 & 0 & 0 \\ 
                0 & 1 & 0 & 0 & 0 & 0 \\ 
                0 & 0 & 1 & 0 & 0 & 0 \\ 
                0 & 0 & 0 & 1 & 0 & 0 \\ 
                0 & 0 & 0 & 0 & 3 & 0 \\ 
                0 & 0 & 0 & 0 & 0 & 3 
            \end{matrix}
        \right] \, .
    \end{equation}
Therefore, if the UV gauge group has $\mathbb{Z}_{3}$ global structure, the IR gauge group also picks up additional $\mathbb{Z}_{3}$ global structure. To identify the explicit quotient structure, we first evaluate $V^{-1}$: 
    \begin{equation}
        V^{-1} = \left[ 
            \begin{matrix}
                1 & 0 & 0 & 0 & 1 & 1 \\ 
                1 & -1 & 0 & 0 & 2 & 2 \\ 
                1 & -1 & 0 & -1 & 3 & 3 \\ 
                0 & 0 & 0 & 0 & 1 & 1 \\ 
                -2 & 2 & 1 & 2 & -1 & -2 \\ 
                -3 & 3 & 1 & 2 & -2 & -4 
            \end{matrix}
        \right] \, .
    \end{equation}
We thus have two congruence vectors, one for each $ \mathbb{Z}_{3}$ factor of the IR quotient:
    \begin{equation}
        \begin{aligned}
            c_{A} = [1, 2; 1, 2; 2, 1] \smod 3 \,, &&  
            c_{B} = [0, 0; 1, 2; 1, 2] \smod 3  \,.
        \end{aligned}
    \end{equation}
Here, $2c_{A}$ is equal to the original congruence vector for $E_{6} \rightarrow SU(3) \times SU(3) \times SU(3) / \mathbb{Z}_{3}$ described in \eqref{eq:E6TrinificationCriterion}. Therefore, $c_{B}$ is the new congruence vector introduced by the UV $\mathbb{Z}_{3}$ global structure. 

If we let $c_{C}$, $c_{L}$ and $c_{R}$ be the congruence vectors for each $SU(3)$ factor in the IR,
as in \eqref{eq:TrinificationIRCongruency}, then $  c_{B} = c_{R} + c_{C} $. 
Therefore, an IR weight $\mu$ can come from the UV weights, only if it satisfies the constraint: $ c_{B} \cdot \mu = c_{R} \cdot \mu  +c_{C} \cdot \mu = 0 \smod 3 $.
This indicates that the additional $\mathbb{Z}_{3}$ identification appearing in the IR is $ (I_{3}, e^{2\pi i /3} I_{3}, I_{3}) \sim (I_{3}, I_{3}, e^{-2\pi i /3} I_{3})  $.

\section{Constraints on the IR Particle Spectrum from the Global Structure} \label{Section:ConstraintsonIRRepGS}

In the previous section, we have explained how the effect of UV global structure on the IR global structure can be determined. The next natural question to ask is what the effects of UV global structure on the IR observables are. 
One such candidate effect is restrictions on the IR particle spectrum. When the UV global structure is trivial, we can use the branching rules to probe the IR global structure by using the method described in Section \ref{sec:GS from Branching}. Since IR global structure can change if we allow the UV global structure to be nontrivial, it is then important to understand when and how the UV global structure imposes extra constraints on the branching rules. 

Regarding the allowed IR representations, we note that for one irreducible UV multiplet, a central UV element acts by \emph{one common scalar phase} on the whole multiplet. After branching, the nonabelian center phase and the $U(1)$ phase can look different in different branches, but their product must reproduce this same UV phase. 
We use this fact to establish the `all-or-none rule' in Section~\ref{sec:PreciseRepStatement}, which provides a precise statement about constraints of UV global structure on the branching rule, hence ultimately on the IR particle spectrum. 
We then apply these rules to various examples to illustrate how things work. 
Lastly, we provide a criterion on how the UV center can be probed only from the Lie algebra data in Section~\ref{sec:Detecting_the_Descendable_UV_Centers}.

\subsection{Precise representation statements}\label{sec:PreciseRepStatement}

Here, we present a master statement regarding the restrictions of UV global structure on the IR representation.

\begin{tcolorbox}[breakable]
\underline{\textbf{UV global structure and restrictions on the IR representation }} 

\textbf{[All-or-none rule%
]} \\

Consider a Lie algebra embedding map $\varphi: \mathfrak{h} \hookrightarrow \mathfrak{g}$. Let the UV gauge group be $G \cong \widetilde{G} / \Gamma_{G}$ with $\Gamma_G\subset Z(\widetilde G)$. Then the connected unbroken subgroup $H$ of $G$ whose Lie algebra is $\mathfrak{h}$ takes the form 
    \begin{equation}
        H \cong \frac{H_{0}}{\Gamma_{H}} \cong \frac{\widetilde{H}}{\Gamma_{\text{tot}}}\, . 
    \end{equation}

    Let $V \cong V_{1} \oplus \cdots \oplus V_{n}$ be an irreducible representation of $\mathfrak g$ whose branching rule is
        \beq
            R_{V}\big|_{\mathfrak h} \cong R_{V_1}\oplus\cdots\oplus R_{V_n} \, . \label{Equation:BranchingRule}
        \eeq
    Let $\chi_V:Z(\widetilde G)\to U(1)$ be its central character, defined by $R_V(z)=\chi_V(z)I_V$ for a central element $z$.
    Then any $V_{i}$ in this branching rule must be invariant under the embedding kernel $\Gamma_{0}$, the global structure of $H_0$ when $\Gamma_G = 1$. When $\Gamma_G$ is non-trivial, $V_i$, collectively for all $i$, are admitted as representations of $H$ only if they are invariant under the additional quotient $\Gamma_{H}$ induced from the UV global structure $\Gamma_{G}$. Explicitly,
    \beq
        V_i\text{ is admitted for every }i
        \quad\Longleftrightarrow\quad
        \chi_V(\gamma)=1
        \quad\text{for every }\gamma\in\Gamma_H. \label{Theorem:All-or-none-rule}
    \eeq
    If $\chi_V|_{\Gamma_H}$ is nontrivial, then \emph{every} $V_i$ in \eqref{Equation:BranchingRule} is forbidden. Thus the surviving UV global-structure obstruction is \emph{all-or-none} among the branches of one irreducible UV representation. A UV-forbidden representation may branch entirely into allowed IR representations if the UV center elements responsible for the obstruction do not survive inside the unbroken subgroup.

\end{tcolorbox}

Let us explain the basic idea behind this statement. We first ask which
representations $R$ of $\widetilde{G}$ descend to well-defined
representations of $G$. Recall that $G \cong \widetilde{G}/\Gamma_G$, so every element of $\Gamma_G$ is identified with the identity in $G$. If some $\gamma\in\Gamma_G$ is represented by a nonidentity
operator, $R(\gamma)\neq\mathbf{1}_V$, then $g$ and $g\gamma$,
which represent the same element of $G$, are assigned different
operators: $R(g\gamma)=R(g)R(\gamma)\neq R(g)$. Consequently, $R$ does not define a well-defined representation of the quotient group $G$.
Thus, a representation of $\widetilde{G}$ descends to a representation
of $G$ if and only if it acts trivially on every element of $\Gamma_G$.

Now consider the breaking $\widetilde{G} \rightarrow H_0$, with the
subgroup embedding $\Phi:H_0\hookrightarrow\widetilde{G}$.
Suppose that an irreducible finite-dimensional complex representation
$R_V$ of $\widetilde{G}$ branches as $R_V|_{H_0} \cong R_{V_1}\oplus\cdots\oplus R_{V_n}$. Each representation on the right-hand side is a well-defined representation of $H_0 \cong \widetilde{H}/\Gamma_0$. Equivalently, its pullback along the covering
map $\widetilde{H}\rightarrow H_0$ acts trivially on $\Gamma_0$, i.e. elements of $\Gamma_0$ are represented by the identity operator.

Next, suppose that the UV gauge group is $G \cong \widetilde{G}/\Gamma_G$ rather than $\widetilde{G}$. For the same subgroup embedding, as discussed in Section~\ref{sec:UVIRGSCorrelation} and at the beginning of this section, the corresponding connected IR gauge group is $H \cong H_0/\Gamma_H$, where $\Gamma_H=\Gamma_G\cap H_0$. Thus, the UV quotient induces a further quotient of $H_0$. This further quotient can be trivial even when $\Gamma_G$ is nontrivial.

Suppose now that $R_V$ does not descend to a representation of $G$ because it acts nontrivially on some element of $\Gamma_G$. Must the representations $R_{V_1},\ldots,R_{V_n}$ appearing in its branching rule also fail to descend to representations of $H$? We note that even if $R_V$ does not descend to a representation of $G$, we can still compute its restriction to $H_0$ as a $\widetilde{G}$-representation. This branching calculation does not assume that a field in $R_V$ is present in the UV theory.

Now, to answer the above question, observe that the additional descent condition for an $H_0$-representation involves only those elements of $\Gamma_G$ that lie in $H_0$, namely the elements of $\Gamma_H$. Since $\Gamma_G$ is central in $\widetilde{G}$ and $V$ is irreducible, Schur's lemma implies that each $\gamma\in\Gamma_G$ acts on $V$ by a \emph{single phase}. Consequently, for $\gamma\in\Gamma_H$, it acts by the same phase on every branch $V_i$: $R_V(\gamma)=\chi_V(\gamma)\mathbf{1}_V$ and $R_{V_i}(\gamma)=\chi_V(\gamma)\mathbf{1}_{V_i}$, where $\chi_V(\gamma)$ denotes the phase associated with $\gamma$. When $U(1)$ factors are present, the individual nonabelian-center and abelian phases can differ from branch to branch, but their product, for a fixed $\gamma\in\Gamma_H$, is always this common UV phase.

Therefore, if $R_V$ acts trivially on every element of $\Gamma_H$, then every $R_{V_i}$ also acts trivially on $\Gamma_H$ and hence descends to a well-defined representation of $H$. Conversely, if $R_V$ acts nontrivially on some $\gamma\in\Gamma_H$, then every $R_{V_i}$ acts nontrivially on that same element, and none descends to a representation of $H$. This is the essence of the \emph{all-or-none} rule regarding constraints induced from the UV global structure.

This observation is particularly useful when $\Gamma_H=\Gamma_G$, or equivalently, $\Gamma_G\subseteq H_0$. In this case, if $R_V$ does not descend to a representation of $G$, then none of the representations $R_{V_i}$ appearing in the branching rule descends to a representation of $H$.

One example of this case is when $\text{rank}(\mathfrak{h}) = \text{rank}(\mathfrak{g})$. Here, $H_{0}$ is a connected subgroup of maximal rank and contains a maximal torus $T$ of $\widetilde G$. Since $Z(\widetilde G)\subset T$, we have
\beq
    \Gamma_G
    \subset
    Z(\widetilde G)
    \subset
    T
    \subset
    H_{0}.
\eeq
Therefore, $\Gamma_H=\Gamma_G$. We thus specify the equal-rank breaking case as a special case:  

\begin{tcolorbox}[breakable]
\underline{\textbf{UV global structure and restrictions on the IR representation }} 

\textbf{[equal-rank breaking: $\rank\mathfrak h=\rank\mathfrak g$]} \\

Let $\rank\mathfrak h=\rank\mathfrak g$, with or without $U(1)$ factors in $\mathfrak h$. Then the entire UV quotient survives:
\beq
    \Gamma_H=\Gamma_G \,.
\eeq
Consequently, if an irreducible UV representation $V$ is forbidden by the UV global structure and branches as
\beq
    V\rightarrow V_1\oplus\cdots\oplus V_n \,,
\eeq
then $V_i$ is forbidden in the IR for every $i$.
Conversely, if $V$ is a valid representation of the UV group $G$, every branch is also admitted as a valid representation of the IR group. 
The full IR global form is nevertheless
\beq
    H 
    =
    \frac{\widetilde{H}_{{\rm ss}} \times U(1)^r}{\Gamma_{\rm tot}} \,,
\eeq
where $\widetilde{H}_{{\rm ss}}$ denotes the universal covering group of the semisimple part of $\mathfrak{h}$ (i.e.~excluding $\mathfrak{u}(1)$ factors). So, this shows that an embedding-induced finite quotient may still impose nontrivial relations among nonabelian center charges and $U(1)$ charges.
\end{tcolorbox}

\subsubsection{Examples}

\paragraph{Example 1. $\mathfrak{su}(5) \longrightarrow \mathfrak{su}(3)\oplus\mathfrak{su}(2)\oplus\mathfrak u(1)$ (Equal-rank with $\mathfrak u(1)$)}
\mbox{}

Consider
\beq
    \mathfrak{su}(5) \longrightarrow \mathfrak{su}(3)\oplus\mathfrak{su}(2)\oplus\mathfrak u(1) \, .
\eeq
We first consider the case where the UV group is $SU(5)$.
Notice that both sides have rank four and this corresponds to the equal-rank breaking case. Choose
\beq
    \widetilde H=SU(3)\times SU(2)\times U(1)
\eeq
and the integer-normalized embedding
\beq
    (A,B,z) \in SU(3)\times SU(2)\times U(1), \quad \widetilde{\Phi} (A,B,z) =
    \begin{pmatrix}
        z^{2}A&0\\
        0&z^{-3}B
    \end{pmatrix}.
\eeq
Here we adopt the same hypercharge convention as in Eq.~\eqref{eq:SU5toSMBranchingRule}.
The element 
\beq
    \gamma_6 = \left( \omega_3 I_{3} \,, -I_{2} \,, e^{-2\pi i/6} \right) , \quad \omega_3=e^{2\pi i/3}
\eeq
lies in the kernel of $\widetilde{\Phi}$ and generates the full kernel $\Gamma_{0}\simeq\mathbb Z_6$. Therefore,
\beq
    H_{0} = S(U(3)\times U(2)) \simeq \frac{SU(3)\times SU(2)\times U(1)}{\mathbb Z_6}.
\eeq

Let $Q_3\in\mathbb Z_3$ denote the $SU(3)$ center charge,
$Q_2\in\mathbb Z_2$ the $SU(2)$ center charge, and $Q\in\mathbb Z$ the
chosen integer-normalized $U(1)$ charge. 
The kernel generator acts as
\beq
    \exp\left(\frac{2\pi i Q_3}{3}\right)
    (-1)^{Q_2}
    \exp\left(-\frac{2\pi i Q}{6}\right).
\eeq
Hence, the constraint imposed in the IR with $\Gamma_G = 1$ can be expressed as
\beq
    -Q+2Q_3+3Q_2 \equiv 0 \pmod6.
\eeq

To discuss the constraint in terms of branches of UV irreps, recall that the UV fundamental representation  $\BV{5}$ branches as
\beq
    \mathbf5
    \longrightarrow
    (\mathbf3,\mathbf1)_{2}
    \oplus
    (\mathbf1,\mathbf2)_{-3}.
\eeq
For the first branch, $
    -2+2(1)+3(0)=0$, 
and for the second, $
    -(-3)+2(0)+3(1)=6$, 
so both satisfy the $\mathbb Z_6$ condition. Hence they are allowed representations of the IR.

Next, if the UV group is $PSU(5)=SU(5)/\mathbb Z_5$, we have
\beq
    \Gamma_H=\Gamma_G=\mathbb Z_5 \, ,
\eeq
since the ranks of UV and IR are equal.
The fundamental representation $\mathbf5$ is forbidden in the UV, so both branches are forbidden in the corresponding IR.
Explicitly, with $\zeta_5=e^{2\pi i/5}$, a preimage of
$\zeta_5 I_{5} $ is $\left( \omega_3 I_3, I_2, e^{-2\pi i/15} \right)$. The action of this element changes the phase of $(\BV{3}, \BV{1})_{2}$ and $(\BV{1}, \BV{2})_{-3}$ by $e^{2\pi i /5}$.
Thus different nonabelian and abelian charges combine to give the same UV central character on both branches.

\paragraph{Example 2.
$\mathfrak{so}(10)\rightarrow\mathfrak{so}(6)\oplus\mathfrak{so}(4)$ (Equal-rank semisimple)} \mbox{}

As our next example, we take
\beq
    \widetilde{G}=\Spin(10),
    \qquad
    G=\SO(10)=\Spin(10)/\{\pm 1\}.
\eeq
As usual, first consider Lie-algebra breaking
\beq
    \mathfrak{so}(10)
    \longrightarrow
    \mathfrak{so}(6)\oplus\mathfrak{so}(4).
\eeq
This breaking is equal-rank since $5=3+2$. 
As discussed in Section \ref{sec:UVIRGSCorrelation}, we have 
    \begin{equation}
        \text{Spin}(10) \rightarrow \frac{\text{Spin}(6) \times \text{Spin}(4)}{\mathbb{Z}_{2}}, \qquad SO(10) \rightarrow SO(6) \times SO(4)
    \end{equation}
since the UV global structure $\Gamma_{G} = \crl{\pm 1}$ of $SO(10)$ is imposed on the IR.

The spinor representation $\mathbf{16}$ of $\Spin(10)$ is not a representation of
$SO(10)$ because the kernel element $-1$ acts nontrivially on it. Its branching rule is %
\beq
    \mathbf{16}  \longrightarrow (\mathbf4,\mathbf2,\mathbf1) \oplus (\overline{\mathbf4},\mathbf1,\mathbf2),
\eeq
where we used 
\beq
    \Spin(6)\simeq SU(4), \qquad \Spin(4)\simeq SU(2)_L\times SU(2)_R.
\eeq
Since the full UV quotient is imposed in the IR, both $(\BV{4}, \BV{2}, \BV{1})$ and $(\overline{\BV{4}}, \BV{1}, \BV{2})$ branches are forbidden in the IR. Indeed, they are not consistent with the global structure of $SO(6)\times SO(4)$.

\paragraph{Example 3. $\mathfrak{so}(10)\rightarrow\mathfrak{so}(5)$ (Rank-reducing semisimple and $\Gamma_H = \Gamma_G$)} \mbox{}

Consider the standard block embedding $\mathfrak{so}(5)\hookrightarrow\mathfrak{so}(10)$ and again take $G=\SO(10)=\Spin (10) / \bz_2$, with $\Gamma_{G} \cong \bz_2$. 
Since the rank of ${\mathfrak so} (5)$ is 2, this breaking is rank-reducing.

Here $\widetilde H =\Spin(5)$, and the standard Clifford-algebra inclusion
\beq
    \widetilde{\Phi}  :\Spin(5)\hookrightarrow\Spin(10)
\eeq
is injective, so $\Gamma_{0}=\{1\}$. However, $\widetilde{\Phi}$ maps $-1\in\Spin(5)$  to the central element $-1\in\Spin(10)$, so
\beq
    \Gamma_H=\{\pm1\}=\Gamma_G.
\eeq
Thus we have
\beq
    H=\Spin(5)/\{\pm1\}=SO(5).
\eeq
This shows that the restriction imposed by the UV quotient $\Gamma_G$ also appears in the IR.

To understand the constraints in terms of branches, we can use
\beq
    \Spin(10)\supset (\Spin(5)\times\Spin(5)) / \mathbb{Z}_{2}^{\rm diag},
\eeq
to get the branching $\mathbf{16}\longrightarrow(\mathbf4,\mathbf4)$.
Restricting further to the first $\Spin(5)$ factor gives\footnote{
The notation $(\mathbf4,\mathbf4)$ denotes the tensor-product space $S_A\otimes S_B$, where $S_A$ and $S_B$ are the four-dimensional complex spinor spaces of the two $\operatorname{Spin}(5)$ factors. Restricting to the first factor means that only elements $(g,1)$ act,
through $R_A(g)\otimes\mathbf1_{S_B}$. It does not discard the second vector space. Choosing a basis $b_1,\ldots,b_4$ of $S_B$, any vector can be written as
\beq
    \Psi=\sum_{a=1}^{4}\psi_a\otimes b_a
    \quad\longmapsto\quad
    \sum_{a=1}^{4}R_A(g)\psi_a\otimes b_a,
    \qquad \psi_a\in S_A.
\eeq
Thus each subspace $S_A\otimes\mathbb C b_a$ is invariant under the first factor and transforms as its spinor $\mathbf4$. Consequently,
\beq
    \left.(\mathbf4,\mathbf4)\right|_{\operatorname{Spin}(5)_A}
    \simeq
    \mathbf4\oplus\mathbf4\oplus\mathbf4\oplus\mathbf4.
\eeq
The second spinor space therefore becomes a \emph{multiplicity space}: its dimension counts the number of copies of the first spinor. More generally, restricting $V_A\otimes V_B$ to the first group gives $\dim_{\mathbb C}V_B$ copies of $V_A$.
}
\beq
    \mathbf{16}
    \longrightarrow
    \mathbf4\oplus\mathbf4\oplus\mathbf4\oplus\mathbf4.
\eeq

The $\text{Spin}(5)$ spinor representation $\BV{4}$ is odd under the central element $-1$, so none of the four branches descends to $SO(5)$. This illustrates that rank reduction does not necessarily remove the UV obstruction.

\paragraph{Example 4. $\mathfrak{su}(3)\longrightarrow\mathfrak{su}(2)$  (Rank-reducing semisimple and $\Gamma_H = 1$)} \mbox{}

Take the UV group to be $G=PSU(3)=SU(3)/\mathbb Z_3$ and the standard block embedding $\mathfrak{su}(3)\longrightarrow\mathfrak{su}(2)$, with
\beq
    A \in SU(2), \quad  A\longmapsto
    \begin{pmatrix}
        A&0\\
        0&1
    \end{pmatrix}.
\eeq
Here $\widetilde H =SU(2)$ and $\Gamma_{0}=1$. The nontrivial $SU(3)$ center elements do not lie in the embedded $SU(2)$ because the lower-right entry is always one. Therefore
\beq
    \Gamma_H=1, \qquad \reviewedit{H}=SU(2).
\eeq
Although the $\mathbf3$ is forbidden as a representation of $PSU(3)$, both branches of  $\mathbf3\longrightarrow\mathbf2\oplus\mathbf1$ are allowed representations of the IR $SU(2)$. While $\mathbf2$ of $SU(2)$ can not descend from $\mathbf3$ of $PSU(3)$, it can nevertheless come from, e.g. $\BV{10} \rightarrow \BV{4} \oplus \BV{3} \oplus \BV{2} \oplus \BV{1}$.

\paragraph{Example 5. $\mathfrak{su}(4) \longrightarrow \mathfrak{su}(2)\oplus\mathfrak u(1)$ (Rank-reducing example with $U(1)$ and $\Gamma_H \neq 1$)} \mbox{}

As our final example consider
\beq
    G=SU(4)/\mathbb Z_2,
    \qquad
    \Gamma_G=\{\mathbf1_4,-\mathbf1_4\},
\eeq
and embed $\mathfrak{su}(2)\oplus\mathfrak u(1) \subset \mathfrak{su}(4)$ through
\beq
    \widetilde{\Phi}  (A,z) =
    \begin{pmatrix}
        zA&0\\
        0&z^{-1}\mathbf1_2
    \end{pmatrix}. \label{Example:SU2U1EmbeddingSU4}
\eeq
With this normalization the map is injective, so $\Gamma_{0}=1$. However, in this case we have
\beq
    \widetilde{\Phi}  (\mathbf1_2,-1) = -\mathbf1_4.
\eeq
This means 
\beq
    \Gamma_H\simeq\mathbb Z_2, \qquad \Gamma_{\rm tot} = \{(\mathbf1_2,1),(\mathbf1_2,-1)\}.
\eeq
That is, the UV global structure survives in the IR and constrains the possible representations. Explicitly, the fundamental branches as
\beq
    \mathbf4 \longrightarrow \mathbf2_{+1} \oplus \mathbf1_{-1} \oplus \mathbf1_{-1}.
\eeq
The nontrivial element $(\mathbf1_2,-1)$ acts by $-1$ on all three
branches, so every branch remains forbidden.

\subsection{Detecting the descendable UV centers} 
\label{sec:Detecting_the_Descendable_UV_Centers}

In Section~\ref{sec:UVGlobalStructureandSmithDecomposition}, we calculated how a nontrivial UV global structure $\Gamma_G$ affects the IR global structure by constructing the corresponding filter matrix $M_{\mathfrak g}$ and then performing the Smith decomposition of $PSM_{\mathfrak g}$. This procedure determines the total quotient group $\Gamma_{\mathrm{tot}}$ defining the IR gauge group.

Although this method computes $\Gamma_{\mathrm{tot}}$ for a given $\Gamma_G$, the calculation alone does not make transparent why the additional quotient $\Gamma_{\mathrm{tot}}/\Gamma_0$ is nontrivial for some choices of $\Gamma_G$. At the group level, this was explained by Eq.~\eqref{eq:LieGroupSSBPattern}, which states that
\begin{equation}
    \frac{\Gamma_{\mathrm{tot}}}{\Gamma_0}
    \cong \Gamma_G \cap H_0.
\end{equation}
Thus, the additional quotient is nontrivial precisely when $\Gamma_G$ has a nontrivial intersection with $H_0$. In this section, we give a corresponding weight-lattice explanation. Throughout, we identify $H_0$ with its embedded image in $\widetilde G$.

\begin{tcolorbox}[breakable]
    \underline{\textbf{The Kernel of $P$ and the Descent of the UV
    Global Structure}}

The notation in this subsection follows the convention of the preceding Smith analysis: $n$ and $m$ denote UV and IR ranks, and $\nu$ and $\mu$ denote UV and IR weights.
Consider a Lie algebra SSB pattern $\mathfrak g\rightarrow\mathfrak h$, where $\mathfrak g$ is compact semisimple of rank $n$, and $\mathfrak h$ is compact reductive of rank $m\leq n$, so that $U(1)$ factors are allowed. Let $\widetilde G$ be the simply connected compact group associated with $\mathfrak g$, and let $H_0\subseteq\widetilde G$ be the closed connected subgroup specified by the embedding.

$\quad$ Choose compatible maximal tori $T_H\subseteq H_0$ and $T_G\subseteq\widetilde G$, with $T_H\subseteq T_G$. Let $P$ be the $m\times n$ projection matrix of rank $m$. Here $P$ represents restriction of weights on the full UV weight lattice, written in fundamental-weight coordinates, with integral weight and charge coordinates on the IR side. In particular, any $U(1)$ charge normalizations are fixed so that $P$ is an integer matrix.

$\quad$ Write its Smith decomposition as
    \begin{equation}
P=VDU^{-1}, \qquad U\in GL(n,\mathbb Z), \qquad V\in GL(m,\mathbb Z),
    \end{equation}
    where $D$ is a rectangular diagonal matrix with a zero block of the form
    \begin{equation}
D= \left( \operatorname{diag}(d_1,\ldots,d_m) \;\middle|\; 0_{m\times (n-m)} \right), \qquad d_a>0.
    \end{equation}
Here, $\operatorname{diag}(d_1,\ldots,d_m)$ is the $m \times m$ matrix with entries $d_1, \cdots , d_m$ on the diagonal and zeros elsewhere, and $0_{m\times (n-m)}$ is an $m \times (n-m)$ zero matrix. The vertical line appearing in the above equation merely separates the two blocks. Now, denote the last $n-m$ columns of $U$ by $u_1,\ldots,u_{n-m}$.
Then a central element $z_G\in Z(\widetilde G)$ belongs to $H_0$ if and only if every $u_i$, $i=1,\ldots,n-m$, is neutral under $z_G$:
    \begin{equation}
        z_G\in H_0
        \quad\Longleftrightarrow\quad
        \chi_{u_i}(z_G)=1
        \quad\text{for all }i=1,\ldots,n-m.
    \end{equation}
Here $\chi_\nu:T_G\rightarrow U(1)$ is the torus character (the phase under a general torus transformation), associated with an integral UV weight $\nu$. Neutrality means that its value on the specified central element is unity.
\end{tcolorbox}

Recall that in Section~\ref{SmithDecompositionGlobalStructure}, we referred to $u_1,\ldots,u_{n-m}$ as the kernel weights of $P$, since $Pu_i=0$. More precisely, they form an integer basis of the kernel lattice
\begin{equation}
K\equiv\ker_{\mathbb Z}P = \bigoplus_{i=1}^{n-m}\mathbb Z u_i.
\end{equation}
They are therefore UV weights whose restrictions to the IR Cartan subalgebra vanish. This is a statement about weights, and does not by itself imply that a state carrying such a weight is an $H_0$ singlet.\footnote{The condition $Pu_i=0$ means that a state of UV weight $u_i$ has zero charge under every unbroken Cartan generator. It can nevertheless belong to a nontrivial $H_0$ multiplet, since the unbroken raising and lowering operators may connect it to other states. For example, the $m=0$ component of an $SU(2)$ triplet has zero Cartan charge, whereas an $SU(2)$ singlet has $j=0$.}

For any IR weight $\mu$, suppose that a UV weight $\nu$ satisfies $P\nu=\mu$. Then $P(\nu+u)=\mu$ for every $u\in K$. Conversely, any other integral UV weight $\nu'$ satisfying $P\nu'=\mu$ differs from $\nu$ by an element of $K$. Thus, the complete set of integral UV lifts of $\mu$ is
\begin{equation}
\left\{ \nu+\sum_{i=1}^{n-m}k_i u_i \;\middle|\; k_i\in\mathbb Z \right\}.
\end{equation}
These are weights in the UV weight lattice; they need not all occur in any one fixed UV representation.

One can understand the role of these kernel weights by recalling that an IR weight $\mu$ is allowed by the global form of $H_0$ if and only if it has an integral UV lift $\nu$ satisfying $P\nu=\mu$. Here, ``allowed weights'' refers to all Cartan-charge vectors compatible with the global form of the gauge group, without imposing a highest-weight condition.\footnote{ Mathematically, these weights form the character lattice of the maximal torus. This lattice records the full Cartan quantum numbers, rather than only the center charges. For example, the $SU(2)$ triplet has weights $2\omega$, $0$, and $-2\omega$, where $\omega$ is the fundamental weight. All three are allowed weights and have trivial center charge, but only $2\omega$ is the highest weight of the triplet. } If the UV gauge group is instead $G=\widetilde G/\Gamma_G$, an allowed UV weight must additionally be neutral under every element of $\Gamma_G$. Accordingly, $\mu$ is allowed by the inherited IR group $H=H_0/(\Gamma_G\cap H_0)$ if and only if there exists an integral UV weight $\nu'$ satisfying both
\begin{equation}
P\nu'=\mu, \qquad \chi_{\nu'}(\gamma)=1 \quad\text{for every }\gamma\in\Gamma_G.
\end{equation}
These lifting statements express the following fact: any Cartan-charge assignment compatible with the IR group can be completed to a Cartan-charge assignment compatible with the UV group. For the embedding $H_0\subseteq\widetilde G$, this means that every allowed IR weight $\mu$ has an integral UV lift $\nu$ satisfying $P\nu=\mu$. After taking the UV quotient, the same statement applies to the physical groups $H\subseteq G$: if $\mu$ is allowed by $H$, its lift $\nu$ can be chosen to be neutral under every element of $\Gamma_G$.\footnote{ Mathematically, every character of a subtorus extends to a character of the ambient torus. A character specifies the phase acquired by a state under the corresponding Cartan transformations. Extension therefore means choosing UV Cartan charges that reproduce the prescribed IR phases upon restriction. Before the UV quotient, the relevant inclusion is $T_H\subseteq T_G$. After the quotient, it is the induced inclusion $T_H/\Gamma_H\subseteq T_G/\Gamma_G$, where $\Gamma_H=\Gamma_G\cap H_0$. }

Suppose that an initial lift $\nu$ is not neutral under $\Gamma_G$. All other lifts have the form $\nu'=\nu+u$, with $u\in K$. If every kernel weight $u_i$ is neutral under every element of $\Gamma_G$, then
\begin{equation}
\chi_{\nu+u}(\gamma) = \chi_\nu(\gamma)\chi_u(\gamma) = \chi_\nu(\gamma), \qquad u\in K,\quad \gamma\in\Gamma_G.
\end{equation}
Every lift therefore has the same $\Gamma_G$ character as $\nu$, and no lift satisfies both conditions above. Consequently, $\mu$ is allowed by $H_0$ but forbidden by $H$. This shows that the additional quotient imposes a nontrivial restriction on $\mu$. For a general $\Gamma_G$, the theorem determines which elements survive by testing neutrality under each element separately.

We now prove the claim. Suppose first that $z_G\in Z(\widetilde G)\cap H_0$. Writing the embedding explicitly as $\Phi:H_0\hookrightarrow\widetilde G$, there is an element $z_H\in H_0$ such that $\Phi(z_H)=z_G$. Since $z_G$ is central in $\widetilde G$ and $\Phi$ is injective, $z_H$ is central in $H_0$. It therefore belongs to the maximal torus $T_H$. Restriction of characters gives
\begin{equation}
\chi_{u_i}\bigl(\Phi(z_H)\bigr)=\chi^{H}_{Pu_i}(z_H)=\chi^{H}_{0}(z_H)=1,
\end{equation}
where $\chi^{H}_{Pu_i}$ denotes the corresponding character of $T_H$. Thus every kernel weight $u_i$ is neutral under this $z_G$. In particular, the kernel weights are neutral under every element of $\Gamma_G\cap H_0$. This proves one direction.

For the converse, choose maximal tori $T_H$ and $T_G$ such that $\Phi(T_H)\subseteq T_G$, and define
\begin{equation}
A_K \equiv \left\{ t\in T_G \;\middle|\; \chi_{u_i}(t)=1 \text{ for all }i=1,\ldots,n-m \right\}.
\end{equation}
Since $Pu_i=0$, every element of $\Phi(T_H)$ acts trivially on every kernel weight, so $\Phi(T_H)\subseteq A_K$.

To conclude that these groups are equal, it is necessary to establish that $A_K$ is connected. A dimension count alone would not exclude additional disconnected components. This is where the integral Smith basis is essential. Let $b_1,\ldots,b_m$ denote the first $m$ columns of $U$. Since $U$ is unimodular, the full set $b_1,\ldots,b_m,u_1,\ldots,u_{n-m}$ is an integer basis of the UV weight lattice. The corresponding characters therefore provide coordinates on the entire torus:
\begin{equation}
t\longmapsto \bigl( \chi_{b_1}(t),\ldots,\chi_{b_m}(t), \chi_{u_1}(t),\ldots,\chi_{u_{n-m}}(t) \bigr) \in U(1)^n.
\end{equation}
In these coordinates, $A_K$ is precisely
\begin{equation}
    U(1)^m\times\{1\}^{n-m}.
\end{equation}
It is therefore a connected $m$-dimensional torus. Since $\Phi(T_H)$ is also an $m$-dimensional torus contained in $A_K$, we obtain
\begin{equation}
    A_K=\Phi(T_H).
\end{equation}
Every central element of $\widetilde G$ belongs to $T_G$. Hence, if $z_G\in Z(\widetilde G)$ is neutral on all the kernel weights, then $z_G\in A_K=\Phi(T_H)$ and therefore $z_G\in H_0$. This proves the converse.

In particular, the subgroup inherited from a chosen UV quotient is
\begin{equation}
\Gamma_H = \left\{ \gamma\in\Gamma_G \;\middle|\; \chi_{u_i}(\gamma)=1 \text{ for all }i=1,\ldots,n-m \right\}.
\end{equation}

This result also admits an interpretation in terms of branching rules, following the all-or-none rule \eqref{Theorem:All-or-none-rule}. For the following argument, assume that every kernel weight is neutral under the full subgroup $\Gamma_G$. Consider an irreducible representation $R_V$ of $\widetilde G$, with branching rule
\begin{equation}
R_V|_{H_0} \cong R_{V_1}\oplus\cdots\oplus R_{V_\ell}.
\end{equation}
If $\nu$ is a weight of $R_V$ and $\mu=P\nu$, then at least one branch $R_{V_k}$ contains $\mu$ as a weight.

Suppose that $R_V$ does not descend to a representation of $G$. Since all weights of an irreducible $\widetilde G$-representation have the same central character, $\nu$ is not neutral under $\Gamma_G$. We may then ask whether another representation $R_{V'}$, which does descend to $G$, could contain the same $H_0$-representation $R_{V_k}$ in its restriction.

If it did, $R_{V'}$ would contain a weight $\nu'$ satisfying $P\nu'=\mu$. Such a weight must have the form $\nu'=\nu+u$, with $u\in K$. Under the stated neutrality assumption on the kernel weights, $\nu'$ has the same nontrivial $\Gamma_G$ character as $\nu$. This contradicts the requirement that every weight of a $G$-representation be neutral under $\Gamma_G$.

The same argument applies to a weight in each branch of $R_V$. Thus, none of these branches descends to a representation of $H$. As explained in Section~\ref{Section:ConstraintsonIRRepGS}, this is the case in which
\begin{equation}
    \Gamma_G\cap H_0=\Gamma_G.
\end{equation}
Without the assumption of neutrality under the full $\Gamma_G$, the obstruction is instead determined by the restriction of the UV central character to $\Gamma_H=\Gamma_G\cap H_0$.

Equal-rank breaking is a special case of the theorem. If $n=m$, then $P$ has trivial kernel, so the neutrality condition on the kernel weights is vacuous. It follows that $\Gamma_G\cap H_0=\Gamma_G$ for every $\Gamma_G\subseteq Z(\widetilde G)$.\footnote{Notice that this conclusion concerns the additional quotient inherited from the UV theory; it does not imply that the original embedding quotient $\Gamma_0$ is trivial.} In the rest of this section, we present a few examples to illustrate the point.

\paragraph{Example 1.
$\mathfrak{so}(10)\rightarrow\mathfrak{su}(5)$} \mbox
 
Using the projection matrix \eqref{eq:SO10SU5ProjectionMatrix} and its Smith decomposition \eqref{SmithDecompositionSO10SU5}, the integer kernel is generated by
\begin{equation}
    u=[-1,1,-1,0,1].
\end{equation}
Its charge under the $\mathbb Z_4$ center of $\operatorname{Spin}(10)$ is $3$. Here we use the center-generator convention in which the charge of a Dynkin-label vector is $c([a_1,\ldots,a_5]) =2a_1+2a_3+a_4+3a_5\pmod 4$ (see Table~\ref{tab:CongruencyVectorTable} for the relevant congruence vector). If $z$ generates this center, then
\begin{equation}
\chi_u(z^a) = \exp\left(\frac{2\pi i\,3a}{4}\right) = 1 \quad\Longleftrightarrow\quad a\equiv0\pmod4.
\end{equation}
Thus, the center has trivial intersection with the embedded $SU(5)$:
\begin{equation}
    Z\bigl(\operatorname{Spin}(10)\bigr)\cap SU(5)=\{1\}.
\end{equation}
At the level of connected unbroken groups, we therefore obtain
\begin{equation}
    \operatorname{Spin}(10)\rightarrow SU(5),
    \qquad
    SO(10)\rightarrow SU(5),
    \qquad
    \frac{SO(10)}{\mathbb Z_2}\rightarrow SU(5).
\end{equation}
This agrees with the analysis of the same example in Sections~\ref{sec:UVIRGSCorrelation} and~\ref{sec:UVGlobalStructureandSmithDecomposition}.

The branching rules illustrate this result. Suppose that we wish to obtain the fundamental representation $\mathbf5$ of $\mathfrak{su}(5)$ by restricting a UV representation. Since $\mathbf{10}\rightarrow\mathbf5\oplus\overline{\mathbf5}$, the vector representation $\mathbf{10}$ provides one such possibility. In the conventions of the projection matrix above, the highest weight $\mu=[1,0,0,0]$ of $\mathbf5$ is the image of the highest weight $\nu=[1,0,0,0,0]$ of $\mathbf{10}$: $P\nu=\mu$. All integral UV lifts of $\mu$ have the form
\begin{equation}
    [1,0,0,0,0]+k[-1,1,-1,0,1], \qquad k\in\mathbb Z.
    \label{Example:UVWeightParametrization}
\end{equation}

The $\mathbf{10}$ has center charge $2$ under $Z(\operatorname{Spin}(10))\cong\mathbb Z_4$ and therefore does not descend to $\operatorname{Spin}(10)/\mathbb Z_4$. Nevertheless, $\mathbf5$ remains an allowed representation of the inherited $SU(5)$ subgroup. It can, for example, occur in the restriction of the center-neutral representation $\mathbf{210}$,\footnote{Here $\mathbf{210}=\bigwedge^4\mathbf{10}$ is the totally antisymmetric four-index tensor representation of $\operatorname{Spin}(10)$. It has $\binom{10}{4}=210$ independent components and Dynkin label $[0,0,0,1,1]$.} whose branching rule is \cite{LieART2}
\begin{equation}
\begin{aligned}
    \mathbf{210}\rightarrow{}&
    \mathbf1\oplus\mathbf5\oplus\overline{\mathbf5}
    \oplus\mathbf{10}\oplus\overline{\mathbf{10}}
    \oplus\mathbf{24} \oplus\mathbf{40}\oplus\overline{\mathbf{40}}
    \oplus\mathbf{75}.
\end{aligned}
\end{equation}

At the level of weights, this is illustrated by the weight
\begin{equation}
    [-1,2,-2,0,2]=\nu+2u
\end{equation}
of $\mathbf{210}$, corresponding to $k=2$ in
Eq.~\eqref{Example:UVWeightParametrization}.
Its projection is still $\mu$, while its center charge is
\begin{equation}
    c(\nu+2u)=2+2\cdot3\equiv0\pmod4.
\end{equation}

The displayed branching rule establishes the occurrence of the $\mathbf5$ summand; the existence of a weight projecting to its highest weight would not, by itself, establish that summand. One can also see the summand directly from
\begin{equation}
\left.\bigwedge\nolimits^4\mathbf{10}\right|_{SU(5)} = \bigwedge\nolimits^4\left(\mathbf5\oplus\overline{\mathbf5}\right) \supset \bigwedge\nolimits^4\overline{\mathbf5}\cong\mathbf5.
\end{equation}

More generally,
\begin{equation}
    c(\nu+ku)=2+3k\pmod4.
\end{equation}
Because the kernel charge $3$ generates $\mathbb Z_4$, adding integer multiples of $u$ allows every UV center charge to be realized without changing the projected IR weight. The relevant property is that the kernel charge generates the full charge group, not merely that it is nonzero.

\paragraph{Example 2.
$\mathfrak{su}(4)\rightarrow
\mathfrak{su}(2)\oplus\mathfrak{u}(1)$} \mbox{}

From the embedding map
\eqref{Example:SU2U1EmbeddingSU4}, the projection matrix is
    \begin{equation}
        P = \left[ 
            \begin{matrix}
                1 & 0 & 0 \\ 
                1 & 2 & 1 
            \end{matrix}
        \right] \, .
    \end{equation}
Its Smith decomposition is specified by
    \begin{equation}
        V^{-1} = \left[ 
            \begin{matrix}
                1 & 0 \\ 
                -1 & 1 
            \end{matrix}
        \right], \quad D = \left[ 
            \begin{matrix}
                1 & 0 & 0 \\ 
                0 & 1 & 0 
            \end{matrix}
        \right], \quad U = \left[ 
            \begin{matrix}
                1 & 0 & 0 \\ 
                0 & 0 & -1\\ 
                0 & 1 & 2 
            \end{matrix}
        \right],
    \end{equation}
which satisfy $V^{-1}PU=D$.
Hence, the integer kernel is generated by
\begin{equation}
    u=[0,-1,2].
\end{equation}
For the conventional $SU(4)$ center charge
$c([a_1,a_2,a_3])=a_1+2a_2+3a_3\pmod4$, we find
\begin{equation}
    c(u)=0-2+6=4\equiv0\pmod4.
\end{equation}
The kernel weight is therefore neutral under the full
$\mathbb Z_4$ center of $SU(4)$.
The theorem implies that this entire center lies in the
embedded subgroup $H_0\cong SU(2)\times U(1)$.
In particular, if $\Gamma_G\cong\mathbb Z_2$, then
$\Gamma_H\cong\mathbb Z_2$ as well.

The kernel-neutrality test by itself identifies which UV central elements belong to $H_0$, but does not specify their components in the chosen $SU(2)\times U(1)$ presentation. That information can be obtained from the explicit embedding map, or from the full projection matrix together with the UV center-charge formula, for example through the procedure in Section~\ref{sec:UVGlobalStructureandSmithDecomposition}.

In the last example one can already infer the direction of the quotient from $P$: if $b=a_1$ and $q=a_1+2a_2+a_3$, the UV charge satisfies $c\equiv 2b-q\pmod4$. Hence the generator $iI_4$ acts as $(-1)^b e^{-i\pi q/2}$, and its square acts as $(-1)^q$. The inherited order-two quotient is $\langle(I_2,-1)\rangle$ acting only on the $U(1)$ factor, and requires even $q$ in the original normalization.

\section{Implications of the Global Structure on Topological Defects}\label{sec:DefectsGlobalStructure}

Let $G$ be a compact UV gauge group, and $H$ be its compact subgroup. We assume that both $G$ and $H$ are connected, i.e.~$\pi_0 (G)=0$ and $\pi_0 (H) = 0$. %
Suppose that $G$ is spontaneously broken down to $H$ by a vev of a scalar field.
Depending on the topology of the vacuum manifold $G/H$, such a breaking can produce solitonic configurations of gauge and scalar fields, which are collectively called \emph{topological defects}. (See \cite{Vilenkin2000} for a comprehensive review.) In this section, we discuss implications of the global structure on the physics of topological defects. A comprehensive account of this question, effects of both global structure and the topological field theory sector on defects, and the possibility of reconstructing this discrete information from defect observables, from the perspective of homotopy groups and their exact sequence, will be presented in \cite{GSreviewBrennanHongLES}. 

Topological defects carry \emph{topological charges}. For a defect with an $n$-dimensional worldvolume in $d$-dimensional spacetime, the asymptotic Higgs configuration on a transverse linking sphere $S^{d-n-1}$ defines a homotopy class in $\pi_{d-n-1}(G/H)$ (with a choice of basepoint for based charges). The corresponding charge sectors need not imply an exact higher-form symmetry: dynamical endpoints and other processes may violate the associated conservation law.
Examples in 4-dimensional spacetime include:

    \begin{itemize}
        \item A magnetic monopole is supported on a 1-dimensional curve, so its topological charge is classified by $\pi_{2}(G/H)$.
        
        \item A cosmic string is supported on a 2-dimensional surface, so its topological charge is classified by $\pi_{1}(G/H)$. 
        
        \item A domain wall is supported on a $3$-dimensional volume, so its topological charge is classified by $\pi_{0}(G/H)$. 
    \end{itemize}

In this section, we discuss how the spectrum of these dynamical topological defects depends on the existence of the global structure in UV and IR.
The conclusion of this subsection is as follows: 
    \begin{tcolorbox}[breakable]
    \underline{\textbf{Global structure and topological defects }} 
    
        Let $\mathfrak{g} \rightarrow \mathfrak{h}$ be the Lie algebra SSB pattern, and let $\widetilde{G}$ and $\widetilde{H}$ be the universal covering groups of compact semisimple Lie algebras $\mathfrak{g}$ and $\mathfrak{h}$, respectively. 
        Provided that both UV and IR gauge groups are connected, the topological charge spectrum is as follows: 
            \begin{enumerate}[label=(\arabic*)]
                \item The topological defects associated to the Lie group SSB pattern $\widetilde{G} \rightarrow H_{0} = \widetilde{H} / \reviewedit{\Gamma_0}$ are as follows: 
                    \begin{equation}
                        \pi_{2}(\widetilde{G} / H_{0}) \cong \Gamma_{0}, \qquad \pi_{1}(\widetilde{G} / H_{0}) \cong 0, \qquad \pi_{0}(\widetilde{G} / H_{0}) \cong 0. 
                    \end{equation}
                    Therefore, the monopole spectrum is nontrivial if there is some part of the IR global structure that has no UV origin.
                \item The topological defect spectrum associated to the Lie group SSB pattern $G = \widetilde{G} / \Gamma_{G} \rightarrow H = \widetilde{H} / \Gamma_{\text{tot}}$ 
                is as follows: 
                    \begin{equation}
                        \pi_{2}(G / H) \cong \Gamma_{0}, \qquad \pi_{1}(G/H) \cong \Gamma_{G} / (\Gamma_{G} \cap H_{0}), \qquad \pi_{0}(G / H) \cong 0. 
                    \end{equation}
                Hence, the cosmic string charge spectrum is nontrivial if there is a UV global structure that does not descend to the IR. Note that the monopole spectrum has not been affected by the presence of UV global structure, while we get a trivial domain wall spectrum since we assumed connected $G$.
            \end{enumerate}
    Here, we assumed that both $\mathfrak{g}$ and $\mathfrak{h}$ do not contain any $\mathfrak{u}(1)$ factors. One can deal with cases when either $\mathfrak{g}$ or $\mathfrak{h}$ contains $\mathfrak{u}(1)$ factors, but one needs to be cautious. 
    \end{tcolorbox}

In this section, we calculate the topological charge spectra associated to homotopy groups, mainly using the long exact sequence as a tool.
Readers who are not familiar with the long exact sequence of homotopy groups are advised to read Appendix \ref{Appendix:LESofHomotopyGroups}, which summarizes some basic facts about them.
We start by providing a formal derivation of our general statements given above and then examine various examples to illustrate the method.

\paragraph{Long exact sequence of homotopy groups.} We begin with the general result of the long exact sequence for homotopy groups
\begin{equation}
\cdots \to \pi_{n}(H) \to \pi_{n}(G) \to \pi_n(G/H) \to \pi_{n-1}(H) \to \pi_{n-1}(G) \to \cdots \, . 
\end{equation}

To extract the effect of global structures of the UV and IR, we make other topological properties of the UV and IR gauge groups be trivial; we require both $G$ and $H$ to be connected, i.e. to have no discrete factors. Then we will have\footnote{Here, $\pi_{2}(G) \cong 0 $ holds whenever $G$ is a finite-dimensional Lie group. See \cite{Milnor1969} for a detailed exposition on this.} 
    \begin{equation}
        \pi_{2}(G) \cong 0 \,, \qquad \pi_{2}(H) \cong 0 \,, \qquad \pi_{0}(H) \cong 0 \,, \qquad \pi_{0}(G) \cong 0 \,. 
    \end{equation}
\par Under this assumption, the long exact sequence can be simplified: 
    \begin{equation}
        \begin{tikzcd}[column sep=1em]
            \cdots \arrow[r] & \pi_{2}(G) \arrow[d, equal] \arrow[r] & \pi_{2}(G/H) \arrow[r] & \pi_{1}(H) \arrow[r, "f_{1}"] & \pi_{1}(G) \arrow[r] & \pi_{1}(G/H) \arrow[r] & \pi_{0}(H) \arrow[d, equal] \arrow[r] & \cdots \\ 
             & 0 & & & & & 0 & 
        \end{tikzcd} \label{eq:LongExactSequenceofHomotopyGroupsShort}
    \end{equation}

Since this sequence is exact, by definition 
    \begin{equation}
        \pi_{2}(G/H) \cong \text{Ker}(f_{1}) \,, \qquad \pi_{1}(G/H) \cong \pi_{1}(G) / \text{Im}(f_{1})\, . \label{eq:HomotopyGroupsCalculation} 
    \end{equation}
Therefore, the definition of the map $f_{1}: \pi_{1}(H) \rightarrow \pi_{1}(G)$ alone determines both $\pi_{1}(G/H)$ and $\pi_{2}(G/H)$. 

The map $f_{1}: \pi_{1}(H) \rightarrow \pi_{1}(G)$ is induced from the embedding map $\Phi: H \hookrightarrow G$; if $\gamma_{H}$ is a loop of $H$ based at the identity element $1_{H}$ of $H$, we define $f_{1}$ by 
    \begin{equation}
        f_{1}(\gamma_{H}) = \Phi \circ \gamma_{H} \, . 
    \end{equation}
That is, $f_{1}$ sends a loop $\gamma_{H}$ of $H$ to $G$, by mapping each point on $\gamma_{H}$ to $G$ by using $\Phi$. 

Since $H$ can be regarded as $\widetilde{H}$ with $\Gamma_{\text{tot}}$ quotiented out, a loop $\ell_{H}$ based at $1_{H}$ of $H$ lifts uniquely to a curve $\gamma_{\widetilde{H}}$ in $\widetilde{H}$ starting at $1_{\widetilde{H}}$ and ending at a point in $\Gamma_{\text{tot}}$. 
Now consider two loops $\ell_{H, 1}$ and $\ell_{H, 2}$, which correspond to curves $\tilde{\gamma}_{H, 1}$ and $\tilde{\gamma}_{H, 2}$ starting at $1_{H}$ and ending at $z_{1}$, $z_{2} \in \Gamma_{\text{tot}}$, respectively. 

Unless $z_{1} = z_{2}$, one cannot continuously deform these two curves into each other with basepoint fixed.
Conversely, two lifted curves with the same endpoint are homotopic with the endpoints fixed, because $ \widetilde{H}$ is simply connected.
Thus, each element $z_{H} \in \Gamma_{\text{tot}}$ labels a homotopy class in $\pi_{1}(H)$. In this context, the map $f_{1}: \pi_{1}(H) \rightarrow \pi_{1}(G)$ can be understood as a map with restriction of the domain $\widetilde{\Phi} \vert_{\Gamma_{\rm tot}} : \Gamma_{\text{tot}} \rightarrow \Gamma_{G}$ denoted here simply by $ \widetilde{\Phi}$. 

Using the discussions in Sections \ref{sec:SimplyConnectedUVGaugeGroup} and \ref{sec:UVIRGSCorrelation}, it follows that $\text{Ker}(\widetilde{\Phi}) = \Gamma_{0}$ and $\text{Im}(\widetilde{\Phi}) \cong \Gamma_{\text{tot}} / \Gamma_{0}$, which is equivalent to $\Gamma_{G} \cap H_{0}$. Therefore, Eq.\,\eqref{eq:HomotopyGroupsCalculation} reads 
    \begin{equation}
        \pi_{2}(G/H) \cong \Gamma_{0} \,, \qquad \pi_{1}(G/H) \cong \Gamma_{G} / (\Gamma_{G} \cap H_{0}) \,. \label{eq:TopologicalDefectsSpectra}
    \end{equation}
Note that $\pi_{2}(G/H)$ is the same regardless of the choice of $\Gamma_{G}$, whereas $\pi_{1}(G/H)$ is nontrivial precisely when some element of $\Gamma_G$ lies outside $H_{0}$. Below, we present a few examples to illustrate the point.

\paragraph{Example 1. $\mathfrak{su} (3) \rightarrow \mathfrak{su} (2)$}
\mbox{}

Let us consider $\widetilde{G} = SU(3)$ and $H_{0} = SO(3) \cong SU(2) / \mathbb{Z}_{2}$, where the UV global structure does not descend to the IR. Here, $\Gamma_{0} = \mathbb{Z}_{2}$ and $\Gamma_{G} = 1$, so \eqref{eq:TopologicalDefectsSpectra} reads 
    \begin{equation}
        \pi_{2}(G/H) \cong \mathbb{Z}_{2} \, , \qquad \pi_{1}(G/H) \cong 0 \, , \qquad \pi_{0}(G/H) \cong 0 \, . 
    \end{equation}
Therefore, this breaking admits a nontrivial $\mathbb{Z}_{2}$ monopole charge sector, but no topologically protected string or wall sector associated with this connected coset. 

On the other hand, if we replace the UV gauge group with $G = SU(3) / \mathbb{Z}_{3}$, the IR gauge group is still $H = SO(3)$, so $\Gamma_{G} = \mathbb{Z}_{3}$, $\Gamma_{0} = \mathbb{Z}_{2}$ and $\Gamma_{\text{tot}} = \mathbb{Z}_{2}$. Hence, 
    \begin{equation}
        \pi_{2}(G/H) \cong \mathbb{Z}_{2} \,, \qquad \pi_{1}(G/H) \cong \mathbb{Z}_{3} \,, \qquad \pi_{0}(G/H) \cong 0 \,. 
    \end{equation}
Comparing these two, we see that modding out $\mathbb{Z}_{3}$ in the UV does not change the magnetic monopole spectrum $\pi_{2}(G/H)$, but only changes the cosmic string spectrum $\pi_{1}(G/H)$. 

\paragraph{Example 2. $\mathfrak{so}(10) \rightarrow \mathfrak{su}(2)_{L} \oplus \mathfrak{su}(2)_{R} \oplus \mathfrak{su}(4)$}
\mbox{}

Let us now discuss the situation, where all of the UV gauge group center descends down to the IR gauge group. One such example is $\mathfrak{so}(10) \rightarrow \mathfrak{so}(6) \oplus \mathfrak{so}(4)$. See \cite{Lazarides1980, Lazarides1980va, Kibble1982A} for discussion of the $\text{Spin}(10)$ GUT theory descending to the SM via the Pati-Salam model. Here, we discuss how the topological defect spectra depend on the UV global structure.

We first analyze the spectra of defects when the UV has a trivial global structure. In this case, $G = \text{Spin}(10)$ and $H = SU(2)_{L} \times SU(2)_{R} \times SU(4)/ \mathbb{Z}_{2}$. %
Therefore, $\Gamma_{G} = 1$, $\Gamma_{0} = \mathbb{Z}_{2}$. Here we assume that the displayed connected subgroup is the full unbroken subgroup. Hence, 
    \begin{equation}
        \pi_{2}(G/H) \cong \mathbb{Z}_{2} \, , \qquad \pi_{1}(G/H) \cong 0 \, , \qquad \pi_{0}(G/H) \cong 0 \, .  \label{TopologicalDefectsSpin10} 
    \end{equation}

If the UV global structure is $\mathbb{Z}_{2}$, then as discussed in Section \ref{sec:UVIRGSCorrelation}, $G = SO(10)$, and $H = SO(6) \times SO(4)$. Since $\Gamma_{G} \cong \mathbb{Z}_{2}$, $\Gamma_{0} \cong \mathbb{Z}_{2}$ and $\Gamma_{\text{tot}} \cong \mathbb{Z}_{2}\times \mathbb{Z}_{2}$, %
\eqref{eq:TopologicalDefectsSpectra} reads 

    \begin{equation}
        \pi_{2}(G/H) \cong \mathbb{Z}_{2} \,, \qquad \pi_{1}(G/H) \cong 0 \,, \qquad \pi_{0}(G/H) \cong 0 \,. 
    \end{equation}
If we compare this result with \eqref{TopologicalDefectsSpin10}, we observe that the spectrum is exactly the same, even though the global structure of the UV has changed. 

\section{Conclusion}\label{sec:ConclusionGlobalStructure}

In this paper, we have developed a systematic group-theoretic framework for determining the global structure of the connected IR gauge group in a spontaneously broken gauge theory. The essential input is the embedding of the unbroken Lie algebra into the UV Lie algebra, together with the global form of the UV gauge group and, when abelian factors are present, the appropriate charge normalization. The resulting IR global structure need not be determined by the unbroken Lie algebra alone, nor by the abstract UV quotient alone.

For a simply connected UV gauge group $\widetilde{G}$, we have shown how to determine the embedding-induced quotient $\Gamma_{0}$ from the kernel of the corresponding homomorphism $\widetilde{\Phi}:\widetilde{H}\to\widetilde{G}$. This quotient can arise from the kernel of an individual group factor or from overlaps of the images of several commuting factors. We have formulated equivalent methods in terms of center charges, the branching of faithful representations, and the Smith decomposition of the projection matrix. The latter provides a particularly practical approach: it determines not only the abstract quotient but also the congruence conditions on the allowed IR weights and, with the charge basis fixed, the explicit central identifications.

We have extended the analysis to a UV group $G=\widetilde{G}/\Gamma_{G}$. The additional IR quotient is precisely $\Gamma_{H}=\Gamma_{G}\cap H_{0}$, where $H_{0}=\widetilde{\Phi}(\widetilde{H})$ is the connected subgroup before the UV quotient is imposed. The total quotient $\Gamma_{\mathrm{tot}}=\widetilde{\Phi}^{-1}(\Gamma_{G})$ contains $\Gamma_{0}$ and satisfies $\Gamma_{\mathrm{tot}}/\Gamma_{0}\cong\Gamma_{H}$. This result can be implemented directly at the level of the weight lattice by restricting the UV lattice before projection. We have also shown that the integer kernel of the original projection matrix determines which elements of the UV center belong to $H_{0}$. These results enable one to distinguish the global information induced by the embedding itself from that inherited from the UV quotient.

One physical implication is a set of restrictions on the quantum numbers of possible IR particles. In particular, Schur's lemma leads to the all-or-none rule: for a given UV irreducible representation of $\widetilde{G}$, either every branch or none of its branches is admitted by the inherited IR global structure. The entire UV quotient survives in an equal-rank breaking, whereas a rank-reducing breaking may remove part or all of this additional obstruction. This can be useful when examining possible matter embeddings and identifying low-energy representations that would rule out a given class of UV theories. We have also related the quotient data to the homotopy of the vacuum manifold. For the connected semisimple case, the embedding-induced kernel determines the monopole charge group, while UV quotient elements outside the connected unbroken subgroup determine the string charge group. The corresponding statements concern topological sectors; the dynamics and abundance of actual solitons require further information.

There are several directions in which this framework can be extended. First, disconnected unbroken groups supply topological-sector information not captured by a central quotient of the identity component. A systematic treatment of these data is the subject of the companion work~\cite{GSreviewTopologicalSectors}. Second, the long exact sequence of homotopy groups contains information beyond the individual charge groups, including which charges can be embedded, screened, or associated with junctions in successive stages of breaking. A natural inverse problem is to determine how much of the UV embedding and global form can be inferred from the spectra and relations of observed defects~\cite{GSreviewBrennanHongLES}. Third, it would be interesting to combine the lattice criteria developed here with the chiral spectrum, anomaly cancellation, Higgs dynamics, and gauge-coupling matching in a systematic survey of UV completions. In particular, finding globally admissible representations is a necessary but not sufficient condition for obtaining a realistic chiral SM spectrum. Fourth, combining the global-structure analysis with the full spectrum of line operators, generalized symmetries, and fractional topological sectors may reveal further observable distinctions between models that share the same low-energy gauge algebra. Fractionally charged particles, axion couplings and the cosmology of defect networks provide concrete settings in which to pursue this question.

The global structure of a gauge group is thus a possible carrier of information about the UV theory, although in general it does not determine the UV completion uniquely. The group-theoretic methods presented here provide a way of systematically determining that information for a given embedding and of identifying what may be lost along a symmetry-breaking chain. We hope that they will be useful in future investigations of the physical implications of global aspects of symmetry, in particle physics and in other systems with spontaneously broken symmetries.

\acknowledgments

The work of YG and SH is supported by the National Research Foundation of Korea (NRF) Grants RS-2023-00211732, RS-2024-00405629, RS-2026-25481264, and by the Samsung Science and Technology Foundation under Project Number SSTF-BA2302-05, and by the POSCO Science Fellowship of POSCO TJ Park Foundation. The work of YG and SH is further supported by the grant for the ``KAIST-KIAS Joint Research Program'' funded by the Korea Advanced Institute of Science and Technology and the Korea Institute for Advanced Study (N11260058). The work of SH is further supported by The Ewon Assistant Professorship at KAIST. LTW acknowledges the support from the
Department of Energy grant DE-SC0009924. \\
In preparing this manuscript, we used ChatGPT (OpenAI) to assist with language editing, improve the pedagogical presentation of group-theoretic material, and cross-check certain technical arguments. The authors take full responsibility for the scientific content and the final presentation of this work.

\appendix

\section{A Short Review of Group Theory and Representation Theory}\label{Appendix:RepresentationTheory}

In this appendix, we review the group-theoretic ingredients used in the main text, with particular emphasis on how information about a Lie-algebra embedding can be translated into the global form of a gauge group. We assume familiarity with the usual Lie-algebra description of gauge theories, but explain the additional notions needed to understand weight lattices, center charges, and the restriction of representations under symmetry breaking. Standard references for the mathematical background and group-theory conventions in particle physics include Refs.~\cite{Hall2015,Brocker1985,Georgi1974,Slansky1981,Yamatsu2015}. Further details of the projection matrices and Smith decomposition are given in Appendices~\ref{Appendix:ProjectionMatrix} and~\ref{app:SmithNormalFormAppendix}.
\subsection{Lie algebras, Lie groups, and their global forms}\label{app:review:groups}

A Lie group is a group that is also a smooth manifold, with smooth multiplication and inversion. Its Lie algebra describes the infinitesimal transformations around the identity element. Throughout the paper, we use the physics convention in which the generators $T^{a}$ of a compact Lie algebra are Hermitian in a unitary representation, so that group elements near the identity have the form $\exp(i\theta^{a}T^{a})$ for real $\theta^{a}$. The commutation relations take the form $[T^{a},T^{b}]=if^{ab}{}_{c}T^{c}$, where $f^{ab}{}_{c}$ are the structure constants. Strictly speaking, the mathematical real Lie algebra consists of anti-Hermitian generators $iT^{a}$; we use Hermitian generators and include the factor of $i$ in exponentials. For $SU(N)$, a common normalization in the defining representation is $\tr(T^{a}T^{b})=\delta^{ab}/2$. Such a normalization fixes coordinates on the algebra, but does not by itself determine the periods of the group elements.

A Lie subalgebra $\mathfrak{h}$ is a linear subspace closed under the commutator. An ideal $\mathfrak{i}$ of $\mathfrak{g}$ is a subalgebra satisfying $[\mathfrak{g},\mathfrak{i}]\subseteq\mathfrak{i}$. A simple Lie algebra is nonabelian and has no ideals other than $0$ and itself. A compact semisimple Lie algebra is a direct sum of compact simple algebras. More generally, the Lie algebra of a compact connected group is reductive: $\mathfrak{h}=\mathfrak{h}_{\rm ss}\oplus\mathfrak{u}(1)^{r}$, where $\mathfrak{h}_{\rm ss}$ denotes the semisimple part. The abelian factors commute with all other generators. The rank is the number of independent commuting Cartan generators, including the abelian generators. We count $\mathfrak{u}(1)$ factors in the rank even when, for brevity, we discuss them together with simple factors in the main text.

A group homomorphism $f:G_{1}\to G_{2}$ preserves multiplication. Its kernel is $\ker f=\{g\in G_{1}\mid f(g)=1\}$, and its image is $\im f=\{f(g)\mid g\in G_{1}\}$. The kernel is a normal subgroup, and the first isomorphism theorem gives $G_{1}/\ker f\cong\im f$. A normal subgroup $K$ is one invariant under conjugation by the whole group, so its cosets $gK$ form the quotient group $G_{1}/K$. In the quotient, $g$ and $gk$ ($k\in K$) describe the same group element. The center of a group, $Z(G)=\{z\in G\mid zg=gz\text{ for all }g\in G\}$, is in particular a normal subgroup. A discrete normal subgroup of a connected Lie group must be central: continuously conjugating one of its elements cannot move it to a different point of the discrete subgroup.

A connected group has a path connecting every element to the identity; a simply connected group has, in addition, no noncontractible loops. Every connected Lie group has a simply connected covering group with the same Lie algebra. For a compact semisimple algebra, the simply connected group $\widetilde{G}$ is compact, and every connected group with that algebra is obtained by taking $G=\widetilde{G}/\Gamma_{G}$ with $\Gamma_{G}\subseteq Z(\widetilde{G})$. For example, $SO(3)=SU(2)/\{\pm I_{2}\}$. The cover distinguishes the two $SU(2)$ elements that give the same rotation in three dimensions. The kernel of the universal covering map is isomorphic to the fundamental group $\pi_{1}(G)$; a loop in $G$ lifts to a path in $\widetilde{G}$ whose endpoint is in $\Gamma_G$ (see Appendix~\ref{Appendix:LESofHomotopyGroups}). The Lie algebra is insensitive to these discrete identifications. When the group is disconnected, its identity component $G^{\circ}$ does not exhaust its global data; the component group $\pi_{0}(G)=G/G^{\circ}$ and its action must also be specified. In this paper the symmetry-breaking arrows describe the connected unbroken subgroup, unless otherwise stated.

\paragraph{Abelian factors and compact covering groups.} The simply connected group integrating $\mathfrak{h}_{\rm ss}\oplus\mathfrak{u}(1)^{r}$ is $\widetilde{H}_{\rm ss}\times\mathbb{R}^{r}$, rather than $\widetilde{H}_{\rm ss}\times U(1)^{r}$. For the compact groups considered in this paper, one can first choose the periods of the abelian generators and use the compact covering group
    \begin{equation}
        \widetilde{H}=\widetilde{H}_{\rm ss}\times U(1)^{r}, \qquad H\cong \widetilde{H}/\Gamma, \qquad \Gamma\subseteq Z(\widetilde{H}) \, . \label{eq:appCompactCover}
    \end{equation}
Here $\Gamma$ is finite. In this notation, the tilde refers to the compact covering group if $r>0$ and to the literal simply connected cover if $r=0$. To understand the distinction, suppose $Y$ generates a closed circle and choose its normalization such that $e^{2\pi iY}=1$ in the relevant covering group or its specified embedding.
A \emph{character} of an abelian Lie group $T$ is a continuous group homomorphism $\chi:T\to U(1)$, i.e.~a one-dimensional unitary representation of $T$.\footnote{More generally, a weight $\mu$ of a Lie algebra defines a character of the corresponding maximal torus through $\chi_{\mu}(e^{iX})=e^{i\mu(X)}$, provided that $\mu$ is compatible with the periodicities of the torus. Intuitively, this means that while a weight specifies the eigenvalues of the Cartan generators at the Lie-algebra level, a character specifies the corresponding phases under finite transformations at the Lie-group level.} In physical terms, a character specifies the phase acquired by a state with definite charges under a symmetry transformation. The homomorphism property, $\chi(g_1g_2)=\chi(g_1)\chi(g_2)$, simply means that successive symmetry transformations give the product of their respective phases.
For a circle $T=U(1)$, any character takes the form $\chi_q(e^{i\theta})=e^{iq\theta}$, where $q$ is the charge of the state. Since $\theta$ and $\theta+2\pi$ correspond to the same group element, the character must satisfy $e^{2\pi iq}=1$, requiring $q\in\mathbb{Z}$.
For several circles, one chooses a basis of their period lattice, and each character is similarly specified by a vector of integer charges.
A nonprimitive choice of a circle generator can introduce an extra finite kernel even before any overlap with nonabelian factors. The compact formulation amounts to factoring out the chosen pure abelian periods from the literal universal cover; a remaining finite kernel can mix the nonabelian centers with the abelian phases. This formulation is equivalent once the periods and the embedding are specified.

It is important to keep the generator, charge, and angle conventions consistent. If $Y\to aY$, then an eigenvalue $q$ becomes $aq$ and the angle describing the same group element becomes $\theta/a$. A mere relabeling with an appropriate change in the period or coupling is not a change of physics; by contrast, keeping the $2\pi$ period fixed while changing the map of the circle into the UV group can change its kernel. For a fixed embedded direction, a primitive integral generator is useful for eliminating this ambiguity. The projection matrices used in the Smith analysis must be written in integral charge coordinates of the chosen compact covering groups, rather than in arbitrary trace-normalized Cartan coordinates. In particular, the Smith invariant factors refer to that choice of covering group. This is important in the $SU(5)/\mathbb{Z}_{5}$ example, where an extra quotient of a circle can leave an abstractly isomorphic IR group but changes the charge lattice relative to the UV embedding.

\subsection{Representations, states, and Cartan generators}\label{app:review:representations}

A representation $R_{V}$ of a group $G$ is a homomorphism $R_{V}:G\to GL(V)$, where $V$ is a complex vector space and $GL(V)$ is the group of invertible linear maps on it. A group element $g$ acts on $v\in V$ as $v\mapsto R_{V}(g)v$. By differentiating the group action one obtains the associated Lie-algebra representation; for compact groups we can choose an invariant inner product on $V$ so that $R_{V}(g)$ is unitary and the represented generators are Hermitian. An irreducible representation (irrep) is one with no nonzero proper invariant subspace. Every finite-dimensional representation of a compact group is completely reducible, meaning that it can be written as a direct sum of irreducible representations. We commonly use a bold number, e.g.~$\BV{3}$, to denote the representation of that dimension, when there is no ambiguity. In general the dimension alone is not a unique label of an irrep.

A representation of a Lie algebra integrates uniquely to a representation of the associated simply connected group. To define a representation of $G=\widetilde{G}/\Gamma_{G}$, the representation of $\widetilde{G}$ must also satisfy $R_{V}(\gamma)=I_{V}$ for every $\gamma\in\Gamma_{G}$. Indeed, if $g\Gamma_{G}=g\gamma\Gamma_{G}$, the two representatives must yield the same operator, $R_{V}(g\gamma)=R_{V}(g)R_{V}(\gamma)=R_{V}(g)$. This is called descent to the quotient group. A representation is faithful if its kernel is trivial. Faithfulness as a Lie-algebra representation does not necessarily imply faithfulness at the group level; for instance the adjoint representation of $SU(2)$ is faithful on $\mathfrak{su}(2)$ but is blind to $-I_{2}$. The adjoint representation of a connected group acts on its Lie algebra by conjugation, $\Ad_{g}(X)=gXg^{-1}$ (in a matrix realization), and its kernel is the center. For an irreducible complex representation, any operator commuting with the entire representation is a scalar (Schur's lemma). Consequently a center element $z$ acts on the whole multiplet by a single phase, $R_{V}(z)=\chi_{V}(z) I_{V}$. The function $\chi_{V}:Z(G)\to U(1)$ is called the central character. It is this phase, rather than the action of individual Cartan generators, that is the same for every component of a multiplet.

\paragraph{Maximal tori and weights.} A maximal torus $T$ of a compact connected Lie group is a maximal connected abelian subgroup; it is isomorphic to $U(1)^{\operatorname{rank}G}$. Its Lie algebra $\mathfrak{t}$ is a Cartan subalgebra. Every group element is conjugate to an element of a maximal torus, all maximal tori are conjugate, and the center lies in every maximal torus. In a finite-dimensional representation we can simultaneously diagonalize the commuting Cartan generators $H_{i}$ ($i=1,\ldots,\operatorname{rank}G$). The vector space then decomposes into weight spaces,
    \begin{equation}
        V=\bigoplus_{\lambda}V_{\lambda}, \qquad H\ket{v}=\lambda(H)\ket{v} \quad (H\in\mathfrak{t},\ \ket{v}\in V_{\lambda}) \, . \label{eq:appWeightSpace}
    \end{equation}
A weight $\lambda$ is a linear functional on the Cartan subalgebra, $\lambda\in\mathfrak{t}^{*}$; its values $\lambda(H_i)$ are the Cartan quantum numbers. The notation $\ket{\lambda}$ is shorthand for a state with weight $\lambda$, not for the weight itself. Several independent states can have the same weight, in which case $\dim V_{\lambda}$ is its multiplicity. For a general superposition of weight states there need not be a definite weight. A weight of a group representation specifies its phase under the maximal torus: for $t=e^{iH}\in T$, $R_{V}(t)|_{V_{\lambda}}=\chi_{\lambda}(t) I_{V_{\lambda}}$, with $\chi_{\lambda}(e^{iH})=e^{i\lambda(H)}$. The single-valued homomorphisms $\chi_{\lambda}:T\to U(1)$ are called torus characters. Their integral charge vectors form the character lattice $X^{*}(T)=\Hom(T,U(1))$. It records the full Cartan quantum numbers compatible with the global group, not just their center charges. A state with such quantum numbers need not be part of the matter spectrum of a particular theory.

\subsection{Roots, coroots, and highest weights}\label{app:review:roots}

The roots are the nonzero weights of the adjoint representation. To describe them, complexify the Lie algebra and choose root vectors $E_{\alpha}$, with $[H,E_{\alpha}]=\alpha(H)E_{\alpha}$ for $H\in\mathfrak{t}$. For a semisimple algebra the decomposition is $\mathfrak{g}_{\mathbb{C}}=\mathfrak{t}_{\mathbb{C}}\oplus\bigoplus_{\alpha\in\Delta}\mathfrak{g}_{\alpha}$, where $\Delta$ is the finite root system and each root space $\mathfrak{g}_{\alpha}=\mathbb{C}E_{\alpha}$ has dimension one. Acting on a weight state with $E_{\alpha}$, we find
    \begin{equation}
        H(E_{\alpha}\ket{\lambda})=([H,E_{\alpha}]+E_{\alpha}H)\ket{\lambda}=(\lambda+\alpha)(H)E_{\alpha}\ket{\lambda} \, .
    \end{equation}
Thus $E_{\alpha}$ changes the Cartan charges by $\alpha$ whenever its action is nonzero. This is why the roots are the charge differences encountered when moving among the components of a multiplet, and why an adjoint gauge boson carries a root charge (or zero Cartan charge). The roots have no components in the central $\mathfrak{u}(1)$ directions.

An invariant positive-definite inner product on the real Cartan space allows us to identify $\mathfrak{t}$ with its dual $\mathfrak{t}^{*}$. For a compact semisimple Lie algebra, such an inner product can be obtained from the negative of the Killing form in the anti-Hermitian convention. In the Hermitian generator convention used in this paper, a particularly convenient choice for $SU(N)$ is
    \begin{equation}
        (X,Y) \equiv 2\tr(XY) \, ,
    \end{equation}
where the trace is taken in the defining representation. This inner product is positive definite and invariant under conjugation, $(gXg^{-1},gYg^{-1})=(X,Y)$. In particular, with the usual normalization $\tr(T^{a}T^{b})=\delta^{ab}/2$, the generators form an orthonormal basis, $(T^{a},T^{b})=\delta^{ab}$.
Recall that a root $\alpha$ is a linear functional on the Cartan subalgebra, whose components $\alpha(H_i)$ can be obtained from the commutators $[H_i,E_{\alpha}]=\alpha(H_i)E_{\alpha}$. Using the inner product, we can associate to each root $\alpha\in\mathfrak{t}^{*}$ a Cartan element $H_{\alpha}\in\mathfrak{t}$, defined by $\alpha(H)=(H_{\alpha},H)$ for every $H\in\mathfrak{t}$. If the Cartan generators $H_i$ form an orthonormal basis, $(H_i,H_j)=\delta_{ij}$, this relation immediately gives
    \begin{equation}
        H_{\alpha}=\sum_i \alpha(H_i)H_i \, , \qquad (\alpha,\alpha)\equiv(H_{\alpha},H_{\alpha})=\sum_i [\alpha(H_i)]^2 \, .
    \end{equation}
More generally, if the basis is not orthonormal, we define the Gram matrix $\mathcal{G}_{ij}=(H_i,H_j)$ and write $H_{\alpha}=\sum_i h_i H_i$. The defining relation $\alpha(H_i)=\sum_j\mathcal{G}_{ij}h_j$ then determines the coefficients $h_i$. Denoting $a_i=\alpha(H_i)$, we obtain
    \begin{equation}
        h_i=(\mathcal{G}^{-1})_{ij}a_j \, , \qquad (\alpha,\alpha)=a_i(\mathcal{G}^{-1})_{ij}a_j \, ,
    \end{equation}
where summation over repeated indices is understood.
The coroot associated with $\alpha$ is defined as
    \begin{equation}
        \alpha^{\vee}=\frac{2H_{\alpha}}{(\alpha,\alpha)} \, , \qquad \alpha(\alpha^{\vee})=2 \, .
    \end{equation}
Thus, while the root $\alpha$ assigns a charge to each Cartan generator, the coroot $\alpha^{\vee}$ is itself a properly normalized Cartan generator. We distinguish the root $\alpha\in\mathfrak{t}^{*}$ from the coroot $\alpha^{\vee}\in\mathfrak{t}$ even when their coordinate vectors coincide in a convenient normalization.
The coroot and the raising and lowering operators $E_{\pm\alpha}$ can be normalized to form the complexified $\mathfrak{su}(2)$ subalgebra: $[\alpha^{\vee},E_{\pm\alpha}]=\pm2E_{\pm\alpha}$ and $[E_{\alpha},E_{-\alpha}]=\alpha^{\vee}$. This explains the factor of two in the definition of the coroot and the fact that weight eigenvalues under coroots are integral: they are twice the familiar $J_3$ eigenvalues of $SU(2)$.
Note that the normalization of the inner product does not affect the resulting coroot. Indeed, under a rescaling $(~,~)\to\kappa(~,~)$, both $H_{\alpha}$ and $(\alpha,\alpha)$ are rescaled by $1/\kappa$, leaving their ratio unchanged. Thus, although the numerical lengths of roots depend on the normalization convention, the coroot itself is independent of such a choice.

One chooses a set of positive roots, for example by evaluating the roots on a generic Cartan element and calling those with positive value positive. Simple roots are the positive roots that cannot be written as a sum of two positive roots. They form a basis of the real space spanned by all roots; every positive root is a nonnegative integer combination of simple roots. For a semisimple algebra of rank $r$ there are $r$ simple roots $\alpha_i$. The corresponding simple coroots form a basis of its Cartan subalgebra. We define the fundamental weights $\omega_i$ as the dual basis of the simple coroots,
    \begin{equation}
        \langle\omega_i,\alpha_j^{\vee}\rangle=\omega_i(\alpha_j^{\vee})=\delta_{ij}, \qquad \lambda=\sum_{i=1}^{r}a_i\omega_i, \qquad a_i=\lambda(\alpha_i^{\vee}) \, . \label{eq:appFundamentalWeights}
    \end{equation}
Here $\langle\lambda,H\rangle\equiv\lambda(H)$ denotes the pairing of a weight and a Cartan element, not an inner product between two roots. The numbers $a_i$ are the Dynkin coordinates of the weight. For a finite-dimensional representation of a simply connected semisimple group they are integers. For an irrep $V_{\Lambda}$, its highest weight $\Lambda$ is the weight of a state annihilated by all positive-root operators. It is dominant integral, meaning that its Dynkin labels $a_i$ are nonnegative integers. Conversely, every dominant integral weight defines a unique finite-dimensional irrep of the simply connected group. Other weights of the same representation need not be dominant. They differ from the highest weight by nonnegative integer sums of simple roots: $\lambda=\Lambda-\sum_i n_i\alpha_i$, with $n_i\geq0$. For a non-simply-connected group the highest weight must additionally satisfy the central-quotient constraints. A $U(1)$ charge is appended as an extra coordinate and has no dominance condition.

\paragraph{Example 1: $SU(2)$.}
Let us illustrate the above discussion using explicit examples, beginning with $SU(2)$. We use the generators $T_i=\sigma_i/2$ and take $H=T_3=\diag(1,-1)/2$ as the Cartan generator. With the inner product defined above, we have $(H,H)=2\tr(H^2)=1$. Introducing the raising and lowering operators $E_{\pm}=T_1\pm iT_2$, we obtain
    \begin{equation}
        [H,E_{\pm}]=\pm E_{\pm} \, .
    \end{equation}
Comparing this with the definition of a root, $[H,E_{\pm\alpha}]=\pm\alpha(H)E_{\pm\alpha}$, we identify the positive root $\alpha$ by $\alpha(H)=1$.
Since $(H,H)=1$, the Cartan element dual to the root is simply $H_{\alpha}=H$, and hence $(\alpha,\alpha)=(H_{\alpha},H_{\alpha})=1$. The associated coroot is therefore
    \begin{equation}
        \alpha^{\vee}=\frac{2H_{\alpha}}{(\alpha,\alpha)}=2H=\diag(1,-1) \, .
    \end{equation}
One can explicitly check that $\alpha(\alpha^{\vee})=\alpha(2H)=2$, as required by the definition of the coroot.
The fundamental weight $\omega$ is defined by $\omega(\alpha^{\vee})=1$, which implies $\omega(H)=1/2$. Comparing this with $\alpha(H)=1$, we find that $\alpha=2\omega$. The two components $\ket{\uparrow}$ and $\ket{\downarrow}$ of the fundamental representation $\BV{2}$ have $H=T_3$ eigenvalues $+1/2$ and $-1/2$, respectively, and thus carry weights $\omega$ and $-\omega$, or equivalently Dynkin coordinates $+1$ and $-1$. The positive-root operator $E_{+}$ maps $\ket{\downarrow}$ to $\ket{\uparrow}$, shifting its weight by $\alpha=2\omega$.
More generally, a spin-$j$ representation has highest weight $2j\omega$, and its weights are $2j\omega,(2j-2)\omega,\ldots,-2j\omega$. The spin-one representation contains the zero weight, but its zero-weight state is not a singlet: $J_{+}\ket{1,0}=\sqrt{2}\ket{1,1}$.

\paragraph{Example 2: $SU(3)$.}
For $SU(3)$, we take the two Cartan generators to be the diagonal Gell-Mann generators
    \begin{equation}
        H_1=\frac{\lambda_3}{2}=\frac{1}{2}\diag(1,-1,0) \, , \qquad H_2=\frac{\lambda_8}{2}=\frac{1}{2\sqrt{3}}\diag(1,1,-2) \, .
    \end{equation}
One can explicitly check that $(H_i,H_j)=2\tr(H_iH_j)=\delta_{ij}$, so that these generators form an orthonormal basis of the Cartan subalgebra.
To determine the roots, consider a general Cartan element $H=\diag(h_1,h_2,h_3)$ with $\sum_i h_i=0$, and denote its eigenvalue on the $i$th defining component by $e_i(H)=h_i$. Let $E_{ij}$ denote the matrix whose only nonzero entry is unity in the $i$th row and $j$th column. Since
    \begin{equation}
        [H,E_{ij}]=(h_i-h_j)E_{ij} \, ,
    \end{equation}
the roots are given by $e_i-e_j$ for $i\neq j$. We choose the simple roots to be $\alpha_1=e_1-e_2$ and $\alpha_2=e_2-e_3$, with the remaining positive root being $\alpha_1+\alpha_2=e_1-e_3$.
Evaluating the simple roots on the Cartan generators, we obtain their components in the dual basis associated with $H_1$ and $H_2$:\footnote{The choice of simple roots is not unique. For example, choosing instead $\alpha'_1=e_1-e_3$ and $\alpha'_2=e_3-e_2$, related to the above choice by a Weyl transformation, gives the coroots $(\alpha'_1)^{\vee}=H_1+\sqrt{3}H_2$ and $(\alpha'_2)^{\vee}=H_1-\sqrt{3}H_2$, as used in the $SU(3)\to SU(2)$ example in Section~\ref{GlobalStructureSimpleIRGaugeGroup}. The physical conclusions are independent of this choice, provided that the weights, coroots, and projection matrix are expressed consistently in the corresponding basis.}
    \begin{equation}
        \alpha_1=(1,0) \, , \qquad \alpha_2=\left(-\frac{1}{2},\frac{\sqrt{3}}{2}\right) \, ,
    \end{equation}
where the two entries of each root denote its values on $H_1$ and $H_2$, respectively. For example, $\alpha_2(H_1)=-1/2$ and $\alpha_2(H_2)=\sqrt{3}/2$ follow directly from the diagonal entries of the two Cartan generators.
Since the Cartan basis is orthonormal, the Cartan elements dual to the two simple roots are
    \begin{equation}
        H_{\alpha_1}=H_1 \, , \qquad H_{\alpha_2}=-\frac{1}{2}H_1+\frac{\sqrt{3}}{2}H_2 \, .
    \end{equation}
It follows that $(\alpha_1,\alpha_1)=(H_{\alpha_1},H_{\alpha_1})=1$ and $(\alpha_2,\alpha_2)=(H_{\alpha_2},H_{\alpha_2})=1/4+3/4=1$. Consequently, the corresponding simple coroots are
    \begin{equation}
        \alpha_1^{\vee}=2H_1=\diag(1,-1,0) \, , \qquad \alpha_2^{\vee}=-H_1+\sqrt{3}H_2=\diag(0,1,-1) \, .
    \end{equation}
We next determine the fundamental weights from their defining relations $\omega_i(\alpha_j^{\vee})=\delta_{ij}$. Writing a weight in the dual coordinates as $\omega=(x,y)$, i.e.~$\omega(H_1)=x$ and $\omega(H_2)=y$, we have
    \begin{equation}
        \omega(\alpha_1^{\vee})=2x \, , \qquad \omega(\alpha_2^{\vee})=-x+\sqrt{3}y \, .
    \end{equation}
Requiring these two quantities to be $(1,0)$ for $\omega_1$ and $(0,1)$ for $\omega_2$, respectively, we obtain
    \begin{equation}
        \omega_1=\left(\frac{1}{2},\frac{1}{2\sqrt{3}}\right) \, , \qquad \omega_2=\left(0,\frac{1}{\sqrt{3}}\right) \, .
    \end{equation}
One can explicitly verify that $\alpha_1=2\omega_1-\omega_2$ and $\alpha_2=-\omega_1+2\omega_2$, which are precisely the relations encoded by the Cartan matrix of $SU(3)$.
Finally, the weights of the three components of the defining representation $\BV{3}$ can be read off directly from the diagonal entries of $H_1$ and $H_2$:
    \begin{equation}
        \mu_1=\left(\frac{1}{2},\frac{1}{2\sqrt{3}}\right)=\omega_1 \, , \qquad \mu_2=\left(-\frac{1}{2},\frac{1}{2\sqrt{3}}\right)=-\omega_1+\omega_2 \, , \qquad \mu_3=\left(0,-\frac{1}{\sqrt{3}}\right)=-\omega_2 \, .
    \end{equation}
In terms of Dynkin coordinates, these are $[1,0]$, $[-1,1]$ and $[0,-1]$, respectively. Note that the differences between these weights are precisely the positive roots, $\mu_1-\mu_2=\alpha_1$, $\mu_2-\mu_3=\alpha_2$, and $\mu_1-\mu_3=\alpha_1+\alpha_2$. This illustrates explicitly how the root operators connect different weight states within a representation.
Among these three weights, only $\mu_1=\omega_1$ is the highest weight of $\BV{3}$, whereas the antifundamental $\overline{\BV{3}}$ has highest weight $\omega_2$. This example is used repeatedly in Section~\ref{GlobalStructureSimpleIRGaugeGroup} to illustrate different embeddings of $\mathfrak{su}(2)$.

\paragraph{Root systems, Cartan conventions and Dynkin diagrams.} The Cartan integers $\alpha_i(\alpha_j^{\vee})$ follow from the $\mathfrak{su}(2)$ root strings. A Dynkin diagram records the angles and relative lengths of the simple roots through these integers. A simply-laced algebra (types $A$, $D$, $E$) has equal root lengths and a symmetric Cartan matrix; types $B$, $C$, $F$, $G$ may have roots of different lengths. The usual classical series correspond to $\mathfrak{su}(r+1)$, $\mathfrak{so}(2r+1)$, the compact symplectic algebra of rank $r$, and $\mathfrak{so}(2r)$, respectively. For the symplectic series we follow the particle-physics convention in which $Sp(2r)$ and $\mathfrak{sp}(2r)$ refer to the group and algebra in the defining $2r$-dimensional complex representation (often denoted $Sp(r)$ and $\mathfrak{sp}(r)$ in mathematics). The ordering of the simple roots, and hence of Dynkin labels and congruence-vector components, must agree with that of the chosen projection matrix. For instance, in the $D_r$ convention used here the two spinor nodes are the last two nodes. The $E_6$ convention in the main text has the chain $1-2-3-4-5$ with node $6$ attached to node $3$. In general the ordering in a table of projection matrices should be checked rather than inferred from the dimension of a representation. Weyl transformations are the reflections $s_{\alpha}(\lambda)=\lambda-\lambda(\alpha^{\vee})\alpha$ generated by the roots; they are induced by conjugation by elements that normalize the maximal torus. Such transformations can change the displayed coordinates of an embedding without changing its global structure. An arbitrary change of integer lattice basis in Smith decomposition, however, is not necessarily a Weyl transformation or a conjugation of the physical subgroup.

\subsection{Root and weight lattices, Cartan matrix, and center charges}\label{Appendix:CartanMatrixFundamentalWeights}

For a semisimple Lie algebra, we define the root and weight lattices, respectively, by
    \begin{equation}
        \Lambda_{r}=\bigoplus_{i=1}^{r}\mathbb{Z}\alpha_i, \qquad \Lambda_{w}=\bigoplus_{i=1}^{r}\mathbb{Z}\omega_i=\{\lambda\in\mathfrak{t}^{*}\mid\lambda(\alpha_i^{\vee})\in\mathbb{Z}\text{ for every }i\} \, . \label{eq:appRootWeightLattice}
    \end{equation}
The two lattices span the same real vector space but in general have different integer spans. The root lattice is contained in the weight lattice, since the roots occur as weights of the adjoint representation. In the main text, $\Lambda_{\mathfrak{g}}$ and $\Lambda_{\mathfrak{h}}$ denote the full weight lattices of the chosen UV and IR covering groups, including the integer abelian charges when present. We do not denote the weight lattice by $P$ in this appendix, since $P$ is reserved for the projection matrix.

With the convention adopted in the main text, the Cartan matrix is defined by
    \begin{equation}
        A_{ij}=\langle\alpha_i,\alpha_j^{\vee}\rangle=\frac{2(\alpha_i,\alpha_j)}{(\alpha_j,\alpha_j)} \, . \label{eq:appCartanConvention}
    \end{equation}
The fundamental weights are dual to the simple coroots, so if $\alpha_i=\sum_j X_{ij}\omega_j$, evaluation on $\alpha_k^{\vee}$ gives $X_{ik}=\alpha_i(\alpha_k^{\vee})=A_{ik}$. Consequently, $\alpha_i=\sum_j A_{ij}\omega_j$, or $\boldsymbol{\alpha}=A\boldsymbol{\omega}$, where $\boldsymbol{\alpha}$ and $\boldsymbol{\omega}$ are columns of basis vectors. It is important to distinguish this relation from the transformation of the numerical coordinates of a fixed vector. Write the same weight as $\lambda=\sum_i b_i\alpha_i=\sum_j a_j\omega_j$. Then
    \begin{equation}
        \lambda=\sum_{i,j}b_i A_{ij}\omega_j, \qquad a_j=\sum_i A_{ij}b_i, \qquad \BV{a}=A^{\top}\BV{b} \, . \label{eq:appCartanCoordinate}
    \end{equation}
Here $\BV{a}$ and $\BV{b}$ are numerical column vectors. Thus $A^{\top}$ is the coordinate matrix of the inclusion $\Lambda_{r}\hookrightarrow\Lambda_{w}$. Conversely, the simple-root coordinates of a weight are $(A^{\top})^{-1}\BV{a}$ and are not necessarily integers. Some references define the Cartan matrix with interchanged indices; this changes whether a transpose is necessary. The convention is immaterial for simply-laced examples, but not in general. For example, $SU(2)$ has $A=(2)$ and $\omega=\alpha/2$, so its root lattice consists of even Dynkin coordinates. For $SU(3)$,
    \begin{equation}
        A=\begin{pmatrix}2&-1\\-1&2\end{pmatrix}, \qquad \begin{pmatrix}\omega_1\\\omega_2\end{pmatrix}=\frac{1}{3}\begin{pmatrix}2&1\\1&2\end{pmatrix}\begin{pmatrix}\alpha_1\\\alpha_2\end{pmatrix} \, .
    \end{equation}
Hence a weight with Dynkin coordinates $[a_1,a_2]$ lies in the root lattice if and only if $a_1+2a_2\equiv 0\pmod 3$. The highest weight of the adjoint $\BV{8}$ is $\omega_1+\omega_2=\alpha_1+\alpha_2$; that of $\BV{10}$ is $3\omega_1=2\alpha_1+\alpha_2$. The latter is not itself a root, although it is an integer combination of roots.

\paragraph{Coroots, coweights, and the periods of a maximal torus.} The coroot lattice $\Lambda_{r}^{\vee}=\bigoplus_i\mathbb{Z}\alpha_i^{\vee}$ lies in the coweight lattice $\Lambda_{w}^{\vee}=\{X\in\mathfrak{t}\mid\alpha_i(X)\in\mathbb{Z}\ \forall i\}$. The fundamental coweights $\omega_i^{\vee}$, defined by $\alpha_j(\omega_i^{\vee})=\delta_{ji}$, form a basis of the latter lattice. Notice that $\omega_i^{\vee}$ is dual to a simple root, whereas a fundamental weight $\omega_i$ is dual to a simple coroot. The cocharacter lattice of $G$ is $X_{*}(T)=\Hom(U(1),T)$, or equivalently the set of Cartan generators $X$ such that $e^{2\pi iX}=1$ in $G$. Every allowed electric weight obeys $\lambda(X)\in\mathbb{Z}$ for every cocharacter $X$; the phase $e^{2\pi i\lambda(X)}$ must be unity.\footnote{Physically, the cocharacter lattice describes the possible magnetic charges, or equivalently the magnetic flux labels of 't Hooft line operators. For a magnetic charge $X$, the gauge transition function around the equator of a sphere surrounding the magnetic source is given by $g(\varphi)=e^{i\varphi X}$. This must be single-valued in $G$, requiring $e^{2\pi iX}=1$ in $G$. If $G=\widetilde{G}/\Gamma$, this condition allows $e^{2\pi iX}$ to be a nontrivial element of $\Gamma$ in $\widetilde{G}$. In the language of generalized symmetries, gauging the electric one-form center symmetry $\Gamma$ thus enlarges the lattice of allowed magnetic charges. At the same time, every allowed electric representation must be neutral under $\Gamma$, requiring $e^{2\pi i\lambda(X)}=1$, or equivalently $\lambda(X)\in\mathbb{Z}$. This is precisely the Dirac quantization condition between electric and magnetic charges.} This is also the electric-magnetic Dirac quantization pairing. For the simply connected semisimple group, the cocharacter lattice is precisely $\Lambda_r^{\vee}$. One way to see this is to require $\exp(2\pi iX)$ to act trivially on every fundamental representation. Since the fundamental weights are dual to the simple coroots, all the coefficients of $X$ in the coroot basis must be integers. These representations separate torus elements. This argument also gives Eq.~\eqref{Equation:CorootLattices} in Appendix~\ref{app:Writing down Center and Identity elements}.

The center consists of torus elements $z=e^{2\pi iX}$ such that $\alpha(X)\in\mathbb{Z}$ for every root $\alpha$. Indeed, the adjoint action on $E_{\alpha}$ is multiplication by $e^{2\pi i\alpha(X)}$, while the Cartan subalgebra itself is invariant. %
Since $G$ is connected, every group element can be expressed as a product of exponentials of Lie algebra elements. If $g$ acts trivially in the adjoint representation, i.e.~$\Ad_g(X)=X$ for every $X\in\mathfrak{g}$, then $g e^{iX}g^{-1}=e^{i\Ad_g(X)}=e^{iX}$. Thus, $g$ commutes with every element of $G$ and hence belongs to its center. Conversely, any central element acts trivially in the adjoint representation. Therefore, for a connected Lie group, $\Ker(\Ad)=Z(G)$.
Using this observation, we can now determine the center in terms of the root system. Recall that every central element belongs to a maximal torus and can therefore be written as $z=e^{2\pi iX}$ for some $X\in\mathfrak{t}$. Its adjoint action on a root generator $E_{\alpha}$ is given by
    \begin{equation}
        \Ad_z(E_{\alpha})=e^{2\pi iX}E_{\alpha}e^{-2\pi iX}=e^{2\pi i\alpha(X)}E_{\alpha} \, .
    \end{equation}
Since the adjoint action of $z$ on the Cartan generators is already trivial, the condition $z\in Z(G)$ amounts to requiring $\alpha(X)\in\mathbb{Z}$ for every root $\alpha$. Moreover, since every root is an integer linear combination of simple roots, it suffices to impose this condition on the simple roots. The set of Cartan elements satisfying this condition is precisely the coweight lattice $\Lambda_w^{\vee}$.
However, different elements of $\Lambda_w^{\vee}$ need not correspond to distinct central elements upon exponentiation. For a simply connected semisimple group $\widetilde{G}$, the Cartan elements that exponentiate to the identity, i.e.~those satisfying $e^{2\pi iX}=1_{\widetilde{G}}$, form the coroot lattice $\Lambda_r^{\vee}$. Thus, two coweights differing by an element of the coroot lattice correspond to the same central element.
We therefore obtain
    \begin{equation}
        Z(\widetilde{G})\cong\frac{\Lambda_w^{\vee}}{\Lambda_r^{\vee}} \, .
    \end{equation}
In other words, the coweight lattice parametrizes the Cartan elements that exponentiate to central elements, while quotienting by the coroot lattice removes the redundancy due to the periodicity of the maximal torus. We will also use the following closely related identification:
    \begin{equation}
        \Lambda_w/\Lambda_r\ \cong\ \Hom(Z(\widetilde{G}),U(1)) \, . \label{eq:appCenterDual}
    \end{equation}
To prove it, write an integral weight as $\lambda=\sum_i b_i\alpha_i$ with possibly noninteger $b_i$. The element $z_i=e^{2\pi i\omega_i^{\vee}}$ is central, since its phase on a root $\sum_j n_j\alpha_j$ is $e^{2\pi i n_i}=1$. Its phase on a state of weight $\lambda$ is $e^{2\pi ib_i}$. Thus $\lambda$ is neutral under the whole center only if every $b_i$ is integral. Conversely any integer sum of roots is neutral under every central element. Every character of the finite center extends to the maximal torus (one can see this by choosing a Smith basis for the finite quotient of the torus). Therefore restriction of torus characters to the center gives Eq.~\eqref{eq:appCenterDual}, with kernel $\Lambda_r$. This gives a nondegenerate pairing between the electric charge classes $\Lambda_w/\Lambda_r$ and the center elements $\Lambda_w^{\vee}/\Lambda_r^{\vee}$, given by $e^{2\pi i\lambda(X)}$. The groups on the two sides are finite abelian, and the center and its character group have the same abstract invariant factors, but their canonical identification is by duality. In particular, center-neutral irreps are exactly those with highest weight in $\Lambda_r$, not merely those whose highest weight is itself a root. Since all weights of an irrep differ by roots, this criterion applies equally to any of its weights. Neutrality under a proper subgroup of the center is weaker.

\paragraph{Congruence vectors.} The quotient $\Lambda_w/\Lambda_r$ describes the possible center charges. Let $z$ be a specified central element of order $N$. If $z$ acts on the fundamental weight $\omega_i$ with phase $e^{2\pi i c_i/N}$, then a weight $\lambda=\sum_i a_i\omega_i$ transforms with phase $e^{2\pi i(c\cdot\BV{a})/N}$. The vector $c=(c_1,\ldots,c_r)$ is the congruence vector associated with $z$; its components are defined modulo $N$. The center charge is the residue $Q(\lambda)=c\cdot\BV{a}\pmod N$. Since the roots have zero center charge, $cA^{\top}=0\pmod N$. Several independent center generators require several congruence vectors. The table of congruence vectors in Table~\ref{tab:CongruencyVectorTable} uses such conventions, with the ordering of roots as explained above; replacing a generator by another generator of the same cyclic group can change the numerical charges without changing the quotient. In particular, for a representation of $SU(N)$ with highest weight $[a_1,\ldots,a_{N-1}]$, the generator $z=e^{2\pi i/N}I_N$ acts with charge
    \begin{equation}
        Q(\lambda)=\sum_{i=1}^{N-1} i a_i \pmod N \, . \label{eq:appSUNCharge}
    \end{equation}
One derivation uses the standard realization of the roots $\alpha_i=e_i-e_{i+1}$ and the fundamental weights $\omega_k=\sum_{i=1}^{k}e_i-\frac{k}{N}\sum_{i=1}^{N}e_i$, in the hyperplane orthogonal to $\sum_i e_i$. We have $k\omega_1-\omega_k=\sum_{i=1}^{k-1}(k-i)\alpha_i\in\Lambda_r$, so the class of $\omega_k$ is $k[\omega_1]$ in the quotient. Equivalently, the representation with highest weight $\omega_k$ is $\bigwedge^k\BV{N}$, with $k$ antisymmetric defining indices; its central phase is $z^k$. The congruence vector is thus $(1,2,\ldots,N-1)$. For $SU(4)/\mathbb{Z}_2$, for example, $\BV{6}=\bigwedge^2\BV{4}$ is allowed even though its full $\mathbb{Z}_4$ charge is $2$, since the quotient only identifies the square of the center generator with unity.

\paragraph{Spin groups.} The simply connected cover of $SO(n)$ for $n\geq3$ is $\operatorname{Spin}(n)$, with kernel $\{\pm1\}$. In the Clifford construction, generated by $e_i^2=-1$ and $e_ie_j=-e_je_i$ for $i\ne j$, $\operatorname{Spin}(n)$ consists of even products of unit vectors. The volume element $\Omega_n=e_1\cdots e_n$ satisfies $\Omega_n e_j=(-1)^{n-1}e_j\Omega_n$. For even $n$, it lies in the spin group and commutes with all even products. Its image in $SO(n)$ is $-I_n$; for odd $n$ it does not belong to the spin group. Since the center of $SO(n)$ is $\{I_n\}$ for odd $n$ and $\{\pm I_n\}$ for even $n\geq4$, lifting these elements gives precisely the centers stated in Section~\ref{sec:UVIRGSCorrelation}. Finally, $\Omega_n^2=(-1)^{n(n+1)/2}$, so the center is $\mathbb{Z}_4$ for $n\equiv2\pmod4$ (with $n\geq6$), and $\mathbb{Z}_2\times\mathbb{Z}_2$ for $n\equiv0\pmod4$. In the latter case the two independent order-two generators need not be chosen as $-1$ and $\Omega_n$; one must state the choice when specifying a quotient. The $\BV{10}$ of $\operatorname{Spin}(10)$ is the vector representation and is blind to $-1$, while the two chiral spinor representations $\BV{16}$ and $\overline{\BV{16}}$ are not. With the standard $D_5$ node ordering, their highest weights are the last two fundamental weights (the assignment of the name $\BV{16}$ depends on chirality convention). These examples explain why the global form is essential for matter embedding in GUTs.

\subsection{Branching rules, tensors, and projection matrices}\label{app:review:branching}

The direct sum $V\oplus W$ describes two multiplets with independent group actions, whereas the tensor product $V\otimes W$ has action $R_{V\otimes W}(g)=R_V(g)\otimes R_W(g)$. The generators act as $T_{V\otimes W}=T_V\otimes I_W+I_V\otimes T_W$. Hence Cartan weights and center charges add in tensor products. The symmetric power $\Sym^k V$ and exterior power $\bigwedge^k V$ describe tensors symmetric or antisymmetric in all $k$ indices, respectively. For example, $\BV{10}=\bigwedge^2\BV{5}$ of $SU(5)$ has $\binom{5}{2}=10$ components, and $\BV{210}=\bigwedge^4\BV{10}$ of $\operatorname{Spin}(10)$ has $\binom{10}{4}=210$ components. A representation of a direct product of groups is a sum of tensor-product irreps, denoted by tuples such as $(\BV{3},\BV{2})_q$; the subscript is the integer $U(1)$ charge. The center acts by the product of its phases from the respective factors. Under restriction to just one factor, the other factor's dimension becomes a multiplicity, e.g.~$(\BV{4},\BV{4})|_{\operatorname{Spin}(5)_A}=\BV{4}^{\oplus4}$, not one copy of $\BV{4}$.

Let $\varphi:\mathfrak{h}\hookrightarrow\mathfrak{g}$ be an injective Lie-algebra homomorphism. It integrates to a homomorphism $\widetilde{\Phi}:\widetilde{H}\to\widetilde{G}$, where $\widetilde{H}$ is the simply connected cover or the compact cover with periods chosen as in Eq.~\eqref{eq:appCompactCover}. We assume a closed connected embedded subgroup $H_0=\im\widetilde{\Phi}$, as appropriate for a Higgs stabilizer. This qualification matters when abelian generators are present: a generic irrational direction in a torus need not generate a closed circle. The group map $\widetilde{\Phi}$ need not be injective even though $\varphi$ is; its kernel is $\Gamma_0$ and $H_0\cong\widetilde H/\Gamma_0$. We write $\Phi:H_0\hookrightarrow\widetilde G$ for the injective map obtained after quotienting. For an irrep of $\widetilde G$, restricting the action to $\mathfrak h$ or pulling it back along $\widetilde{\Phi}$ gives the branching rule $V|_{\mathfrak h}\cong\bigoplus_i V_i$. The restriction changes the transformation law, not the total number of components. In particular all branches are automatically representations of $H_0$. In a faithful UV representation, the common kernel of the IR branches is exactly $\Gamma_0$, which explains the branching-rule method of Section~\ref{sec:GS from Branching}. It is important not to infer that the known low-energy matter spectrum is faithful to the entire unbroken group: the spectrum need not detect every center element. Likewise, a Lie-algebra branching calculation can be performed even for a parent representation that does not descend to a particular UV global form.

Choose compatible Cartan subalgebras, such that the IR Cartan is mapped into the UV Cartan by $\varphi$. Write $n=\operatorname{rank}\mathfrak{g}$ and $m=\operatorname{rank}\mathfrak{h}$ ($m\leq n$), and denote the UV and IR weights by $\nu$ and $\mu$, respectively, with their Dynkin coordinates written as columns. In arbitrary Cartan bases $H_{\mathfrak g,j}$, $H_{\mathfrak h,i}$ the embedding matrix is defined by $\varphi(H_{\mathfrak h,i})=M_{ij}H_{\mathfrak g,j}$. Thus the eigenvalues of these generators satisfy $\mu(H_{\mathfrak h,i})=\nu(\varphi(H_{\mathfrak h,i}))=M_{ij}\nu(H_{\mathfrak g,j})$. The projection matrix $P$ is the same operation expressed in the integer Dynkin-coordinate bases (including integer $U(1)$ charges if necessary):
    \begin{equation}
        \mu_i=P_{ij}\nu_j, \qquad \varphi(\alpha_{\mathfrak h,i}^{\vee})=P_{ij}\alpha_{\mathfrak g,j}^{\vee} \, . \label{eq:appProjectionCoroots}
    \end{equation}
In the second equality we assumed no abelian factors in the UV or in the specified IR rows; for an IR $U(1)$ row one replaces the IR coroot by the integral circle generator. The equality follows by evaluating both sides on every UV fundamental weight. Therefore the rows of $P$ encode the unbroken Cartan generators as linear combinations of UV generators, and multiplication by $P$ computes the corresponding charges of the same state. If $F_{\mathfrak g}$ and $F_{\mathfrak h}$ are matrices whose columns contain the fundamental weights in the respective Cartan-coordinate bases (including a basis of the abelian character lattice), the general conversion is $M F_{\mathfrak g}=F_{\mathfrak h}P$; this is explained in more detail in Appendix~\ref{Appendix:ProjectionMatrix}.

For example, embed $SU(2)$ in the upper-left block of $SU(3)$ and take the commuting circle generator $Y=\diag(1,1,-2)$. Then the projection is $P=\begin{pmatrix}1&0\\1&2\end{pmatrix}$, since the $SU(2)$ coroot is the first $SU(3)$ coroot and $Y=\alpha_{\mathfrak g,1}^{\vee}+2\alpha_{\mathfrak g,2}^{\vee}$. Applying $P$ to the three defining weights $[1,0],[-1,1],[0,-1]$ gives $(1,1),(-1,1),(0,-2)$, so $\BV{3}\to\BV{2}_{1}\oplus\BV{1}_{-2}$. This also illustrates how to determine the branching from projected weights: identify a highest weight, subtract the full weight system of that irrep with its multiplicities, and continue. A weight equal to the highest weight of some irrep need not, on its own, establish the occurrence of that irrep as a summand. The state may be a non-highest-weight component of a larger multiplet. Similarly $P\nu=0$ means zero charge under every unbroken Cartan generator, not that the state is necessarily an IR singlet or has been removed from the spectrum.

The group-theoretic origin of the charge operator in Eq.~\eqref{eq:CenterEquations} can now be seen immediately. If the IR center generator $z$ has order $N$ and congruence vector $c$, then $\widehat{Q}_{\mathfrak h}=c_i\alpha_{\mathfrak h,i}^{\vee}$ has eigenvalue $c_i\mu_i$ on an IR weight state, and $z=\exp(2\pi i\widehat{Q}_{\mathfrak h}/N)$. Embedding this Cartan element into the UV algebra and expanding each UV coroot in the chosen Cartan basis yields
    \begin{equation}
        \widehat{Q}=\varphi(\widehat{Q}_{\mathfrak h})=c_iP_{ij}\alpha_{\mathfrak g,j}^{\vee}=c_iP_{ij}(\alpha_{\mathfrak g,j}^{\vee})_kH_{\mathfrak g,k} \, .
    \end{equation}
Its eigenvalue is $c_iP_{ij}\nu_j$, while the IR center charge $Q(\nu)$ is that eigenvalue modulo $N$. Exponentiation gives the image $\widetilde{\Phi}(z)=\exp(2\pi i\widehat{Q}/N)$. The latter is a finite group element, not a Cartan generator, and need not be central in the full UV group. This is the distinction used in Section~\ref{GlobalStructureSimpleIRGaugeGroup}.

\subsection{Integer lattices and the computation of global structure}\label{app:review:smith}

An integer lattice of rank $r$ is an additive group with $r$ independent generators and arbitrary integer coefficients, hence is isomorphic to $\mathbb{Z}^{r}$. A sublattice can have finite index, meaning that there are finitely many inequivalent cosets. For example, $2\mathbb{Z}\subset\mathbb{Z}$ has index two. An integer basis change is represented by a unimodular matrix (an integer square matrix with determinant $\pm1$), so its inverse is also integer and no points of the lattice are lost. The image of an integer $m\times n$ matrix $P$ is the lattice $P\mathbb{Z}^{n}\subseteq\mathbb{Z}^{m}$; the cokernel $\coker P=\mathbb{Z}^{m}/P\mathbb{Z}^{n}$ consists of cosets, not of individual excluded weights. The Smith decomposition of $P$ writes $P=VDU^{-1}$ with $U\in GL(n,\mathbb{Z})$ and $V\in GL(m,\mathbb{Z})$ unimodular. The rectangular diagonal matrix $D$ has positive entries $d_1|d_2|\cdots|d_s$, where $s=\operatorname{rank}P$, and all remaining entries are zero. Since $U^{-1}\mathbb{Z}^n=\mathbb{Z}^n$, the map $[x]\mapsto[V^{-1}x]$ identifies $\coker P$ with $\coker D$. Thus
    \begin{equation}
        \coker P\cong\bigoplus_{a=1}^{s}\mathbb{Z}_{d_a}\oplus\mathbb{Z}^{m-s} \, . \label{eq:appSmithCoker}
    \end{equation}
In our symmetry-breaking applications $P$ has full row rank ($s=m$) so the last term is absent. An IR charge vector $\mu$ belongs to the image if and only if $(V^{-1}\mu)_a\equiv0\pmod{d_a}$ for all $a$. Thus the nontrivial rows of $V^{-1}$ provide congruence vectors. The last $n-m$ columns of $U$ are an integer basis of the kernel lattice, not merely a spanning set over the real numbers. In particular the kernel lattice is saturated: if $k\nu$ is in it for a nonzero integer $k$, then $\nu$ is also in it. We use this fact in Section~\ref{sec:Detecting_the_Descendable_UV_Centers}. The details, geometric illustrations, and examples of Smith decomposition are collected in Appendix~\ref{app:SmithNormalFormAppendix}.

Why does this integer computation determine the global form? The restriction map of torus characters for an inclusion of compact connected tori is surjective: every character of a subtorus extends to the larger torus. In lattice language, the cocharacter lattice of a connected subtorus is a saturated sublattice of the ambient cocharacter lattice. A basis of this sublattice extends to an integer basis of the ambient lattice, and assigning integral charges to the subtorus amounts to specifying the corresponding subset of coordinates of the ambient character lattice. Consequently the weights of $H_0$ allowed by the group are exactly the image $P\Lambda_{\mathfrak g}$, where the IR lattice is written for the compact covering group $\widetilde H$. The quotient map $\widetilde H\to H_0$ identifies $X^{*}(T_{H_0})$ with the weights of $\widetilde H$ trivial on $\Gamma_0$. Therefore
    \begin{equation}
        \Lambda_{\mathfrak h}/P\Lambda_{\mathfrak g}\cong\Hom(\Gamma_0,U(1)), \qquad \Gamma_0\cong\prod_{a=1}^{m}\mathbb{Z}_{d_a} \, . \label{eq:appSmithDual}
    \end{equation}
The isomorphism to the character group is canonical; the second abstract group identification follows because finite abelian groups are isomorphic to their duals. One must still specify the subgroup of the center of $\widetilde H$ being quotiented. If $c_a$ is the $a$th row of $V^{-1}$, its phase $\exp(2\pi i c_a\cdot\mu/d_a)$ specifies a particular order-$d_a$ element of the center; the collection of these elements generates $\Gamma_0$. More explicitly, for semisimple factors choose their simple coroots, and for each circle choose its $2\pi$-periodic generator. Calling this combined dual basis $K_i$, the element is $\exp(2\pi i\sum_i(c_a)_i K_i/d_a)$. This expression remains valid for quotients mixing factors of different center orders. For a factor-center generator $z_j$ of order $N_j$ and congruence vector $c^{(j)}$, an element $\prod_j z_j^{k_j}$ has phase $\exp(2\pi i\sum_j k_j c^{(j)}\cdot\mu/N_j)$, with additional circle phases when needed. In comparing congruence vectors one must compare the fractions in the exponent modulo integers, rather than add unnormalized center charges with different moduli.

The same reasoning applies to a specified UV quotient. For $G=\widetilde G/\Gamma_G$, let $\Lambda_G$ be the weights in $\Lambda_{\mathfrak g}$ neutral under $\Gamma_G$. The exact analogue of Eq.~\eqref{eq:appSmithDual} is $\Lambda_{\mathfrak h}/P\Lambda_G\cong\Hom(\Gamma_{\rm tot},U(1))$. For a semisimple UV algebra the center charges are computed by applying Smith decomposition to $A_{\mathfrak g}^{\top}$, since $\Lambda_r=A_{\mathfrak g}^{\top}\mathbb Z^n$ in fundamental-weight coordinates. If $A_{\mathfrak g}^{\top}=S\Delta_{\mathfrak g}T^{-1}$, the columns of $S$ form a new weight-lattice basis and $S^{-1}\nu$ gives the coordinates in it. Reducing these modulo the diagonal entries of $\Delta_{\mathfrak g}$ determines the center charges. Restricting these coordinates to be neutral under $\Gamma_G$ gives an integer sublattice parametrized by the filter matrix $M_{\mathfrak g}$, so $\Lambda_G=SM_{\mathfrak g}\mathbb{Z}^{n}$. The modified projection matrix is thus $PSM_{\mathfrak g}$, as in Section~\ref{sec:UVGlobalStructureandSmithDecomposition}. For a reductive UV algebra, the abelian charge coordinates must also be included; their full integer values, not just finite residues from the semisimple Cartan matrix, enter the congruence conditions. For a specified embedding and covering convention, one can equivalently find a basis of $\Lambda_G$ directly by imposing the phases of the generators of $\Gamma_G$.

\subsection{Embeddings, Higgs vacua, and topological charges}\label{app:review:embedding}

We conclude by summarizing a few global facts used throughout the paper. If $\mathfrak h=\bigoplus_i\mathfrak h_i$, its factors commute. Their connected images in $\widetilde G$ commute as well, but need not have trivial intersection. An element common to the images of two commuting factors is central in both images. Lifting this equality to the compact covering groups can produce a diagonal identification. More generally a product of three or more center elements can be identified with the identity even if the pairwise intersections are trivial. This is the origin of the overlap discussed in Section~\ref{sec:GlobalStructureIRGaugeGroupSemisimple}. For example, the $SU(3)$ embedding above is $(A,e^{i\theta})\mapsto\diag(e^{i\theta}A,e^{-2i\theta})$. The only nontrivial kernel element is $(-I_2,-1)$, giving $H_0=U(2)\cong[SU(2)\times U(1)]/\mathbb{Z}_2$. A spin-$j$ representation of $SU(2)$ with integer circle charge $q$ descends precisely when $2j+q=0\pmod2$. The quotient thus correlates the nonabelian representation with the abelian charge.

When the UV group is $G=\widetilde G/\Gamma_G$, the physical connected subgroup is the image of $H_0$ in $G$. Its defining quotient can be written in either of two ways,
    \begin{equation}
        H\cong\frac{H_0}{\Gamma_H}\cong\frac{\widetilde H}{\Gamma_{\rm tot}}, \qquad \Gamma_H=\Gamma_G\cap H_0, \qquad \Gamma_{\rm tot}=\widetilde\Phi^{-1}(\Gamma_G), \qquad \Gamma_{\rm tot}/\Gamma_0\cong\Gamma_H \, . \label{eq:appGlobalStructureSummary}
    \end{equation}
These definitions distinguish the embedding kernel, the inherited UV quotient inside $H_0$, and the total quotient inside $\widetilde H$; they need not split as a direct product. The full algebraic embedding, not merely the name of the IR algebra, is the relevant input. If the ranks are equal, a maximal torus of $H_0$ is also a maximal torus of $\widetilde G$, so the full UV center is contained in $H_0$. For rank-reducing breaking, the common annihilator of the integer kernel weights of $P$ in the UV torus is exactly the embedded IR torus. Thus testing those weights for neutrality under a UV center element determines whether it belongs to $H_0$. For a Higgs vacuum $v$ in a representation $V$, the stabilizer or little group is $\{g\in G\mid R_V(g)v=v\}$, whose Lie algebra consists of the generators annihilating $v$. Choosing a singlet direction in a branching rule ensures invariance under the specified subgroup but does not by itself exclude a larger stabilizer. The identity component of a stabilizer is closed; its possible extra disconnected components are separate data. These facts underlie Sections~\ref{sec:UVIRGSCorrelation} and~\ref{NontrivialUVGSHiggsField}.

Finally, the vacuum manifold for the orbit of a Higgs configuration with stabilizer $H$ is the coset space $G/H$. For a connected breaking, the long exact sequence of the fibration $H\hookrightarrow G\to G/H$ gives
    \begin{equation}
        0\to\pi_2(G/H)\to\pi_1(H)\xrightarrow{f_1}\pi_1(G)\to\pi_1(G/H)\to0 \, ,
    \end{equation}
where we used $\pi_2(G)=0$ for a Lie group and connected $H$. Here $f_1$ sends a loop in $H$ to the same loop regarded as a path in $G$. A loop of $H$ that is contractible in $G$ gives the topological charge of a smooth monopole, while a UV loop not in the image of $f_1$ gives a string charge. For semisimple connected groups the fundamental groups can be read directly from the universal covering kernels. If there are compact $U(1)$ factors, one must use the true simply connected covers (or include their period lattices): the compact-cover quotient alone is not $\pi_1(H)$. For example, $U(2)$ has fundamental group $\mathbb Z$ rather than $\mathbb Z_2$. More generally, $\pi_1(G)\cong X_*(T)/\Lambda_r^\vee$, with the coroot lattice of the semisimple part. The same embedding that restricts electric characters maps the magnetic cocharacters in the opposite direction; with compatible integer bases this is the transpose of the character-restriction map. This observation connects our weight-lattice computations to the topological charge groups discussed in Section~\ref{sec:DefectsGlobalStructure}. Further details of exactness and its use for defect charges are given in Appendix~\ref{Appendix:LESofHomotopyGroups}.
\section{Proofs of the Statements}

In this appendix, we supplement mathematical details and prove various statements presented in the main text.

\subsection{Writing down center and identity elements} \label{app:Writing down Center and Identity elements}

We examine how one can write down the center element $z \in Z(\widetilde{H})$ in terms of Cartan generators $H_{k}$ of $\mathfrak{h}$.\footnote{In this subsection, we omit the subscript $\mathfrak{h}$, since it is evident that they are Cartan generators of $\mathfrak{h}$.}
That is, we are asking whether we can write $z$ in the form of 
    \begin{align}
        z = \exp \left( i \sum_{n=1}^{r} \beta_{n} H_{n} \right) \, , \label{CenterElements}
    \end{align}
where $\beta_{n}$ are constants, and $r$ is the rank of $\mathfrak{h}$. 
Our statement is as follows:
    \begin{tcolorbox}[breakable]
        \underline{\textbf{Writing center elements in terms of Cartan generators}}\\
        Let $\mathfrak{h}$ be any compact simple Lie algebra, and let $\widetilde{H}$ be its universal covering group.
        Let $r$ be the rank of $\mathfrak{h}$, $H_{1}$, $\cdots$, $H_{r}$ be its Cartan generators and $\alpha_{i}^{\vee}$ be the coroots of $\mathfrak{h}$. 
            \begin{enumerate}[label=(\arabic*)]
                \item For any integers $m_{i}$, 
                    \begin{equation}
                        \exp(2\pi i \sum_{i, j} m_{i} (\alpha_{i}^{\vee})_{j} H_{j}) = 1 \, .  \label{Equation:CorootLattices} 
                    \end{equation}
                \item Let $z$ be a generator of the center of $\widetilde{H}$, whose order is $N$. Then there exists $c_{i} \in \mathbb{Z}$ such that 
                    \begin{equation}
                        z = \exp \left( \frac{2\pi i}{N} \sum_{i, j} c_{i} (\alpha_{i}^{\vee})_{j} H_{j} \right)  \,. \label{Equation:CenterAsCartans} 
                    \end{equation}
                We say $c = (c_{1}, \cdots, c_{r})$ is the \emph{congruence vector} associated with $z$.
            \end{enumerate}
    \end{tcolorbox}

We first prove Eq.~\eqref{Equation:CorootLattices}.
Let $X=\sum_j x_j H_j$ be a Cartan element in the Hermitian convention, with $x=(x_1,\ldots,x_r)^\top$ its numerical coefficients. The condition
    \begin{equation}
        \exp(iX)=1 \label{Equation:Exponentiateto1}
    \end{equation}
means that $\exp(i\mu(X))=1$ for every integral weight $\mu$ of the simply connected group. Since such weights are integer combinations of fundamental weights $\omega_i$, it suffices to require $\omega_i(X)\in2\pi\mathbb Z$ for each $i$. The simple coroots are dual to the fundamental weights, $\omega_i(\alpha_j^\vee)=\delta_{ij}$. Writing $X/(2\pi)=\sum_i m_i\alpha_i^\vee$, the preceding condition is therefore equivalent to $m_i\in\mathbb Z$. Hence the full set of solutions is
    \begin{equation}
        \frac{X}{2\pi}=\sum_i m_i\alpha_i^\vee,\qquad m_i\in\mathbb Z. \label{eq:omega}
    \end{equation}
This establishes Eq.~\eqref{Equation:CorootLattices}, including the converse for a simply connected compact semisimple group.
We next prove Eq.~\eqref{Equation:CenterAsCartans}. Since a central element belongs to every maximal torus, we may write $z=\exp(iB)$ with $B=\sum_j\beta_jH_j$. For an element of order $N$, $z^N=1$ implies by Eq.~\eqref{eq:omega} that $NB/(2\pi)=\sum_i m_i\alpha_i^\vee$ for some integers $m_i$. 
Evaluating both sides on $\omega_i$ gives $\omega_i(B)=2\pi m_i/N$. Thus the action of $z$ on a state of fundamental weight $\omega_i$ is the phase $\exp(2\pi i m_i/N)$. On a general weight $\mu=\sum_i a_i\omega_i$ the phase is $\exp(2\pi i\sum_i a_i m_i/N)$. Comparing with the definition of the congruence vector gives $c_i\equiv m_i\pmod N$. Replacing $m_i$ by $c_i$ in the exponential leaves $z$ unchanged, by Eq.~\eqref{Equation:CorootLattices}. This proves the second statement.

For compact simple Lie algebras, we list their congruence vectors in Table~\ref{tab:CongruencyVectorTable}.
One can systematically obtain congruence vectors for arbitrary compact semisimple Lie algebras $\mathfrak{h}$, by applying Smith decomposition to the Cartan matrix $A$ of the Lie algebra.
This procedure is explained in Appendix \ref{app:SmithNormalFormAppendix}. 

\subsection{Embedding map and projection matrix} \label{Appendix:ProjectionMatrix}

Let $\mathfrak{g}$ and $\mathfrak{h}$ be UV and IR gauge Lie algebras, and let $\widetilde{G}$ and $\widetilde{H}$ be the covering groups of $\mathfrak{g}$ and $\mathfrak{h}$ in the convention of Appendix~\ref{Appendix:RepresentationTheory}, respectively.
Let $\varphi: \mathfrak{h} \hookrightarrow \mathfrak{g}$ be the embedding of the IR gauge Lie algebra into the UV, and $\widetilde{\Phi}: \widetilde{H} \rightarrow \widetilde{G}$ be the corresponding group homomorphism, which need not be injective.
We denote $H_i^{\mathfrak h}$ and $H_a^{\mathfrak g}$ for the IR and UV Cartan bases, and $\omega_{\mathfrak h,j}$ and $\omega_{\mathfrak g,b}$ for the fundamental weights (including the unit integral abelian character when present).
From now on, we will follow this notation unless otherwise specified.

Given a Lie algebra $\mathfrak{g}$ and its Lie subalgebra $\mathfrak{h}$, the projection matrix maps weights of $\mathfrak{g}$ to weights of $\mathfrak{h}$.
Here, both the input and output of the projection matrices are written in terms of Dynkin labels.
We explain how one can evaluate the projection matrix from the matrix $M$ describing the embedding map $\varphi: \mathfrak{h} \hookrightarrow \mathfrak{g}$ on the Cartan generators and vice versa, once the Cartan bases are fixed.

If $H_{i}^{\mathfrak{h}}$ is a Cartan generator of $\mathfrak{h}$, $\varphi(H_{i}^{\mathfrak{h}})$ belongs to the chosen Cartan subalgebra of $\mathfrak{g}$
so that it is expressed as
    \begin{equation}
        \varphi(H_{i}^{\mathfrak{h}}) = \sum_{a} M_{ia} H_{a}^{\mathfrak{g}} \label{Equation:DecompositionofIRintoUV} 
    \end{equation}
for some $ M_{ia} $s where $H_{a}^{\mathfrak{g}}$ ($a = 1, 2, \cdots, \text{rank}(\mathfrak{g})$) are the Cartan generators of $\mathfrak{g}$. 
We call the matrix $M$ the \emph{embedding matrix}.
Then, if a UV weight $\nu$ restricts to the IR weight $\mu$, their evaluations on the chosen Cartan generators satisfy
    \begin{equation}
        \sum_a M_{ia}\nu(H_a^{\mathfrak g})=\mu(H_i^{\mathfrak h}) \, .  \label{Equation:UVIRWeightRelation}
    \end{equation}
On the other hand, the \emph{projection matrix} $P$ maps UV Dynkin coordinates to IR Dynkin and abelian charge coordinates: %
    \begin{equation}
        \sum_a P_{ia}\nu_a=\mu_i. \label{eq:ProjectionMatrixDefinition}
    \end{equation}
Rewriting Eq.~\eqref{Equation:UVIRWeightRelation}, one finds that 
    \begin{equation}
        \sum_a M_{ia}\omega_{\mathfrak g,b}(H_a^{\mathfrak g})=\sum_j P_{jb}\omega_{\mathfrak h,j}(H_i^{\mathfrak h}) \, . \label{eq:EmbeddingandProjectionMatrix} 
    \end{equation}
This explicitly shows the relation between the embedding map $\varphi$ represented by $ M $ and the projection matrix $P$.
Define the weight-evaluation matrices $F_{\mathfrak g}$ and $F_{\mathfrak h}$ with entries $(F_{\mathfrak g})_{ab}=\omega_{\mathfrak g,b}(H_a^{\mathfrak g})$ and $(F_{\mathfrak h})_{ij}=\omega_{\mathfrak h,j}(H_i^{\mathfrak h})$. The preceding relation is then a matrix equation:
    \begin{equation}
        M F_{\mathfrak g} = F_{\mathfrak h} P \, , 
    \end{equation}
where $M$ and $P$ are matrices whose entries are $M_{ia}$ and $P_{jb}$, respectively.

Let us demonstrate this using the Georgi-Glashow $SU(5)$ model broken to the SM as an example.
The IR Lie algebra $\mathfrak{h} = \mathfrak{su}(3) \oplus \mathfrak{su}(2) \oplus \mathfrak{u}(1)$ has 4 Cartan generators; 
$H_{1}^{\mathfrak{h}}$ and $H_{2}^{\mathfrak{h}}$ are Cartan generators of  $\mathfrak{su}(3)$, $H_{3}^{\mathfrak{h}}$ is a Cartan generator of $\mathfrak{su}(2)$, and $H_{4}^{\mathfrak{h}}$ represents the generator of $\mathfrak{u}(1)$. 
Also, the UV Lie algebra $\mathfrak{g} = \mathfrak{su}(5)$ also has 4 Cartan generators; let us label them $H_{a}^{\mathfrak{g}}$ ($a=1,\cdots,4$) and choose
    \begin{equation}
        \begin{aligned}
            H_{1}^{\mathfrak{g}} & = \frac{1}{2} \text{diag}(1, -1, 0, 0, 0) \,, \qquad & 
            H_{2}^{\mathfrak{g}} & = \frac{1}{2 \sqrt{3}} \text{diag}(1, 1, -2, 0, 0) \,, \\ 
            H_{3}^{\mathfrak{g}} & = \frac{1}{2 \sqrt{6}} \text{diag}(1, 1, 1, -3, 0) \,, \qquad & 
            H_{4}^{\mathfrak{g}} & = \frac{1}{2 \sqrt{10}} \text{diag}(1, 1, 1, 1, -4) \,. 
        \end{aligned}
    \end{equation} 
In this basis, 
    \begin{equation}
        \begin{aligned}
            \varphi(H_{1}^{\mathfrak{h}}) & = H_{1}^{\mathfrak{g}}  \,, \qquad & 
            \varphi(H_{2}^{\mathfrak{h}}) & = H_{2}^{\mathfrak{g}} \,, \\ 
            \varphi(H_{3}^{\mathfrak{h}}) & = - \frac{\sqrt{6}}{4} H_{3}^{\mathfrak{g}} + \frac{\sqrt{10}}{4} H_{4}^{\mathfrak{g}} \,, \qquad &  
            \varphi(H_{4}^{\mathfrak{h}}) & = \frac{\sqrt{10}}{4} H_{3}^{\mathfrak{g}} + \frac{\sqrt{6}}{4} H_{4}^{\mathfrak{g}} \,.
        \end{aligned}
    \end{equation}
Then the embedding matrix $M$ is given by
    \begin{equation}
        M = \left[ 
            \begin{matrix}
                1 & 0 & 0 & 0 \\ 
                0 & 1 & 0 & 0 \\ 
                0 & 0 & - \sqrt{6} / 4 & \sqrt{10} / 4 \\ 
                0 & 0 & \sqrt{10}/4 & \sqrt{6} / 4 
            \end{matrix}
        \right] \, .
    \end{equation}
We choose the fundamental weight matrices as follows: 
    \begin{equation}
        F_{\mathfrak h} = \left[ \displaystyle 
            \begin{matrix}
                \frac{1}{2} & 0 & 0 & 0 \\ 
                \frac{1}{2\sqrt{3}} & \frac{1}{\sqrt{3}} & 0 & 0 \\ 
                0 & 0 & \frac{1}{2} & 0 \\ 
                0 & 0 & 0 & 1 
            \end{matrix}
        \right], \qquad F_{\mathfrak g} = \left[ 
            \begin{matrix}
                \frac{1}{2} & 0 & 0 & 0 \\ 
                \frac{1}{2 \sqrt{3}} & \frac{1}{\sqrt{3}} & 0 & 0 \\ 
                \frac{1}{2 \sqrt{6}} & \frac{1}{\sqrt{6}} & \frac{3}{2 \sqrt{6}} & 0 \\ 
                \frac{1}{2\sqrt{10}} & \frac{1}{\sqrt{10}} & \frac{3}{2 \sqrt{10}} & \frac{2}{\sqrt{10}} 
            \end{matrix}
        \right] \,. \label{eq:UVIRFundamentalWeightChoices} 
    \end{equation}
Using \eqref{eq:EmbeddingandProjectionMatrix}, we obtain 
    \begin{equation}
        P_{1} = \left[
            \begin{matrix}
                1 & 0 & 0 & 0 \\ 
                0 & 1 & 0 & 0 \\ 
                0 & 0 & 0 & 1 \\ 
                \frac{1}{\sqrt{15}} & \frac{2}{\sqrt{15}} & \frac{3}{\sqrt{15}} & \frac{3}{2 \sqrt{15}} 
            \end{matrix} 
        \right] \,.
    \end{equation}
This matches the projection matrix used in \eqref{eq:SU5SMProjectionMatrix} except the last row.
In this example, one can replace the last column of $F_{\mathfrak h}$ by $(0,0,0,1/(2\sqrt{15}))^\top$, which amounts to using the integer-normalized generator $Y=\diag(2,2,2,-3,-3)$ rather than the trace-normalized generator. The angular period and the charge coordinate must be chosen consistently.
Then we obtain the same projection matrix used in Eq.~\eqref{eq:SU5SMProjectionMatrix}.

Next, we also demonstrate how one can obtain the embedding matrix from the projection matrix.
This time, we use the alternative projection matrix $P_{1}^{\prime}$ of the Georgi-Glashow model, given in \eqref{eq:SU5SMProjectionMatrixAlternative}.
Given the matrices \eqref{eq:UVIRFundamentalWeightChoices}, the solution to \eqref{eq:EmbeddingandProjectionMatrix} is given by
    \begin{equation}
        M = \left[ 
            \begin{matrix}
                \frac{1}{2} & \frac{\sqrt{3}}{2} & 0 & 0 \\ 
                \frac{1}{2\sqrt{3}} & - \frac{1}{6} & \frac{1}{3 \sqrt{2}} & \sqrt{\frac{5}{6}} \\ 
                - \frac{1}{2} & \frac{1}{2 \sqrt{3}} & \frac{2}{\sqrt{6}} & 0 \\ 
                5 & - \frac{5}{\sqrt{3}} &\frac{10}{\sqrt{6}} & - \sqrt{10} 
            \end{matrix}
        \right] \,.
    \end{equation}
The embedding of IR Cartan generators to the UV would be 
    \begin{equation}
        \begin{aligned}
            \varphi(H_{1}^{\mathfrak{h}}) & = \frac{1}{2} \text{diag}(1, 0, -1, 0, 0) \,, \qquad & 
            \varphi(H_{2}^{\mathfrak{h}}) & = \frac{1}{2 \sqrt{3}} \text{diag}(1, 0, 1, 0, -2) \,, \\ 
            \varphi(H_{3}^{\mathfrak{h}}) & = \frac{1}{2} \text{diag}(0, 1, 0, -1, 0) \,, \qquad & 
            \varphi(H_{4}^{\mathfrak{h}}) & = \text{diag}(2, -3, 2, -3, 2)  \,.
        \end{aligned}
    \end{equation}
This also clarifies our claim in Section \ref{SmithDecompositionGlobalStructure} that $P_{1}$ and $P_{1}'$ are equivalent.
In fact, $P_{1}$ and $ P_{1}^{\prime}$ correspond to the cases when the Higgs vev was chosen to be proportional to $\text{diag}(2, 2, 2, -3, -3)$, and $\text{diag}(2,-3,2,-3,2)$, respectively.

In the last expression $\varphi(H_4^{\mathfrak h})$ is already the integral generator of the chosen $U(1)$ circle. Dividing it by $2\sqrt{15}$ gives a trace-normalized Lie-algebra generator. The two conventions must not be interchanged while keeping the same period and integer charge labels; for the Smith calculation we use the integral normalization.

\subsection{Proof of Eq.~\eqref{eq:CenterEquations}} \label{GlobalStructureSimpleGroupProof}

We prove Eq.~\eqref{eq:CenterEquations} based on results of the previous subsections.
If $z$ is a generator of the center of $\widetilde{H}$, we ask for the smallest positive integer $k$ that satisfies
    \begin{equation}
        \widetilde{\Phi}(z^{k}) = 1 \, ,
    \end{equation}
where $ N $ is the order of $ z $.
As we discussed in Appendix \ref{app:Writing down Center and Identity elements}, 
we can write $z$ as 
    \begin{equation}
        z = \exp \left( \frac{2\pi i }{N} \sum_{i, j} c_{i} (\alpha_{i}^{\mathfrak{h} \vee})_{j} H_{j}^{\mathfrak{h}} \right) \, , 
    \end{equation}
where $c_{i}$ is the congruence vector associated with $z$.

Taking the $k$th power and using Eq.~\eqref{Equation:DecompositionofIRintoUV}, the condition $\widetilde{\Phi}(z^{k}) = 1$ can be written as
    \begin{equation}
       \exp \left( \frac{2\pi i k}{N} \sum_{i, j} c_{i} (\alpha_{i}^{\mathfrak{h} \vee})_{j} \sum_{a} M_{ja} H_{a}^{\mathfrak{g}} \right) =1  = \exp \left( 2\pi i \sum_{a, b} m_{b} (\alpha_{b}^{\mathfrak{g} \vee} )_{a} H_{a}^{\mathfrak{g}} \right) 
    \end{equation}
for any $ m_{b} \in \mathbb{Z} $, where we used Eq.~\eqref{Equation:CorootLattices} for the second equality.
Therefore, we see that there exist integers $ n_{b} $ such that
    \begin{equation}
        \frac{k}{N} \sum_{i, j} c_{i} (\alpha_{i}^{\mathfrak{h} \vee})_{j}  M_{ja} = \sum_{b} n_{b} (\alpha_{b}^{\mathfrak{g} \vee})_{a} \,. 
    \end{equation}
By multiplying both sides by $(\mu_{b}^{\mathfrak{g}})_{a}$ and using \eqref{eq:EmbeddingandProjectionMatrix}, we find that 
    \begin{equation}
        \frac{k}{N} \sum_{i, j, q} c_{i} (\alpha_{i}^{\mathfrak{h} \vee})_{j} P_{qb} (\mu_{q}^{\mathfrak{h}})_{j} = \frac{k}{N} \sum_{q} c_{q} P_{qb} = n_{b} \, . 
    \end{equation}
Therefore, 
    \begin{equation}
        \exp \left( \frac{2\pi i k}{N} \sum_{i, a, b} c_{i} P_{ia} (\alpha_{a}^{\mathfrak{g} \vee})_{b} H_{b}^{\mathfrak{g}} \right) = 1 \,, 
    \end{equation}
which proves Eq.~\eqref{eq:CenterEquations}. 

\subsection{Proof of (iii) in the box of Section \ref{NontrivialUVGSHiggsField}} 

\label{app:Proof_of_Section_3.2}

Consider a spontaneous symmetry breaking pattern $\widetilde{G} \rightarrow H_{0}$ which can be reproduced by a Higgs field in representation $\BV{R}$, whose vacuum expectation value is $v$.
In Section \ref{NontrivialUVGSHiggsField}, we have stated that $G \rightarrow H$ with $G \cong \widetilde{G} / \Gamma_{G}$ and $H \cong \widetilde{H} / \Gamma_{\text{tot}}$ can be reproduced by a Higgs field in the representation corresponding to the tensor product of finitely many copies of $\BV{R}$. During the discussion, we have used that the connected component of the invariant subgroup of $v \otimes \cdots \otimes v$ is exactly $H_{0}$. We prove this statement. 

Suppose there exists a generator $X \in \mathfrak{g}$ of the invariant subgroup of $v \otimes \cdots \otimes v$, yet $X$ does not leave $v$ invariant. Let the Lie group representation $\Pi$ of $\widetilde{G}$ satisfy the following for any value of $\theta$: 
    \begin{equation}
        \Pi(e^{i \theta X}) = e^{i \theta \BV{R}(X)} \, . 
    \end{equation}
By assumption,  
    \begin{equation}
        (\Pi \otimes \cdots \otimes \Pi)(e^{i \theta X}) (v \otimes \cdots \otimes v) = (v \otimes \cdots \otimes v) \label{Equation:GroupMultiplicationRestriction} 
    \end{equation}
for every $\theta \in \mathbb{R}$, but $\Pi(e^{i\theta X}) v \neq v$ for some $\theta$. Note that we define $\Pi \otimes \cdots \otimes \Pi$ as 
    \begin{equation}
        (\Pi \otimes \cdots \otimes \Pi)(g) = \Pi(g) \otimes \cdots \otimes \Pi(g) 
    \end{equation}
for any $g \in \widetilde{G}$ \cite{Hall2015}.
By differentiating \eqref{Equation:GroupMultiplicationRestriction} with respect to $\theta$, we have
    \begin{equation}
        (\BV{R} \otimes 1 \otimes \cdots \otimes 1 + 1 \otimes \BV{R} \otimes \cdots \otimes 1 + \cdots + 1 \otimes 1 \otimes \cdots \otimes \BV{R})(X)(v \otimes \cdots \otimes v) = 0 \, . 
    \end{equation}
This can be satisfied only when $\BV{R}(X)v = 0$, but this leads to $\Pi(e^{i \theta X}) v  = v$ for every $\theta \in \mathbb{R}$, contradicting our assumptions. Therefore, the connected component of the invariant subgroup of $v \otimes \cdots \otimes v$ is exactly $H_{0}$.

\section{Smith Normal Form and Cokernels} \label{app:SmithNormalFormAppendix} 

As explained in the main text, Smith decomposition is roughly a generalized version of `diagonalization'.
Given an $m \times n$ integer matrix $A$, we decompose it into 
    \begin{equation}
        A = VDU^{-1} ~~~~~~(V \in GL(m; \mathbb{Z}),~~ U \in GL(n; \mathbb{Z})) \, , 
    \end{equation}
where $D$ is a `diagonal' $m \times n$ integer matrix, such that $D_{ij} = 0$ whenever $i \neq j$, and $D_{i, i}$ divides $D_{i+1, i+1}$.
Also, $V$ and $U$ have determinant $\pm 1$, hence are invertible.
Note that even when $m = n$, $U$ and $V$ need not equal one another. 
They describe independent changes of basis in the domain and codomain, respectively, whereas ordinary diagonalization uses the same change of basis in both spaces.
In this appendix, we explain how one can understand Smith decomposition, and how we can apply this to probe the global structure of a compact semisimple Lie group.

\subsection{An intuitive picture on Smith decomposition}

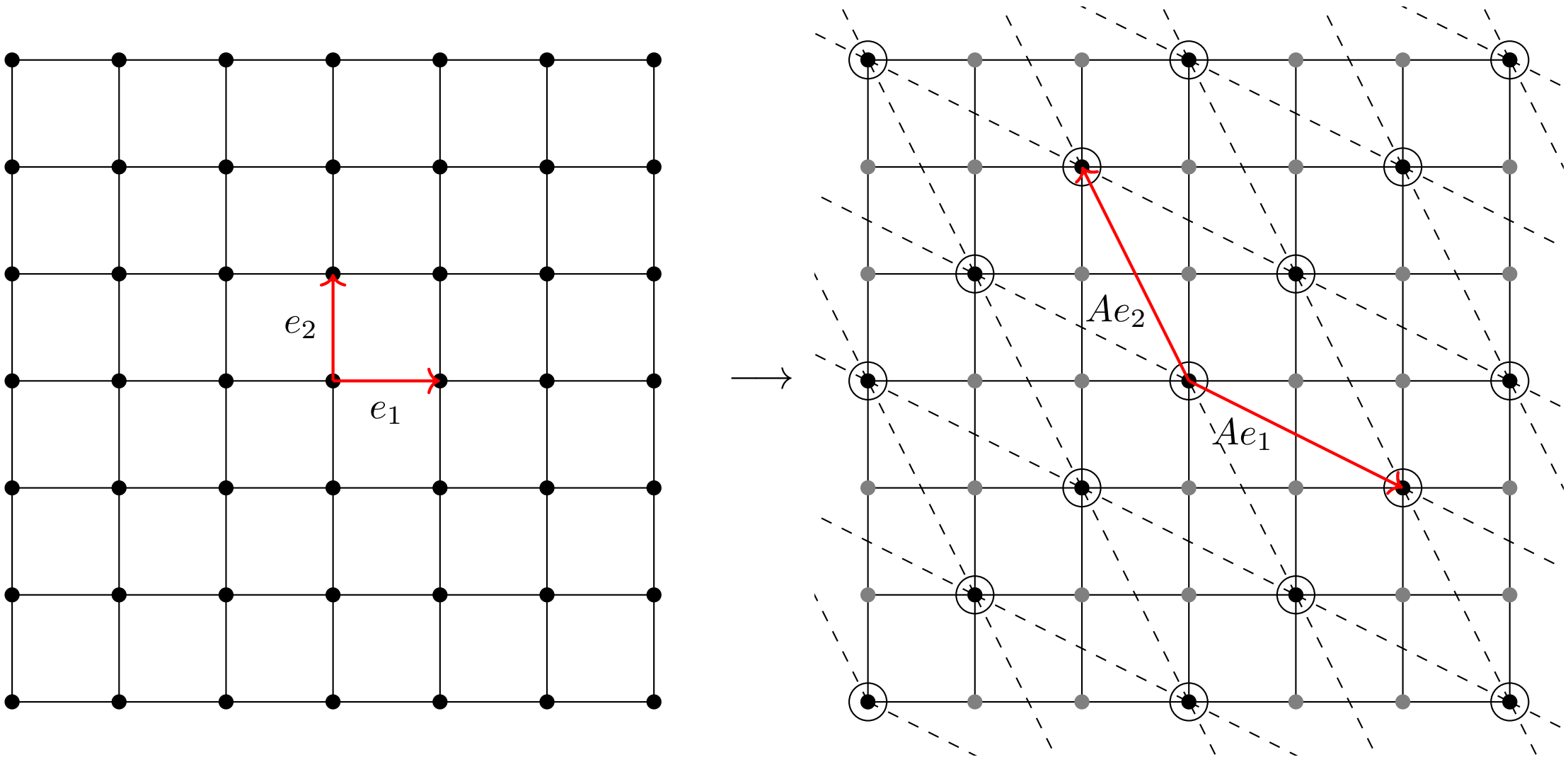
\begin{figure}[t]
    \centering
    \begin{tikzpicture}[scale=1]
    \begin{scope}
        \clip (-0.5,-0.5) rectangle(6.5cm, 6.5cm);
        
        \draw (0,0) grid (6,6);
        \foreach \x in {0,...,6}
        \foreach \y in {0,...,6}
        {
        \fill (\x,\y) circle (2pt);
        }

        \draw[->, red, thick] (3, 3) -> (4, 3); 
        \draw[->, red, thick] (3, 3) -> (3, 4);

        \node[font=\small] at (2.7, 3.5) {$e_{2}$};
        \node[font=\small] at (3.5, 2.7) {$e_{1}$};

    \end{scope}
    
        \node at (7,3) {$\longrightarrow$};
    \draw (8,0) grid (14,6);

    \begin{scope}[shift={(11,3)}]
    \clip (-3.5, -3.5) rectangle(3.5cm, 3.5cm);
    \foreach \x in {-3, ..., 3} 
    \foreach \y in {-3, ..., 3} 
    {
        \fill [fill=black!50] (\x, \y) circle (2pt); 
    }
    \foreach \x in {-3, ..., 3} 
    \foreach \y in {-3, ..., 3}
    {
        \fill (2*\x-\y, -\x+2*\y) circle (2pt);
    }
    \foreach \x in {-3,...,3}
    \foreach \y in {-3,...,3}
    {
        \draw (2*\x-\y,-\x+2*\y) circle (5pt);  
    }

    \foreach \x in {-3, ..., 3}
    \foreach \y in {-3, ..., 3} 
        {
        \draw[-, dashed] (2*\x-\y, -\x+2*\y) ->(2*\x-\y + 2, -\x+2*\y-1);
        \draw[-, dashed] (2*\x-\y, -\x+2*\y) ->(2*\x-\y - 1, -\x+2*\y+2);
        }

        \draw [->, red, thick] (0,0)->(2, -1);
        \draw [->, red, thick] (0,0)->(-1, 2);
        
        \node[font=\small] at (0.5, -0.5) {$Ae_{1}$}; 
        \node[font=\small] at (-0.68, +0.65) {$Ae_{2}$};
    \end{scope}
    \end{tikzpicture} 
    \caption{The transformation from $\mathbb{Z}^{2}$ to $\mathbb{Z}^{2}$, by the matrix $A$ defined in \eqref{SimpleTransformationMatrix}. The dashed line on the right hand side indicates the image of the transformation $A$. Note that the basis $\crl{e_{1}, e_{2}}$ is mapped to $\crl{Ae_{1}, Ae_{2}}$ in the new lattice. Points of the new lattice $\mathbb{Z}^{2}$ that are included in the image of $A$ are indicated by a big circle. }
    \label{IntegerMatrixTransformation}
\end{figure}

Given a map between integer lattices, Smith decomposition helps us efficiently organize the points on the codomain lattices in terms of the cokernels. 
To demonstrate this, consider the following transformation matrix $A$ from $\mathbb{Z}^{2}$ to $\mathbb{Z}^{2}$: 
    \begin{equation}
        A = \left[
            \begin{matrix}
                2 & -1 \\ 
                -1 & 2 
            \end{matrix}
        \right] \label{SimpleTransformationMatrix} 
    \end{equation} 
with $ \det A  = 3 $. Now, let us call the former $\mathbb{Z}^{2}$ lattice the `old' lattice, and the latter one the `new' lattice. Then as one can see explicitly in Figure~\ref{IntegerMatrixTransformation}, not all of the points in the new lattice are included in the image of $A$. For example, points such as $(1, 0)$ and $(0, 1)$ are not included in the image.

Roughly, this is because 
the image $ A \mathbb{Z}^{2} $ of the old lattice is much sparser than the new $\mathbb{Z}^{2}$ lattice.
When a unit cell of the old lattice is mapped to the new lattice, it becomes a parallelogram in the new lattice of area $\vert \det A \vert = 3$, as indicated in Figure \ref{IntegerMatrixTransformation}.
From here, we can also conclude that
    \begin{equation}
        \mathbb{Z}^{2} / A\mathbb{Z}^{2} \cong \mathbb{Z}_{3}. 
    \end{equation}
This means that the new $\mathbb{Z}^{2}$ is partitioned into three sets, namely $C_{0}$, $C_{1}$ and $C_{2}$ which correspond to $0$, $1$ and $2$ in $\mathbb{Z}_{3}$.
This $ \mathbb{Z}_{3} $ is called the \emph{cokernel} of $A$.
If we let $e_{1}$ and $e_{2}$ be the basis of the old $\mathbb{Z}^{2}$ lattice, then $C_{i}$ can be defined as follows: 
    \begin{equation}
        \begin{aligned}
            C_{0} & \equiv \crl{m_{1} Ae_{1} + m_{2} Ae_{2} ~ \middle| ~ m_{1}, m_{2} \in \mathbb{Z}} \,, \\ 
            C_{2} & \equiv \crl{m_{1} Ae_{1} + m_{2} Ae_{2} + (1, 0) ~ \middle| ~ m_{1}, m_{2} \in \mathbb{Z}} \,, \\ 
            C_{1} & \equiv \crl{m_{1} Ae_{1} + m_{2} Ae_{2} + (0, 1) ~ \middle| ~ m_{1}, m_{2} \in \mathbb{Z}} \,. 
        \end{aligned}
    \end{equation}

However, the definition of this partition is rather ad-hoc; it relies on choosing a point for each $C_{i}$.
If the dimension of the lattices increases, finding such points would be computationally challenging.
The Smith decomposition provides a systematical approach to this classification, which we discuss in detail below.

\begin{figure}[t]
    \centering
    \begin{tikzpicture}[scale=1]
    \begin{scope}
        \clip (-0.5,-0.5) rectangle(6.5cm, 6.5cm);
        
        \draw (0,0) grid (6,6);
        \foreach \x in {0,...,6}
        \foreach \y in {0,...,6}
        {
        \fill (\x,\y) circle (2pt);
        }

        \draw[->, blue, thick] (3, 3) -> (4, 4); 
        \draw[->, blue, thick] (3, 3) -> (4, 5);

        \node[font=\small] at (3.6, 3.35) {$e_{1}'$};
        \node[font=\small] at (3.4, 4.4) {$e_{2}'$};

    \end{scope}
    
        \node at (7 , 3) {$\longrightarrow$};
    \draw (8,0) grid (14,6);

    \begin{scope}[shift={(11,3)}]
    \clip (-3.5, -3.5) rectangle(3.5cm, 3.5cm);
    \foreach \x in {-3, ..., 3} 
    \foreach \y in {-3, ..., 3} 
    {
        \fill [fill=black!50] (\x, \y) circle (2pt); 
    }
    \foreach \x in {-3, ..., 3} 
    \foreach \y in {-3, ..., 3}
    {
        \fill (2*\x-\y, -\x+2*\y) circle (2pt);
    }
    \foreach \x in {-3,...,3}
    \foreach \y in {-3,...,3}
    {
        \draw (2*\x-\y,-\x+2*\y) circle (5pt);  
    }

    \foreach \x in {-3, ..., 3}
    \foreach \y in {-3, ..., 3} 
        {
        \draw[-, dashed] (2*\x-\y, -\x+2*\y) ->(2*\x-\y + 1, -\x+2*\y+1);
        \draw[-, dashed] (2*\x-\y, -\x+2*\y) ->(2*\x-\y , -\x+2*\y-3);
        }

        \draw [->, blue, thick] (0,0)->(1,1);
        \draw [->, blue, thick] (0,0)->(0, 3);
        
        \node[font=\small] at (0.3, 0.8) {$Ae_{1}'$}; 
        \node[font=\small] at (-0.4, 1.5) {$Ae_{2}'$};
    \end{scope}
    \end{tikzpicture} 
    \caption{The transformation from $\mathbb{Z}^{2}$ to $\mathbb{Z}^{2}$, by the matrix $A$ defined in \eqref{SimpleTransformationMatrix} after the basis transformation indicated as in \eqref{Equation:SmithChange}. The new basis vectors of the old $\mathbb{Z}^{2}$ lattice are drawn in the figure by a blue arrow. After these two basis transformations, the basis of the new $\mathbb{Z}^{2}$ lattice and $A \mathbb{Z}^{2}$ align with each other, helping us to organize points according to the cokernel $\mathbb{Z}^{2} / A\mathbb{Z}^{2} \cong \mathbb{Z}_{3}$ of this map. }
    \label{SmithNormalFormIllustration}
\end{figure}
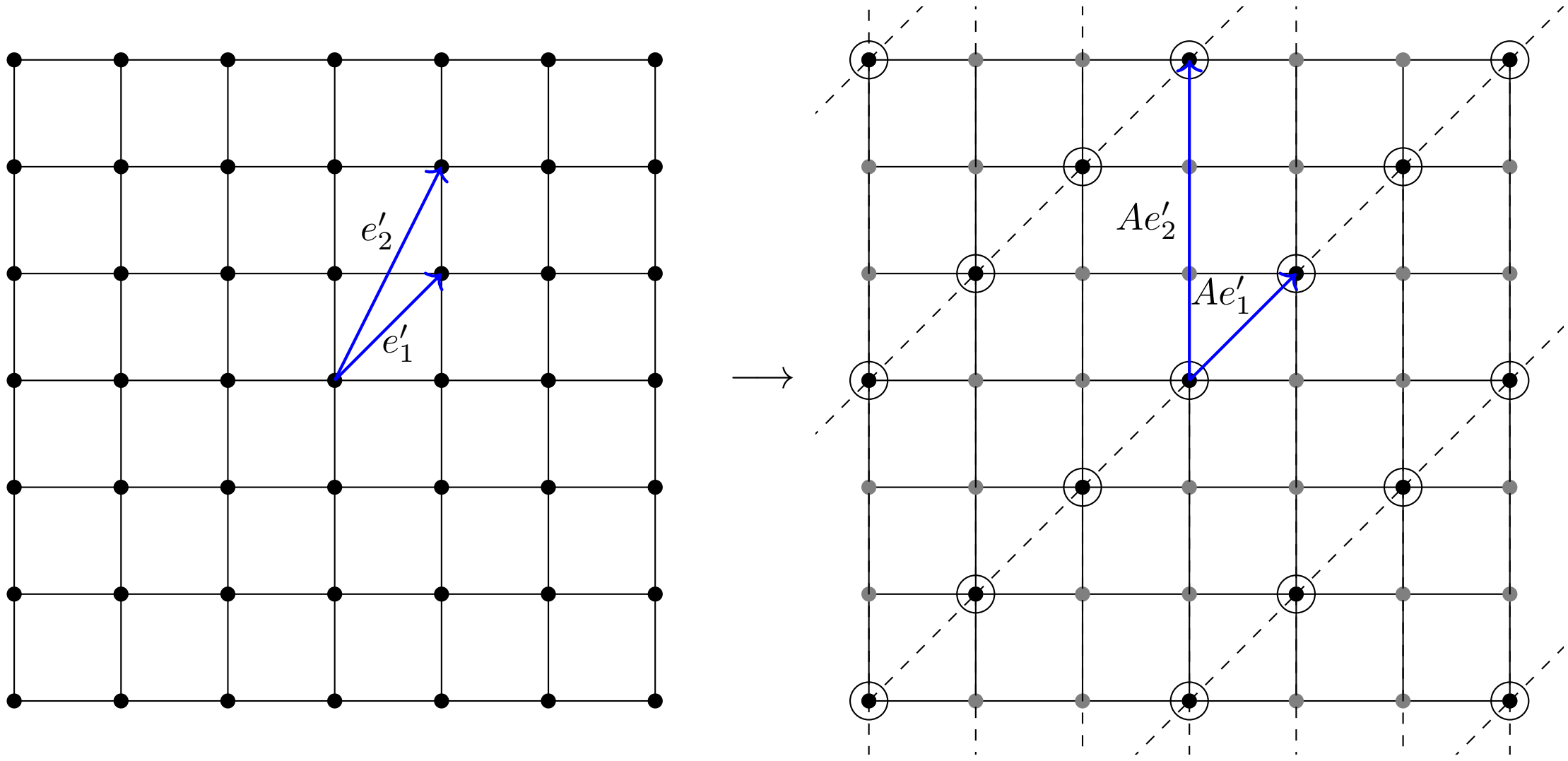

The Smith decomposition on $A$ writes the matrix as $A = VDU^{-1}$;
 for this example, 
    \begin{equation}
        V = \left[ 
            \begin{matrix}
                1 & 0 \\ 
                1 & 1 
            \end{matrix}
        \right], \quad D = \left[ 
            \begin{matrix}
                1 & 0 \\ 
                0 & 3 
            \end{matrix}
        \right], \quad U = \left[ 
            \begin{matrix}
                1 & 1 \\ 
                1 & 2 
            \end{matrix}
        \right] \, . \label{Equation:SmithChange} 
    \end{equation}
Here, we can understand $U$ and $V$ as the basis transformations in the old and new $\mathbb{Z}^{2}$ lattices, respectively.
Let $e_{i}'$ and $\hat{e}_{j}'$ denote the $i$th column
of $U$ and the $j$th column of $V$, respectively.
Then one can see that any $x$ in the new $\mathbb{Z}^{2}$ lattice can be written by 
    \begin{equation}
        x = n_{1} \hat{e}_{1}' + n_{2} \hat{e}_{2}' \,, \qquad  n_{1} \,, n_{2} \in \mathbb{Z}  \, .
    \end{equation}
Moreover, $x \in C_{i}$ whenever $n_{2} \equiv i \smod 3$.
Since we do not even have to identify the points in the `parallelogram', this means that we can classify the points just by looking at the coefficients in this basis.
Note that
    \begin{equation}
        Ae_{1}' = \hat{e}_{1}' \,, \qquad Ae_{2}' = 3\hat{e}_{2}' \,,
    \end{equation}
so the image of $A$ indeed corresponds to the points with $n_{2} \equiv 0 \smod 3$. The basis transformations done by $U$ and $V$ are represented in Figure \ref{SmithNormalFormIllustration}. 
Therefore, the Smith decomposition helps us to organize points in terms of the cokernels of the map $A$. 

\paragraph{Congruence Vectors.} 

The classification described above can be made more efficiently, by introducing the congruence vector $ c $.
If we had a vector $c$ 
such that $ c \cdot \hat{e}_{1}\prime = 0 $ but $ c \cdot \hat{e}_{2}\prime = 1 $, 
then for an arbitrary vector $ \mu $ in the new lattice space, $c \cdot \mu$ only captures the coefficient of $\mu$ with respect to $\hat{e}_{2}$.
Then we can easily conclude that $\mu$ is in $C_{i}$ whenever $c \cdot \mu \equiv i \smod 3$. 

The congruence vector $c$ corresponds to the $2$nd row of $V^{-1}$. 
This can be shown from the fact that, since $V^{-1} V = I$, the $i$th row of $V^{-1}$ is orthogonal to every column of $V$ except the $i$th one, whose inner product with the $i$th row is exactly $1$. 

We can generalize the above construction straightforwardly for a general $ m \times m $ matrix $ A = VDU^{-1} $ whose Smith decomposition is given with $D = \text{diag}(d_{1}, \cdots, d_{m})$.
Denoting the $i$th column of $V$ as $\hat{e}_{i}'$, the image of $A$ in the new lattice becomes
    \begin{equation}
        \crl{d_{1} n_{1} \hat{e}_{1}' + \cdots d_{m} n_{m} \hat{e}_{m}' ~|~n_{i} \in \mathbb{Z}}. \label{Equation:GeneralImageofA}
    \end{equation}
If $d_{i} \neq 0$, 
let $c_{i}$ be the $i$th row of $V^{-1}$. Then for any $\mu$ in the new lattice, $\mu$ is in Eq.~\eqref{Equation:GeneralImageofA} if and only if
    \begin{equation}
        c_{i} \cdot \mu \equiv 0 \smod d_{i}
    \end{equation}
for each $c_{i}$ such that $d_{i} \neq 0$.

\subsection{Smith decomposition and center charges}

So far, our discussion in the previous section was purely mathematical.
By identifying the `old' and `new' lattices as the root lattice and the weight lattice of a compact semisimple Lie algebra $\mathfrak{g}$ respectively, the matrix $A$ is interpreted as the transpose of the Cartan matrix of $\mathfrak{g}$, as discussed in Appendix \ref{Appendix:CartanMatrixFundamentalWeights}.

In the example discussed in the previous subsection, $\mathfrak{g} = \mathfrak{su}(3)$ and we define center charge as $ Q = c \cdot \mu $, since the weight belongs to the root lattice if and only if $Q \equiv 0 \, \smod 3 $. 

In general, given a compact semisimple Lie algebra $\mathfrak{g}$ and its Cartan matrix $A_{\mathfrak{g}}$, let the Smith decomposition of its transpose be $A_{\mathfrak{g}}^{\top} = S\Delta_{\mathfrak{g}} T^{-1}$, where $\Delta_{\mathfrak{g}} = \text{diag}(d_{1}, \cdots, d_{r})$.
Here, to make a tighter notational consistency with the main text, we use $ S $, $ T$, and $ \Delta_{\mathfrak{g}} $ instead of $ V $, $ U$, and $ D $.
Then, its center charge is defined by  
    \begin{equation}
        \BV{Q} = (c_{1} \cdot \mu \smod d_{1}, \cdots, c_{r} \cdot \mu\smod d_{r}) \, , 
    \end{equation}
where we write the $i$th row of $S^{-1}$ as $c_{i}$. 
We list the congruence vectors of compact simple Lie algebras in Table \ref{tab:CongruencyVectorTable}, obtained from this method.

\subparagraph{Example 1.} Let us examine $\mathfrak{su}(5)$ as a demonstration. The Cartan matrix $A$ of this Lie algebra is given as 
    \begin{equation}
        A = \left[
            \begin{matrix}
                2 & -1 & 0 & 0 \\ 
                -1 & 2 & -1 & 0 \\ 
                0 & -1 & 2 & -1 \\ 
                0 & 0 & -1 & 2 
            \end{matrix}
        \right] \,
    \end{equation}
and the Smith decomposition of its transpose is 
    \begin{equation}
        S^{-1} = \left[ 
            \begin{matrix}
                1 & 1 & 1 & 1 \\ 
                1 & 2 & 2 & 2 \\ 
                1 & 2 & 3 & 3 \\ 
                1 & 2 & 3 & 4 
            \end{matrix}
        \right], \qquad 
        T = \left[ 
            \begin{matrix}
                1 & 0 & 0 & -1 \\ 
                0 & 1 & 0 & -2 \\ 
                0 & 0 & 1 & -3 \\ 
                0 & 0 & 0 & 1 
            \end{matrix}
        \right], \qquad \Delta_{\mathfrak{g}} = \left[ 
            \begin{matrix}
                1 & 0 & 0 & 0 \\ 
                0 & 1 & 0 & 0 \\ 
                0 & 0 & 1 & 0 \\ 
                0 & 0 & 0 & 5
            \end{matrix}
        \right] .
    \end{equation}
If we let the weight lattice and root lattice of $\mathfrak{su}(5)$ be $P$ and $Q$ respectively, then the diagonal entry $5$ of $D$ indicates that $P / Q \cong \mathbb{Z}_{5}$. 
Since the $5$ is in the last column, we identify the last row of $S^{-1}$, $(1, 2, 3, 4)$, as a congruence vector of $\mathfrak{su}(5)$ associated with the $ \mathbb{Z}_{5}$ factor. 

\subparagraph{Example 2.}

Another nontrivial example is $\mathfrak{g}=\mathfrak{so}(8)$.
The Cartan matrix of this Lie algebra is %
    \begin{equation}
        A_{\mathfrak{g}} = \left[ 
           \begin{matrix}
                2 & -1 & 0 & 0 \\ 
                -1 & 2 & -1 & -1 \\ 
                0 & -1 & 2 & 0 \\ 
                0 & -1 & 0 & 2 
            \end{matrix}
        \right] . \label{Equation:SO8Cartan} 
    \end{equation}

The Smith decomposition of $A_{\mathfrak{g}}^{\top}$ is as follows: 
    \begin{equation}
        S^{-1} = \left[ 
            \begin{matrix}
                2 & 3 & 2 & 2 \\ 
                1 & 2 & 1  &1 \\ 
                1 & 2 & 2 & 1 \\ 
                1 & 2 & 1 & 2 
            \end{matrix}
        \right], \qquad T = \left[ 
            \begin{matrix}
                1 & 0 & -1 & -1 \\ 
                0 & 1 & 0 & 0 \\ 
                0 & 0 & 1 & 0 \\ 
                0 & 0 & 0 & 1 
            \end{matrix}
        \right], \qquad \Delta_{\mathfrak{g}} = \left[ 
            \begin{matrix}
                1 & 0 & 0 & 0 \\ 
                0 & 1 & 0 & 0 \\
                0 & 0 & 2 & 0 \\ 
                0 & 0 & 0 & 2 
            \end{matrix}
        \right] . \label{Equation:SO8CartanSmith} 
    \end{equation}
From the diagonal entries of $\Delta_{\mathfrak{g}}$, we observe that the center is $\mathbb{Z}_{2} \times \mathbb{Z}_{2}$.
The last two entries of $\Delta_{\mathfrak{g}}$ are nontrivial, so the last two rows of $S^{-1}$ will serve as appropriate congruence vectors;
$c_{1} = (1, 2, 2, 1)$ and $c_{2} = (1, 2, 1, 2)$ are the congruence vectors for the first and second $\mathbb{Z}_{2}$ factors in the center, respectively.

Hence, given a weight $\mu = [\mu_{1}, \mu_{2}, \mu_{3}, \mu_{4}]$ for $\mathfrak{so}(8)$, its center charge $(Q_{1}, Q_{2})$ is determined as follows: 
    \begin{equation}
        \begin{aligned}
            Q_{1}  = c_{1} \cdot \mu = \mu_{1} + \mu_{4} \smod 2 \,, &&   
            Q_{2} = c_{2} \cdot \mu = \mu_{1} + \mu_{3} \smod 2 \,. 
        \end{aligned}
    \end{equation}
That is, the fundamental representation $[1, 0, 0, 0]$ has center charge $(1, 1)$. On the other hand, the spinor representation $[0, 0, 0, 1]$ has center charge $(1, 0)$ while its antispinor representation $[0,0,1,0]$ has center charge $(0, 1)$.

\section{Long Exact Sequences of Homotopy Groups} \label{Appendix:LESofHomotopyGroups}

Given a UV gauge group $G$ and an IR gauge group $H$, $\pi_{i}(G/H)$ is the equivalence class of the map $S^{i} \rightarrow G/H$, where $ S^{i}$ is the $i$-dimensional sphere.
We say maps $f$ and $g$ are in the same equivalence class if one can continuously deform $f$ to $g$.
In principle, if one knows about the space $G/H$, one can evaluate $\pi_{i}(G/H)$ by using this definition.
However, the involved processes are quite tedious and usually hard to evaluate.  %
Here, the method of using exact sequences can help. 
In the following, we define an exact sequence and explain some elementary consequences of exactness.

\begin{figure}[t]
        \centering
        \includegraphics[width=0.75\linewidth]{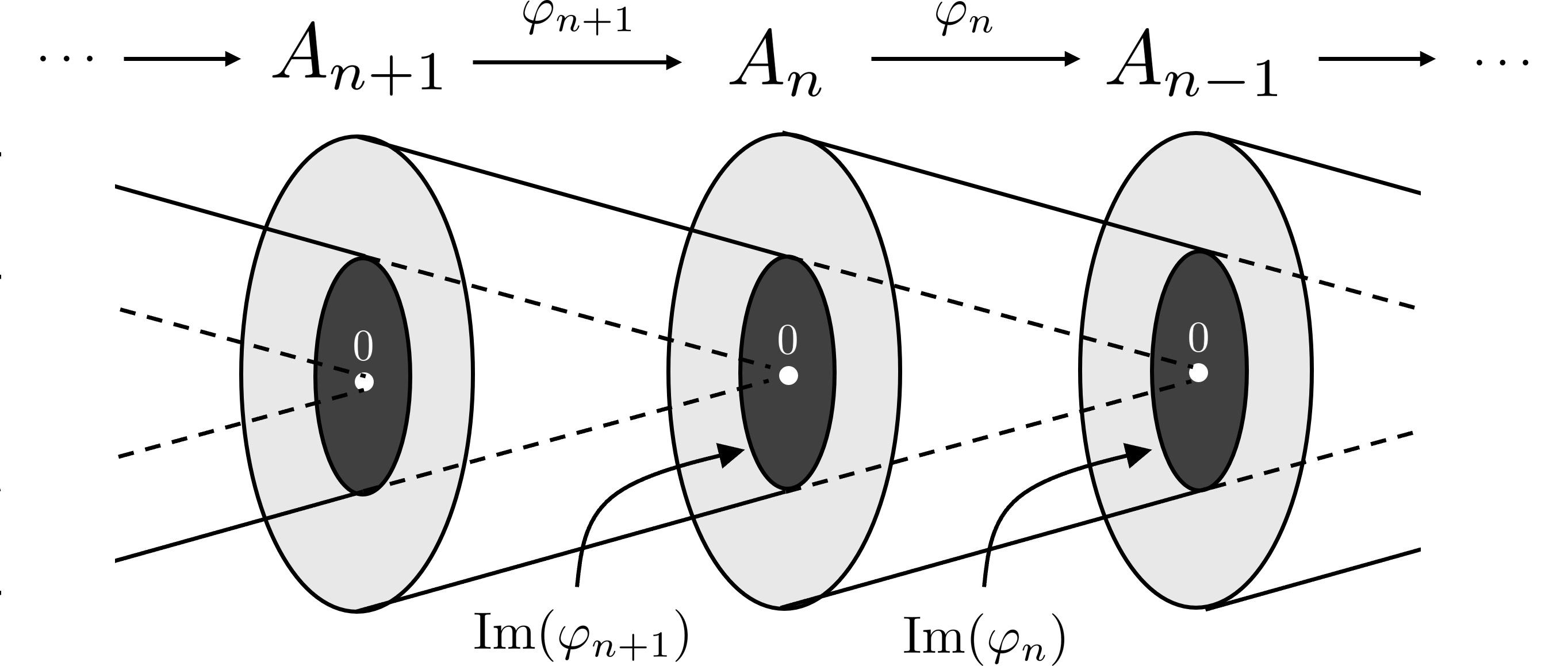}
        \caption{The diagram explaining about the exact sequence.
        Here, gray and dark shaded regions indicate the domain and image of the map, respectively, and they are connected by a solid line. 
        Dashed lines denote how the image $ \varphi_{n+1}$ is mapped by $ \varphi_{n}$ onto $ A_{n-1}$ which should be the trivial element by definition.
        (This figure is adapted from \cite{exact_sequence}.) 
        }
        \label{fig:ExactSequenceExplanation}
    \end{figure}

Consider the following sequence of abelian groups:
    \begin{equation}
        \begin{tikzcd}
            \cdots \arrow[r] & A_{n+1} \arrow[r, "\varphi_{n+1}"] & A_{n} \arrow[r, "\varphi_{n}"] & A_{n-1} \arrow[r, "\varphi_{n-1}"] & A_{n-2} \arrow[r] & \cdots \, , 
        \end{tikzcd}
    \end{equation}
where $\varphi_{n}: A_{n} \rightarrow A_{n-1}$ is a group homomorphism for each $\varphi_{n}$. We say this sequence is exact, if $\text{Im}(\varphi_{n}) = \text{Ker}(\varphi_{n-1})$. 
In particular, 
for any $a \in A_{n}$, $\varphi_{n}(a)$ is mapped to a trivial element of $A_{n-2}$ by $\varphi_{n-1}$. Said otherwise, $(\varphi_{n-1} \circ \varphi_{n})(a) = 0$ for all $a \in A_{n}$.
See Figure~\ref{fig:ExactSequenceExplanation} for the diagrammatic understanding of the exact sequence.

This property imposes a strong constraint on the maps $\varphi_{n}$ and $\varphi_{n-1}$, if one of the abelian groups in the exact sequence is trivial. One typical case is as follows: 
    \begin{equation}
        \begin{tikzcd}
            \cdots \arrow[r] & A_{n} \arrow[r, "\varphi_{n}"] & A_{n-1} \arrow[r, "\varphi_{n-1}"] & 0 \arrow[r] & \cdots 
        \end{tikzcd}
    \end{equation}
Since $\varphi_{n-1}: A_{n-1} \rightarrow 0$, $\text{Ker}(\varphi_{n-1}) = A_{n-1} $. Then $\reviewedit{\text{Im}(\varphi_n)=A_{n-1}}$, so $\varphi_{n}$ is necessarily surjective.

Another typical case is as follows: 
    \begin{equation}
        \begin{tikzcd}
            \cdots \arrow[r] & 0 \arrow[r, "\varphi_{n+1}"] & A_{n} \arrow[r, "\varphi_{n}"] & A_{n-1} \arrow[r] & \cdots 
        \end{tikzcd}
    \end{equation}
Since $\text{Im}(\varphi_{n+1})=0$, $\text{Ker}(\varphi_{n})$ is trivial, and hence $\varphi_{n}$ is necessarily injective.

One can consider when these two situations occur at the same time.
That is, we have the following part in the exact sequence: 
    \begin{equation}
        \begin{tikzcd}
            \cdots \arrow[r] & 0 \arrow[r, "\varphi_{n+1}"] & A_{n} \arrow[r, "\varphi_{n}"] & A_{n-1} \arrow[r, "\varphi_{n-1}"] & 0 \arrow[r] & \cdots 
        \end{tikzcd}
    \end{equation}
From our previous observation, we conclude $\varphi_{n}$ is bijective and $A_{n}$ is isomorphic to $A_{n-1}$.

One might also wonder what happens if we have the following exact sequence: 
    \begin{equation}
        \begin{tikzcd}
            \cdots \arrow[r] & 0 \arrow[r, "\varphi_{m+1}"] & A_{m} \arrow[r, "\varphi_{m}"] & 0 \arrow[r] & \cdots 
        \end{tikzcd}
    \end{equation}
In this case, we can show $ A_{m} = 0 $ as follows:
\begin{equation}
      0 = \text{Im}(\varphi_{m}) \cong  A_{m} / \text{Ker}(\varphi_{m}) =   A_{m} / \text{Im}(\varphi_{m+1}) = A_{m} \, , \label{FirstIsomorphismTheorem}
    \end{equation}
where we have used the fundamental homomorphism theorem in the second relation and the definition of the exact sequence in the third equality.

\section{Tables}\label{sec:GlobalStructureTables}

Here, we summarize the global structures for various SSB patterns that appear in the literature in Tables~\ref{tab:FamousSSBPatterns} to \ref{tab:F4SSB}, including selected exceptional groups $E_{6}$, $E_{7}$, $E_{8}$ and $F_{4}$. 
The $G_2$ rows are not yet included in the present draft. 

Given a Lie algebra SSB pattern, we evaluate the possible pair of UV global structure and IR global structure. For concreteness, in most of our examples the IR gauge group's Lie algebra $\mathfrak{h}$ is a maximal Lie subalgebra of the UV Lie algebra $\mathfrak{g}$, i.e. if there is any Lie algebra $\mathfrak{t}$ of $\mathfrak{g}$ that contains $\mathfrak{h}$ as its Lie subalgebra, then either $\mathfrak{t} = \mathfrak{h}$ or $\mathfrak{t} = \mathfrak{g}$. If the IR Lie algebra $\mathfrak{h}$ is not a maximal Lie subalgebra of $\mathfrak{g}$, one can select a maximal Lie subalgebra $\mathfrak{m}$ of $\mathfrak{g}$ that $\mathfrak{h}$ belongs to, and proceed again.

We explain the notation used in the tables. First, the congruence vectors for each compact simple Lie algebra are defined according to Table~\ref{tab:CongruencyVectorTable}. These are obtained by applying Smith decomposition to the Cartan matrix of each compact simple Lie algebra. The components are in the same order as the rows and columns of the Cartan matrix.  These agree with the preexisting literature, e.g. \cite{LieART}.

Next, the generator of the center of each compact Lie group is uniformly written as $z$. For example, the $\mathbb{Z}_{3}$ center of $SU(3)$ is written as $z$, which satisfies $z^{3} = 1$.\footnote{Note that this naturally has ambiguities: the generator of $\mathbb{Z}_{3}$ could either be $e^{2\pi i /3} I_{3}$ or $e^{4\pi i /3} I_{3}$. However, unless there are two different identifications acting on the same center of each simple group, we will not distinguish among them.} One exception is the $U(1)$ group, which is technically neither simple nor semisimple. We will write the elements explicitly as $e^{i \alpha}$. 

If the IR gauge group possesses multiple generators of the center, we will distinguish them by attaching subscripts or $'$. One example is $\text{Spin}(2n)$ for even $n$. Its center is $\mathbb{Z}_{2} \times \mathbb{Z}_{2}$, so we will label the generator of each $\mathbb{Z}_{2}$ factor group as $z_{A}$ and $z_{B}$. 

Also, if the IR gauge group contains $U(1)$ factors, the IR identification is defined after absorbing quotient factors that are only contained in the $U(1)$ factor. For example, the $U(1)$ factor in $SO(10) \rightarrow SU(5) \times U(1) / \mathbb{Z}_{5}$ picks up $\mathbb{Z}_{2}$ quotient from the UV global structure, but the IR identification is defined after identifying $U(1) / \mathbb{Z}_{2}$ as $U(1)$. 

The tables in this section are derived from applying Smith decomposition to the projection matrices listed in \cite{Yamatsu2015}. We then list the possible UV global structure and IR global structure for each selected Lie algebra embedding.
For an explicit map of $H$ into $G$, see \cite{Antoneli2012} for $G = SU(n)$, $SO(n)$ and $Sp(n)$. The exceptional compact simple Lie group cases are described in \cite{ExceptionalLieGroups}. 
\newpage 

\begin{table}[H]
    \centering
    \begin{tabular}{|c|c|}
         \hline 
         \rowcolor{lightgray}
         \multicolumn{2}{|c|}{$\mathfrak{su}(5) \rightarrow \mathfrak{su}(3) \oplus \mathfrak{su}(2) \oplus \mathfrak{u}(1)$} \\
         \hline 
         Lie Group SSB pattern & IR Identification \\ 
         \hline 
         \multirow{2}{*}{$\displaystyle SU(5) \rightarrow \frac{SU(3) \times SU(2) \times U(1)}{\mathbb{Z}_{6}}$}  & \\ 
          & $(z_3, 1, 1) \sim (1, 1, e^{2\pi i /3})$ \\ 
        \cline{1-1}
        \multirow{2}{*}{$\displaystyle \frac{SU(5)}{\mathbb{Z}_{5}} \rightarrow \frac{SU(3) \times SU(2) \times U(1)}{\mathbb{Z}_{6}}$}  & $(1,z_2, 1) \sim (1,1, e^{2\pi i /2})$ \\ 
          & \\ 
        \hline 
        \rowcolor{lightgray} 
        \multicolumn{2}{|c|}{$\mathfrak{so}(10) \rightarrow \mathfrak{so}(6) \oplus \mathfrak{so}(4)$}\\ 
        \hline 
        Lie Group SSB pattern & IR Identification \\ 
        \hline 
         $\text{Spin}(10) \rightarrow \displaystyle \frac{\text{Spin}(6) \times \text{Spin}(4)}{ \mathbb{Z}_{2}}$  & $(-1,-1)\sim(1,1)$ \\
        \cline{1-2}
        \multirow{2}{*}{$SO(10) \rightarrow SO(6) \times SO(4)$}  & $(-1,1)\sim(1,1)$ \\ 
          & $(1,-1)\sim(1,1)$ \\ 
        \cline{1-2}
        \multirow{3}{*}{$\displaystyle \frac{SO(10)}{\mathbb{Z}_{2}} \rightarrow \frac{SO(6) \times SO(4)}{ \mathbb{Z}_{2}}$}  & $(-1,1)\sim(1,1)$ \\ 
          & $(1,-1)\sim(1,1)$ \\ 
          & $(\Omega_6,\Omega_4)\sim(1,1)$ \\ 
        \hline 
        \rowcolor{lightgray} 
        \multicolumn{2}{|c|}{$\mathfrak{so}(10) \rightarrow \mathfrak{su}(5)$}\\  
        \hline 
        Lie Group SSB pattern & IR Identification \\ 
        \hline 
         $\text{Spin}(10) \rightarrow SU(5)$  & \multirow{3}{*}{$-$} \\
         \cline{1-1}
        $SO(10) \rightarrow SU(5)$  & \\ 
        \cline{1-1}
        $SO(10)/\mathbb{Z}_{2} \rightarrow SU(5)$  & \\ 
        \hline 
        \rowcolor{lightgray} 
        \multicolumn{2}{|c|}{$\mathfrak{so}(10) \rightarrow \mathfrak{su}(5) \oplus \mathfrak{u}(1)$}\\ 
        \hline 
        Lie Group SSB pattern & IR Identification \\ 
        \hline 
         \multirow{2}{*}{$\text{Spin}(10) \rightarrow \displaystyle \frac{ SU(5) \times U(1)}{\mathbb{Z}_{5}}$}  & \multirow{6}{*}{$(z, 1) \sim (1, e^{2\pi i /5})$} \\
         & \\ 
        \cline{1-1}
        \multirow{2}{*}{$SO(10) \rightarrow \displaystyle \frac{SU(5) \times U(1)}{ \mathbb{Z}_{5}}$ } & \\
        & \\ 
        \cline{1-1} 
        \multirow{2}{*}{$\displaystyle \frac{SO(10)}{\mathbb{Z}_{2}} \rightarrow \frac{SU(5) \times U(1)}{\mathbb{Z}_{5}} $}  & \\ 
          & \\ 
        \hline 
        \rowcolor{lightgray} 
        \multicolumn{2}{|c|}{$E_{6} \rightarrow \mathfrak{su}(3) \oplus \mathfrak{su}(3) \oplus \mathfrak{su}(3)$}\\ 
        \hline 
        Lie Group SSB pattern & IR Identification \\ 
        \hline 
        \multirow{2}{*}{$\displaystyle E_{6} \rightarrow \frac{SU(3) \times SU(3) \times SU(3)}{\mathbb{Z}_{3}}$} & \multirow{2}{*}{$(z, z, z) \sim (1, 1, 1)$} \\ 
        & \\ 
        \hline 
        \multirow{2}{*}{$\displaystyle \frac{E_{6}}{\mathbb{Z}_{3}} \rightarrow \frac{SU(3) \times SU(3) \times SU(3)}{\mathbb{Z}_{3} \times \mathbb{Z}_{3}}$} & $(z, z, z)\sim(1, 1, 1)$ \\ 
        & $(z, 1, z^{-1})\sim(1, 1, 1)$ \\ 
        \hline 
        \rowcolor{lightgray} 
        \multicolumn{2}{|c|}{$E_{6} \rightarrow \mathfrak{so}(10) \oplus \mathfrak{u}(1)$}\\ 
        \hline 
        Lie Group SSB pattern & IR Identification \\ 
        \hline 
        \multirow{2}{*}{$\displaystyle E_{6} \rightarrow \frac{\text{Spin}(10) \times U(1)}{\mathbb{Z}_{4}}$} & \multirow{4}{*}{$(z, 1) \sim (1, e^{2\pi i /4})$} \\ 
        & \\ 
        \cline{1-1} 
        \multirow{2}{*}{$\displaystyle \frac{E_{6}}{\mathbb{Z}_{3}} \rightarrow \frac{\text{Spin}(10) \times U(1)}{\mathbb{Z}_{4}}$} & \\ 
        & \\ 
        \hline 
    \end{tabular}
    \caption{Lie-group SSB patterns for selected Lie-algebra embeddings. The IR identification is written in terms of the compact covering group. In the spin-group rows $\Omega_n=e_1\cdots e_n$. The abelian charges refer to the indicated circle normalization. }
    \label{tab:FamousSSBPatterns}
\end{table}

\begin{table}[!htbp]
    \centering
    \begin{tabular}{|c|c|c|}
         \hline 
         \rowcolor{lightgray}
         \multicolumn{3}{|c|}{$E_{6} \rightarrow \mathfrak{su}(6) \oplus \mathfrak{su}(2)$} \\ 
         \hline 
         \multirow{2}{*}{Lie group SSB pattern} & \multirow{2}{*}{IR identification} & Center Charge Relation \\ 
         & & $(c_{6}: SU(6), \quad c_{2}: SU(2))$ \\ 
         \hline 
         \multirow{2}{*}{$\displaystyle  E_{6} \rightarrow \frac{SU(6) \times SU(2)}{\mathbb{Z}_{2}}$} & \multirow{2}{*}{$(z_{6}^{3}, 1) \sim (1, z_{2})$} & \multirow{2}{*}{$3c_{6} + 3c_{2} = 0 \smod 6$}\\  
         & & \\ 
         \hline 
         \multirow{2}{*}{$\displaystyle  \frac{E_6}{\mathbb Z_3} \rightarrow \frac{SU(6)\times SU(2)}{\mathbb Z_6}$} & \multirow{2}{*}{$(z_{6}, 1) \sim (1, z_{2})$} & \multirow{2}{*}{$-c_{6} + 3c_{2} = 0 \smod 6$} \\  
         & & \\ 

         \hline 
         \rowcolor{lightgray}
         \multicolumn{3}{|c|}{$E_{6} \rightarrow \mathfrak{sp}(8)$} \\ 
         \hline 
         \multirow{2}{*}{Lie group SSB pattern} & \multirow{2}{*}{IR identification} & Center Charge Relation \\ 
         & & ($c: Sp(8)$) \\ 
         \hline 
         \multirow{2}{*}{$\displaystyle  E_{6} \rightarrow \frac{Sp(8)}{\mathbb{Z}_{2}}$} & \multirow{4}{*}{$z \sim 1$} & \multirow{4}{*}{$c = 0 \smod 2$}\\  
         & & \\ 
         \cline{1-1} 
         \multirow{2}{*}{$\displaystyle  \frac{E_{6}}{\mathbb{Z}_{3}} \rightarrow \frac{Sp(8)}{\mathbb{Z}_{2}}$} &  & \\  
         & & \\ 

         \hline 
         \rowcolor{lightgray}
         \multicolumn{3}{|c|}{$E_{6} \rightarrow \mathfrak{su}(3) \oplus G_{2}$} \\ 
         \hline 
         \multirow{2}{*}{Lie group SSB pattern} & \multirow{2}{*}{IR identification} & Center Charge Relation \\ 
         & & ($c_{3}: SU(3)$) \\ 
         \hline 
         $\displaystyle  E_{6} \rightarrow SU(3) \times G_{2}$ & $-$  & $-$ \\ 
         \hline  
         \multirow{2}{*}{$\displaystyle  \frac{E_{6}}{\mathbb{Z}_{3}} \rightarrow \frac{SU(3)}{\mathbb{Z}_{3}} \times G_{2}$} & \multirow{2}{*}{$(z, 1) \sim (1, 1)$} & \multirow{2}{*}{$2c_{3} = 0 \smod 3$}\\  
         & & \\ 

         \hline 
        \end{tabular}
    \caption{Lie Group SSB patterns for some Lie algebra SSB patterns associated with $E_{6}$.}
    \label{tab:E6GlobalStructure}
\end{table} 

\begin{table}[!htbp]
    \centering
    \footnotesize
    \begin{tabular}{|c|c|c|}
        \hline 
         
         \hline 
          \rowcolor{lightgray}\multicolumn{3}{|c|}{ $E_{7} \rightarrow \mathfrak{su}(8)$} \\ 
         \hline 
         \multirow{2}{*}{Lie group SSB pattern} & \multirow{2}{*}{IR identification} & Center charge constraints \\ 
         & & $(c_{8}: SU(8))$ \\ 
         \hline 
         \multirow{2}{*}{$\displaystyle  E_{7} \rightarrow \frac{SU(8)}{\mathbb{Z}_{2}}
         $} & \multirow{2}{*}{$z^4 \sim 1$} & \multirow{2}{*}{$4c_{8} = 0 \smod 8 $}\\  
         & & \\ 
         \hline 
         \multirow{2}{*}{$\displaystyle  \frac{E_{7}}{\mathbb{Z}_{2}} \rightarrow \frac{SU(8)}{\mathbb{Z}_{4}}
         $} & \multirow{2}{*}{$z^2\sim 1$} & \multirow{2}{*}{$2c_{8} = 0 \smod 8 $}\\  
         & & \\ 
         
        \hline 
         \rowcolor{lightgray}
         \multicolumn{3}{|c|}{$E_{7} \rightarrow \mathfrak{su}(6)\oplus \mathfrak{su}(3)$} \\ 
         \hline 
         \multirow{2}{*}{Lie group SSB pattern} & \multirow{2}{*}{IR identification} & Center charge constraints \\ 
         & & ($c_{6}: SU(6)$, $c_{3}: SU(3)$) \\ 
         \hline 
         \multirow{2}{*}{$\displaystyle  E_{7} \rightarrow \frac{SU(6) \times SU(3)}{\mathbb{Z}_{3}}
         $} & \multirow{2}{*}{$(z_6^2,1)\sim(1,z_3)$} & \multirow{2}{*}{$c_{6} - c_{3} = 0 \smod 3$}\\  
         & & \\ 
         \hline 
         \multirow{2}{*}{$\displaystyle  \frac{E_{7}}{\mathbb{Z}_{2}} \rightarrow \frac{SU(6) \times SU(3)}{\mathbb{Z}_{6}}$} &  \multirow{2}{*}{$(e^{2\pi i /6} I_{6}, I_{3}) \sim (I_{6}, e^{-2\pi i /3} I_{3})$} & \multirow{2}{*}{$c_{6} + 2c_{3} = 0 \smod 6$}\\  
         & & \\ 
        
        \hline 
         \rowcolor{lightgray}
         \multicolumn{3}{|c|}{$E_{7} \rightarrow \mathfrak{so}(12)\oplus \mathfrak{su}(2)$} \\ 
         \hline 
         \multirow{2}{*}{Lie group SSB pattern} & \multirow{2}{*}{IR identification} & Center charge constraints \\ 
         & & ($c_{A}, c_{B}: \text{Spin}(12)$, $c_{2}: SU(2)$) \\ 
         \hline 
         \multirow{2}{*}{$\displaystyle  E_{7} \rightarrow \frac{\text{Spin}(12) \times SU(2)}{\mathbb{Z}_{2}}
         $} & \multirow{2}{*}{$(\Omega_{12},I_2)\sim(1,-I_2)$} & \multirow{2}{*}{$c_{A} + c_{2} = 0 \smod 2$}\\  
         & & \\ 
         \hline 
         \multirow{2}{*}{$\displaystyle  \frac{E_{7}}{\mathbb{Z}_{2}} \rightarrow \frac{(\operatorname{Spin}(12)/\langle-\Omega_{12}\rangle)\times SU(2)}{\mathbb Z_2}$} &  $(\Omega_{12},I_2)\sim(1,-I_2)$ & $c_{A} + c_{2} = 0 \smod 2$\\  
         & $(-\Omega_{12},I_2)\sim(1,I_2)$ & $c_{B} = 0 \smod 2$  \\ 

          \hline 
         \rowcolor{lightgray}
         \multicolumn{3}{|c|}{$E_{7} \rightarrow E_{6}\oplus \mathfrak{u}(1)$} \\ 
         \hline 
         \multirow{2}{*}{Lie group SSB pattern} & \multirow{2}{*}{IR identification} &Center charge constraints \\ 
         & & ($e_{6}: E_{6}$, $q: U(1)$) \\ 
         \hline 
         \multirow{2}{*}{$\displaystyle  E_{7} \rightarrow \frac{E_{6} \times U(1)}{\mathbb{Z}_{3}}
         $} & \multirow{2}{*}{$(z,1)\sim(1,e^{-2\pi i/3})$} & \multirow{2}{*}{$2e_6-q=0\smod3$}\\  
         & & \\ 
         \cline{1-1}
         \multirow{2}{*}{$\displaystyle  \frac{E_{7}}{\mathbb{Z}_{2}} \rightarrow \frac{E_{6} \times U(1)}{\mathbb{Z}_{3}}$} & \multirow{2}{*}{$(z,1)\sim(1,e^{2\pi i/3})$} & \multirow{2}{*}{$e_6-q =0\smod 3$} \\  
         &  &  \\

         \hline 
         \rowcolor{lightgray}
         \multicolumn{3}{|c|}{$E_{7} \rightarrow \mathfrak{su}(2)_{L} \oplus \mathfrak{su}(2)_{R}$} \\ 
         \hline 
         \multirow{2}{*}{Lie group SSB pattern} & \multirow{2}{*}{IR identification} & Center charge constraints \\ 
         & & ($c_{2L}:SU(2)_{L}$, $c_{2R}: SU(2)_{R}$) \\ 
         \hline 
         \multirow{2}{*}{$\displaystyle  E_{7} \rightarrow \frac{SU(2)_{L}}{\mathbb{Z}_{2}} \times SU(2)_{R}
         $} & \multirow{2}{*}{$(e^{\pi i} I_{2}, I_{2}) \sim (I_{2},  I_{2})$} & \multirow{2}{*}{$c_{2L} = 0 \smod 2$}\\  
         & & \\ 
         \hline
         \multirow{2}{*}{$\displaystyle  \frac{E_{7}}{\mathbb{Z}_{2}} \rightarrow \frac{SU(2)_{L}}{\mathbb{Z}_{2}} \times \frac{SU(2)_{R}}{\mathbb{Z}_{2}} $}& $(e^{\pi i} I_{2}, I_{2}) \sim (I_{2}, I_{2})$  & $c_{2L} = 0 \smod 2$\\  
         & $(I_{2}, e^{\pi i } I_{2}) \sim (I_{2}, I_{2})$ & $c_{2R} = 0 \smod 2$ \\
         
         \hline 
         \rowcolor{lightgray}
         \multicolumn{3}{|c|}{$E_{7} \rightarrow \mathfrak{su}(3)$} \\ 
         \hline 
         \multirow{2}{*}{Lie group SSB pattern} & \multirow{2}{*}{IR identification} & Center charge constraints \\ 
         & & ($c_{3}: SU(3)$) \\ 
         \hline 
         \multirow{2}{*}{$\displaystyle  E_{7} \rightarrow \frac{SU(3)}{\mathbb{Z}_{3}} $} & \multirow{4}{*}{$e^{-2\pi i /3} I_{3} \sim I_{3}$} & \multirow{4}{*}{$2c_{3} = 0 \smod 3$}\\  
         & & \\ 
         \cline{1-1}
         \multirow{2}{*}{$\displaystyle  \frac{E_{7}}{\mathbb{Z}_{2}} \rightarrow \frac{SU(3)}{\mathbb{Z}_{3}} $}& & \\  
         &  & \\

         \hline

    \end{tabular}
    \caption{Lie-group SSB patterns for selected maximal-subalgebra embeddings of $E_7$. For the $E_{7} \rightarrow \mathfrak{so}(12) \oplus \mathfrak{su}(2)$ case, $c_{A}$ and $c_{B}$ are the center charges with respect to $\Omega_{12} = e_{1} \cdots e_{12}$ and $-\Omega_{12}$, respectively. }
    \label{tab:E7SSB}
\end{table}

\begin{table}[!htbp]
    \centering
    \begin{tabular}{|c|c|c|}
         \hline 
         \rowcolor{lightgray}
         Lie group SSB pattern & IR identification & Center charge constraints \\ 
         \hline 
         \multirow{2}{*}{$\displaystyle E_{8} \rightarrow \frac{SU(5) \times SU(5)}{\mathbb{Z}_{5}}$} & \multirow{2}{*}{$(e^{4\pi i /5}I_{5}, I_{5}) \sim (I_{5}, e^{2\pi i /5} I_{5})$} & $2c_{5, L} - c_{5, R} = 0 \smod 5 $ \\ 
         & & $ (c_{5, L}, c_{5, R}: SU(5))$\\ 
         \hline 
         \multirow{2}{*}{$\displaystyle E_{8} \rightarrow \frac{E_{6} \times SU(3)}{\mathbb{Z}_{3}}$} & \multirow{2}{*}{$(z^{2}, I_{3}) \sim (1, e^{2\pi i /3} I_{3})$} & $2e_{6} - c_{3} = 0 \smod 3$ \\ 
         & & ($e_{6}: E_{6}$, $c_{3}: SU(3)$) \\ 
         \hline 
         \multirow{2}{*}{$\displaystyle E_{8} \rightarrow \frac{SU(9)}{\mathbb{Z}_{3}}$} & \multirow{2}{*}{$e^{2\pi i /3} I_{9} \sim I_{9}$} & $3c_{9} = 0 \smod 9$ \\ 
         & & $(c_{9}: SU(9))$ \\ 
         \hline 
         \multirow{2}{*}{$\displaystyle E_{8} \rightarrow \frac{\text{Spin}(16)}{\mathbb{Z}_{2}}$} & \multirow{2}{*}{$(e_{1} \cdots e_{16}) \sim 1$} & $c_{16A} = 0 \smod 2$ \\ 
         & & $(c_{16A}, c_{16B}: \text{Spin}(16)$) \\ 
         \hline 
         \multirow{2}{*}{$\displaystyle E_{8} \rightarrow \frac{E_{7} \times SU(2)}{\mathbb{Z}_{2}}$} & \multirow{2}{*}{$(z,1)\sim(1,e^{\pi i} I_2)$} & $e_{7} + c_{2} = 0 \smod 2$ \\ 
         & & $(e_{7}: E_{7}$, $c_{2}: SU(2))$ \\ 
         \hline 
    \end{tabular}
    \caption{SSB patterns from $E_{8}$ to some of its maximal subalgebras. For the $E_{8} \rightarrow \mathfrak{so}(16)$ case, $c_{A}$ and $c_{B}$ are the center charges with respect to $\Omega_{16} = e_{1} \cdots e_{16}$ and $-\Omega_{16}$, respectively.}
    \label{tab:E8SSB}
\end{table}
\begin{table}[!htbp]
    \centering
    \begin{tabular}{|c|c|c|}
         \hline
         \rowcolor{lightgray}
         Lie group SSB pattern & IR identification & Center Charge Relation \\ 
         \hline 
         \multirow{2}{*}{$\displaystyle  F_{4} \rightarrow \frac{Sp(6) \times SU(2)}{\mathbb{Z}_{2}}$} & \multirow{2}{*}{$(e^{-\pi i } I_{6}, I_{2}) \sim (I_{6}, e^{\pi i } I_{2})$} & $c_{6} + c_{2} = 0 \smod 2$\\  
         & & $(c_{6}: \text{Sp}(6)$, $c_{2}: SU(2))$\\ 
         
         \hline 
         \multirow{2}{*}{$\displaystyle F_{4} \rightarrow \frac{SU(3)_{L} \times SU(3)_{R}}{\mathbb{Z}_{3}}$} & \multirow{2}{*}{$(e^{2\pi i /3} I_{3}, I_{3}) \sim (I_{3}, e^{2\pi i /3} I_{3})$} & $-c_{3L} + c_{3R} = 0 \smod 3$\\ 
         & & $(c_{3L}: SU(3)_{L}, c_{3R} : SU(3)_{R})$\\ 
         \hline 
         \multirow{2}{*}{$\displaystyle F_{4} \rightarrow \text{Spin}(9)$} & \multirow{2}{*}{$-$} & \multirow{2}{*}{$-$}\\ 
         & & \\ 
         \hline 
    \end{tabular}
    \caption{Selected symmetry-breaking patterns of $F_4$, with explicit center identifications and corresponding charge constraints.}
    \label{tab:F4SSB}
\end{table}

\newpage 
\bibliographystyle{JHEP}
\bibliography{GUT}

\end{document}